\documentclass[11pt]{article}
\usepackage[margin=1in]{geometry}
\usepackage[sectionbib]{natbib}
\usepackage{array,rotating}
\usepackage{placeins}
\usepackage{float}
\usepackage{needspace}
\usepackage{amsmath,amssymb,amsfonts,amsthm,mathtools}
\usepackage{bm,graphicx,booktabs,multirow}
\usepackage{enumitem}
\usepackage[hidelinks]{hyperref}
\newtheorem{theorem}{Theorem}
\newtheorem{lemma}{Lemma}
\newtheorem{corollary}{Corollary}
\newtheorem{proposition}{Proposition}
\theoremstyle{definition}
\newtheorem{definition}{Definition}
\newtheorem{assumption}{Assumption}
\newtheorem{example}{Example}
\newtheorem{remark}{Remark}

\newcommand{\R}{\mathbb{R}}
\newcommand{\E}{\mathbb{E}}
\newcommand{\T}{\top}
\newcommand{\loglog}{\operatorname{loglog}}
\newcommand{\logit}{\operatorname{logit}}

\title{Power-quantile regression for bounded responses:\\ coherence, the log-log link and likelihood inference}
\author{Rolando de la Cruz\thanks{Faculty of Engineering and Sciences, Universidad Adolfo Ib\'a\~nez, and N\'ucleo Milenio para la Ciencia de Datos Sociales (SODAS), Santiago, Chile. Corresponding author. E-mail: rolando.delacruz@uai.cl}
\and Christian E. Galarza\thanks{Departamento de Matem\'aticas, Escuela Superior Polit\'ecnica del Litoral, Guayaquil, Ecuador. E-mail: chedgala@espol.edu.ec}
\and Jorge R. Ochoa\thanks{Department of Mathematics, University of Atacama, Copiap\'o, Chile. E-mail: jorge.ochoa.15@alumnos.uda.cl}
\and Hugo S. Salinas\thanks{Department of Mathematics, University of Atacama, Copiap\'o, Chile. E-mail: hugo.salinas@uda.cl}}
\date{}

\begin{document}
\maketitle

\begin{abstract}
Quantile regression models for bounded responses link the quantile at an analyst-chosen reference level to covariates; models fitted at different levels in general differ. For the power-quantile class of unit distributions, which contains the unit-Weibull and unit truncated positive normal (UTPN) models, we characterize when the choice of reference level is a reparameterization. With covariates varying along a segment, a link onto the real line has this property exactly when the family is a location family on the link scale; for the class this singles out the log-log link, and under the logit, probit and complementary log-log links models at two levels share no law that varies along the segment. Under the log-log link one fit gives all conditional quantiles, estimating common slopes more efficiently than linear quantile regression under correct specification. For power-shape families such as the unit-Weibull, an affine reciprocal shape gives quantile-specific slopes and keeps coherence. For the UTPN model, a non-steep exponential family, we derive conditions for maximum likelihood estimation and quantify how penalties that guarantee existence change the second-order bias coefficient of the shape estimator.

\end{abstract}

\renewcommand{\theequation}{\thesection.\arabic{equation}}

\section{Introduction}\label{sec:intro}

Proportions, rates and indices restricted to the unit interval are common in applications, and quantile regression \citep{A01} describes how their whole conditional distribution changes with covariates. A large literature builds parametric quantile regression models for such responses by taking a unit distribution with a closed-form quantile function, reparameterizing it by its quantile $\mu$ at a level $\tau_0$, the \emph{reference level}, and linking $\mu$ to covariates, almost always through the logit function \citep[e.g.][]{O15,Mazucheli2020UW}. Seven of these models, and five more after another choice of the parameter held fixed, belong to what we call the \emph{power-quantile class}: the laws of $Y=\exp(-\sigma W)$, with $W$ positive and a shape parameter $\lambda$ indexing its law.

Unlike linear quantile regression, a parametric fit at level $\tau_0$ specifies the whole conditional distribution, yet $\tau_0$ is chosen by the analyst and models at several levels are fitted separately, which produces several conditional distributions for the same data. The choice is not innocuous. In the body fat data of Section~\ref{sec:app-bodyfat}, the maximized log-likelihood of the unit truncated positive normal (UTPN) model with logit link rises from $449.30$ at $\tau_0=0.02$ to $454.70$ at $\tau_0=0.98$: each level gives a different model. With the log-log link, $\loglog(y)=-\log(-\log y)$, fits at five levels give the same slopes, shape and likelihood. We take as a principle that the model should not depend on the reference level, call a link \emph{coherent} when the models indexed by all levels coincide, and ask which links are coherent, what structure the model has under a coherent link, and what that structure implies for estimation.

The first answer is a characterization. With a common shape and a covariate space containing a segment, a link onto the real line is coherent exactly when the family is a location family on the scale of the link, and the coherent links are then the affine transformations of that scale (Proposition~\ref{prop:T-location}); in the terminology of \citet{HothornMostBuhlmann2018}, the model is then a linear transformation model with the link as transformation. For the power-quantile class, $\loglog(Y)=-\log\sigma-\log W$, so the log-log link is, up to affine maps, the only coherent link onto the real line (Theorem~\ref{thm:coherence}), and under the logit, probit and complementary log-log links models at two levels share no law whose quantile varies along a segment (Proposition~\ref{prop:incompat}). Proposition~\ref{prop:T-location} explains why the logit link is coherent for the Johnson $S_B$ model and the probit link for the Vasicek model.

The second answer is that a coherent fit is one fit for all quantiles: under the log-log link every member is an accelerated failure time model for $-\log Y$, a change of $\tau_0$ only reparameterizes the intercept, and the common slopes are, under correct specification, estimated more efficiently than by linear quantile regression (Corollary~\ref{cor:loglog}, Proposition~\ref{prop:class-inf}). The common slopes come from the common shape, not from coherence: a linear predictor for $1/\lambda$ keeps the unit-Weibull model coherent and gives quantile-specific slopes (Proposition~\ref{prop:shape-x}).

The third answer concerns the UTPN model, whose exponential family is not steep \citep{delCastillo1994}: its boundary contains the exponential laws for $-\log Y$, and the likelihood can be maximized there. Under the log-log link the intercept is a free scale parameter, which reduces the regression likelihood to a homogeneous one. The resulting profile gives a sufficient condition for existence (Theorem~\ref{thm:exist-reg}), and the local analysis shows that this condition is not necessary (Theorem~\ref{thm:local}). Under the stated design conditions, the maximum likelihood estimator exists and is unique with probability tending to one, and is consistent and asymptotically normal (Theorem~\ref{thm:global}). Penalties that enforce existence add to the second-order bias coefficient of the shape a term that is unbounded near the boundary (Proposition~\ref{prop:penalty}).

Models that specify all quantiles jointly, so that no reference level arises, include quantile regression coefficient models with $\beta(\tau)=\Theta b(\tau)$ for a known basis \citep{FrumentoBottai2016} and transformation models \citep{HothornMostBuhlmann2018}; under a coherent link the quantile-parameterized models become models of this kind, with a basis determined by the family. Separately fitted linear quantile regressions can also cross, which \citet{BondellReichWang2010} prevent by constraining a joint fit; a coherent model gives all quantiles from one law, so they cannot cross. For the truncated normal family, existence was settled in the homogeneous case by \citet{delCastillo1994}; we are not aware of results for regression on its scale. Sections~\ref{sec:coherence} to~\ref{sec:utpn} contain the theory, Sections~\ref{sec:simulation} and~\ref{sec:application} simulations and two applications, and Section~\ref{sec:discussion} a discussion; proofs and further results are in the Supplementary Material.

\section{Coherence and the Choice of Link}\label{sec:coherence}

\subsection{The power-quantile class and its quantile regression models}\label{sec:class}

\begin{definition}[Power-quantile class]\label{def:class}
Let $\{F_W(\cdot;\lambda):\lambda\in\Lambda\}$ be a family of distribution functions of positive random variables, each continuous and strictly increasing on $(0,\infty)$. For $\sigma>0$ let $Y=\exp(-\sigma W)$ with $W\sim F_W(\cdot;\lambda)$. The family of distributions of $Y$, indexed by $(\sigma,\lambda)\in(0,\infty)\times\Lambda$, is the power-quantile class generated by $F_W$, with shape $\lambda$.
\end{definition}

The quantile function of $Y$ is $Q_Y(\tau;\sigma,\lambda)=\exp\{-\sigma c_\lambda(\tau)\}$, where $c_\lambda(\tau)=F_W^{-1}(1-\tau;\lambda)$ is a continuous strictly decreasing bijection of $(0,1)$ onto $(0,\infty)$.

\begin{lemma}[Quantile reparameterization]\label{lem:reparam}
Fix $\tau_0\in(0,1)$ and $\lambda\in\Lambda$. The map $\sigma\mapsto\mu=Q_Y(\tau_0;\sigma,\lambda)$ is a bijection of $(0,\infty)$ onto $(0,1)$, with inverse $\sigma=-\log\mu/c_\lambda(\tau_0)$, and for every $\tau\in(0,1)$
\begin{equation}\label{eq:power-quantile}
Q_Y(\tau)=\mu^{\,\kappa_\lambda(\tau,\tau_0)},\qquad \kappa_\lambda(\tau,\tau_0)=\frac{c_\lambda(\tau)}{c_\lambda(\tau_0)} .
\end{equation}
\end{lemma}

Every quantile is thus a power of any other, with an exponent that depends only on the shape and the two levels. The class contains the UTPN model of \citet{H08}, in which $W$ is normal with mean $\lambda$ and unit variance truncated to $(0,\infty)$ and $c_\lambda(\tau)=\lambda-\Phi^{-1}\{\tau\Phi(\lambda)\}$, the unit-Weibull model, with $c_\lambda(\tau)=(-\log\tau)^{1/\lambda}$, and five other published models; Section~\ref{sec:S-class} of the Supplementary Material gives a membership criterion, applies it to twenty-two published models and verifies that the shape is identifiable for the members, which the likelihood results require.

Let $g:(0,1)\to\R$ be a link, a continuous strictly monotone bijection of $(0,1)$ onto $\R$. Covariate vectors are $x=(1,\tilde x^\T)^\T$ with $\tilde x\in\mathcal X\subseteq\R^p$, and $\beta=(\beta_0,\tilde\beta^\T)^\T$. We write $Q_\tau(x)$ for the conditional $\tau$-quantile of $Y$ given $x$.

\begin{definition}[Quantile regression model at level $\tau_0$, coherence]\label{def:model}\label{def:coherence}
The model $\mathcal M(g,\tau_0)$ specifies that, given $x$, $Y$ belongs to the power-quantile class with shape $\lambda\in\Lambda$, not depending on $x$, and with $\tau_0$-quantile satisfying $g\{Q_{\tau_0}(x)\}=x^\T\beta$. By Lemma~\ref{lem:reparam}, this is equivalent to
\begin{equation}\label{eq:sigma-x}
\sigma(x)=\frac{u(x^\T\beta)}{c_\lambda(\tau_0)},\qquad u(\eta)=-\log g^{-1}(\eta).
\end{equation}
We identify $\mathcal M(g,\tau_0)$ with the set of conditional distributions $\{x\mapsto\mathcal L(Y\mid x):\beta\in\R^{p+1},\lambda\in\Lambda\}$. The link $g$ is \emph{coherent} if $\mathcal M(g,\tau_0)=\mathcal M(g,\tau_1)$ for all $\tau_0,\tau_1\in(0,1)$.
\end{definition}

Coherence says that every conditional distribution that is linear in the $\tau_0$-quantile on the scale of $g$ is also linear in the $\tau_1$-quantile. By \eqref{eq:sigma-x}, the reference level enters the scale of the response through $c_\lambda(\tau_0)$, a function of the shape, so that choosing $\tau_0$ amounts to choosing a link for $\sigma(x)$. Coherence is distinct from non-crossing, which holds for one parametric conditional distribution whatever the link, and it does not imply common slopes (Proposition~\ref{prop:shape-x}).

\subsection{Characterization of coherent links}\label{sec:coherence-char}

\begin{assumption}\label{ass:segment}
$\mathcal X$ contains a nondegenerate segment $\{\tilde x_0+td:\ t\in(t_1,t_2)\}$, with $d\neq0$ and $-\infty<t_1<t_2<\infty$.
\end{assumption}

Assumption~\ref{ass:segment} concerns the covariate space, not the observed design points; it holds whenever one covariate can vary over an interval with the others held fixed, and fails, for example, for a covariate and its square. Some such condition is needed: if $\mathcal X$ is finite and the vectors $x$, $\tilde x\in\mathcal X$, are linearly independent (a saturated design), every link is coherent, because a law of the class is determined by its shape and its $\tau_1$-quantile, and every real function on $\mathcal X$ is of the form $x^\T\beta'$.

The characterization applies to any family that becomes a location family after a transformation of the response, and we state it in that form. Let $T:(0,1)\to\R$ be a continuous strictly increasing bijection and $\{G(\cdot;\lambda):\lambda\in\Lambda\}$ a family of continuous strictly increasing distribution functions on $\R$.

\begin{definition}[Transformed location family]\label{def:T-location}
The $T$-location family generated by $G$ is the family of distributions of $Y=T^{-1}(m+V)$, $V\sim G(\cdot;\lambda)$, indexed by $(m,\lambda)\in\R\times\Lambda$, with shape $\lambda$. A \emph{quantile-parameterized family with common shape} is a family $\{Q(\cdot;\mu,\lambda,\tau_0):\mu\in(0,1),\lambda\in\Lambda\}$ of quantile functions, defined for each $\tau_0\in(0,1)$, each a continuous strictly increasing bijection of $(0,1)$ onto itself with $Q(\tau_0;\mu,\lambda,\tau_0)=\mu$, such that, for fixed $\lambda$, the set $\mathcal L_\lambda$ of distributions with quantile functions $Q(\cdot;\mu,\lambda,\tau_0)$, $\mu\in(0,1)$, does not depend on $\tau_0$.
\end{definition}

With $q_\lambda=G^{-1}(\cdot;\lambda)$, the $T$-location family satisfies $T\{Q_Y(\tau)\}=T(\mu)+q_\lambda(\tau)-q_\lambda(\tau_0)$ when it is parameterized by its $\tau_0$-quantile $\mu$, so it is a quantile-parameterized family with common shape. For such a family the models $\mathcal M(g,\tau_0)$ and coherence are defined as in Definition~\ref{def:model}. For a link whose range is an interval $\Omega\neq\R$, the coefficients are restricted to $\{\beta:x^\T\beta\in\Omega\text{ for all }\tilde x\in\mathcal X\}$.

\begin{proposition}[Coherent links of transformed location families]\label{prop:T-location}
Let $T$ and $G$ be as above.
\begin{enumerate}[label=(\alph*),leftmargin=*]
\item The power-quantile class generated by $F_W$ is the $\loglog$-location family generated by $G(v;\lambda)=1-F_W(e^{-v};\lambda)$, with $m=-\log\sigma$ and $\loglog(\mu)=-\log(-\log\mu)$; conversely, every $\loglog$-location family is a power-quantile class.
\item Every link $g=A\,T+B$, $A\neq0$, $B\in\R$, is coherent for the $T$-location family. Conversely, if Assumption~\ref{ass:segment} holds, every continuous strictly monotone map of $(0,1)$ onto $\R$ that is coherent for that family is of this form.
\item Every link $g=A\exp(-kT)+B$, $A\neq0$, $k\neq0$, $B\in\R$, whose range is a half-line, is coherent for the $T$-location family. If, in addition to Assumption~\ref{ass:segment}, $\mathcal X$ is bounded, every coherent continuous strictly monotone $g:(0,1)\to\R$ whose range is not $\R$ is of this form; in particular, no link with bounded range is coherent.
\item Let a quantile-parameterized family with common shape be given, and fix $\lambda$. There is a continuous strictly increasing distribution function $G(\cdot;\lambda)$ on $\R$ such that $\mathcal L_\lambda$ is the set of distributions of $T^{-1}(m+V)$, $V\sim G(\cdot;\lambda)$, $m\in\R$, if and only if, for some (equivalently, for every) $\tau_0$ and every $\tau\in(0,1)$, the difference $T\{Q(\tau;\mu,\lambda,\tau_0)\}-T(\mu)$ does not depend on $\mu$.
\item Let a quantile-parameterized family with common shape be given and let Assumption~\ref{ass:segment} hold. If a continuous strictly monotone map $g$ of $(0,1)$ onto $\R$ is coherent for it, then $g\{Q(\tau;\mu,\lambda,\tau_0)\}-g(\mu)$ does not depend on $\mu$ for every $\lambda$, $\tau_0$ and $\tau$. Hence, by (d) with $T=g$ or $T=-g$, the family is a location family on the scale of $g$, and by (b) its coherent links onto $\R$ are the affine transformations of $g$.
\end{enumerate}
\end{proposition}

Part (a) places the power-quantile class among these families with $T=\loglog$, and for the class part (b) reads as follows.

\begin{theorem}[Uniqueness of the log-log link]\label{thm:coherence}
A link $g=A\loglog+B$, with $A\neq0$ and $B\in\R$, is coherent for the power-quantile class. Conversely, under Assumption~\ref{ass:segment}, every coherent link onto $\R$ is of this form.
\end{theorem}

The classification follows from a functional equation for the action of changes in reference level (Section~\ref{sec:S-proofs-coherence}): coherence reduces to $K(\kappa v)=a(\kappa)+b(\kappa)K(v)$ for $K=u^{-1}$, whose continuous strictly monotone solutions are the affine transformations of the logarithm and of the powers $v^k$, $k\neq0$. The logarithmic solution yields the log-log link, and the power solutions yield the links with half-line range of (c), $A(-\log\mu)^k+B$ for the class; the transformation $\psi=\loglog^{-1}\circ T$ transfers the classification to $T$-location families (Proposition~\ref{prop:T-location}).

The mechanism behind the converse is simple. If $g$ is coherent, the map $H$ that sends $g$ of the $\tau_0$-quantile of a law to $g$ of its $\tau_1$-quantile must carry every function $\tilde x\mapsto x^\T\beta$ to another function of the same form. Along the segment of Assumption~\ref{ass:segment} both are affine in the position on the segment, so $H$ is affine on an interval; scaling the slopes and moving the intercept extends this to the whole line, and the order of quantiles, which has the same sign for every law, forces the slope of $H$ to be one: if $H(\eta)=a+b\eta$ and $H(\eta)-\eta$ has a constant strict sign on all of $\R$, then $b=1$. Coherence therefore makes every change of reference level act as a translation on the scale of the link, which is the definition of a location family on that scale. On the log-log scale the class has exactly this property, since $\loglog\{Q_Y(\tau)\}=\loglog(\mu)-\log\kappa_\lambda(\tau,\tau_0)$.

By (d), whether a published model is a $T$-location family can be checked by evaluating $T\{Q(\tau;\mu,\lambda,\tau_0)\}-T(\mu)$ over $\mu$. The Johnson $S_B$, unit-logistic and unit-Gumbel models are logit-location families, so the logit link is coherent for them; the Vasicek model is a probit-location family, so its coherent links are the affine transformations of the probit link, not the logit link of its software. The link should follow from the family, and for the power-quantile class it is the log-log link.

\subsection{Incompatibility under the usual links}\label{sec:incompat}

Theorem~\ref{thm:coherence} concerns all pairs of levels. For the usual links the failure occurs at every single pair.

\begin{proposition}[Incompatibility]\label{prop:incompat}
Let $g\in\{\logit,\ \Phi^{-1},\ \mathrm{cloglog}\}$ and $\tau_0\neq\tau_1$. Suppose that the conditional law of $Y$ belongs to $\mathcal M(g,\tau_0)$ and that its $\tau_0$-quantile is nonconstant along some segment $\{\tilde x_0+td:\ t\in(t_1,t_2)\}\subseteq\mathcal X$, $d\neq0$. Then there is no $\beta'$ such that $g\{Q_{\tau_1}(x)\}=x^\T\beta'$ for all $\tilde x\in\mathcal X$; in particular, the law does not belong to $\mathcal M(g,\tau_1)$.
\end{proposition}

Separate fits at several levels with these links therefore cannot all be correctly specified. Incompatibility does not imply that their quantiles are far apart: in the body fat data the discrepancy is small, while the maximized likelihood changes with $\tau_0$ (Section~\ref{sec:app-bodyfat}).

\section{One Fit for All Quantiles}\label{sec:onefit}

\subsection{The log-log model}\label{sec:loglog-model}

\begin{corollary}[Properties of the log-log model]\label{cor:loglog}
Under $g=\loglog$ write $\mathcal M_{\rm LL}=\mathcal M(\loglog,\tau_0)$, which does not depend on $\tau_0$ by Theorem~\ref{thm:coherence}. Then:
\begin{enumerate}[label=(\alph*),leftmargin=*]
\item For every $\tau\in(0,1)$, $\loglog\{Q_\tau(x)\}=\beta_0(\tau)+\tilde x^\T\tilde\beta$ with $\beta_0(\tau)=\beta_0-\log\kappa_\lambda(\tau,\tau_0)$, strictly increasing in $\tau$. All conditional quantiles share the slope vector $\tilde\beta$, and the quantile curves are parallel on the log-log scale.
\item The map $(\beta_0,\tilde\beta,\lambda)\mapsto(\beta_0-\log\kappa_\lambda(\tau_1,\tau_0),\tilde\beta,\lambda)$ is a bijection between the parameterizations at levels $\tau_0$ and $\tau_1$ that leaves the conditional laws unchanged. Hence the supremum of the likelihood and the set of maximum likelihood estimates of $(\tilde\beta,\lambda)$ do not depend on $\tau_0$, and whenever the maximum likelihood estimator is unique, fits at different levels give the same fitted conditional distribution.
\item $Z=-\log Y$ satisfies $Z=\sigma(x)W$ with $\log\sigma(x)=\alpha-\tilde x^\T\tilde\beta$, $\alpha=-\beta_0-\log c_\lambda(\tau_0)$: $\mathcal M_{\rm LL}$ is an accelerated failure time model for $Z$ \citep{KalbfleischPrentice2002}, in which a unit increase in $\tilde x_j$ multiplies every quantile of $-\log Y$ by $e^{-\beta_j}$.
\end{enumerate}
\end{corollary}

By (c), the unit-Weibull and unit-gamma log-log models can be fitted with standard survival software applied to $z=-\log y$ (Section~\ref{sec:S-aft}).

\subsection{What a change of reference level preserves}\label{sec:preserved}

Under the log-log link the choice of $\tau_0$ is a reparameterization of the intercept and nothing else: the slopes, the shape, the likelihood and the fitted conditional distribution are the same at every level, and $\beta_j$ has one interpretation, as a multiplicative effect on every quantile of $-\log Y$. Quantiles, intervals and predictions at all levels follow from a single fit.

Under the logit, probit and complementary log-log links, when the $\tau_0$-quantile varies along a segment of the covariate space, the same choice changes the model. By \eqref{eq:sigma-x}, the scale is $u(x^\T\beta)/c_\lambda(\tau_0)$, and the factor $1/c_\lambda(\tau_0)$, a function of the shape, is not absorbed by the intercept unless $u$ is exponential, that is, unless $g$ is an affine transformation of $\loglog$. Separate fits at several levels then estimate parameters of different models, at most one of which can contain the generating law (Proposition~\ref{prop:incompat}), and differences between their slopes are not quantile-specific effects within a single model.

What the log-log model does restrict is the variation of covariate effects across levels. By Corollary~\ref{cor:loglog}(a) the slopes are common to all levels on the log-log scale. This restriction comes from the shape being common to all covariate values, and not from coherence: applied at each $x$, Lemma~\ref{lem:reparam} gives
\[
\loglog\{Q_\tau(x)\}=\loglog\{Q_{\tau_0}(x)\}-\log\kappa_{\lambda(x)}(\tau,\tau_0),
\]
and when the shape varies with $x$ the shift is a function of $x$ that the intercept cannot absorb. Common slopes are the location-shift hypothesis for the linear quantile regression (LQR) of $\loglog(y)$ \citep{KoenkerXiao2002}, which can be tested. For members in which the shape acts as a power, a regression for the shape relaxes the restriction without losing coherence.

\begin{proposition}[Coherence with a covariate-dependent shape]\label{prop:shape-x}
Let $W_\lambda=V^{1/\lambda}$, $\lambda>0$, where $V>0$ has a continuous distribution function $F_V$, strictly increasing on $(0,\infty)$, and let $l_\tau=\log F_V^{-1}(1-\tau)$, so that $\log c_\lambda(\tau)=l_\tau/\lambda$, as for the unit-Weibull model, with $l_\tau=\log(-\log\tau)$. Suppose that, given $x$, $Y$ has the law of $\exp(-\sigma W_{\lambda(x)})$ for some $\sigma=\sigma(x)>0$ and $\lambda(x)>0$, with $\loglog\{Q_{\tau_0}(x)\}=x^\T\beta$.
\begin{enumerate}[label=(\alph*),leftmargin=*]
\item If $1/\lambda(x)=x^\T\nu$, with $x^\T\nu>0$ on $\mathcal X$, then $\loglog\{Q_\tau(x)\}=x^\T\{\beta+(l_{\tau_0}-l_\tau)\nu\}$ for every $\tau$. The model in which $(\beta,\nu)$ ranges over the vectors with $x^\T\nu>0$ on $\mathcal X$ is coherent: $(\beta,\nu)\mapsto(\beta+(l_{\tau_0}-l_{\tau_1})\nu,\nu)$ maps its parameterization at level $\tau_0$ onto that at level $\tau_1$ without changing the laws, and its slopes $\tilde\beta+(l_{\tau_0}-l_\tau)\tilde\nu$ vary with $\tau$ when $\tilde\nu\neq0$.
\item If $\tilde x\mapsto1/\lambda(x)$ is not affine along a segment contained in $\mathcal X$, for instance if $\log\lambda(x)=x^\T\nu$ with $x^\T\nu$ nonconstant on it, then for every $\tau\neq\tau_0$ the law belongs to no model with a linear predictor for $\loglog\{Q_\tau(x)\}$.
\end{enumerate}
\end{proposition}

By (a), the coefficient functions on the log-log scale are of the form $\Theta b(\tau)$ of \citet{FrumentoBottai2016}, with $\Theta=(\beta,\nu)$ and a basis $b(\tau)=(1,l_{\tau_0}-l_\tau)^\T$ determined by the family. In the piped water data this model fits far better than the common-shape fits (Section~\ref{sec:app-water}).

\subsection{Efficiency of a single fit}\label{sec:general}

By Corollary~\ref{cor:loglog}(c), under the log-log link every member of the class satisfies
\begin{equation}\label{eq:aft}
\log Z_i=x_i^\T\gamma+\varepsilon_i,\qquad \varepsilon_i=\log W_i\ \text{independent},
\end{equation}
with $\gamma=(\alpha,\delta^\T)^\T$, $\delta=-\tilde\beta$ and $\theta=(\gamma^\T,\lambda)^\T$: a location model for $\log Z$ whose error distribution depends only on the shape. Let $f_\varepsilon(\cdot;\lambda)$ be the density of $\varepsilon$, $\chi_\lambda=\partial\log f_\varepsilon/\partial t$, $s_\lambda=\partial\log f_\varepsilon/\partial\lambda$, $I_{\rm loc}=\E\chi_\lambda(\varepsilon)^2$, $I_{\gamma\lambda}=-\E\{\chi_\lambda(\varepsilon)s_\lambda(\varepsilon)\}$ and $I_{\lambda\lambda}=\E s_\lambda(\varepsilon)^2$, $X$ the design matrix, $\mathbf 1$ the vector of ones and $\Sigma_{x,c}$ the limit of the empirical covariance matrix of the $\tilde x_i$. Under standard regularity conditions (Assumption~\ref{ass:asn}), which hold at every shape for the UTPN, unit-Weibull and unit-gamma models, the likelihood equations have, with probability tending to one, a consistent and asymptotically normal root (Proposition~\ref{prop:asn}).

\begin{proposition}[Information, orthogonality and efficiency]\label{prop:class-inf}
Let the conditions of Assumption~\ref{ass:asn} hold.
\begin{enumerate}[label=(\alph*),leftmargin=*]
\item The expected information for $\theta$ is $\mathcal I(\theta)=\begin{pmatrix} I_{\rm loc}X^\T X & I_{\gamma\lambda}X^\T\mathbf 1\\ I_{\gamma\lambda}\mathbf 1^\T X & n\,I_{\lambda\lambda}\end{pmatrix}$. If the covariates are centered, it is block diagonal, so that the slopes are orthogonal to $(\alpha,\lambda)$ \citep{CoxReid1987}, and in any case the slope component $\hat\delta_n$ of the consistent root satisfies $\sqrt n(\hat\delta_n-\delta_0)\to N(0,\{I_{\rm loc}(\lambda_0)\Sigma_{x,c}\}^{-1})$, the limit that holds when $\lambda$ is known.
\item Let $\xi_\tau=\log c_{\lambda_0}(\tau)$. The slopes of the LQR of $\loglog(y)$ at level $\tau$ have asymptotic covariance $\tau(1-\tau)f_\varepsilon(\xi_\tau;\lambda_0)^{-2}\Sigma_{x,c}^{-1}$, and the asymptotic relative efficiency of $\hat\delta_n$ with respect to them is
\[
\mathrm{ARE}_\delta(\tau,\lambda_0)=I_{\rm loc}(\lambda_0)\,\tau(1-\tau)\,f_\varepsilon(\xi_\tau;\lambda_0)^{-2}\ >1 .
\]
\end{enumerate}
\end{proposition}

For the unit-Weibull model $I_{\rm loc}(\lambda)=\lambda^2$ and for the UTPN model $I_{\rm loc}(\lambda)=1+\E W^2$. Part (b) states that, when the model is correct, the single fit estimates the common slopes strictly more efficiently than LQR at every level. For the UTPN model the ratio exceeds $1.5$ at all tabulated levels for the four shapes considered and exceeds $10$ at $\tau\in\{0.90,0.95\}$ for $\lambda\in\{-1,0.75,3\}$ (Table~\ref{tab:are} in Section~\ref{sec:S-quantiles}, with the efficiency for conditional quantiles). With a constant shape, $\loglog(y)$ follows a linear location model, the setting of composite quantile regression \citep{ZouYuan2008}, which estimates common slopes by pooling the check losses of several levels; part (b) compares the single fit with LQR at one level. Section~\ref{sec:simulation} examines what happens when the model is wrong.

\section{Likelihood in the UTPN Model}\label{sec:utpn}

This section asks what happens when a coherent model whose family has a boundary of genuine distributions, the UTPN log-log model, is fitted by maximum likelihood. In this model the free scale intercept reduces the likelihood at fixed slopes to a homogeneous truncated normal problem; this reduction makes the exponential boundary explicit and leads to finite-sample criteria for existence.

\subsection{The exponential face and the homogeneous case}\label{sec:face}

Let $Z=-\log Y$ have the truncated positive normal law $\mathrm{TPN}(\sigma,\lambda)$, with density $\phi(z/\sigma-\lambda)/\{\sigma\Phi(\lambda)\}$, $z>0$. Expanding the square,
\begin{equation}\label{eq:expfam}
f_Z(z)=\exp\{\eta_1z^2+\eta_2z-\psi(\eta)\},\qquad \eta_1=-\frac{1}{2\sigma^2},\quad \eta_2=\frac{\lambda}{\sigma},
\end{equation}
an exponential family with natural parameter space $\mathcal N=\{\eta_1<0\}\cup\{\eta_1=0,\ \eta_2<0\}$. Its interior corresponds to $(\sigma,\lambda)$, and the \emph{exponential face} $\{\eta_1=0,\ \eta_2<0\}$ consists of the exponential laws for $Z$, the power-function laws for $Y$, reached as $\lambda\to-\infty$ and $\sigma\to\infty$ with $\lambda/\sigma\to\eta_2$. The family is neither regular nor steep \citep{delCastillo1994}, so the existence theory of \citet[Ch.~5]{Brown1986} does not apply, and the estimate can lie on the face. The ratio $r(\lambda)=\E Z^2/(\E Z)^2$ does not depend on $\sigma$ and decreases strictly from $2$ to $1$ as $\lambda$ increases from $-\infty$ to $\infty$ (Lemma~\ref{lem:ratio}).

In the homogeneous model this ratio decides existence. For a sample that is not constant, let $m_k=n^{-1}\sum_iz_i^k$ and $R_n=m_2/m_1^2$. If $R_n<2$ the maximum likelihood estimator exists, is unique and satisfies $\hat\lambda=r^{-1}(R_n)$; if $R_n\ge2$ the likelihood has no maximizer, its supremum is the maximized likelihood of the exponential law, and every maximizing sequence approaches the face \citep[Theorem~4.2]{delCastillo1994}. The event $R_n\ge2$ has positive probability for every $n\ge3$, substantial for negative shapes and small samples ($0.12$ for $\lambda=-1$ and $n=10$; Section~\ref{sec:S-homog}). The criterion is an equivalence: one number decides whether the estimate is interior or on the face. In regression the equivalence in terms of the moment ratio is lost; Theorem~\ref{thm:exist-reg}(ii) gives an equivalence in terms of the profile likelihood, and the results below separate what a single number certifies from what it does not.

\subsection{Existence in regression}\label{sec:existence}

By Corollary~\ref{cor:loglog}(c) the UTPN log-log model is
\begin{equation}\label{eq:reg-scale}
Z_i\sim\mathrm{TPN}(\sigma_i,\lambda),\qquad \sigma_i=\sigma\exp(\tilde x_i^\T\delta),
\end{equation}
independently, with $\delta=-\tilde\beta$. Under the log-log link the intercept is a free scale parameter, and this reduces the regression likelihood to a homogeneous one. For $\delta\in\R^p$ let $w_i(\delta)=z_i\exp(-\tilde x_i^\T\delta)$, $m_k(\delta)=n^{-1}\sum_iw_i(\delta)^k$ and $R(\delta)=m_2(\delta)/m_1(\delta)^2$. In the boundary model for regression $Z_i$ is exponential with mean $\omega\exp(\tilde x_i^\T\delta)$, and its log-likelihood maximized over $\omega$ is $\ell_E(\delta)=-n\log m_1(\delta)-n-\sum_i\tilde x_i^\T\delta$.

\begin{assumption}\label{ass:design}
(a) The $n\times(p+1)$ matrix with rows $(1,\tilde x_i^\T)$ has full column rank. (b) The vector $(\log z_1,\dots,\log z_n)^\T$ does not belong to its column space.
\end{assumption}

Under (a), $\ell_E$ is strictly concave with a unique maximizer $\hat\delta_E$, the slopes of a gamma generalized linear model with log link fitted to $z$, which define the \emph{boundary fit}; (b) holds with probability one for atomless responses and $n>p+1$.

\begin{theorem}[Existence of the maximum likelihood estimator]\label{thm:exist-reg}
Under Assumption~\ref{ass:design}, let $D(R)=1+\sup_{\eta\in\mathcal N}\{\eta_1R+\eta_2-\psi(\eta)\}$ for $R>1$, the gain per observation of the TPN model over the boundary model for data with $m_1=1$ and $m_2=R$.
\begin{enumerate}[label=(\roman*),leftmargin=*]
\item $D$ is convex and nonincreasing, positive on $(1,2)$ and zero on $[2,\infty)$, and the supremum of the log-likelihood of \eqref{eq:reg-scale} is the attained maximum of $\ell_p(\delta)=\ell_E(\delta)+n\,D\{R(\delta)\}$.
\item A maximum likelihood estimator exists if and only if $\ell_p$ is maximized at some $\delta^\ast$ with $R(\delta^\ast)<2$; its shape and scale are then the homogeneous estimates computed from $w(\delta^\ast)$.
\item (Sufficient condition.) If $R(\hat\delta_E)<2$, the maximum likelihood estimator exists.
\item (Nonexistence.) If the maximum likelihood estimator does not exist, then $\hat\delta_E$ is the unique maximizer of $\ell_p$, $R(\hat\delta_E)\ge2$, and the supremum of the log-likelihood is $\ell_E(\hat\delta_E)$, the log-likelihood of the boundary fit.
\end{enumerate}
\end{theorem}

Unlike the homogeneous criterion, condition (iii) is only sufficient. In the homogeneous case $R_n\ge2$ places the estimate on the face; in regression, $R(\hat\delta_E)>2$ establishes only that the boundary fit is a strict local maximizer, as the next result shows, and not that it is the global one. Let $w_i=w_i(\hat\delta_E)$, $\pi_i=w_i/\sum_jw_j$, $\bar x_\pi=\sum_i\pi_i\tilde x_i$, and
\begin{gather*}
q=2R(\hat\delta_E)\Big(\bar x_\pi-\frac{\sum_iw_i^2\tilde x_i}{\sum_iw_i^2}\Big),\qquad H=\sum_i\pi_i(\tilde x_i-\bar x_\pi)(\tilde x_i-\bar x_\pi)^\T,\\
\Delta=R(\hat\delta_E)-2,\qquad \Gamma=\tfrac14q^\T H^{-1}q,
\end{gather*}
so that $q=\nabla R(\hat\delta_E)$ and $H=-n^{-1}\nabla^2\ell_E(\hat\delta_E)$.

\begin{theorem}[Local behaviour at the face]\label{thm:local}
Under Assumption~\ref{ass:design}:
\begin{enumerate}[label=(\roman*),leftmargin=*]
\item If $\Delta>0$, or if $\Delta=0$ and $\Gamma<1$, the boundary fit is a strict local maximizer of the log-likelihood: there is $\rho>0$ such that every $(\delta,\sigma,\lambda)$ with $\|\delta-\hat\delta_E\|<\rho$, $\sigma>(2\rho)^{-1/2}$ and $\lambda\in\R$ has log-likelihood strictly below $\ell_E(\hat\delta_E)$.
\item If $\Delta=0$ and $\Gamma>1$, the maximum likelihood estimator exists, also for all response vectors in a neighbourhood, some of which have $\Delta>0$, and the boundary fit is not a local maximizer.
\end{enumerate}
\end{theorem}

The constant $\Gamma$ compares the profile gain obtained by moving the slopes so that $R$ drops below two with the loss in the exponential log-likelihood caused by that move, since $D(R)=(2-R)^2/8+O\{(2-R)^3\}$ as $R\uparrow2$ and $D(R)=0$ for $R\ge2$. By (ii) the converse of Theorem~\ref{thm:exist-reg}(iii) is false; an explicit sample is given in Section~\ref{sec:S-counter}, where a boundary fit that is a strict local maximizer is also shown not to be global. Under the model, with fixed bounded covariates and Assumption~\ref{ass:asn}(a), $n\Gamma=O_p(1)$ (Lemma~\ref{lem:Gamma}), so case (ii) is rare. In practice we compute $\hat\delta_E$; if $R(\hat\delta_E)\ge2$ we evaluate the profile log-likelihood of $\lambda$ on a grid extending to very negative values, and any value above $\ell_E(\hat\delta_E)$ proves existence by Theorem~\ref{thm:exist-reg}(iv); otherwise nonexistence is indicated numerically, not proved (Section~\ref{sec:S-check}).

\subsection{Asymptotic behaviour}\label{sec:asymptotics}

Write $W\sim\mathrm{TPN}(1,\lambda)$, $h=\phi(\lambda)/\Phi(\lambda)$, $\mu_1=\E W=\lambda+h$, $\mu_2=\E W^2=1+\lambda\mu_1$, $v=\operatorname{Var}W$ and $a=1+\mu_2$. In the parameterization $\log\sigma_i=x_i^\T\gamma$ of \eqref{eq:aft}, the information has the form of Proposition~\ref{prop:class-inf}(a) with $I_{\rm loc}=a$, $I_{\gamma\lambda}=\mu_1$ and $I_{\lambda\lambda}=v$ (Section~\ref{sec:S-info}), and $av-\mu_1^2\sim4|\lambda|^{-6}$ as $\lambda\to-\infty$: the information about the shape vanishes at the face.

\begin{theorem}[Existence, uniqueness and asymptotic normality]\label{thm:global}
Consider the UTPN log-log model with true value $\theta_0$, $\lambda_0\in\R$, and fixed $p$. Assume that the covariates are nonrandom and bounded and that their empirical distribution converges weakly to a distribution $G$ not supported on an affine hyperplane. Then, with probability tending to one, the maximum likelihood estimator $\hat\theta_n$ exists and is unique; $\hat\theta_n\to\theta_0$ in probability and $\sqrt n(\hat\theta_n-\theta_0)\to N(0,\mathcal I_\infty^{-1})$, where $\mathcal I_\infty$ is the limit of $n^{-1}\mathcal I(\theta_0)$.
\end{theorem}

The proof uses the profile $\ell_p$, the concavity of $\ell_E$ and a lemma showing that $R(\delta)$ stays away from one uniformly in $\delta$; outside a fixed neighbourhood of $\theta_0$, including near the face, the log-likelihood stays below its value at $\theta_0$ by a margin proportional to $n$. For the UTPN model the consistent root of Section~\ref{sec:general} is thus the maximum likelihood estimator.

\subsection{The shape parameter: adjustment and penalties}\label{sec:adjusted}

We use the second-order bias of \citet{CoxSnell1968}, the expectation of the $O_p(n^{-1})$ term of a stochastic expansion, not the bias of an estimator that fails to exist with positive probability. That of $\hat\lambda$ is $\{p\,b(\lambda)+b_0(\lambda)\}/n$, with $b=\mu_1\mu_2/\{a(av-\mu_1^2)\}>0$ and $b_0/n$ the homogeneous bias, so its covariate part grows with $p/n$. The adjusted likelihood
\begin{equation}\label{eq:adjusted}
\ell_A(\gamma,\lambda)=\ell(\gamma,\lambda)-\frac p2\log a(\lambda)
\end{equation}
which with centered covariates equals the adjusted profile likelihood of \citet{CoxReid1987} computed with the expected information of the slopes (Proposition~\ref{prop:adjprofile}), replaces $b$ by $b_A=\{\mu_1\mu_2/a-a'/2\}/(av-\mu_1^2)$, where $a'=2\lambda+h-\lambda h\mu_1$ is the derivative of $a$, and numerically $|b_A(\lambda)|\le0.114\,|b(\lambda)|$ on $[-60,200]$. Since $-\frac p2\log a(\lambda)$ increases to zero as $\lambda\to-\infty$, $\ell_A$ has no maximizer when the maximum likelihood estimator does not exist (Proposition~\ref{prop:bias}). Proposition~\ref{prop:penalty}(i) gives a sufficient condition for a finite estimate, a penalty that diverges at the face, and this has a price.

\begin{proposition}[Penalties that guarantee existence]\label{prop:penalty}
Let $P:\R\to\R$ be continuous and $\ell_P(\gamma,\lambda)=\ell(\gamma,\lambda)+P(\lambda)$.
\begin{enumerate}[label=(\roman*),leftmargin=*]
\item Under Assumption~\ref{ass:design}, if $P(\lambda)\to-\infty$ as $\lambda\to-\infty$ and $P(\lambda)/\lambda^2\to0$ as $\lambda\to\infty$, then $\ell_P$ has a maximizer.
\item Let $P$ be twice continuously differentiable and not depend on $n$. Under the conditions of Theorem~\ref{thm:global}, with probability tending to one $\ell_P$ has a unique maximizer $\hat\theta_P$ near $\theta_0$ (global if $P$ is bounded above on $(-\infty,0]$ and $P(\lambda)\le C(1+\log\lambda)$ for $\lambda\ge1$), $\hat\theta_P-\hat\theta_n=O_p(n^{-1})$, and the second-order bias of its shape component is
\[
\frac1n\Big\{p\,b(\lambda)+b_0(\lambda)+\frac{a(\lambda)P'(\lambda)}{a(\lambda)v(\lambda)-\mu_1(\lambda)^2}\Big\}.
\]
\end{enumerate}
\end{proposition}

The Jeffreys penalty $\frac p2\log a+\frac12\log(av-\mu_1^2)$ \citep{Firth1993} satisfies (i), and so does $P_{AJ}=-\frac p2\log a+\frac12\log(av-\mu_1^2)$, which keeps the adjustment \eqref{eq:adjusted} for the slopes and adds the Jeffreys penalty of the homogeneous model. The cost is not specific to these choices. For any differentiable penalty satisfying the condition of (i), $P(\lambda)\to-\infty$ as $\lambda\to-\infty$, the term $aP'/(av-\mu_1^2)$ that it adds to the second-order bias coefficient cannot be $O(|\lambda|^{5-\epsilon})$ for any $\epsilon>0$: since $a\to1$ and $av-\mu_1^2\sim4|\lambda|^{-6}$, such a bound would make $P'$ integrable at $-\infty$, and $P$ would have a finite limit there. What can diverge near the face is thus the term added to the coefficient, not necessarily the total second-order bias, in which it may partly cancel with $b_0$, nor the bias of the estimator itself. Under the Jeffreys penalty the covariate contribution to the bias coefficient changes from $p\,b(\lambda)\sim p|\lambda|^3/2$ to $p\,b_J(\lambda)\sim p|\lambda|^3$, and the penalty adds $b_{J0}(\lambda)\sim\frac34|\lambda|^5$ to the homogeneous part (Section~\ref{sec:S-bias}).

\section{What the Simulations Show}\label{sec:simulation}

Designs and complete results are in Section~\ref{sec:S-sim}. Study C asks when a single coherent fit gives better conditional quantiles; Studies A and B concern estimation of the shape near the boundary.

\paragraph{Conditional quantile estimation (Study C).} With $x_i\sim N(0,1)$ and $b_i\sim\mathrm{Bernoulli}(0.5)$, responses are generated from (1) the UTPN log-log model, $\log\sigma_i=-1+0.4x_i-0.3b_i$, $\lambda=0.75$; (2) the UTPN model with logit link at the median; (3) a Kumaraswamy model \citep{O15}; (4) a beta regression; (5) model (1) with $5\%$ of the responses replaced by values in $(0.001,0.02)$; and (6) $\log Z_i=-1+0.4x_i-0.3b_i+e^{kx_i}\log W_i$, $W_i\sim\mathrm{TPN}(1,0.75)$, whose local log-log slope in $x$ at $x=0$ goes from $-0.48$ at $\tau=0.1$ to $-0.26$ at $\tau=0.9$ for $k=0.1$ and from $-0.56$ to $-0.11$ for $k=0.2$. Table~\ref{tab:simC} compares the single UTPN log-log fit, separate UTPN logit fits at each level, as in the literature, and the LQR of $\loglog(y)$.

\begin{table}[t!]
\caption{Study C, $n=300$: root mean squared difference ($\times100$) between estimated and true conditional $\tau$-quantiles, averaged over $300$ replicates. LL: UTPN log-log model, single fit; Logit: UTPN model with logit link, separate fits at $\tau_0=\tau$; LQR: linear quantile regression of $\loglog(y)$. The smallest value in each row and level is in bold. Results for $n=100$, for the Kumaraswamy model and for the LQR of $\logit(y)$ are in Section~\ref{sec:S-sim}.}
\label{tab:simC}
\centering\small
\resizebox{\linewidth}{!}{\begin{tabular}{lccccccccc}
\toprule
 & \multicolumn{3}{c}{$\tau=0.1$} & \multicolumn{3}{c}{$\tau=0.5$} & \multicolumn{3}{c}{$\tau=0.9$}\\
\cmidrule(lr){2-4}\cmidrule(lr){5-7}\cmidrule(lr){8-10}
Generating model & LL & Logit & LQR & LL & Logit & LQR & LL & Logit & LQR\\
\midrule
(1) UTPN log-log & \textbf{1.80} & 2.12 & 2.19 & \textbf{1.54} & 1.64 & 2.20 & 0.80 & \textbf{0.79} & 2.16\\
(2) UTPN logit & 2.21 & \textbf{1.94} & 2.55 & 2.53 & \textbf{1.83} & 3.11 & 2.17 & \textbf{1.90} & 4.27\\
(3) Kumaraswamy & 2.71 & 3.38 & \textbf{2.58} & 6.96 & 7.09 & \textbf{2.57} & 18.51 & 18.61 & \textbf{4.51}\\
(4) Beta & \textbf{1.76} & 2.10 & 2.11 & 2.86 & 2.84 & \textbf{2.17} & 7.67 & 7.67 & \textbf{2.95}\\
(5) Contaminated & 24.06 & 24.24 & \textbf{5.46} & 6.78 & 6.87 & \textbf{2.56} & 2.46 & 2.46 & \textbf{2.19}\\
(6) $k=0.1$ & \textbf{1.84} & 2.45 & 2.20 & 2.24 & \textbf{2.03} & 2.35 & 2.27 & 2.19 & \textbf{2.09}\\
(6) $k=0.2$ & \textbf{2.06} & 3.17 & 2.23 & 3.68 & 3.13 & \textbf{2.42} & 4.15 & 3.99 & \textbf{1.98}\\
\bottomrule
\end{tabular}}
\end{table}

Under correct specification the single fit is the most accurate at $\tau=0.1$ and $0.5$, and at $\tau=0.9$ its error is similar to that of the separate logit fits ($0.80$ and $0.79$), while that of LQR is $2.7$ times larger, consistent with the slope efficiencies of Proposition~\ref{prop:class-inf}(b) (Section~\ref{app:sim-details}). Under the logit link the separate logit fits are better, although the generating law belongs to the logit model at the median only (Proposition~\ref{prop:incompat}): a model can predict a quantile well without containing the conditional law. Under distributional misspecification no parametric model dominates, and with contamination near $y=0$ nonexistence of the log-log estimator is indicated numerically in every replicate and the reported fit is the boundary fit, with an error at $\tau=0.1$ that does not decrease with $n$. 

Model (6) examines how the single fit behaves when covariate effects vary across quantiles and the conditional quantiles are nonlinear on the log-log scale, so that the LQR of $\loglog(y)$ is also misspecified (Section~\ref{sec:S-sim}). For $k=0.1$ the single fit is at most $9\%$ worse than LQR, but for $k=0.2$ it is $2.1$ times worse at $\tau=0.9$, an error that hardly decreases with $n$ and is consistent with persistent approximation error, which separate logit fits do not remove. Before relying on a single coherent fit we recommend a test of common slopes on the LQR of $\loglog(y)$, quantile residuals \citep{DunnSmyth1996} and, for the UTPN model, an inspection of the smallest responses, which can move the fit to the face.

\paragraph{Shape estimation near the boundary (Studies A and B).} Study A, under the correct UTPN log-log model with up to ten covariates, confirms the asymptotic theory. Existence was guaranteed in $41\,941$ of the $42\,000$ data sets by Theorem~\ref{thm:exist-reg}(iii); the remaining $59$, all with $\lambda=-1$, were classified numerically as boundary fits. In Study B, with $p\in\{5,10\}$ and $n\le200$, away from the face ($\lambda\ge0.75$) the adjusted reporting rule of Section~\ref{sec:S-sim} removes most of the bias (at most $0.06$, against up to $0.54$ for maximum likelihood) and its intervals cover between $0.91$ and $0.97$. Near the face ($\lambda=-1$) the adjustment favours the boundary model: the adjusted fit was classified numerically as a boundary fit in up to $87$ of $300$ replicates. The Jeffreys estimator always existed but had median bias up to $2.05$ and Wald coverage as low as $0.02$. The $P_{AJ}$ estimator behaved like the adjusted one away from the face and near it had the smallest median absolute error in five of six settings, with an upward median bias of $0.32$ to $0.89$. We recommend $\hat\lambda_{AJ}$ as the point estimate, since it exists for every data set satisfying Assumption~\ref{ass:design}. Near the face we report it with the profile interval from $\ell_A$, one-sided when unbounded, as a reporting rule whose coverage was studied empirically in these designs, and with the existence check of Section~\ref{sec:existence}.

\section{Two Applications}\label{sec:application}

\subsection{Body fat in the arms: invariance, prediction and adequacy}\label{sec:app-bodyfat}

The body fat data of \citet{P16}, available in the R package \texttt{vasicekreg}, give the proportion of body fat in the arms of $n=298$ adults, with age, body mass index, sex and physical activity level (sedentary, insufficiently active, active) as covariates. Table~\ref{tab:links} reports the maximized log-likelihood of four models under four links at $\tau_0=0.5$. For every model the log-log link gives the highest likelihood. Under it, the UTPN fits at $\tau_0\in\{0.1,0.25,0.5,0.75,0.9\}$ give slopes and shape estimates that agree to within $10^{-8}$ and the same log-likelihood, $460.57$ (Corollary~\ref{cor:loglog}(b)). Under the logit link the UTPN log-likelihood rises monotonically from $449.30$ at $\tau_0=0.02$ to $454.70$ at $\tau_0=0.98$, while the quantiles of separate logit fits differ on average by at most $0.001$ from those implied by the fit at the median: the incompatibility of Proposition~\ref{prop:incompat} is numerically small here.

In ten-fold cross-validation repeated five times, the single UTPN log-log fit has the smallest check loss at every level, but the differences are modest: $1.9\%$ to $3.0\%$ below the separate UTPN logit fits and $2.3\%$ to $6.7\%$ below the LQR of $\logit(y)$ (Section~\ref{sec:S-bodyfat}). The common slopes are compatible with the data: the joint Wald test of equal slopes in the LQR of $\loglog(y)$ at five levels \citep{KoenkerBassett1982} gives $W=17.4$ on $20$ degrees of freedom ($P=0.63$); interquantile fusion penalties \citep{JiangWangBondell2013} would detect such commonality by shrinking slope differences between adjacent levels.

\begin{table}[H]
\caption{Body fat data: maximized log-likelihood by model and link at $\tau_0=0.5$; each fit has seven parameters. UW, unit-Weibull; UGHN, unit-generalized half-normal; cloglog, complementary log-log. The Kumaraswamy model, in the published parameterization, is not a member of the power-quantile class.}
\label{tab:links}
\centering\small
\begin{tabular}{lcccc}
\toprule
Model & logit & probit & cloglog & log-log \\
\midrule
UTPN  & 451.84 & 455.56 & 446.70 & 460.57 \\
UW    & 427.47 & 430.52 & 423.39 & 434.32 \\
UGHN  & 404.07 & 406.47 & 400.65 & 409.33 \\
Kumaraswamy & 429.52 & 432.15 & 426.20 & 436.13 \\
\bottomrule
\end{tabular}
\end{table}

These comparisons do not show that any model is adequate. Quantile residuals \citep{DunnSmyth1996} of the UTPN, unit-Weibull and unit-generalized half-normal log-log fits depart from normality in a diagnostic check ($P<0.001$, unadjusted for estimation).

\begin{figure}[H]
\centering
\includegraphics[width=0.78\linewidth]{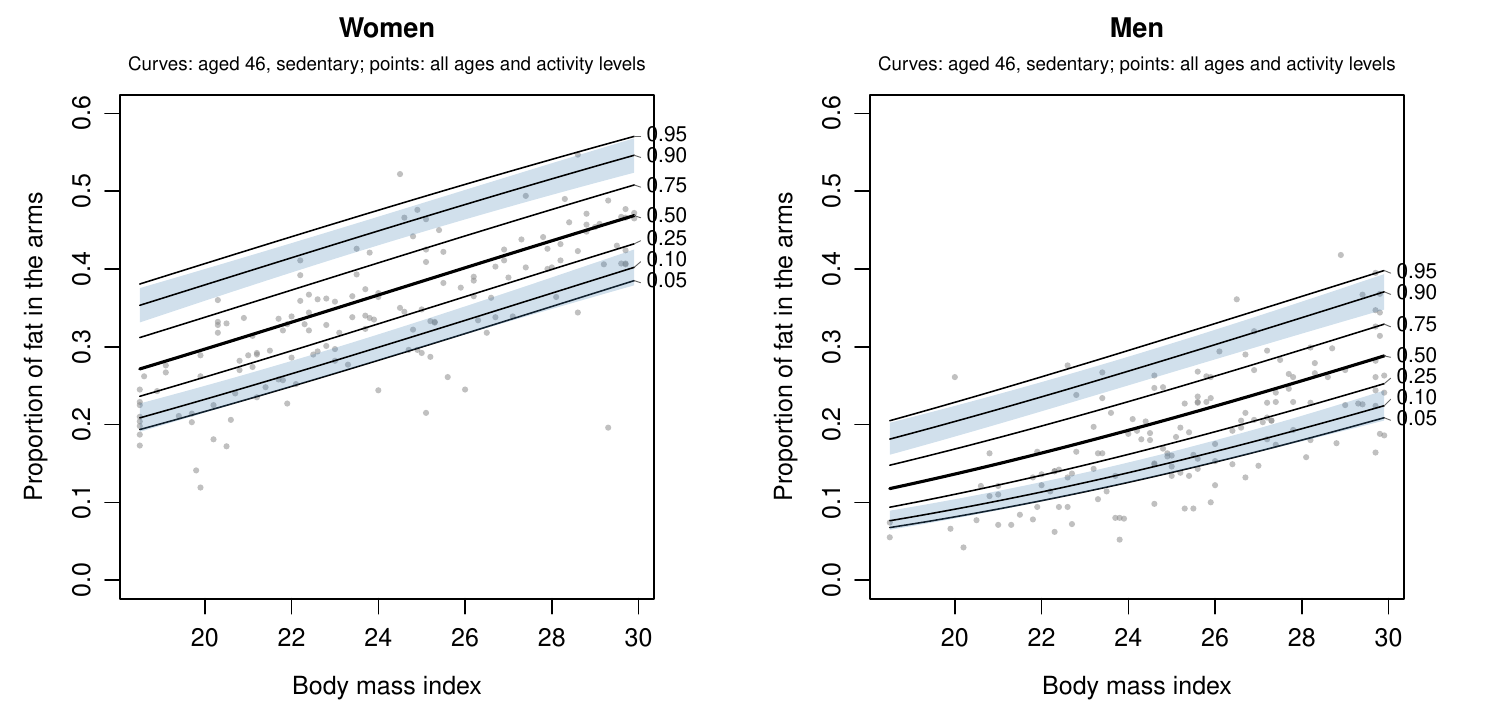}
\caption{Body fat data: conditional centiles of the proportion of fat in the arms as functions of body mass index, for sedentary women (left) and men (right) aged 46, from a single fit of the UTPN log-log model, at $\tau=0.05$, $0.10$, $0.25$, $0.50$, $0.75$, $0.90$ and $0.95$, with pointwise $95\%$ delta-method bands for $\tau=0.10$ and $0.90$. Points are the observed proportions for all women (left) and all men (right).}
\label{fig:centiles}
\end{figure}

Two other members, with logistic or normal $\log W$, pass the check, with log-likelihoods about $10$ units higher and slopes within one standard error of the UTPN fit. Coherence, predictive accuracy and distributional adequacy are different properties, and these data separate them. In the UTPN log-log fit (Section~\ref{sec:S-bodyfat}), one unit of body mass index multiplies every quantile of $-\log Y$ by $0.954$; Figure~\ref{fig:centiles} shows the centiles from the single fit.

\FloatBarrier
\subsection{Piped water: boundary fit and varying slopes}\label{sec:app-water}

The piped water data of \citet{Mazucheli2020UW}, in the R package \texttt{unitquantreg}, give the proportion of households with piped water in $n=3457$ Brazilian municipalities, with the human development index, the region and the population (log scale) as standardized covariates; $8\%$ of the proportions exceed $0.99$. For the UTPN log-log model, $R(\hat\delta_E)=2.07$ and $\Gamma=0.11$, so by Theorem~\ref{thm:local}(i) the boundary fit is a strict local maximizer of the likelihood. Whether it is the global maximizer requires the check of Section~\ref{sec:existence}: on a grid of $243$ values of $\lambda$ in $[-500,3]$ the profile log-likelihood stays below the boundary value and approaches it as $\lambda$ decreases (gaps $36.3$, $1.25$ and $0.003$ at $\lambda=-2$, $-10$ and $-200$), which is numerical evidence, not a proof, that the face attains the supremum.

A member of the class that contains the face as an interior point is a natural alternative: the unit-Weibull family, whose member with shape one is the exponential law for $Z$. Its log-log fit has shape $1.19$ ($95\%$ interval $(1.16,1.22)$) and log-likelihood $92.5$ units above the boundary fit. The logit link fits better still, by $8.9$ units, but its fits at different levels are incompatible; this improvement is consistent with a failure of the common slopes. The equal-slopes test rejects the restriction under the working independence assumption: the Wald test of equal slopes gives $W=154.9$ on $12$ degrees of freedom ($P<10^{-26}$), and the slope of the development index in the LQR of $\loglog(y)$ increases from $0.82$ at $\tau=0.1$ to $1.07$ at $\tau=0.9$. The coherent unit-Weibull model with $1/\lambda(x)=x^\T\nu$ (Proposition~\ref{prop:shape-x}(a)), with $x^\T\nu>0$ imposed at the observed covariate vectors and hence on their convex hull, improves the log-likelihood by $71.5$ units relative to the common-shape log-log model (likelihood ratio statistic $143.0$, with a nominal $\chi^2_3$ reference). Its log-likelihood is $62.6$ units higher than that of the logit fit, and its log-log slope of the development index increases from $0.73$ at $\tau=0.1$ to $1.22$ at $\tau=0.9$, close to LQR. Standard errors, intervals and the nominal tests assume independence across municipalities, which may be spatially dependent.

\section{Discussion}\label{sec:discussion}

Requiring that a quantile-parameterized model not depend on its reference level singles out, for the power-quantile class, the log-log link. Coherence is a property of the pair formed by the family and the link, and the link should follow from the family. Under the logit, probit and complementary log-log links, and when the quantile varies along a segment, the slopes of separate fits are parameters of different models, not quantile-specific effects.

We recommend the log-log link as the default in the class, and reading a better fit of an incoherent link as a diagnostic. In the piped water data the logit link fitted better than the common-shape log-log models, the common slopes were rejected, and a coherent model with a covariate-dependent shape fitted far better than both. When an incoherent link fits better, common slopes should be tested on the linear quantile regression of $\loglog(y)$ \citep{KoenkerXiao2002} before choosing between that link and a coherent model with a richer shape.

Coherence is a structural property, not evidence of adequacy. The common slopes restrict the heterogeneity of quantile effects, and the efficiency gains over linear quantile regression hold under correct specification; under misspecification or contamination every parametric model considered can have errors that do not decrease with $n$. Choosing the distribution of $W$ within the class, by likelihood and quantile residuals, is part of the analysis, as the body fat data show.

For the UTPN model the boundary of the family is the main practical difficulty. Existence is certified when $R(\hat\delta_E)<2$, the boundary fit is a strict local maximizer when $R(\hat\delta_E)>2$, and a simple, directly checkable sufficient condition for its global optimality remains open. Coherent regressions for the shape of the UTPN model, and robust estimation for it, which a few low responses move to the boundary, are further open problems.

\section*{Supplementary Material}
The Supplementary Material, which follows the references, contains the proofs, the classification of published models, the asymptotic theory for the class, the complete existence analysis for the UTPN model, the full simulation study, an application to CD34+ cell recovery and additional numerical results.

\section*{Acknowledgements}
This work was partially supported by ANID, Chile, through grant ANID/FONDECYT/1260228 and the ANID Millennium Science Initiative grant NCN2024\_103.

\section*{Code and data availability}
R and Python code reproducing all results is available in the GitHub repository \href{https://github.com/rolandodelacruz74/coherent-unit-qr}{\texttt{coherent-unit-qr}} and archived at Zenodo (\href{https://doi.org/10.5281/zenodo.25404470}{\nolinkurl{doi.org/10.5281/zenodo.25404470}}). The body fat, stem cell and piped water data are available in the R packages \texttt{vasicekreg}, \texttt{simplexreg} and \texttt{unitquantreg}, respectively.

\bibliographystyle{chicago}
\bibliography{refs}

\clearpage
\FloatBarrier
\setcounter{section}{0}
\setcounter{equation}{0}
\setcounter{table}{0}
\setcounter{figure}{0}
\setcounter{theorem}{0}
\setcounter{lemma}{0}
\setcounter{proposition}{0}
\setcounter{corollary}{0}
\setcounter{assumption}{0}
\setcounter{example}{0}
\setcounter{remark}{0}
\setcounter{definition}{0}
\renewcommand{\thesection}{S\arabic{section}}
\renewcommand{\thetable}{S\arabic{table}}
\renewcommand{\thefigure}{S\arabic{figure}}
\renewcommand{\theequation}{S\arabic{equation}}
\renewcommand{\thetheorem}{S\arabic{theorem}}
\renewcommand{\thelemma}{S\arabic{lemma}}
\renewcommand{\theproposition}{S\arabic{proposition}}
\renewcommand{\thecorollary}{S\arabic{corollary}}
\renewcommand{\theassumption}{S\arabic{assumption}}
\renewcommand{\theexample}{S\arabic{example}}
\renewcommand{\theremark}{S\arabic{remark}}
\renewcommand{\thedefinition}{S\arabic{definition}}

\begin{center}
{\Large\bf Supplementary Material}
\end{center}
\medskip

\noindent References to sections, equations, tables and results without the prefix S are to the main article. Section~\ref{sec:S-coh} contains the classification of published models, the results on links with restricted range and the proofs of Sections~\ref{sec:coherence} and~\ref{sec:onefit}; Section~\ref{sec:S-asym} the asymptotic theory for the class and the results on conditional quantiles; Section~\ref{sec:S-utpn} the complete analysis of the UTPN likelihood; Section~\ref{sec:S-sim} the full simulation study; Section~\ref{sec:S-apps} further results for the applications and the CD34+ data; and Section~\ref{sec:S-numerics} additional numerical results.

\section{The Power-Quantile Class and Coherence}\label{sec:S-coh}

\subsection{Identifiability and membership}\label{sec:S-class}

The distribution and quantile functions of $Y$ in Definition~\ref{def:class} are
\begin{equation}\label{eq:cdf-q}
F_Y(y;\sigma,\lambda)=1-F_W\!\left(-\frac{\log y}{\sigma};\lambda\right),\qquad
Q_Y(\tau;\sigma,\lambda)=\exp\{-\sigma\,c_\lambda(\tau)\},
\end{equation}
with $c_\lambda(\tau)=F_W^{-1}(1-\tau;\lambda)$,
for $y,\tau\in(0,1)$.

\begin{assumption}\label{ass:ident}
The map $(\sigma,\lambda)\mapsto$ distribution of $Y$ is injective on $(0,\infty)\times\Lambda$.
\end{assumption}

\begin{lemma}[Identifiability]\label{lem:ident}
Assumption~\ref{ass:ident} holds if and only if, for $\lambda\neq\lambda'$ in $\Lambda$, there is no $s>0$ such that $W_\lambda$ and $sW_{\lambda'}$ have the same distribution. In particular, it holds if there is a functional $\mathcal T$ of distributions on $(0,\infty)$ such that $\mathcal T(sV)=\mathcal T(V)$ for every $s>0$ and $\lambda\mapsto \mathcal T(W_\lambda)$ is injective on $\Lambda$.
\end{lemma}

\begin{proof}
Since $y\mapsto-\log y$ is a bijection, $(\sigma,\lambda)$ and $(\sigma',\lambda')$ give the same law of $Y$ if and only if $\sigma W_\lambda$ and $\sigma'W_{\lambda'}$ have the same law. If $W_\lambda\overset{d}{=}sW_{\lambda'}$ with $\lambda\neq\lambda'$, then $(1,\lambda)$ and $(s,\lambda')$ give the same law, and Assumption~\ref{ass:ident} fails. Conversely, suppose that no such $s$ exists and that $\sigma W_\lambda\overset{d}{=}\sigma'W_{\lambda'}$. Then $W_\lambda\overset{d}{=}(\sigma'/\sigma)W_{\lambda'}$, so $\lambda=\lambda'$; the medians of $\sigma W_\lambda$ and $\sigma'W_\lambda$ are $\sigma m$ and $\sigma'm$, where $m=F_W^{-1}(1/2;\lambda)>0$, so $\sigma=\sigma'$. For the last claim, $W_\lambda\overset{d}{=}sW_{\lambda'}$ implies $\mathcal T(W_\lambda)=\mathcal T(W_{\lambda'})$, hence $\lambda=\lambda'$.
\end{proof}

The following criterion gives a simple check of membership in the class for a family of distributions parameterized by a quantile.

\begin{lemma}[Membership criterion]\label{lem:membership}
For each $\tau_0\in(0,1)$, let $\{Q(\cdot;\mu,\lambda,\tau_0):\mu\in(0,1),\lambda\in\Lambda\}$ be a family of quantile functions, each a continuous strictly increasing bijection of $(0,1)$ onto itself with $Q(\tau_0;\mu,\lambda,\tau_0)=\mu$, such that, for fixed $\lambda$, the set $\mathcal L_\lambda$ of distributions with quantile functions $Q(\cdot;\mu,\lambda,\tau_0)$, $\mu\in(0,1)$, does not depend on $\tau_0$. Fix $\lambda$. There is a positive random variable $W_\lambda$, whose distribution does not depend on $\mu$ or $\tau_0$, such that $\mathcal L_\lambda$ is the set of distributions of $\exp(-\sigma W_\lambda)$, $\sigma>0$, if and only if, for some (equivalently, for every) $\tau_0$ and for every $\tau\in(0,1)$, the ratio $\log Q(\tau;\mu,\lambda,\tau_0)/\log\mu$ does not depend on $\mu$. In that case $F_W(\cdot;\lambda)$, the distribution function of $W_\lambda$, satisfies the conditions of Definition~\ref{def:class}.
\end{lemma}

\begin{proof}
Suppose that $\mathcal L_\lambda$ is the set of distributions of $\exp(-\sigma W_\lambda)$, $\sigma>0$. Since $Q(\cdot;\mu,\lambda,\tau_0)$ is a continuous strictly increasing bijection of $(0,1)$, the distribution function of $Y$, and hence that of $W_\lambda=-\log(Y)/\sigma$, is continuous and strictly increasing on its support, which is $(0,1)$ for $Y$ and $(0,\infty)$ for $W_\lambda$; this proves the last claim. Since $Q(\cdot;\mu,\lambda,\tau_0)$ is the quantile function of a law in $\mathcal L_\lambda$ with $\tau_0$-quantile $\mu$, it is $Q_Y(\cdot;\sigma,\lambda)$ with $\sigma=-\log\mu/c_\lambda(\tau_0)$. By Lemma~\ref{lem:reparam}, $\log Q(\tau;\mu,\lambda,\tau_0)/\log\mu=\kappa_\lambda(\tau,\tau_0)$, which does not depend on $\mu$, for every $\tau_0$.

Conversely, suppose that for some $\tau_0$ the ratio equals $k(\tau)$ for all $\mu$. Taking $\mu=e^{-1}$ gives $k(\tau)=-\log Q(\tau;e^{-1},\lambda,\tau_0)$, so $k$ is a continuous strictly decreasing bijection from $(0,1)$ onto $(0,\infty)$. Let $U$ be uniform on $(0,1)$ and $W_\lambda=k(U)$; its distribution function $w\mapsto1-k^{-1}(w)$ is continuous and strictly increasing on $(0,\infty)$, with limit $0$ at $0$. For every $\mu$, $Q(U;\mu,\lambda,\tau_0)=\exp\{(\log\mu)k(U)\}=\exp(-\sigma W_\lambda)$ with $\sigma=-\log\mu$, and $\sigma$ ranges over $(0,\infty)$ as $\mu$ ranges over $(0,1)$. Hence $\mathcal L_\lambda$, which is the same for every $\tau_0$, is the set of distributions of $\exp(-\sigma W_\lambda)$, $\sigma>0$. Applying the first part with any other level, which is possible because $\mathcal L_\lambda$ is, by hypothesis, the same for every level, shows that the ratio does not depend on $\mu$ for every $\tau_0$.
\end{proof}

Membership of a quantile regression model is thus a property of its parameterization: the model belongs to the class if the parameter it holds fixed across covariate values, the shape, makes $-\log Y$ a scale family for each of its values, and a different choice of the fixed parameter can turn a non-member into a member (Table~\ref{tab:membership}). Assumption~\ref{ass:ident} additionally requires, by Lemma~\ref{lem:ident}, that different shape values give distributions of $W$ that are not rescalings of each other.

Table~\ref{tab:membership} applies Lemma~\ref{lem:membership} to the unit quantile regression models in the literature for which the quantile function is available, in their published parameterizations, through the relative dispersion $\max_\mu R/\min_\mu R-1$ of $R=\log Q(\tau;\mu,\lambda,\tau_0)/\log\mu$ over grids of $\mu$, $\tau$, $\tau_0$ and the shape parameter (Section~\ref{app:membership-grids}). The dispersion is below $10^{-12}$ for the members of the class, for which Example~\ref{ex:members} shows analytically that $R$ does not depend on $\mu$, and at least $0.7$ for the other models; a dispersion of that size at one grid point is a counterexample to the condition of Lemma~\ref{lem:membership}, so non-membership is established by the grid computation and membership by the analytic argument. The unit NET and unit Burr--Hatke models require small adaptations of the criterion, described with the grids.

\begin{example}[Members of the class]\label{ex:members}
\begin{enumerate}[label=(\alph*)]
\item \emph{Unit truncated positive normal (UTPN)} \citep{H08}: $W\sim\mathrm{TPN}(1,\lambda)$, the normal distribution with mean $\lambda$ and unit variance truncated to $(0,\infty)$ \citep{I09}, $\lambda\in\R$; $c_\lambda(\tau)=\lambda-\Phi^{-1}\{\tau\,\Phi(\lambda)\}$.
\item \emph{Unit-Weibull (UW)} \citep{Mazucheli2020UW}: $W$ Weibull with shape $\lambda>0$ and unit scale; $c_\lambda(\tau)=(-\log \tau)^{1/\lambda}$. The unit-Rayleigh distribution is the case $\lambda=2$.
\item \emph{Unit-generalized half-normal (UGHN)} \citep{N14}, in the version $Y=\exp(-X)$: $F_W(w)=2\Phi(w^{\lambda})-1$, $\lambda>0$; $c_\lambda(\tau)=\{\Phi^{-1}(1-\tau/2)\}^{1/\lambda}$.
\item \emph{Unit-gamma} \citep{grassia1977,RochaEtAl2025}: $W\sim\mathrm{Gamma}(\lambda,1)$, $\lambda>0$; $c_\lambda(\tau)$ is the $(1-\tau)$-quantile of $\mathrm{Gamma}(\lambda,1)$.
\item \emph{Unit-Birnbaum--Saunders} \citep{Mazucheli.etal.2021}: $W$ Birnbaum--Saunders with shape $\lambda>0$ and unit scale; $c_\lambda(\tau)=\big[\{\lambda z_{1-\tau}+(\lambda^2z_{1-\tau}^2+4)^{1/2}\}/2\big]^2$, where $z_\tau=\Phi^{-1}(\tau)$.
\item \emph{Unit log-log distribution} of \citet{KorkmazKorkmaz2021} (the name is unrelated to the log-log link): $F_Y(y)=\exp\{1-\vartheta^{(-\log y)^{\lambda}}\}$ with $\vartheta>1$ and the shape $\lambda>0$ held fixed, as in the published quantile regression model. Then $-\log Y=(\log\vartheta)^{-1/\lambda}W$ with $P(W>w)=\exp(1-e^{w^\lambda})$, and $c_\lambda(\tau)=\{\log(1-\log \tau)\}^{1/\lambda}$.
\item \emph{Transmuted unit-Rayleigh} \citep{KorkmazChesneauKorkmaz2021}: $W$ has the transmuted Rayleigh distribution $F_W(w)=(1+\varsigma)G(w)-\varsigma G(w)^2$, $G(w)=1-e^{-w^2/2}$, $\varsigma\in[-1,1]$, where $\varsigma=\lambda$ if the transmuted distribution function is that of $-\log Y$ and $\varsigma=-\lambda$ if it is that of $Y$, $\lambda$ being the published transmutation parameter. Equivalently, $P(W>w)=(1-\varsigma)e^{-w^2/2}+\varsigma e^{-w^2}$. Solving $P(W>c)=\tau$ gives $c(\tau)=(-2\log \tau)^{1/2}$ for $\varsigma=0$ and $c(\tau)=\big(-2\log\big[\{\varsigma-1+((1-\varsigma)^2+4\varsigma \tau)^{1/2}\}/(2\varsigma)\big]\big)^{1/2}$ for $\varsigma\neq0$.
\end{enumerate}
\end{example}

In Table~\ref{tab:membership}, the dispersion is the quantity described above. Quantile functions are taken from the R package \texttt{unitquantreg} \citep{unitquantreg} or implemented from the cited definitions. In the table, UTPN denotes the unit truncated positive normal; GHN, generalized half-normal; EG, exponential-geometric; NET, the distribution of \citet{SaglamKarakaya2024}. The unit log-log distribution is that of \citet{KorkmazKorkmaz2021}. A dagger marks models that belong to the class under an alternative choice of the shape parameter (see text). The column $T$-location gives the function $T$, among the logit, probit, complementary log-log and log-log functions, for which the range over $\mu$ of $T\{Q(\tau;\mu,\lambda,\tau_0)\}-T(\mu)$ is below $10^{-10}$ on the same grids (Proposition~\ref{prop:T-location}(d)); this is consistent with a $T$-location family, which is established analytically for the members and for the models discussed after Proposition~\ref{prop:T-location}, while a range of at least $0.5$, found for the other functions, is an explicit counterexample; by Proposition~\ref{prop:T-location}(b), its affine transformations are coherent links. A dash indicates that none of the four functions gives a location family.

Assumption~\ref{ass:ident} holds for members (a) to (f), and for (g) after removal of the value $\varsigma=1$ (Section~\ref{app:ident-members}).

\begin{table}[ht]
\centering
\small
\caption{Membership of unit quantile regression models in the power-quantile class, in their published parameterizations: maximum relative dispersion of $R$ and $T$-location function (definitions in the text of Section~\ref{sec:S-class}).}
\label{tab:membership}
\footnotesize
\setlength{\tabcolsep}{4pt}
\begin{tabular}{l>{\raggedright\arraybackslash}p{5.2cm}rl}
\toprule
Model & Reference & Max.\ dispersion & $T$-location\\
\midrule
\multicolumn{4}{l}{\emph{Members of the class}}\\
UTPN & \citet{H08} & $2\times10^{-14}$ & log-log\\
Unit-Weibull & \citet{Mazucheli2020UW} & $9\times10^{-13}$ & log-log\\
Unit-GHN ($Y=e^{-X}$) & \citet{N14} & $2\times10^{-13}$ & log-log\\
Unit-gamma & \citet{RochaEtAl2025} & $2\times10^{-13}$ & log-log\\
Unit-Birnbaum--Saunders & \citet{Mazucheli.etal.2021} & $1\times10^{-13}$ & log-log\\
Unit log-log & \citet{KorkmazKorkmaz2021} & $1\times10^{-13}$ & log-log\\
Transmuted unit-Rayleigh & \citet{KorkmazChesneauKorkmaz2021} & $4\times10^{-15}$ & log-log\\
\midrule
\multicolumn{4}{l}{\emph{Not members}}\\
Kumaraswamy$^\dagger$ & \citet{O15} & $5\times10^{11}$ & --\\
Unit-Burr-XII & \citet{KorkmazChesneau2021} & $65.4$ & --\\
Unit-Chen & \citet{KorkmazAltunChesneauYousof2022} & $5.4$ & --\\
Unit Burr--Hatke & \citet{SaglamKarakaya2022} & $1.9$ & --\\
Unit NET$^\dagger$ & \citet{SaglamKarakaya2024} & $1.2$ & --\\
Vasicek & \citet{MazuchelialvesKorkmazLeive2022} & $579$ & probit\\
Johnson $S_B$ & \citet{C03} & $13.3$ & logit\\
Unit-logistic & \citet{E05} & $26.3$ & logit\\
Unit-Lindley & \citet{G07} & $3.0$ & --\\
Log-Lindley$^\dagger$ & \citet{F06} & $0.72$ & --\\
Log-extended EG$^\dagger$ & \citet{JodraJimenezGamero2020} & $35.6$ & --\\
Unit-GHN ($Y=X/(1+X)$) & \citet{unitquantreg} & $18.5$ & logit\\
Unit-Gompertz$^\dagger$ & \citet{unitquantreg} & $17.6$ & --\\
Unit-Gumbel & \citet{unitquantreg} & $13.6$ & logit\\
Arcsecant hyperbolic Weibull & \citet{unitquantreg} & $4.0$ & --\\
\bottomrule
\end{tabular}
\end{table}

Among the non-members, two kinds deserve comment. The unit-Burr-XII, unit-Chen and unit Burr--Hatke models are of the form $Y=\exp(-X)$, but the distribution of $X$ has no free scale parameter, so that, once $\mu$ is fixed, the remaining parameter changes the shape of the distribution of $-\log Y$ and not only its scale; these models enter the class only if a scale parameter is added. The five models marked with a dagger belong to the class under a different choice of shape parameter. For the Kumaraswamy distribution, $Q(\tau)=\{1-(1-\tau)^{1/b}\}^{1/a}$, so $-\log Y$ is a scale family, with scale $1/a$, when $b$ is held fixed, whereas the quantile regression model of \citet{O15} holds $a$ fixed. Similarly, $-\log Y$ is a scale family when the parameter $\alpha$ is held fixed in the log-extended exponential-geometric and unit-Gompertz distributions as parameterized in \citet{unitquantreg}, and when the product of the two parameters is held fixed in the two-parameter log-Lindley distribution \citep{F06}. The unit NET model takes $-\log Y$ with the NET distribution, which has two rate parameters and a third parameter, links the logarithm of one rate to the covariates and keeps the other two parameters fixed, so that the ratio of the rates varies with the covariates; holding that ratio and the third parameter fixed gives a member of the class with a two-dimensional shape parameter. Under these alternative parameterizations, the results of Section~\ref{sec:coherence} apply to these models, and those of Section~\ref{sec:general} apply under Assumption~\ref{ass:asn} when the shape is scalar.

By (a), parts (b) and (c) contain Theorem~\ref{thm:coherence} and Proposition~\ref{prop:restricted} as the case $T=\loglog$. By (d), whether a quantile-parameterized model is a $T$-location family for a given $T$ can be checked as in Lemma~\ref{lem:membership}. By (e), among families with a common shape, the $T$-location families are the only ones with a coherent link onto $\R$, so (b) describes all such links; links with range a half-line are not covered by (e). The last column of Table~\ref{tab:membership} reports the result of this check for $T$ equal to the logit, probit, complementary log-log and log-log functions, computed as the range over $\mu$ of $T\{Q(\tau;\mu,\lambda,\tau_0)\}-T(\mu)$ on the grids of the table. In their published parameterizations, the Johnson $S_B$, unit-logistic and unit-Gumbel models and the unit-generalized half-normal model with $Y=X/(1+X)$ are logit-location families, since, with the shape held fixed, $\logit(Y)$ is normal, logistic, Gumbel and the logarithm of a generalized half-normal variable plus a location, respectively; for them the logit link, used in their quantile regression models, is coherent. The Vasicek model is a probit-location family, since $\Phi^{-1}\{Q(\tau)\}=\Phi^{-1}(\mu)+\{\theta/(1-\theta)\}^{1/2}\{\Phi^{-1}(\tau)-\Phi^{-1}(\tau_0)\}$, so that, by (b), its coherent links onto $\R$ are the affine transformations of the probit link, and not the logit link, which is the default in the R package \texttt{vasicekreg}. For the other non-members, none of the four functions gives a location family; this does not exclude that some other link is coherent for them.

\subsection{Links with restricted range}\label{sec:S-restricted}

The power solutions correspond to links whose range is a half-line. Such links require restricting the coefficients: for a continuous strictly monotone $g:(0,1)\to\R$ with range the open interval $\Omega=g\{(0,1)\}$, let
\[
\mathcal B_g=\{\beta\in\R^{p+1}:\ x^\T\beta\in\Omega\ \text{for all }\tilde x\in\mathcal X\},
\]
define $\mathcal M(g,\tau_0)$ as in Definition~\ref{def:model} with $\beta$ ranging over $\mathcal B_g$, and call $g$ coherent if these models satisfy Definition~\ref{def:coherence}. When $\Omega=\R$, $\mathcal B_g=\R^{p+1}$ and nothing changes.

\begin{proposition}[Links with restricted range]\label{prop:restricted}
\begin{enumerate}[label=(\alph*)]
\item Every link $g(\mu)=A(-\log\mu)^{k}+B$ with $A\neq0$, $k\neq0$ and $B\in\R$ is coherent. Its range is $(B,\infty)$ if $A>0$ and $(-\infty,B)$ if $A<0$.
\item Let Assumption~\ref{ass:segment} hold and let $\mathcal X$ be bounded. If $g$ is coherent, then either $\Omega=\R$ and $g$ is as in Theorem~\ref{thm:coherence}, or $\Omega$ is a half-line and $g$ is as in (a). In particular, no link with bounded range is coherent.
\end{enumerate}
\end{proposition}

The links in (a) apply the Box--Cox family to $-\log\mu$; for $k=1$, \eqref{eq:sigma-x} gives the identity link for the scale, $\sigma(x)=(x^\T\beta-B)/\{A\,c_\lambda(\tau_0)\}$. Boundedness of $\mathcal X$ in (b) ensures that $\mathcal B_g$ contains coefficient vectors with $\tilde\beta\neq0$; if, for instance, $\mathcal X=\R^p$ and $\Omega$ is a half-line, every $\beta\in\mathcal B_g$ has $\tilde\beta=0$, and every such link is trivially coherent. The proof is in Section~\ref{sec:S-proof-thm1}.

\subsection{The reference level as an implicit link}

\begin{remark}[The quantile level as an implicit link]\label{rem:tau-link}
Under a non-coherent link, the choice of $\tau_0$ changes the model and can change the maximized likelihood (Section~\ref{sec:app-bodyfat}). By \eqref{eq:sigma-x}, choosing $\tau_0$ amounts to choosing a link for the scale $\sigma(x)$, which depends on $\lambda$ through $c_\lambda(\tau_0)$. For the logit link, $u(\eta)=\log(1+e^{-\eta})$, and as $\tau_0\uparrow1$ and $\tau_0\downarrow0$ the models approach the log-log model and the identity link for $\sigma$ of Proposition~\ref{prop:restricted}(a) with $k=1$, respectively (Section~\ref{app:tau-link}).
\end{remark}

\subsection{Fitting with survival software}\label{sec:S-aft}

\begin{remark}[Fitting with survival software]\label{rem:aft}
By Corollary~\ref{cor:loglog}(c), the log-log model of any member of the class is an accelerated failure time model for $Z=-\log Y$, $\log Z=\alpha-\tilde x^\T\tilde\beta+\log W$, with error distribution that of $\log W$. For the unit-Weibull and unit-gamma members these are the Weibull and gamma accelerated failure time models, which can be fitted with standard software for parametric survival regression applied to $z=-\log y$. The log-likelihood on the scale of $y$ is obtained by adding $\sum_iz_i$, the logarithm of the Jacobian of $y\mapsto-\log y$. If the software parameterizes the model as $\log Z=\gamma_0+\tilde x^\T\tilde\gamma+\varepsilon$, as the function \texttt{survreg} of the R package \texttt{survival} does for the Weibull model (with $\varepsilon$ equal to $1/\lambda$ times a standard minimum Gumbel variable), then $\tilde\beta=-\tilde\gamma$ and $\beta_0=-\gamma_0-\log c_\lambda(\tau_0)$; if it links the covariates to the logarithm of the rate $1/\sigma(x)$, its slopes equal $\tilde\beta$.
\end{remark}

\subsection{Proofs}\label{sec:S-proofs-coherence}

\begin{proof}[Proof of Lemma~\ref{lem:reparam}]
By \eqref{eq:cdf-q}, $\mu=\exp\{-\sigma c_\lambda(\tau_0)\}$ with $c_\lambda(\tau_0)>0$, which is a strictly decreasing bijection of $\sigma\in(0,\infty)$ onto $\mu\in(0,1)$ with the stated inverse. Substituting $\sigma=-\log\mu/c_\lambda(\tau_0)$ in $Q_Y(\tau)=\exp\{-\sigma c_\lambda(\tau)\}$ gives \eqref{eq:power-quantile}. The last claim follows from the properties of $c_\lambda$, since $c_\lambda(\tau_0)$ is a positive constant.
\end{proof}

\subsubsection{Proof of Theorem~\ref{thm:coherence} and Proposition~\ref{prop:restricted}}\label{sec:S-proof-thm1}

Throughout, $g:(0,1)\to\R$ is continuous and strictly monotone with range the open interval $\Omega$, $\mathcal B_g$ is as in Section~\ref{sec:coherence} ($\mathcal B_g=\R^{p+1}$ when $\Omega=\R$), $u(\eta)=-\log g^{-1}(\eta)$ is a continuous strictly monotone bijection from $\Omega$ onto $(0,\infty)$, and $K=u^{-1}$, a continuous strictly monotone bijection from $(0,\infty)$ onto $\Omega$. Since $u\{g(\mu)\}=-\log\mu$, we have $g(\mu)=K(-\log\mu)$.

\paragraph{Step 1: reduction to a cone condition.}
Let $S_g=\{s_\beta:\beta\in\mathcal B_g\}$, with $s_\beta(x)=u(x^\T\beta)$, a set of positive functions on $\mathcal X$, and write $\mathcal L(\lambda,\sigma)$ for the conditional law $x\mapsto\mathcal L\{\exp(-\sigma(x)W_\lambda)\}$. By \eqref{eq:sigma-x},
\[
\mathcal M(g,\tau_0)=\{\mathcal L(\lambda,s/c_\lambda(\tau_0)):\ \lambda\in\Lambda,\ s\in S_g\}.
\]
Call $S_g$ a cone if $\kappa S_g=S_g$ for every $\kappa>0$.

(i) If $S_g$ is a cone, then $\{s/c_\lambda(\tau_0):s\in S_g\}=S_g$ for every $\lambda$ and $\tau_0$, so $\mathcal M(g,\tau_0)=\{\mathcal L(\lambda,s):\lambda\in\Lambda,s\in S_g\}$ for every $\tau_0$, and $g$ is coherent. This part does not use Assumption~\ref{ass:segment}.

(ii) Let $g$ be coherent. Fix $\lambda\in\Lambda$, $\tau_0,\tau_1\in(0,1)$ and $s\in S_g$. By \eqref{eq:sigma-x} and Lemma~\ref{lem:reparam}, the conditional law $\mathcal L(\lambda,s/c_\lambda(\tau_0))$ has $\tau_1$-quantile $\exp\{-\kappa_\lambda(\tau_1,\tau_0)s(x)\}$ at $x$. Since this law belongs to $\mathcal M(g,\tau_1)$, there are $\lambda'\in\Lambda$ and $s'\in S_g$ with $\mathcal L(\lambda,s/c_\lambda(\tau_0))=\mathcal L(\lambda',s'/c_{\lambda'}(\tau_1))$, and the law on the right has $\tau_1$-quantile $\exp\{-s'(x)\}$ at $x$. The two quantiles coincide, so $s'=\kappa_\lambda(\tau_1,\tau_0)\,s$, whatever $\lambda'$ is. Hence $\kappa S_g\subseteq S_g$ for $\kappa=\kappa_\lambda(\tau_1,\tau_0)$, and, by Lemma~\ref{lem:reparam}, $\kappa_\lambda(\tau_1,\tau_0)$ ranges over $(0,\infty)$ as $\tau_1$ ranges over $(0,1)$. Thus $\kappa S_g\subseteq S_g$ for every $\kappa>0$, and $S_g=\kappa(\kappa^{-1}S_g)\subseteq\kappa S_g$, so $S_g$ is a cone.

\paragraph{Step 2: local functional equation.}
Let $\{\tilde x_0+td:t\in(t_1,t_2)\}\subseteq\mathcal X$ be a segment as in Assumption~\ref{ass:segment}, and let $\beta\in\R^{p+1}$ with $d^\T\tilde\beta\neq0$. Then $\eta_\beta(t)=\beta_0+\tilde x_0^\T\tilde\beta+t\,d^\T\tilde\beta$ is a nonconstant affine function of $t$, and $I_\beta=\{\eta_\beta(t):t\in(t_1,t_2)\}$ is a nonempty open interval whose endpoints $\eta_\beta(t_1)$ and $\eta_\beta(t_2)$ are continuous functions of $\beta$. Suppose that $I_\beta\subseteq\Omega$ and that, for some $\kappa>0$ and $\beta'\in\R^{p+1}$,
\begin{equation}\label{eq:fe-x}
K\{\kappa\,u(x^\T\beta)\}=x^\T\beta'\qquad\text{for all }x=(1,\tilde x^\T)^\T,\ \tilde x\in\mathcal X.
\end{equation}
Along the segment, $x^\T\beta'$ is an affine (possibly constant) function of $t$, and $t=\{\eta_\beta(t)-\beta_0-\tilde x_0^\T\tilde\beta\}/d^\T\tilde\beta$. Eliminating $t$ gives constants $a,b$ with $K\{\kappa u(\eta)\}=a+b\eta$ for $\eta\in I_\beta$. Writing $v=u(\eta)$, so that $\eta=K(v)$,
\begin{equation}\label{eq:fe-local}
K(\kappa v)=a+b\,K(v)\qquad\text{for }v\in J_\beta=u(I_\beta),
\end{equation}
a nonempty open interval. If $K(\kappa v)=a'+b'K(v)$ also holds on an open subinterval $J\subseteq J_\beta$, then $(a-a')+(b-b')K(v)=0$ on $J$, and since $K$ is not constant on $J$, $(a',b')=(a,b)$. Thus $(a,b)$ is determined by $\kappa$ and the values of $K$ on any open subinterval of $J_\beta$.

\paragraph{Step 3: global functional equation.}
Let Assumption~\ref{ass:segment} hold, let $g$ be coherent, and suppose that $\Omega=\R$ or that $\mathcal X$ is bounded. By Step 1(ii), $S_g$ is a cone. Let $C=\{\beta\in\mathcal B_g:\ d^\T\tilde\beta>0\}$.

First, every $\eta\in\Omega$ lies in $I_\beta$ for some $\beta\in C$. Let $t_m=(t_1+t_2)/2$, $\tilde x_m=\tilde x_0+t_md$, and, for $r>0$, $\tilde\beta=r d$ and $\beta_0=\eta-r\tilde x_m^\T d$. Then $x^\T\beta=\eta+r(\tilde x-\tilde x_m)^\T d$. If $\Omega=\R$, take $r=1$. If $\mathcal X$ is bounded, $|(\tilde x-\tilde x_m)^\T d|\le M$ on $\mathcal X$ for some $M<\infty$, and, $\Omega$ being open, $[\eta-r M,\eta+r M]\subseteq\Omega$ for $r$ small enough. In both cases $\beta\in\mathcal B_g$, $d^\T\tilde\beta=r\|d\|^2>0$ and $\eta_\beta(t_m)=\eta$. In particular $C$ is nonempty.

Fix $\kappa>0$. For $\beta\in C$, $I_\beta\subseteq\Omega$, and the cone condition gives $\beta'\in\mathcal B_g$ with $\kappa s_\beta=s_{\beta'}$, which is \eqref{eq:fe-x}. By Step 2, \eqref{eq:fe-local} holds on $J_\beta$ with constants $(a_\beta,b_\beta)$. If $\beta^*\in C$ is close enough to $\beta$, the endpoints of $I_{\beta^*}$ are close to those of $I_\beta$, so $I_\beta\cap I_{\beta^*}$, and hence $J_\beta\cap J_{\beta^*}$, contains a nonempty open interval, and $(a_{\beta^*},b_{\beta^*})=(a_\beta,b_\beta)$ by the uniqueness in Step 2. The map $\beta\mapsto(a_\beta,b_\beta)$ is therefore locally constant on $C$. The set $C$ is convex, as the intersection of the convex sets $\{\beta:x^\T\beta\in\Omega\}$, $\tilde x\in\mathcal X$, and the half-space $\{d^\T\tilde\beta>0\}$; it is therefore connected, and the map is constant on $C$, say equal to $(a(\kappa),b(\kappa))$. Since $\bigcup_{\beta\in C}I_\beta=\Omega$ and $u(\Omega)=(0,\infty)$,
\begin{equation}\label{eq:fe}
K(\kappa v)=a(\kappa)+b(\kappa)\,K(v)\qquad\text{for all }v>0,\ \kappa>0.
\end{equation}

\paragraph{Step 4: solution of the functional equation.}
Let $L(t)=K(e^t)$, a continuous strictly monotone function on $\R$, and let $\tilde a(\xi)=a(e^\xi)$ and $\tilde b(\xi)=b(e^\xi)$, so that $L(t+\xi)=\tilde a(\xi)+\tilde b(\xi)L(t)$ for all $t,\xi\in\R$. Fix $s_1\neq s_2$. Then $\tilde b(\xi)=\{L(s_1+\xi)-L(s_2+\xi)\}/\{L(s_1)-L(s_2)\}$ and $\tilde a(\xi)=L(s_1+\xi)-\tilde b(\xi)L(s_1)$ are continuous, and $\tilde b(\xi)\neq0$ because $L$ is injective. Applying the equation twice,
\[
\tilde a(\xi_1+\xi_2)+\tilde b(\xi_1+\xi_2)L(t)=\tilde a(\xi_1)+\tilde b(\xi_1)\tilde a(\xi_2)+\tilde b(\xi_1)\tilde b(\xi_2)L(t)\quad\text{for all }t,
\]
and since $L$ is not constant, $\tilde b(\xi_1+\xi_2)=\tilde b(\xi_1)\tilde b(\xi_2)$ and $\tilde a(\xi_1+\xi_2)=\tilde a(\xi_1)+\tilde b(\xi_1)\tilde a(\xi_2)$. In particular $\tilde b(\xi)=\tilde b(\xi/2)^2>0$, so $\log\tilde b$ is continuous and satisfies Cauchy's equation $f(\xi_1+\xi_2)=f(\xi_1)+f(\xi_2)$. Its continuous solutions are linear \citep{Aczel1966}. Therefore $\tilde b(\xi)=e^{k\xi}$ for some $k\in\R$.

If $k=0$, then $\tilde a(\xi_1+\xi_2)=\tilde a(\xi_1)+\tilde a(\xi_2)$, so, by the same result, $\tilde a(\xi)=A\xi$ for some $A\in\R$, and $L(t+\xi)=A\xi+L(t)$ with $t=0$ gives $L(\xi)=A\xi+B$, $B=L(0)$; $A\neq0$ because $L$ is strictly monotone. Hence $K(v)=A\log v+B$, whose range is $\R$.

If $k\neq0$, exchanging $\xi_1$ and $\xi_2$ in the second equation gives $\tilde a(\xi_1)\{1-\tilde b(\xi_2)\}=\tilde a(\xi_2)\{1-\tilde b(\xi_1)\}$. Fixing $\xi_2=\xi^*\neq0$, for which $\tilde b(\xi^*)\neq1$, gives $\tilde a(\xi)=m\{\tilde b(\xi)-1\}$ with $m=\tilde a(\xi^*)/\{\tilde b(\xi^*)-1\}$. Then $L(t+\xi)+m=e^{k\xi}\{L(t)+m\}$, and $t=0$ gives $L(\xi)=Ae^{k\xi}+B$ with $A=L(0)+m\neq0$ and $B=-m$. Hence $K(v)=Av^k+B$, whose range is $(B,\infty)$ if $A>0$ and $(-\infty,B)$ if $A<0$.

\paragraph{Conclusion.}
\emph{Theorem~\ref{thm:coherence}.} Since $\loglog(\mu)=-\log(-\log\mu)$, the links $A\loglog(\mu)+B$, $A\neq0$, are the links $A\log(-\log\mu)+B$, $A\neq0$. If $g(\mu)=A\log(-\log\mu)+B$ with $A\neq0$, then $u(\eta)=\exp\{(\eta-B)/A\}$ and $S_g=\{x\mapsto\exp(\alpha+\tilde x^\T\gamma):\alpha\in\R,\gamma\in\R^p\}$, which is a cone because $\kappa\exp(\alpha+\tilde x^\T\gamma)=\exp(\alpha+\log\kappa+\tilde x^\T\gamma)$; by Step 1(i), $g$ is coherent. Conversely, let Assumption~\ref{ass:segment} hold and let $g$, with $\Omega=\R$, be coherent. By Steps 3 and 4, $K$ is $A\log v+B$ or $Av^k+B$; the latter has range a half-line, so $K(v)=A\log v+B$ with $A\neq0$ and $g(\mu)=K(-\log\mu)=A\log(-\log\mu)+B$.

\emph{Proposition~\ref{prop:restricted}(a).} For $g(\mu)=A(-\log\mu)^k+B$, the range of $(-\log\mu)^k$ over $\mu\in(0,1)$ is $(0,\infty)$, which gives $\Omega$, and $u(\eta)=\{(\eta-B)/A\}^{1/k}$ for $\eta\in\Omega$. Let $\beta\in\mathcal B_g$, $\kappa>0$ and $\beta'=\kappa^k\beta+B(1-\kappa^k)e_1$, with $e_1=(1,0,\dots,0)^\T$. Then $x^\T\beta'-B=\kappa^k(x^\T\beta-B)$, so $(x^\T\beta'-B)/A>0$ for every $\tilde x\in\mathcal X$, that is, $\beta'\in\mathcal B_g$, and $s_{\beta'}=\kappa s_\beta$. Hence $\kappa S_g\subseteq S_g$ for every $\kappa>0$, which implies $\kappa S_g=S_g$ as in Step 1(ii), and $g$ is coherent by Step 1(i).

\emph{Proposition~\ref{prop:restricted}(b).} By Steps 3 and 4, $K(v)=A\log v+B$, with $\Omega=\R$, or $K(v)=Av^k+B$, with $\Omega$ a half-line; correspondingly $g(\mu)=K(-\log\mu)$ is $A\log(-\log\mu)+B$ or $A(-\log\mu)^k+B$. A bounded $\Omega$ is excluded. \qed

\subsubsection{Proof of Proposition~\ref{prop:incompat}}

Let $(\beta,\lambda)$ represent the law in $\mathcal M(g,\tau_0)$. Along the segment, $x^\T\beta=\beta_0+\tilde x_0^\T\tilde\beta+t\,d^\T\tilde\beta$ and $\mu(x)=g^{-1}(x^\T\beta)$ with $g^{-1}$ strictly monotone, so $\mu$ is nonconstant along the segment if and only if $d^\T\tilde\beta\neq0$. By \eqref{eq:cdf-q} and \eqref{eq:sigma-x},
\[
Q_{\tau_1}(x)=\exp\{-\sigma(x)c_\lambda(\tau_1)\}=\exp\{-\kappa\,u(x^\T\beta)\},\qquad \kappa=\kappa_\lambda(\tau_1,\tau_0)\neq1,
\]
where $\kappa\neq1$ because $\kappa_\lambda(\cdot,\tau_0)$ is injective (Lemma~\ref{lem:reparam}) and $\kappa_\lambda(\tau_0,\tau_0)=1$. Suppose that $g\{Q_{\tau_1}(x)\}=x^\T\beta'$ on $\mathcal X$. With $K(v)=g(e^{-v})=u^{-1}(v)$ this is \eqref{eq:fe-x}, and Step 2 of the previous proof, which uses only the segment and $d^\T\tilde\beta\neq0$, gives $K(\kappa v)=a+bK(v)$ for $v$ in a nonempty open interval. For the three links, $K$ is real analytic on $(0,\infty)$ (for the probit link, $\Phi^{-1}$ is real analytic on $(0,1)$ by the inverse function theorem for real analytic functions \citep[Section~1.5]{KrantzParks2002}, since $\Phi$ is real analytic with $\Phi'>0$), so $v\mapsto K(\kappa v)-a-bK(v)$ is real analytic on the connected set $(0,\infty)$ and vanishes on an open interval; by the identity theorem for real analytic functions \citep{KrantzParks2002} it vanishes on $(0,\infty)$. For the three links $|K(v)|\to\infty$ both as $v\downarrow0$ and as $v\to\infty$; dividing the equation by $K(v)$ gives
\[
b=\lim_{v\downarrow0}\frac{K(\kappa v)}{K(v)}=\lim_{v\to\infty}\frac{K(\kappa v)}{K(v)} .
\]
The limits are as follows.

\emph{Logit}, $K(v)=-\log(e^{v}-1)$: $K(v)=-\log v+o(1)$ as $v\downarrow0$ and $K(v)=-v+o(1)$ as $v\to\infty$, so the limits are $1$ and $\kappa$.

\emph{Probit}, $K(v)=\Phi^{-1}(e^{-v})$: from $\Phi^{-1}(q)=-\{2\log(1/q)\}^{1/2}\{1+o(1)\}$ as $q\downarrow0$, which follows from $\Phi(-t)=\phi(t)t^{-1}\{1+O(t^{-2})\}$ as $t\to\infty$ (with $t=-\Phi^{-1}(q)$, $\log(1/q)=t^2/2+\log t+\log(2\pi)/2+o(1)=(t^2/2)\{1+o(1)\}$), and the symmetry $\Phi^{-1}(1-q)=-\Phi^{-1}(q)$, $K(v)=\{2\log(1/v)\}^{1/2}\{1+o(1)\}$ as $v\downarrow0$, because $1-e^{-v}=v\{1+o(1)\}$, and $K(v)=-(2v)^{1/2}\{1+o(1)\}$ as $v\to\infty$; the limits are $1$ and $\kappa^{1/2}$.

\emph{Complementary log-log}, $K(v)=\log\{-\log(1-e^{-v})\}$: $K(v)=\log\log(1/v)+o(1)$ as $v\downarrow0$ and $K(v)=-v+o(1)$ as $v\to\infty$; the limits are $1$ and $\kappa$.

In every case the two limits differ because $\kappa\neq1$, a contradiction. Finally, every law in $\mathcal M(g,\tau_1)$ has $g\{Q_{\tau_1}(x)\}=x^\T\beta'$ for some $\beta'$, by Definition~\ref{def:model}, whatever its shape parameter; hence the law does not belong to $\mathcal M(g,\tau_1)$. \qed

\subsubsection{Verification of Assumption~\ref{ass:ident} for the members of Example~\ref{ex:members}}\label{app:ident-members}

By Lemma~\ref{lem:ident}, it suffices to give, for each member, a functional $\mathcal T$ with $\mathcal T(sV)=\mathcal T(V)$ for $s>0$ and $\lambda\mapsto\mathcal T(W_\lambda)$ injective; $F_V^{-1}$ denotes the quantile function of a random variable $V$.
For (a), take $\mathcal T(V)=\E(V^2)/\{\E(V)\}^2$; then $\mathcal T(W_\lambda)$ is the function $r(\lambda)$ of Lemma~\ref{lem:ratio}, which is strictly decreasing.
For (b), (c) and (f), $W_\lambda\overset{d}{=}V^{1/\lambda}$, where $V$ has a fixed continuous distribution on $(0,\infty)$ with strictly increasing distribution function: standard exponential, the distribution of $|N|$ with $N$ standard normal, and $P(V>v)=\exp(1-e^v)$, respectively. With $\mathcal T(V)=F_V^{-1}(3/4)/F_V^{-1}(1/4)$ we have $\mathcal T(W_\lambda)=\mathcal T(V)^{1/\lambda}$ and $\mathcal T(V)>1$, so $\mathcal T(W_\lambda)$ is strictly decreasing in $\lambda>0$.
For (d), the coefficient of variation of $W_\lambda$ is $\lambda^{-1/2}$.
For (e), $W_\lambda$ has median $c_\lambda(1/2)=1$, so $\mathcal T(V)=F_V^{-1}(3/4)/F_V^{-1}(1/2)$ gives $\mathcal T(W_\lambda)=c_\lambda(1/4)=\big[\{\lambda z+(\lambda^2z^2+4)^{1/2}\}/2\big]^2$ with $z=\Phi^{-1}(3/4)>0$, which is strictly increasing in $\lambda$.
For (g), $\varsigma=1$ gives $P(W>w)=e^{-w^2}$, so $W_1\overset{d}{=}W_0/\sqrt2$, and $(\sigma,1)$ and $(\sigma/\sqrt2,0)$ give the same distribution of $Y$: Assumption~\ref{ass:ident} fails on $[-1,1]$. Removing $\varsigma=1$ changes neither the set of distributions of the class nor, for any link and level, the model of Definition~\ref{def:model}, since both are sets of distributions. On $\varsigma\in[-1,1)$ the assumption holds: if $\sigma W_\varsigma\overset{d}{=}\sigma'W_{\varsigma'}$, then $V=\sigma^2W_\varsigma^2/2$ satisfies
\[
(1-\varsigma)e^{-v/\sigma^2}+\varsigma e^{-2v/\sigma^2}=P(V>v)=(1-\varsigma')e^{-v/\sigma'^2}+\varsigma' e^{-2v/\sigma'^2},\qquad v>0.
\]
If $\sigma>\sigma'$, multiplying by $e^{v/\sigma^2}$ and letting $v\to\infty$ gives $1-\varsigma=0$, which is excluded; by symmetry $\sigma=\sigma'$, and then $(\varsigma'-\varsigma)(e^{-v/\sigma^2}-e^{-2v/\sigma^2})=0$ for all $v>0$ gives $\varsigma=\varsigma'$.

\subsubsection{Limits in Remark~\ref{rem:tau-link}}\label{app:tau-link}

Fix $\lambda$ and $\beta^*\in\R^{p+1}$, write $c_0=c_\lambda(\tau_0)$, and recall that $c_0\to0$ as $\tau_0\uparrow1$ and $c_0\to\infty$ as $\tau_0\downarrow0$. For the logit link, $u(\eta)=\log(1+e^{-\eta})$. By \eqref{eq:sigma-x}, the law in $\mathcal M(\logit,\tau_0)$ with shape $\lambda$ and coefficients $(\beta^*_0-\log c_0,\tilde\beta^{*\T})^\T$ has scale
\[
\sigma(x)=\frac{\log\{1+c_0e^{-x^\T\beta^*}\}}{c_0},\qquad 0\le e^{-x^\T\beta^*}-\sigma(x)\le \frac{c_0}{2}\,e^{-2x^\T\beta^*},
\]
because $y-y^2/2\le\log(1+y)\le y$ for $y\ge0$. Hence $\sigma(x)\to e^{-x^\T\beta^*}$ as $\tau_0\uparrow1$, uniformly on $\mathcal X$ if $\mathcal X$ is bounded; the limit is the scale of a law in the log-log model. If $x^\T\beta^*<0$ on $\mathcal X$, the law with coefficients $c_0\beta^*$ has scale
\[
\sigma(x)=\frac{\log\{1+e^{-c_0x^\T\beta^*}\}}{c_0}=-x^\T\beta^*+\frac{\log\{1+e^{c_0x^\T\beta^*}\}}{c_0},
\]
and the last term lies in $(0,\log2/c_0)$; hence $\sigma(x)\to-x^\T\beta^*$ as $\tau_0\downarrow0$, uniformly on $\mathcal X$, an affine scale. \qed

\subsubsection{Proof of Proposition~\ref{prop:T-location}}

\begin{proof}
Let $\psi=\loglog^{-1}\circ T$, that is, $\psi(y)=\exp\{-e^{-T(y)}\}$. It is a continuous strictly increasing bijection of $(0,1)$ onto itself, with $\loglog\circ\psi=T$ and $-\log\psi(y)=e^{-T(y)}$. Let $V\sim G(\cdot;\lambda)$ and $Y=T^{-1}(m+V)$. Then
\[
\psi(Y)=\loglog^{-1}(m+V)=\exp(-e^{-m}e^{-V})=\exp(-\sigma W),\qquad \sigma=e^{-m},\quad W=e^{-V},
\]
and $W$ is positive with distribution function $F_W(w;\lambda)=P(V\ge-\log w)=1-G(-\log w;\lambda)$, which is continuous and strictly increasing on $(0,\infty)$, since $G(\cdot;\lambda)$ is continuous and strictly increasing on $\R$. Hence $\psi$ maps the $T$-location family generated by $G$ onto the power-quantile class generated by $F_W$, the law with parameter $(m,\lambda)$ onto the law with parameter $(e^{-m},\lambda)$. Since $\psi$ is a bijection, the law of $Y$ determines that of $\psi(Y)$ and conversely, and $m\mapsto e^{-m}$ is a bijection of $\R$ onto $(0,\infty)$.

(a) With $T=\loglog$, $\psi$ is the identity, and the computation above shows that the $\loglog$-location family generated by $G$ is the power-quantile class generated by $F_W(w;\lambda)=1-G(-\log w;\lambda)$. Conversely, given $F_W$, let $G(v;\lambda)=1-F_W(e^{-v};\lambda)$, which is continuous and strictly increasing on $\R$; then $\loglog\{\exp(-\sigma W)\}=-\log\sigma-\log W$, and $V=-\log W$ has distribution function $P(W\ge e^{-v})=G(v;\lambda)$, so $\exp(-\sigma W)=\loglog^{-1}(m+V)$ with $m=-\log\sigma$.

For (b) and (c), let $g$ be a continuous strictly monotone map of $(0,1)$ onto an open interval $\Omega$, and let $\tilde g=g\circ\psi^{-1}$, which has the same properties and the same range, so that $\mathcal B_{\tilde g}=\mathcal B_g$. Since $\psi$ is strictly increasing, the $\tau_0$-quantile of $\psi(Y)$ is $\psi(\mu)$ when $\mu$ is that of $Y$, and $g(\mu)=\tilde g\{\psi(\mu)\}$. Hence a conditional law of $Y$, with shape $\lambda$ and $\tau_0$-quantile $\mu(x)$, belongs to $\mathcal M_T(g,\tau_0)$ with coefficients $\beta$ if and only if the conditional law of $\psi(Y)$, which has shape $\lambda$ and $\tau_0$-quantile $\psi\{\mu(x)\}$, belongs to the model $\mathcal M(\tilde g,\tau_0)$ of Definition~\ref{def:model} for the class generated by $F_W$, with the same coefficients. As $x\mapsto\mathcal L(Y\mid x)$ determines $x\mapsto\mathcal L\{\psi(Y)\mid x\}$ and conversely, $\mathcal M_T(g,\tau_0)=\mathcal M_T(g,\tau_1)$ if and only if $\mathcal M(\tilde g,\tau_0)=\mathcal M(\tilde g,\tau_1)$. Thus $g$ is coherent for the $T$-location family if and only if $\tilde g$ is coherent for the power-quantile class generated by $F_W$.

(b) If $g=AT+B$, then $\tilde g=A\loglog+B$, which is coherent by Theorem~\ref{thm:coherence}. Conversely, under Assumption~\ref{ass:segment}, by the equivalence above, $\tilde g$ is coherent with range $\R$, so that, by Theorem~\ref{thm:coherence}, $\tilde g(\mu)=A'\loglog(\mu)+B'$ with $A'\neq0$. Then, since $\loglog\circ\psi=T$, $g(y)=\tilde g\{\psi(y)\}=A'T(y)+B'$.

(c) Since $-\log\psi(y)=e^{-T(y)}$, $g=A\exp(-kT)+B$ if and only if $\tilde g(\mu)=A(-\log\mu)^k+B$. The first claim follows from Proposition~\ref{prop:restricted}(a) and the equivalence above. For the second, under the stated conditions Assumption~\ref{ass:segment} holds, $\mathcal X$ is bounded and, by the equivalence above, $\tilde g$ is coherent, with range that of $g$, which is not $\R$; by Proposition~\ref{prop:restricted}(b), $\tilde g(\mu)=A(-\log\mu)^k+B$ with $A\neq0$ and $k\neq0$, and hence $g=A\exp(-kT)+B$. Since the range of such a $g$ is a half-line, no coherent $g$ has bounded range.

(d) Let $Q^*(\tau;\mu^*,\lambda,\tau_0)=\psi[Q\{\tau;\psi^{-1}(\mu^*),\lambda,\tau_0\}]$, $\mu^*\in(0,1)$. Each $Q^*(\cdot;\mu^*,\lambda,\tau_0)$ is a continuous strictly increasing bijection of $(0,1)$ onto itself with $Q^*(\tau_0;\mu^*,\lambda,\tau_0)=\mu^*$, and it is the quantile function of the image under $\psi$ of the law with quantile function $Q(\cdot;\psi^{-1}(\mu^*),\lambda,\tau_0)$; hence the set $\mathcal L^*_\lambda$ of these laws is the image of $\mathcal L_\lambda$ under $\psi$ and does not depend on $\tau_0$, and $\{Q^*\}$ satisfies the conditions of Lemma~\ref{lem:membership}. With $\mu=\psi^{-1}(\mu^*)$,
\[
\frac{\log Q^*(\tau;\mu^*,\lambda,\tau_0)}{\log\mu^*}=\frac{-e^{-T\{Q(\tau;\mu,\lambda,\tau_0)\}}}{-e^{-T(\mu)}}=\exp\big[-T\{Q(\tau;\mu,\lambda,\tau_0)\}+T(\mu)\big],
\]
which does not depend on $\mu^*$ if and only if $T\{Q(\tau;\mu,\lambda,\tau_0)\}-T(\mu)$ does not depend on $\mu$, since $\psi$ is a bijection. By Lemma~\ref{lem:membership}, this holds for some (equivalently, for every) $\tau_0$ and every $\tau$ if and only if $\mathcal L^*_\lambda$ is the set of laws of $\exp(-\sigma W_\lambda)$, $\sigma>0$, for a positive $W_\lambda$ whose distribution function is continuous and strictly increasing on $(0,\infty)$. Applying $\psi^{-1}=T^{-1}\circ\loglog$ and the computation in the proof of (a), this holds if and only if $\mathcal L_\lambda$ is the set of laws of $T^{-1}(m+V)$, $m\in\R$, with $V=-\log W_\lambda$, whose distribution function $G(v;\lambda)=1-F_W(e^{-v};\lambda)$ is continuous and strictly increasing on $\R$; conversely, if $\mathcal L_\lambda$ has this form for some such $G$, then $\mathcal L^*_\lambda$ is the set of laws of $\exp(-\sigma W)$, $\sigma>0$, with $W=e^{-V}$.

(e) Fix $\lambda$, $\tau_0$ and $\tau_1\neq\tau_0$, and let $H(t)=g[Q\{\tau_1;g^{-1}(t),\lambda,\tau_0\}]$, $t\in\R$. Take a segment $\{\tilde x_0+sd:s\in(s_1,s_2)\}\subseteq\mathcal X$ as in Assumption~\ref{ass:segment} and $\beta\in\R^{p+1}$ with $d^\T\tilde\beta\neq0$. The conditional law with shape $\lambda$ and $\tau_0$-quantile $g^{-1}(x^\T\beta)$ belongs to $\mathcal M(g,\tau_0)$, hence to $\mathcal M(g,\tau_1)$, so its $\tau_1$-quantile is $g^{-1}(x^\T\beta')$ for some $\beta'$, that is, $H(x^\T\beta)=x^\T\beta'$ on $\mathcal X$. Along the segment $x^\T\beta$ is a nonconstant affine function of $s$ and $x^\T\beta'$ an affine one, so $H$ is affine on the open interval $I_\beta=\{x^\T\beta:\tilde x=\tilde x_0+sd,\ s\in(s_1,s_2)\}$. Scaling $\tilde\beta$ and shifting $\beta_0$ makes $I_\beta$ contain any bounded interval, and two affine functions that agree on an open interval coincide; hence $H(t)=a+bt$ for all $t\in\R$. Since $Q(\tau_1;\mu,\lambda,\tau_0)-\mu$ has the sign of $\tau_1-\tau_0$ for every $\mu$ and $g$ is strictly monotone, $H(t)-t=a+(b-1)t$ has the same sign for every $t\in\R$, which forces $b=1$. Thus $g\{Q(\tau_1;\mu,\lambda,\tau_0)\}-g(\mu)=a$ does not depend on $\mu$, and the rest follows from (d) and (b).
\end{proof}

\subsubsection{Proof of Corollary~\ref{cor:loglog}}

\begin{proof}
(a) Under the log-log link,
\[-\log\mu(x)=\exp(-x^\T\beta).\]
 By \eqref{eq:power-quantile}, $-\log Q_\tau(x)=\kappa_\lambda(\tau,\tau_0)\exp(-x^\T\beta)$, and taking $-\log$ gives the claim. For the monotonicity in (a), $\kappa_\lambda(\cdot,\tau_0)$ is strictly decreasing by Lemma~\ref{lem:reparam}, so $\beta_0(\tau)$ is strictly increasing. By (a), the curves $\tilde x\mapsto\loglog\{Q_\tau(x)\}$ and $\tilde x\mapsto\loglog\{Q_{\tau'}(x)\}$ differ by the constant $\beta_0(\tau')-\beta_0(\tau)>0$, and since $\loglog$ is strictly increasing, $Q_\tau(x)<Q_{\tau'}(x)$. (b) By (a) at level $\tau_1$, the law with parameter $(\beta_0,\tilde\beta,\lambda)$ at level $\tau_0$ has $\tau_1$-quantile
\[
Q_{\tau_1}(x)=\loglog^{-1}\{\beta_0-\log\kappa_\lambda(\tau_1,\tau_0)+\tilde x^\T\tilde\beta\},
\]
so by Lemma~\ref{lem:reparam} it is the law with parameter $(\beta_0-\log\kappa_\lambda(\tau_1,\tau_0),\tilde\beta,\lambda)$ at level $\tau_1$. The inverse map adds $\log\kappa_\lambda(\tau_1,\tau_0)$ to the intercept. The likelihood is a function of the conditional laws, so it is preserved, and the claims follow. (c) Follows from \eqref{eq:sigma-x} with $u(\eta)=e^{-\eta}$.
\end{proof}

\subsubsection{Proof of Proposition~\ref{prop:shape-x}}

\begin{proof}
Since $F_{W_\lambda}^{-1}(u)=\{F_V^{-1}(u)\}^{1/\lambda}$, $\log c_\lambda(\tau)=\log F_{W_\lambda}^{-1}(1-\tau)=l_\tau/\lambda$, and $l_\tau$ is strictly decreasing in $\tau$. By Lemma~\ref{lem:reparam} at each $x$, $\loglog\{Q_\tau(x)\}=\loglog\{Q_{\tau_0}(x)\}-\log c_{\lambda(x)}(\tau)+\log c_{\lambda(x)}(\tau_0)=x^\T\beta+(l_{\tau_0}-l_\tau)/\lambda(x)$. (a) Substituting $1/\lambda(x)=x^\T\nu$ gives the first claim. The image of $(\beta,\nu)$ has the same $\nu$, so it ranges over the same set, and by Lemma~\ref{lem:reparam} the law with shape $\lambda(x)$ and $\tau_1$-quantile $\loglog^{-1}[x^\T\{\beta+(l_{\tau_0}-l_{\tau_1})\nu\}]$ is the law with parameter $(\beta,\nu)$ at level $\tau_0$. (b) For $\tau\neq\tau_0$, $l_{\tau_0}-l_\tau\neq0$, so along the segment $\loglog\{Q_\tau(x)\}$ is an affine function plus a nonzero multiple of a function that is not affine. If $\log\lambda(x)=x^\T\nu$, then $1/\lambda(x)=e^{-x^\T\nu}$, the exponential of an affine function that is nonconstant along the segment, which is not affine.
\end{proof}

\section{Asymptotic Theory for the Class}\label{sec:S-asym}

\subsection{Regularity conditions and consistent roots}\label{sec:S-asym-roots}

By Corollary~\ref{cor:loglog}(c), under the log-log link every member of the class satisfies model \eqref{eq:aft} of the main text, where $x_i=(1,\tilde x_i^\T)^\T$, $\gamma=(\alpha,\delta^\T)^\T$, $\delta=-\tilde\beta$, $\alpha=-\beta_0-\log c_\lambda(\tau_0)$ and $\theta=(\gamma^\T,\lambda)^\T$. This is a location model for $\log Z$ whose error distribution depends on the shape parameter only. When $W$ has a density $f_W(\cdot;\lambda)$, as for the members considered below, $\varepsilon_i$ has density $f_\varepsilon(t;\lambda)=f_W(e^{t};\lambda)\,e^{t}$. We write $X$ for the $n\times(p+1)$ matrix with rows $x_i^\T$, $\tilde X$ for the $n\times p$ matrix with rows $\tilde x_i^\T$, $\mathbf 1$ for the vector of ones and $e_1=(1,0,\dots,0)^\T\in\R^{p+1}$. Let $\chi_\lambda(t)=\partial\log f_\varepsilon(t;\lambda)/\partial t$ and $s_\lambda(t)=\partial\log f_\varepsilon(t;\lambda)/\partial\lambda$, and, with $\varepsilon$ distributed according to $f_\varepsilon(\cdot;\lambda)$,
\[
I_{\rm loc}(\lambda)=\E\{\chi_\lambda(\varepsilon)^2\},\qquad I_{\gamma\lambda}(\lambda)=-\E\{\chi_\lambda(\varepsilon)s_\lambda(\varepsilon)\},\qquad I_{\lambda\lambda}(\lambda)=\E\{s_\lambda(\varepsilon)^2\},
\]
\[
J(\lambda)=\begin{pmatrix}I_{\rm loc}(\lambda)&I_{\gamma\lambda}(\lambda)\\ I_{\gamma\lambda}(\lambda)&I_{\lambda\lambda}(\lambda)\end{pmatrix}.
\]
Thus $I_{\rm loc}$ is the Fisher information for location of $\varepsilon$, and $J(\lambda)$ is the Fisher information per observation of the homogeneous model in $(\log\sigma,\lambda)$.

\begin{assumption}\label{ass:asn}
(a) The covariates are nonrandom, there is $C_x<\infty$ such that $\|\tilde x_i\|\le C_x$ for all $i$ and $n$, and $n^{-1}X^\T X\to\Sigma_x$, a positive definite matrix.
(b) The true value $\theta_0=(\gamma_0^\T,\lambda_0)^\T$ has $\lambda_0$ in the interior of $\Lambda$, and there are $t_0>0$ and a compact neighborhood $\Lambda_0\subset\Lambda$ of $\lambda_0$ such that: $f_\varepsilon(t;\lambda)$ is positive and three times continuously differentiable in $(t,\lambda)\in\R\times\Lambda_0$; the partial derivatives of $\log f_\varepsilon$ of orders one to three, evaluated at $(t+r,\lambda)$, are bounded in absolute value for $|r|\le t_0$ and $\lambda\in\Lambda_0$ by a function $M(t)$ with $\E\{M(\varepsilon)^2\}<\infty$ under $\lambda_0$; and $\int\sup_{|r|\le t_0,\,\lambda\in\Lambda_0}|\partial f_\varepsilon(t+r;\lambda)|\,dt<\infty$ for every partial derivative $\partial$ of $f_\varepsilon$ in $(t,\lambda)$ of order one or two.
(c) The matrix $J(\lambda_0)$ is positive definite.
\end{assumption}

Under Assumption~\ref{ass:asn}(a), write $\Sigma_x=\begin{pmatrix}1&\bar x^\T\\ \bar x&S_x\end{pmatrix}$, where $\bar x$ and $S_x$ are the limits of $\bar x_n=n^{-1}\sum_i\tilde x_i$ and $n^{-1}\tilde X^\T\tilde X$, and let $\Sigma_{x,c}=S_x-\bar x\bar x^\T$, the limit of $n^{-1}\sum_i(\tilde x_i-\bar x_n)(\tilde x_i-\bar x_n)^\T$, which is positive definite. Define
\[
\mathcal I_\infty(\theta)=\begin{pmatrix} I_{\rm loc}(\lambda)\,\Sigma_x & I_{\gamma\lambda}(\lambda)\,\Sigma_xe_1\\ I_{\gamma\lambda}(\lambda)\,e_1^\T\Sigma_x & I_{\lambda\lambda}(\lambda)\end{pmatrix}.
\]

\begin{proposition}[Asymptotic normality]\label{prop:asn}
Consider model \eqref{eq:aft} for a member of the power-quantile class, under Assumption~\ref{ass:asn}. Then $\mathcal I_\infty(\theta_0)$ is positive definite and, with probability tending to one, the likelihood equations have a solution $\hat\theta_n$ such that $\hat\theta_n\to\theta_0$ in probability and
\[
\sqrt n\,(\hat\theta_n-\theta_0)\ \to\ N\big(0,\ \mathcal I_\infty(\theta_0)^{-1}\big).
\]
Assumption~\ref{ass:asn}(b) and (c) hold at every $\lambda_0\in\Lambda$ for the UTPN model ($\Lambda=\R$), the unit-Weibull model, in which $W$ is Weibull with shape $\lambda$ and unit scale, and the unit-gamma model, in which $W\sim\mathrm{Gamma}(\lambda,1)$ (both with $\Lambda=(0,\infty)$).
\end{proposition}

Proposition~\ref{prop:asn} concerns a consistent root of the likelihood equations, as is usual when the log-likelihood is not concave. For the UTPN model a global result is given in Theorem~\ref{thm:global}. Its consequences for the information and for the efficiency of the slopes are given in Proposition~\ref{prop:class-inf}; the following adjustment of the profile likelihood is used in Section~\ref{sec:S-bias}.

\begin{proposition}[Adjusted profile likelihood]\label{prop:adjprofile}
Suppose that Assumption~\ref{ass:asn}(b) holds with $\lambda_0$ replaced by $\lambda$, for every $\lambda\in\Lambda$. If $X$ has full column rank and the covariates are centered, the adjusted profile log-likelihood of \citet{CoxReid1987} for $(\alpha,\lambda)$, computed with the expected instead of the observed information of $\delta$, equals $\sup_\delta\ell_A(\alpha,\delta,\lambda)$ up to an additive constant, where $\ell_A(\gamma,\lambda)=\ell(\gamma,\lambda)-\frac p2\log I_{\rm loc}(\lambda)$ and $\ell$ is the log-likelihood of model \eqref{eq:aft}.
\end{proposition}

\subsubsection{Proof of Proposition~\ref{prop:asn}}\label{app:proof-asn}

Write $\ell_n(\theta)=\sum_i\log f_\varepsilon(\log z_i-x_i^\T\gamma;\lambda)$ and $\varepsilon_i=\log z_i-x_i^\T\gamma_0$, which under $\theta_0$ are independent copies of $\varepsilon$. Expectations are under $\lambda_0$.

\emph{Positive definiteness of $\mathcal I_\infty(\theta_0)$.} By Assumption~\ref{ass:asn}(c), $I_{\rm loc}(\lambda_0)>0$, so the $\gamma$ block $I_{\rm loc}\Sigma_x$ is positive definite. Its Schur complement is $I_{\lambda\lambda}-I_{\gamma\lambda}^2e_1^\T\Sigma_x(I_{\rm loc}\Sigma_x)^{-1}\Sigma_xe_1=I_{\lambda\lambda}-I_{\gamma\lambda}^2(\Sigma_x)_{11}/I_{\rm loc}=\det J(\lambda_0)/I_{\rm loc}(\lambda_0)>0$, because $(\Sigma_x)_{11}=1$.

\emph{Moment identities.} For $|r|\le t_0$ and $\lambda\in\Lambda_0$, $\int f_\varepsilon(t+r;\lambda)\,dt=1$. By the integrability condition in Assumption~\ref{ass:asn}(b) and dominated convergence, this identity may be differentiated twice under the integral sign with respect to $(r,\lambda)$. Since $\partial f_\varepsilon/f_\varepsilon=\partial\log f_\varepsilon$ and $\partial^2f_\varepsilon/f_\varepsilon=\partial^2\log f_\varepsilon+(\partial\log f_\varepsilon)(\partial'\log f_\varepsilon)$ for first-order derivatives $\partial,\partial'$, at $r=0$ this gives $\E\chi_{\lambda}(\varepsilon)=\E s_{\lambda}(\varepsilon)=0$ and $\E\{\partial\partial'\log f_\varepsilon(\varepsilon;\lambda)\}=-\E\{\partial\log f_\varepsilon(\varepsilon;\lambda)\,\partial'\log f_\varepsilon(\varepsilon;\lambda)\}$, all quantities being finite because the derivatives of $\log f_\varepsilon$ are bounded by $M$, with $\E M(\varepsilon)^2<\infty$.

\emph{Score.} We have $U_n(\theta_0)=\sum_iA_i\mathbf s(\varepsilon_i)$, with $\mathbf s(t)=(\chi_{\lambda_0}(t),s_{\lambda_0}(t))^\T$ and $A_i=\operatorname{diag}(-x_i,1)$, a $(p+2)\times2$ matrix. The vectors $\mathbf s(\varepsilon_i)$ are independent and identically distributed with mean zero and covariance $\begin{pmatrix}I_{\rm loc}&-I_{\gamma\lambda}\\-I_{\gamma\lambda}&I_{\lambda\lambda}\end{pmatrix}$, so that $n^{-1}\operatorname{Var}U_n(\theta_0)=n^{-1}\mathcal I(\theta_0)\to\mathcal I_\infty(\theta_0)$ by the computation in the proof of Proposition~\ref{prop:class-inf}(a), which at $\theta_0$ uses only Assumption~\ref{ass:asn}(b). The $A_i$ are bounded, $\|A_i\|\le1+C_x$. For $c\in\R^{p+2}$, $\bar c=(1+C_x)\|c\|$ and every $\iota>0$,
\[
\frac1n\sum_i\E\big[(c^\T A_i\mathbf s(\varepsilon_i))^2\,\mathbf 1\{|c^\T A_i\mathbf s(\varepsilon_i)|>\iota\sqrt n\}\big]\le \bar c^2\,\E\big[\|\mathbf s(\varepsilon)\|^2\mathbf 1\{\bar c\|\mathbf s(\varepsilon)\|>\iota\sqrt n\}\big]\to0 ,
\]
so the Lindeberg--Feller theorem and the Cram\'er--Wold device give $n^{-1/2}U_n(\theta_0)\to N(0,\mathcal I_\infty(\theta_0))$ \citep[Prop.~2.27]{vanderVaart1998}.

\emph{Hessian.} Each entry of $\nabla^2\ell_n(\theta_0)$ is of the form $\sum_i\varsigma_i\upsilon(\varepsilon_i)$, where $|\varsigma_i|\le(1+C_x)^2$ and $\upsilon$ is a second-order partial derivative of $\log f_\varepsilon$ at $\lambda_0$, with $\E\upsilon(\varepsilon)^2\le\E M(\varepsilon)^2$. By Chebyshev's inequality, $n^{-1}\sum_i\varsigma_i\{\upsilon(\varepsilon_i)-\E\upsilon(\varepsilon)\}\to0$ in probability, and by the moment identities $n^{-1}\sum_i\varsigma_i\E\upsilon(\varepsilon)$ is the corresponding entry of $-n^{-1}\mathcal I(\theta_0)$. Hence $H_n=n^{-1}\nabla^2\ell_n(\theta_0)\to-\mathcal I_\infty(\theta_0)$ in probability.

\emph{Third derivatives.} Choose $\rho_0>0$ such that $(1+C_x)\rho_0\le t_0$ and $[\lambda_0-\rho_0,\lambda_0+\rho_0]\subset\Lambda_0$, and let $B_\rho=\{\theta:\|\theta-\theta_0\|\le\rho\}$. For $\theta\in B_{\rho_0}$, $\log z_i-x_i^\T\gamma=\varepsilon_i-x_i^\T(\gamma-\gamma_0)$ with $|x_i^\T(\gamma-\gamma_0)|\le t_0$, and each third partial derivative of $\ell_n$ is a sum over $i$ of a product of at most three coordinates of $x_i$ and a third-order partial derivative of $\log f_\varepsilon$ at $(\varepsilon_i-x_i^\T(\gamma-\gamma_0),\lambda)$. Hence, with $C=(p+2)^3(1+C_x)^3$ and $\bar M_n=n^{-1}\sum_iM(\varepsilon_i)$, the sum of the absolute values of the third partial derivatives of $n^{-1}\ell_n$ is at most $C\bar M_n$ on $B_{\rho_0}$, and $\bar M_n\to\E M(\varepsilon)$ almost surely. Consequently, for $\theta\in B_\rho$, $\rho\le\rho_0$,
\begin{equation}\label{eq:hess-lip}
\|n^{-1}\nabla^2\ell_n(\theta)+\mathcal I_\infty(\theta_0)\|\le\|H_n+\mathcal I_\infty(\theta_0)\|+C\rho\bar M_n .
\end{equation}

\emph{Existence of a consistent root.} Let $\nu>0$ be the smallest eigenvalue of $\mathcal I_\infty(\theta_0)$ and choose $\rho_1\le\rho_0$ with $C\rho_1\E M(\varepsilon)\le3\nu/16$. For $\rho\le\rho_1$ and $\|\theta-\theta_0\|=\rho$, $u=\theta-\theta_0$, Taylor's theorem gives
\[
n^{-1}\{\ell_n(\theta)-\ell_n(\theta_0)\}\le\rho\|n^{-1}U_n(\theta_0)\|-\tfrac12\nu\rho^2+\tfrac12\rho^2\|H_n+\mathcal I_\infty(\theta_0)\|+\tfrac16C\rho^3\bar M_n .
\]
With probability tending to one, $\|n^{-1}U_n(\theta_0)\|\le\nu\rho/8$, $\|H_n+\mathcal I_\infty(\theta_0)\|\le\nu/4$ and $\bar M_n\le2\E M(\varepsilon)$, and then the right-hand side is at most $\nu\rho^2(\tfrac18-\tfrac12+\tfrac18+\tfrac1{16})<0$. On that event the continuous function $\ell_n$ attains its maximum over $B_\rho$ at an interior point, which solves the likelihood equations. Since this holds for every $\rho\in(0,\rho_1]$, there are $\rho_n\downarrow0$ such that, with probability tending to one, a root $\hat\theta_n$ exists in $B_{\rho_n}$; in particular $\hat\theta_n\to\theta_0$ in probability.

\emph{Asymptotic normality.} On the event that $\hat\theta_n\in B_{\rho_0}$ is a root, Taylor's theorem applied to each coordinate of the score gives $0=U_n(\theta_0)+n\{H_n+E_n\}(\hat\theta_n-\theta_0)$ with $\|E_n\|\le C\bar M_n\|\hat\theta_n-\theta_0\|=o_p(1)$. Hence $\sqrt n(\hat\theta_n-\theta_0)=\{-H_n-E_n\}^{-1}n^{-1/2}U_n(\theta_0)\to N(0,\mathcal I_\infty(\theta_0)^{-1})$.

\emph{Verification for particular members.} In each case $\Lambda_0=[\lambda_-,\lambda_+]$ is a compact interval in $\Lambda$ and $C'$ denotes a constant depending on $\Lambda_0$ and $t_0$. For the UTPN model, $\log f_\varepsilon(t;\lambda)=t-\tfrac12(e^t-\lambda)^2-\log\Phi(\lambda)-\tfrac12\log(2\pi)$. With $w=e^t$, its partial derivatives of orders one to three are $1-w^2+\lambda w$, $-(2w^2-\lambda w)$, $-(4w^2-\lambda w)$, $w-\lambda-h(\lambda)$, $-1-h'(\lambda)$, $-h''(\lambda)$, $w$ (for $\partial_t\partial_\lambda$ and $\partial_t^2\partial_\lambda$) and $0$, that is, polynomials of degree at most two in $w$ with coefficients bounded on $\Lambda_0$; at $t+r$, $w$ becomes $we^r\le we^{t_0}$, so $M(t)=C'(1+e^{2t})$ and $\E M(\varepsilon)^2<\infty$ because $W$ has Gaussian tails. The partial derivatives of $f_\varepsilon$ of orders one and two are $f_\varepsilon$ times polynomials of degree at most four in $w$, and $\sup_{|r|\le t_0,\lambda\in\Lambda_0}f_\varepsilon(t+r;\lambda)\le C'e^{t}\exp\{-\tfrac12(e^{t-t_0}-\lambda_+)_+^2\}$, so the integrability condition holds. For the unit-Weibull model, $\log f_\varepsilon(t;\lambda)=\log\lambda+\lambda t-e^{\lambda t}$ with $\lambda_->0$; its partial derivatives of orders one to three are sums of terms $\lambda^{-k}$, $t^k$ and $t^ke^{\lambda t}$, $k\le3$, with bounded coefficients. Since $e^{\lambda(t+r)}\le e^{\lambda_+t_0}e^{\lambda_-t}\le e^{\lambda_+t_0}$ for $t<0$ and $e^{\lambda(t+r)}\le e^{\lambda_+t_0}e^{\lambda_+t}$ for $t\ge0$, at $t+r$ they are bounded by $M(t)=C'(1+|t|)^3$ for $t<0$ and $M(t)=C'(1+t)^3e^{\lambda_+t}$ for $t\ge0$, and $\E M(\varepsilon)^2<\infty$ because $W=e^\varepsilon$ has finite moments of all positive orders and $|\log W|$ has finite moments of all orders. The partial derivatives of $f_\varepsilon=\lambda e^{\lambda t}\exp(-e^{\lambda t})$ of orders one and two at $(t+r,\lambda)$ are bounded by $C'(1+|t|)^4e^{\lambda_-t}$ for $t<0$ and by $C'(1+t)^4e^{5\lambda_+t}\exp(-e^{\lambda_-(t-t_0)})$ for $t\ge0$, both integrable. For the unit-gamma model, $\log f_\varepsilon(t;\lambda)=\lambda t-e^t-\log\Gamma(\lambda)$, whose partial derivatives of orders one to three are $\lambda-e^t$, $-e^t$, $t-\digamma(\lambda)$, $1$, $-\digamma'(\lambda)$, $-\digamma''(\lambda)$ and $0$, with $\digamma$ the digamma function, so $M(t)=C'(1+|t|+e^{t})$ suffices; the partial derivatives of $f_\varepsilon$ of orders one and two are bounded by $C'(1+|t|)^2(1+e^{2t})e^{\lambda_-t}$ for $t<0$ and by $C'(1+t)^2e^{(\lambda_++2)t}\exp(-e^{t-t_0})$ for $t\ge0$, both integrable.

Finally, $J(\lambda)$ is positive definite for all three models. For the UTPN model, $\det J=av-\mu_1^2>0$ by the proof of Proposition~\ref{prop:info}. For the unit-gamma model, $Z$ belongs to the minimal two-parameter exponential family of gamma distributions, whose natural parameter is a diffeomorphic function of $(\log\sigma,\lambda)$. For the unit-Weibull model, let $G=\lambda\varepsilon$ and $\mathcal E=e^G=W^\lambda$, which has the standard exponential distribution. Then $\chi_\lambda(\varepsilon)=\lambda(1-\mathcal E)$ and $s_\lambda(\varepsilon)=\lambda^{-1}\{1+G(1-\mathcal E)\}$. Differentiating $\E\mathcal E^{k+u}=\Gamma(k+1+u)$ once and twice at $u=0$ gives $\E(\mathcal E^kG)=k!\,\digamma(k+1)$ and $\E(\mathcal E^kG^2)=k!\{\digamma(k+1)^2+\digamma'(k+1)\}$ for $k=0,1,2$. With $\digamma(1)=-\gamma_E$, $\digamma(2)=1-\gamma_E$, $\digamma(3)=\tfrac32-\gamma_E$, $\digamma'(1)=\pi^2/6$, $\digamma'(2)=\pi^2/6-1$ and $\digamma'(3)=\pi^2/6-\tfrac54$, where $\gamma_E$ is Euler's constant, this yields $\E\{G(1-\mathcal E)\}=-1$, $\E\{G(1-\mathcal E)^2\}=1-\gamma_E$ and $\E\{G^2(1-\mathcal E)^2\}=\pi^2/6+(1-\gamma_E)^2+1$. Hence $I_{\rm loc}=\lambda^2\operatorname{Var}\mathcal E=\lambda^2$, $I_{\gamma\lambda}=-\E\{(1-\mathcal E)+G(1-\mathcal E)^2\}=\gamma_E-1$ and $I_{\lambda\lambda}=\lambda^{-2}[1+2\E\{G(1-\mathcal E)\}+\E\{G^2(1-\mathcal E)^2\}]=\lambda^{-2}\{\pi^2/6+(1-\gamma_E)^2\}$, so that $\det J(\lambda)=\pi^2/6>0$. \qed

\subsubsection{Proof of Proposition~\ref{prop:class-inf}}

\emph{Part (a): information.} With $e_i=\log z_i-x_i^\T\gamma$, the scores are $U_\gamma=-\sum_ix_i\chi_\lambda(e_i)$ and $U_\lambda=\sum_is_\lambda(e_i)$. Under $\theta$ the $e_i$ are independent copies of $\varepsilon$, and by the moment identities in the proof of Proposition~\ref{prop:asn} (which use only Assumption~\ref{ass:asn}(b) at $\lambda$) $\chi_\lambda(\varepsilon)$ and $s_\lambda(\varepsilon)$ have mean zero, while the expected information equals the covariance of the score. Hence $\E U_\gamma U_\gamma^\T=I_{\rm loc}X^\T X$, $\E U_\gamma U_\lambda=I_{\gamma\lambda}X^\T\mathbf 1$ and $\E U_\lambda^2=nI_{\lambda\lambda}$. Since the first column of $X$ is $\mathbf 1$, $n^{-1}X^\T\mathbf 1=n^{-1}X^\T Xe_1\to\Sigma_xe_1$, which gives $n^{-1}\mathcal I(\theta)\to\mathcal I_\infty(\theta)$.

\emph{Part (a): orthogonality and the limit of the slopes.} If $\sum_i\tilde x_i=0$, then $X^\T\mathbf 1=(n,0^\T)^\T$ and $X^\T X=\operatorname{diag}(n,\tilde X^\T\tilde X)$, which gives the block structure. For the asymptotic statements, let $P=\begin{pmatrix}1&\bar x^\T\\0&I_p\end{pmatrix}$. Then $\Sigma_x=P^\T\operatorname{diag}(1,\Sigma_{x,c})P$ and $\Sigma_xe_1=P^\T e_1$, so that, with $\bar P=\operatorname{diag}(P,1)$, $\mathcal I_\infty(\theta_0)=\bar P^\T\mathcal I_{\infty,c}\bar P$, where $\mathcal I_{\infty,c}$ is block diagonal with block $I_{\rm loc}\Sigma_{x,c}$ for $\delta$ and $J(\lambda_0)$ for $(\alpha,\lambda)$. The rows of $\bar P^{-1}$ corresponding to $\delta$ are $(0,I_p,0)$, so the $\delta$ block of $\mathcal I_\infty(\theta_0)^{-1}=\bar P^{-1}\mathcal I_{\infty,c}^{-1}\bar P^{-\T}$ is $\{I_{\rm loc}(\lambda_0)\Sigma_{x,c}\}^{-1}$, and Proposition~\ref{prop:asn} gives the limit of $\sqrt n(\hat\delta_n-\delta_0)$. When $\lambda$ is known, the proof of Proposition~\ref{prop:asn}, with $\lambda$ fixed at $\lambda_0$ and $\theta$ replaced by $\gamma$, gives $\sqrt n(\hat\gamma-\gamma_0)\to N(0,\{I_{\rm loc}(\lambda_0)\Sigma_x\}^{-1})$ for a consistent root $\hat\gamma$ of the likelihood equations for $\gamma$, so the asymptotic covariance of the slope estimator is the $\delta$ block of $\{I_{\rm loc}\Sigma_x\}^{-1}$, which is $\{I_{\rm loc}\Sigma_{x,c}\}^{-1}$ by the formula for the inverse of a partitioned matrix. If the covariates are centered, $\bar x=0$, $\bar P$ is the identity, $\mathcal I_\infty(\theta_0)=\mathcal I_{\infty,c}$ is block diagonal, and the joint normal limit of Proposition~\ref{prop:asn} has independent components $\delta$ and $(\alpha,\lambda)$.

\emph{Part (b): efficiency.} The response $\loglog(y)=-\log z$ follows the linear model $-\log z_i=-x_i^\T\gamma-\varepsilon_i$ with independent and identically distributed errors $-\varepsilon_i$, whose density $f_\varepsilon(-u;\lambda_0)$ is continuous and positive and whose $\tau$-quantile is $-F_\varepsilon^{-1}(1-\tau)=-\xi_\tau$, because $c_\lambda(\tau)=F_W^{-1}(1-\tau;\lambda)$. The covariates are bounded and $n^{-1}X^\T X\to\Sigma_x$, so by \citet[Thm.~4.1]{Koenker2005} the LQR estimator at level $\tau$ is asymptotically normal with covariance $\tau(1-\tau)f_\varepsilon(\xi_\tau;\lambda_0)^{-2}\Sigma_x^{-1}$; its slope components estimate $-\delta=\tilde\beta$, and the slope block of $\Sigma_x^{-1}$ is $\Sigma_{x,c}^{-1}$. Comparing with (b) gives $\mathrm{ARE}_\delta$.

For the strict inequality we use only the following consequences of Assumption~\ref{ass:asn}(b) at $\lambda_0$: (b1) $f_\varepsilon(\cdot;\lambda_0)$ is positive on $\R$ and $\chi_{\lambda_0}$ is continuous on $\R$; (b2) $\partial f_\varepsilon(t;\lambda_0)/\partial t$ is integrable over $\R$; (b3) $\E\chi_{\lambda_0}(\varepsilon)=0$ and $I_{\rm loc}(\lambda_0)<\infty$ (moment identities in the proof of Proposition~\ref{prop:asn}). Write $f=f_\varepsilon(\cdot;\lambda_0)$, $\chi=\chi_{\lambda_0}$, $\bar\tau=F_\varepsilon(\xi_\tau)=1-\tau\in(0,1)$ and $D_\tau=\mathbf 1\{\varepsilon\le\xi_\tau\}-\bar\tau$, so that $\E D_\tau=0$ and $\E D_\tau^2=\tau(1-\tau)>0$; up to the factor $f(\xi_\tau)^{-1}$, $D_\tau$ is the influence function of the sample $\bar\tau$-quantile of the errors, and $\chi(\varepsilon)$ is the location score.

\emph{Covariance identity.} By (b2), $f$ has limits at $\pm\infty$, which are zero because $f$ is integrable; hence $f(\xi_\tau)=\int_{-\infty}^{\xi_\tau}f'(t)\,dt=\int\mathbf 1\{t\le\xi_\tau\}\chi(t)f(t)\,dt=\E[\mathbf 1\{\varepsilon\le\xi_\tau\}\chi(\varepsilon)]$, and by (b3), $f(\xi_\tau)=\E\{D_\tau\chi(\varepsilon)\}$.

\emph{Inequality.} By the Cauchy--Schwarz inequality, $f(\xi_\tau)^2\le\E(D_\tau^2)\,\E\{\chi(\varepsilon)^2\}=\tau(1-\tau)I_{\rm loc}(\lambda_0)$, that is, $\mathrm{ARE}_\delta\ge1$; the ratio is finite because $f(\xi_\tau)>0$ by (b1).

\emph{Exclusion of equality.} Since $\E D_\tau^2>0$, equality in the Cauchy--Schwarz inequality holds if and only if $\chi(\varepsilon)=cD_\tau$ almost surely for some constant $c$, and then $c=\E\{D_\tau\chi(\varepsilon)\}/\E D_\tau^2=f(\xi_\tau)/\{\tau(1-\tau)\}>0$. Suppose this holds. By (b1), the law of $\varepsilon$ and Lebesgue measure have the same null sets, so $\chi(t)=c(1-\bar\tau)$ for Lebesgue-almost every $t<\xi_\tau$ and $\chi(t)=-c\bar\tau$ for Lebesgue-almost every $t>\xi_\tau$. A set of full Lebesgue measure in an open interval is dense in it, and $\chi$ is continuous, so these equalities hold for every $t<\xi_\tau$ and every $t>\xi_\tau$, respectively. Letting $t\to\xi_\tau$ from the left and from the right gives $\chi(\xi_\tau)=c(1-\bar\tau)=-c\bar\tau$, that is, $c=0$, a contradiction. Hence the inequality is strict and $\mathrm{ARE}_\delta(\tau,\lambda_0)>1$ for every $\tau\in(0,1)$. The argument does not use the differentiability of $f_\varepsilon$ in $\lambda$ or Assumption~\ref{ass:asn}(c).

\emph{Proof of Proposition~\ref{prop:adjprofile}.} Write $\varphi=(\alpha,\lambda)$ and $\ell_{\rm pr}(\varphi)=\sup_\delta\ell(\alpha,\delta,\lambda)$. For parameters $\varphi$ orthogonal to the nuisance parameter $\delta$, the adjusted profile log-likelihood of \citet{CoxReid1987} is $\ell_{\rm pr}(\varphi)-\tfrac12\log\det j_{\delta\delta}(\varphi,\hat\delta_\varphi)$; with the expected information, by Proposition~\ref{prop:class-inf}(a), $j_{\delta\delta}$ is replaced by $I_{\rm loc}(\lambda)\tilde X^\T\tilde X$, which does not depend on $(\alpha,\delta)$ and is nonsingular because $X$ has full column rank and $I_{\rm loc}(\lambda)>0$. Indeed, $I_{\rm loc}(\lambda)=0$ would force $\chi_\lambda=0$ almost everywhere, hence everywhere by continuity, that is, $f_\varepsilon(\cdot;\lambda)$ constant on $\R$, which is impossible for a density. Since $\log\det\{I_{\rm loc}(\lambda)\tilde X^\T\tilde X\}=p\log I_{\rm loc}(\lambda)+\log\det(\tilde X^\T\tilde X)$, the adjusted profile log-likelihood equals $\ell_{\rm pr}(\varphi)-\tfrac p2\log I_{\rm loc}(\lambda)=\sup_\delta\ell_A(\alpha,\delta,\lambda)$ up to the constant $-\tfrac12\log\det(\tilde X^\T\tilde X)$. \qed

\subsection{The UTPN parameterization and conditional quantiles}\label{sec:S-quantiles}

We use the parameterization of Corollary~\ref{cor:loglog}(c) for the UTPN log-log model,
\begin{equation}\label{eq:gamma-param}
Z_i=-\log Y_i\sim\mathrm{TPN}(\sigma_i,\lambda),\qquad \log\sigma_i=x_i^\T\gamma,\qquad \theta=(\gamma^\T,\lambda)^\T\in\R^{p+1}\times\R .
\end{equation}
The parameter space is the whole of $\R^{p+2}$, no reference level is needed, and every conditional quantile is available in closed form:
\begin{equation}\label{eq:zeta}
\zeta_\tau(x)=\log\{-\log Q_\tau(x)\}=-\loglog\{Q_\tau(x)\}=x^\T\gamma+\log c_\lambda(\tau),\qquad Q_\tau(x)=\exp\{-e^{\zeta_\tau(x)}\},
\end{equation}
where $c_\lambda(\tau)=\lambda-\Phi^{-1}\{\tau\Phi(\lambda)\}$ for the TPN distribution. Write $W\sim\mathrm{TPN}(1,\lambda)$, $h=h(\lambda)=\phi(\lambda)/\Phi(\lambda)$, and
\begin{gather*}
\mu_1(\lambda)=\E W=\lambda+h,\qquad \mu_2(\lambda)=\E W^2=1+\lambda\mu_1,\\
v(\lambda)=\operatorname{Var}W=1-h(\lambda+h),\qquad a(\lambda)=1+\mu_2(\lambda).
\end{gather*}

By \eqref{eq:zeta}, every conditional quantile of the response is a smooth function of $\theta$, so a single fit gives estimates and intervals for all quantile levels. Let $z_{0.975}=\Phi^{-1}(0.975)$.

\begin{proposition}[Delta-method intervals]\label{prop:delta}
Under the conditions of Theorem~\ref{thm:global}, let $\hat\theta_n$ be the maximum likelihood estimator, $\tau\in(0,1)$ and $x=(1,\tilde x^\T)^\T$ fixed. Then $\hat\zeta_\tau(x)=x^\T\hat\gamma+\log c_{\hat\lambda}(\tau)$ satisfies $\sqrt n\{\hat\zeta_\tau(x)-\zeta_\tau(x)\}\to N\{0,\mathbf t_\tau(x)^\T\mathcal I_\infty(\theta_0)^{-1}\mathbf t_\tau(x)\}$, where
\[
\mathbf t_\tau(x)=\nabla_\theta\zeta_\tau(x)=\Big(x^\T,\ \frac{\partial\log c_\lambda(\tau)}{\partial\lambda}\Big)^\T,\qquad
\frac{\partial\log c_\lambda(\tau)}{\partial\lambda}=\frac1{c_\lambda(\tau)}\Big[1-\frac{\tau\,\phi(\lambda)}{\phi\{\Phi^{-1}(\tau\Phi(\lambda))\}}\Big].
\]
With $\widehat{\mathrm{se}}=\{\mathbf t_\tau(x)^\T\mathcal I(\hat\theta_n)^{-1}\mathbf t_\tau(x)\}^{1/2}$, $\mathbf t_\tau(x)$ evaluated at $\hat\lambda$, the interval
\[
\big[\exp\{-e^{\hat\zeta_\tau(x)+z_{0.975}\widehat{\mathrm{se}}}\},\ \exp\{-e^{\hat\zeta_\tau(x)-z_{0.975}\widehat{\mathrm{se}}}\}\big]\subset(0,1)
\]
contains $Q_\tau(x)$ with probability tending to $0.95$, for each fixed $x$ and $\tau$; the intervals are pointwise.
\end{proposition}

The empirical coverage of these intervals is reported in Section~\ref{app:deltacov}.

Under model \eqref{eq:gamma-param}, LQR of $\loglog(y)$ estimates the slopes $\tilde\beta$ without distributional assumptions, and Proposition~\ref{prop:class-inf}(b) with $I_{\rm loc}=a$ and $f_\varepsilon(\xi_\tau;\lambda_0)=c_{\lambda_0}(\tau)\phi\{c_{\lambda_0}(\tau)-\lambda_0\}/\Phi(\lambda_0)$ gives the asymptotic relative efficiency $\mathrm{ARE}_\delta(\tau,\lambda_0)$ of the maximum likelihood estimator of the slopes. The intercept of LQR estimates $-\zeta_\tau$ at $\tilde x=0$, and the efficiency for the conditional quantile at the mean covariate is as follows.

\begin{proposition}[Efficiency for the conditional quantile]\label{prop:are}
Under the conditions of Theorem~\ref{thm:global}, assume that $\int x\,dG(x)=0$, and let $x_0=e_1$. The ratio of the asymptotic variance of the estimator of $\zeta_\tau(x_0)$ given by LQR of $\loglog(y)$ at level $\tau$ to that of the maximum likelihood estimator $\hat\zeta_\tau(x_0)$ is
\[
\mathrm{ARE}_Q(\tau,\lambda_0)=\frac{\tau(1-\tau)\,f_\varepsilon(\xi_\tau;\lambda_0)^{-2}}{\tilde{\mathbf t}_\tau^\T J(\lambda_0)^{-1}\tilde{\mathbf t}_\tau},\qquad \tilde{\mathbf t}_\tau=\Big(1,\frac{\partial\log c_\lambda(\tau)}{\partial\lambda}\Big|_{\lambda=\lambda_0}\Big)^\T,
\]
with $J(\lambda_0)=\begin{pmatrix}a(\lambda_0)&\mu_1(\lambda_0)\\ \mu_1(\lambda_0)&v(\lambda_0)\end{pmatrix}$.
\end{proposition}

\begin{figure}[!htbp]
\centering
\includegraphics[width=0.95\textwidth]{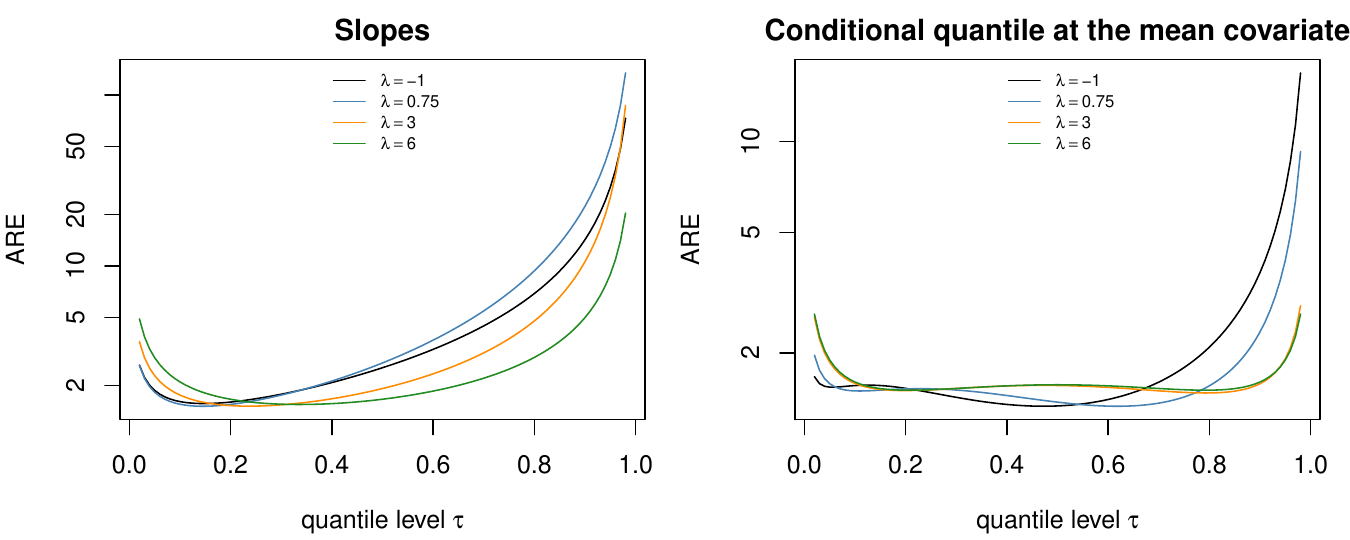}
\caption{UTPN log-log model: asymptotic relative efficiency (ARE) of maximum likelihood with respect to linear quantile regression as a function of the quantile level $\tau$ of $Y$, for $\lambda\in\{-1,0.75,3,6\}$, logarithmic vertical axis. Left: slopes, $\mathrm{ARE}_\delta$; right: conditional quantile at the mean covariate, $\mathrm{ARE}_Q$. The dotted line marks $\mathrm{ARE}=1$.}
\label{fig:are}
\end{figure}

Table~\ref{tab:are} and Figure~\ref{fig:are} show the two efficiencies for the UTPN log-log model. For the slopes and the values of $\lambda$ in Table~\ref{tab:are}, the asymptotic variance of LQR is at least $1.5$ times that of maximum likelihood at all levels shown in the table, and the ratio exceeds $10$ at the tabulated levels $0.90$ and $0.95$ for $\lambda\in\{-1,0.75,3\}$; these levels correspond to the lower tail of $\varepsilon=\log W$, where its density is small. For the conditional quantile at the mean covariate, the ratio lies between $1.3$ and $1.9$ for $0.05\le\tau\le0.75$, and for $\lambda=-1$ it equals $3.7$ and $7.0$ at $\tau=0.90$ and $0.95$. These efficiencies hold under correct specification; their behavior under misspecification is examined in Section~\ref{sec:sim-C}.

\begin{table}[ht]
\centering
\caption{UTPN log-log model: asymptotic relative efficiency of maximum likelihood with respect to linear quantile regression (LQR) at quantile level $\tau$ (ratio of asymptotic variances, LQR over maximum likelihood), centered covariates. Slopes: $\mathrm{ARE}_\delta$ (Proposition~\ref{prop:class-inf}(b)); quantile at the mean covariate: $\mathrm{ARE}_Q$ (Proposition~\ref{prop:are}).}
\label{tab:are}
\begin{tabular}{llccccccc}
\toprule
 & $\lambda$ & $\tau=0.05$ & $0.10$ & $0.25$ & $0.50$ & $0.75$ & $0.90$ & $0.95$\\
\midrule
Slopes & $-1$   & 1.87 & 1.61 & 1.67 & 2.54 & 5.43 & 14.26 & 29.00\\
       & $0.75$ & 1.82 & 1.55 & 1.63 & 2.70 & 6.98 & 22.37 & 49.99\\
       & $3$    & 2.28 & 1.75 & 1.51 & 1.91 & 3.74 & 10.59 & 25.19\\
       & $6$    & 2.90 & 2.09 & 1.58 & 1.66 & 2.49 & 4.99 & 8.95\\
\midrule
Quantile at  & $-1$   & 1.54 & 1.56 & 1.48 & 1.34 & 1.79 & 3.69 & 6.96\\
the mean     & $0.75$ & 1.58 & 1.50 & 1.52 & 1.38 & 1.43 & 2.35 & 4.05\\
covariate    & $3$    & 1.86 & 1.59 & 1.51 & 1.56 & 1.48 & 1.58 & 1.92\\
             & $6$    & 1.90 & 1.60 & 1.51 & 1.57 & 1.51 & 1.60 & 1.90\\
\bottomrule
\end{tabular}
\end{table}

\subsubsection{Proof of Proposition~\ref{prop:delta}}

The map $\theta\mapsto\zeta_\tau(x)=x^\T\gamma+\log c_\lambda(\tau)$ is continuously differentiable with gradient $\mathbf t_\tau(x)$; the derivative of $c_\lambda(\tau)=\lambda-\Phi^{-1}\{\tau\Phi(\lambda)\}$ is $1-\tau\phi(\lambda)/\phi[\Phi^{-1}\{\tau\Phi(\lambda)\}]$, and $\partial\log c_\lambda/\partial\lambda=c_\lambda^{-1}\partial c_\lambda/\partial\lambda$. Theorem~\ref{thm:global} and the delta method give the limit of $\sqrt n\{\hat\zeta_\tau(x)-\zeta_\tau(x)\}$, whose variance $\varsigma^2=\mathbf t_\tau(x)^\T\mathcal I_\infty(\theta_0)^{-1}\mathbf t_\tau(x)$ is positive because the first coordinate of $\mathbf t_\tau(x)$ is one and $\mathcal I_\infty(\theta_0)$ is positive definite. By \eqref{eq:info}, $n^{-1}\mathcal I(\theta)$ is a continuous function of $\lambda$ and of $n^{-1}X^\T X$, so $n^{-1}\mathcal I(\hat\theta_n)\to\mathcal I_\infty(\theta_0)$ in probability, and $\mathbf t_\tau(x)$ at $\hat\lambda$ converges to its value at $\lambda_0$; hence $\sqrt n\,\widehat{\mathrm{se}}\to\varsigma$ in probability and $P\{|\hat\zeta_\tau(x)-\zeta_\tau(x)|\le z_{0.975}\widehat{\mathrm{se}}\}\to0.95$. Since $\zeta\mapsto\exp(-e^\zeta)$ is a strictly decreasing bijection of $\R$ onto $(0,1)$, this event is the event that the stated interval contains $Q_\tau(x)$. \qed

\subsubsection{Proof of Proposition~\ref{prop:are}}

Since $\int x\,dG=0$, $\Sigma_x=\operatorname{diag}(1,\Sigma_{x,c})$. By the proof of Proposition~\ref{prop:class-inf}(b), the intercept of LQR of $\loglog(y)$ at level $\tau$ estimates $-\alpha-\xi_\tau=-\zeta_\tau(x_0)$, with asymptotic variance $\tau(1-\tau)f_\varepsilon(\xi_\tau;\lambda_0)^{-2}(\Sigma_x^{-1})_{11}=\tau(1-\tau)f_\varepsilon(\xi_\tau;\lambda_0)^{-2}$, where $f_\varepsilon(\xi_\tau;\lambda_0)=c_{\lambda_0}(\tau)f_W\{c_{\lambda_0}(\tau);\lambda_0\}$. For maximum likelihood, by Proposition~\ref{prop:delta} the asymptotic variance is $\mathbf t_\tau(x_0)^\T\mathcal I_\infty(\theta_0)^{-1}\mathbf t_\tau(x_0)$, with $\mathbf t_\tau(x_0)=(1,0^\T,\partial\log c_\lambda(\tau)/\partial\lambda)^\T$ evaluated at $\lambda_0$. Since $\Sigma_xe_1=e_1$, $\mathcal I_\infty(\theta_0)$ is block diagonal with block $J(\lambda_0)$ for $(\alpha,\lambda)$, and the variance equals $\tilde{\mathbf t}_\tau^\T J(\lambda_0)^{-1}\tilde{\mathbf t}_\tau$. \qed

\section{The UTPN Likelihood}\label{sec:S-utpn}

\subsection{The exponential family and the homogeneous case}\label{sec:S-homog}

This is a minimal two-parameter exponential family with sufficient statistic $T(z)=(z^2,z)$ and natural parameter $\eta=(\eta_1,\eta_2)$. Its natural parameter space is
\[
\mathcal N=\{\eta:\eta_1<0\}\cup\{\eta:\eta_1=0,\ \eta_2<0\}.
\]
The map $(\sigma,\lambda)\mapsto\eta$ is a bijection from $(0,\infty)\times\R$ onto $\operatorname{int}\mathcal N=\{\eta_1<0\}$, with inverse $\sigma=(-2\eta_1)^{-1/2}$, $\lambda=\eta_2\sigma$. The boundary piece $\{\eta_1=0,\eta_2<0\}$ consists of the exponential distributions with rate $-\eta_2$; for $Y=e^{-Z}$ these are the power-function distributions $\mathrm{Beta}(-\eta_2,1)$. We call this set of distributions the boundary model. It is attained in the limit $\lambda\to-\infty$, $\sigma\to\infty$ with $\lambda/\sigma\to\eta_2$. The family is neither regular, because $\mathcal N$ is not open, nor steep, because $T$ has finite moments at the boundary points \citep[p.~71]{Brown1986}; that the truncated normal family is not steep was shown by \citet{delCastillo1994}. In a steep family the maximum likelihood estimator exists if and only if the observed sufficient statistic lies in the interior of the convex support, and it then lies in the interior of the parameter space \citep[Ch.~5]{Brown1986}; here it can lie on the boundary.

\begin{lemma}[Second-moment ratio]\label{lem:ratio}
Let $r(\lambda)=\E(Z^2)/\{\E(Z)\}^2$ for $Z\sim\mathrm{TPN}(\sigma,\lambda)$, which does not depend on $\sigma$. With $h(\lambda)=\phi(\lambda)/\Phi(\lambda)$,
\[
r(\lambda)=\frac{1+\lambda^2+\lambda h(\lambda)}{\{\lambda+h(\lambda)\}^2}.
\]
The function $r$ is continuous and strictly decreasing on $\R$, and $r(\lambda)$ tends to $2$ as $\lambda\to-\infty$ and to $1$ as $\lambda\to\infty$. Consequently, the set of mean vectors $\nabla\psi(\eta)=(\E Z^2,\E Z)$, $\eta\in\operatorname{int}\mathcal N$, is
\[
\mathcal V=\{(t_2,t_1):\ t_1>0,\ t_1^2<t_2<2t_1^2\}.
\]
\end{lemma}

The set $\mathcal V$ is, with $\E Z^2$ in place of $-\E Z^2$, the domain of means in \citet[Theorem~4.2]{delCastillo1994}, and the bound $r(\lambda)<2$, a coefficient of variation below one, is his Corollary~4.3. The function $r$ is also the left-hand side of the equation for $\lambda$ obtained in \citet{H08} after elimination of $\sigma$ from the likelihood equations, so Lemma~\ref{lem:ratio} gives the range of that equation.

\begin{theorem}[Existence of the maximum likelihood estimator, homogeneous case]\label{thm:exist-iid}
Let $z_1,\dots,z_n>0$, $n\ge2$, not all equal, $m_k=n^{-1}\sum_iz_i^k$ and $R_n=m_2/m_1^2$ (so $R_n>1$). Let $\ell(\sigma,\lambda)$ be the TPN log-likelihood.
\begin{enumerate}[label=(\roman*)]
\item If $R_n<2$, $\ell$ has a unique maximizer $(\hat\sigma,\hat\lambda)\in(0,\infty)\times\R$. It is the unique solution of the likelihood equations, and $\hat\lambda=r^{-1}(R_n)$, $\hat\sigma=m_1/\{\hat\lambda+h(\hat\lambda)\}$.
\item If $R_n\ge2$, $\ell$ has no maximizer on $(0,\infty)\times\R$. Its supremum equals $-n(1+\log m_1)$, the maximized log-likelihood of the boundary model, and every maximizing sequence $(\sigma_k,\lambda_k)$ satisfies $\sigma_k\to\infty$, $\lambda_k\to-\infty$ and $\lambda_k/\sigma_k\to-1/m_1$.
\end{enumerate}
\end{theorem}

Part (i), and the fact that for $R_n\ge2$ the maximum of the likelihood over $\mathcal N$ is attained at the boundary, are due to \citet[Theorem~4.2 and Corollary~4.4]{delCastillo1994}, who states the condition as a sample coefficient of variation below one; this is equivalent to $R_n<2$, since $R_n=1+\mathrm{CV}_n^2$ with the variance computed with divisor $n$. \citet{LevineRichardsSu2025} extend the necessary condition to the multivariate truncated normal family. We give a self-contained proof below, because its steps and the description of maximizing sequences in (ii) are used in the regression case and in Proposition~\ref{prop:bias}.

\begin{corollary}[Probability of nonexistence]\label{cor:prob}
Let $z_1,\dots,z_n$ be independent $\mathrm{TPN}(\sigma,\lambda)$ variables, $n\ge2$. Then $P(\text{the maximum likelihood estimator does not exist})=P(R_n\ge2)$. This probability is zero for $n=2$, positive for every $n\ge3$, and tends to zero as $n\to\infty$, for every $(\sigma,\lambda)$. Moreover, $\sqrt n\{R_n-r(\lambda)\}$ converges in distribution to $N\{0,\nu^2(\lambda)\}$, where $\nu^2(\lambda)=\operatorname{Var}(Z^2/\mu_1^2-2\mu_2Z/\mu_1^3)>0$, $\mu_k=\E Z^k$ and $Z\sim\mathrm{TPN}(1,\lambda)$.
\end{corollary}

Since $r(\lambda)\to2$ as $\lambda\to-\infty$, nonexistence is frequent for negative shape values and small samples. Corollary~\ref{cor:prob} suggests the normal approximation
\[
P(R_n\ge2)\approx1-\Phi\big[\sqrt n\,\{2-r(\lambda)\}/\nu(\lambda)\big],
\]
in which $\nu^2(\lambda)$ is computed from the first four moments of the TPN distribution. Table~\ref{tab:nonexist} compares it with the Monte Carlo probability of nonexistence. The approximation is adequate for $\lambda=-1$ and $n=50$; it overestimates the probability in smaller samples and underestimates it when the probability is small, so that the Monte Carlo values, not the approximation, indicate the probability of nonexistence in small samples. The approximation is descriptive: the central limit theorem gives no relative accuracy for a tail probability that changes with $n$. For exponential samples, which follow the boundary model, \citet[Section~5]{delCastillo1994} gives a normal approximation and simulated values of $P(\mathrm{CV}_n\ge1)$.

\begin{table}[ht]
\centering
\caption{Probability that the maximum likelihood estimator does not exist in the homogeneous UTPN model, $P(R_n\ge2)$: Monte Carlo estimate ($20\,000$ replicates) and normal approximation $1-\Phi[\sqrt n\{2-r(\lambda)\}/\nu(\lambda)]$ based on Corollary~\ref{cor:prob}, rounded to three decimals. For $\lambda=3$ (not shown), no replicate had $R_n\ge2$ for $n\in\{10,20,50,100\}$, and the normal approximation is below $10^{-10}$.}
\label{tab:nonexist}
\begin{tabular}{ccccccc}
\toprule
 & \multicolumn{2}{c}{$\lambda=-1$} & & \multicolumn{2}{c}{$\lambda=0.75$}\\
\cmidrule(lr){2-3}\cmidrule(lr){5-6}
$n$ & Monte Carlo & Normal approx. & & Monte Carlo & Normal approx.\\
\midrule
10 & 0.116 & 0.216 & & 0.010 & 0.002\\
20 & 0.093 & 0.134 & & 0.001 & 0.000\\
50 & 0.042 & 0.040 & & 0.000 & 0.000\\
100 & 0.013 & 0.007 & & 0.000 & 0.000\\
\bottomrule
\end{tabular}
\end{table}

\subsubsection{Proof of Lemma~\ref{lem:ratio}}

Write $Z=\sigma(\lambda+V)$, where $V$ is standard normal truncated to $(-\lambda,\infty)$. Then $\E V=h(\lambda)$ and $\E V^2=1-\lambda h(\lambda)$, which gives $\E Z=\sigma\{\lambda+h(\lambda)\}$, $\E Z^2=\sigma^2\{1+\lambda^2+\lambda h(\lambda)\}$ and the formula for $r$. Continuity follows from that of $h$.

\emph{Injectivity.} Suppose $r(\lambda_1)=r(\lambda_2)$ with $\lambda_1\neq\lambda_2$. Choose $\sigma_1=1$ and $\sigma_2>0$ such that the two distributions $\mathrm{TPN}(\sigma_1,\lambda_1)$ and $\mathrm{TPN}(\sigma_2,\lambda_2)$ have the same mean; since $r$ is scale free, they also have the same second moment. The two corresponding natural parameters in $\operatorname{int}\mathcal N$ are distinct, but $\nabla\psi$ is injective on $\operatorname{int}\mathcal N$. Indeed, $\nabla^2\psi(\eta)=\operatorname{Var}_\eta\{T(Z)\}$ is positive definite there, because $1$, $z$ and $z^2$ are linearly independent functions on $(0,\infty)$ and $Z$ has a density, so $\psi$ is strictly convex on the convex set $\operatorname{int}\mathcal N$; if $\nabla\psi(\eta)=\nabla\psi(\eta')$ with $\eta\neq\eta'$, then $\{\nabla\psi(\eta)-\nabla\psi(\eta')\}^\T(\eta-\eta')=0$, whereas strict convexity makes this quantity positive. This is a contradiction, so $r$ is injective and, being continuous, strictly monotone.

\emph{Limits.} As $\lambda\to\infty$, $h(\lambda)\to0$ and $\lambda h(\lambda)\to0$, so $r(\lambda)\to1$. As $\lambda\to-\infty$, let $s=-\lambda$ and take $\sigma=1$. The density of $U=sZ$ is proportional to $\exp\{-u-u^2/(2s^2)\}$ on $(0,\infty)$, and by monotone convergence $\int_0^\infty u^k e^{-u-u^2/(2s^2)}du\to k!$ for $k=0,1,2$. Hence $\E U\to1$, $\E U^2\to2$ and $r(\lambda)=\E U^2/(\E U)^2\to2$. Since the limits are ordered, $r$ is strictly decreasing with range $(1,2)$.

\emph{Mean vectors.} For $\eta\in\operatorname{int}\mathcal N$, $(\E Z^2,\E Z)=(t_2,t_1)$ with $t_1=\sigma\{\lambda+h(\lambda)\}>0$ and $t_2/t_1^2=r(\lambda)\in(1,2)$. Conversely, given $(t_2,t_1)$ with $t_1>0$ and $t_2/t_1^2\in(1,2)$, take $\lambda=r^{-1}(t_2/t_1^2)$ and $\sigma=t_1/\{\lambda+h(\lambda)\}$. \qed

\subsubsection{Proof of Theorem~\ref{thm:exist-iid}}

In natural parameters the log-likelihood is $\ell(\eta)=n\{\eta_1m_2+\eta_2m_1-\psi(\eta)\}$, $\eta\in\mathcal N$. The set $\mathcal N$ is convex. For $\eta\neq\eta'$ in $\mathcal N$ and $t\in(0,1)$, H\"older's inequality gives $\psi\{t\eta+(1-t)\eta'\}\le t\psi(\eta)+(1-t)\psi(\eta')$, with equality only if $(\eta-\eta')^\T T(z)$ is constant for almost every $z>0$, which is impossible because $1$, $z$ and $z^2$ are linearly independent; hence $\ell$ is strictly concave on $\mathcal N$. Extend $\psi$ by $+\infty$ outside $\mathcal N$; by Fatou's lemma the extension is lower semicontinuous, so $\ell$ is upper semicontinuous on $\R^2$ and equal to $-\infty$ outside $\mathcal N$.

\emph{Bounded upper level sets.} Let $t=(m_2,m_1)$. The convex support of $T(Z)=(Z^2,Z)$ is the closed convex hull of $\{(z^2,z):z\ge0\}$, whose interior is $\{(t_2,t_1):t_1>0,\ t_2>t_1^2\}$; since the $z_i$ are positive and not all equal, $m_2>m_1^2$ and $t$ lies in that interior. Let $e$ be a unit vector. If $e^\T T(z)\le e^\T t$ for all $z>0$, the convex support would lie in the half-plane $\{s:e^\T s\le e^\T t\}$ and $t$ would not be an interior point; hence there is $z_e>0$ with $e^\T T(z_e)>e^\T t$. By continuity of $T$ there are $\xi_e>0$ and a bounded nondegenerate interval $I_e\subset(0,\infty)$ with $e^\T T(z)\ge e^\T t+2\xi_e$ for $z\in I_e$. Since $T$ is bounded on $I_e$, the inequality $e'^\T T(z)\ge e'^\T t+\xi_e$ holds for $z\in I_e$ and all unit vectors $e'$ in an open neighborhood of $e$. By compactness of the unit circle, finitely many such neighborhoods, for $e_1,\dots,e_J$, cover it. Fix $\eta^0\in\operatorname{int}\mathcal N$ and let $\xi=\min_j\xi_{e_j}>0$ and $c=\min_j\int_{I_{e_j}}e^{\eta^{0\T}T(z)}dz>0$. For every unit vector $e$ there is $j$ with $e^\T T(z)\ge e^\T t+\xi$ on $I_{e_j}$, so for $s\ge0$
\[
\psi(\eta^0+se)\ge\log\int_{I_{e_j}}e^{\eta^{0\T}T(z)+se^\T T(z)}dz\ge\log c+s(e^\T t+\xi),
\]
and therefore $\ell(\eta^0+se)\le n\{\eta^{0\T}t-\log c\}-ns\xi$. Hence the upper level sets of $\ell$ are bounded, and $\ell$, being upper semicontinuous, attains its maximum over $\R^2$ at a point $\eta^\ast\in\mathcal N$, unique by strict concavity. The point $\eta^\ast$ may lie on the boundary piece $\{\eta_1=0,\eta_2<0\}$ because the family is not steep.

\emph{Case $R_n<2$.} Then $(m_2,m_1)\in\mathcal V$ by Lemma~\ref{lem:ratio}, so there is $\eta^\circ\in\operatorname{int}\mathcal N$ with $(\E Z^2,\E Z)=(m_2,m_1)$, that is, $\nabla\ell(\eta^\circ)=0$. By concavity, $\ell(\eta)\le\ell(\eta^\circ)+\nabla\ell(\eta^\circ)^\T(\eta-\eta^\circ)=\ell(\eta^\circ)$ for all $\eta\in\mathcal N$, hence $\eta^\ast=\eta^\circ\in\operatorname{int}\mathcal N$, which corresponds to a unique $(\hat\sigma,\hat\lambda)$. The likelihood equations in $(\sigma,\lambda)$ are equivalent to $\nabla\ell(\eta)=0$ because the reparameterization is a diffeomorphism, so their solution is unique; eliminating $\sigma$ gives $r(\hat\lambda)=R_n$.

\emph{Case $R_n\ge2$.} Then $(m_2,m_1)\notin\mathcal V$, so $\nabla\ell$ does not vanish on $\operatorname{int}\mathcal N$, and $\eta^\ast$, which would be an interior stationary point if it were interior, lies on the boundary piece. A maximizer of $\ell(\sigma,\lambda)$ would be a maximizer of the differentiable function $\ell$ on the open set $\operatorname{int}\mathcal N$, hence a stationary point, which does not exist; so $\ell(\sigma,\lambda)$ has no maximizer. On the boundary, $\ell(0,\eta_2)=n\{\eta_2m_1+\log(-\eta_2)\}$ is maximized at $\eta_2=-1/m_1$ with value $-n(1+\log m_1)$. Because $\psi(\eta_1,\eta_2)\to\psi(0,\eta_2)$ as $\eta_1\uparrow0$ for $\eta_2<0$ (monotone convergence), $\sup_{\operatorname{int}\mathcal N}\ell=\ell(\eta^\ast)$. Any maximizing sequence is bounded, by the level-set bound above; each of its limit points maximizes the upper semicontinuous extension of $\ell$, so it lies in $\mathcal N$ (points with $\eta_1=0$, $\eta_2\ge0$ have $\ell=-\infty$) and equals $\eta^\ast=(0,-1/m_1)$ by uniqueness. Translating back, $\sigma_k=(-2\eta_{1k})^{-1/2}\to\infty$, $\lambda_k/\sigma_k=\eta_{2k}\to-1/m_1$ and $\lambda_k\to-\infty$. \qed

\subsubsection{Proof of Corollary~\ref{cor:prob}}

The TPN distribution is continuous, so the $z_i$ are almost surely not all equal, and the first equality follows from Theorem~\ref{thm:exist-iid}. For $n=2$, $R_2=2(z_1^2+z_2^2)/(z_1+z_2)^2<2$ because $z_1z_2>0$. For $n\ge3$, $R_n$ is a continuous function on $(0,\infty)^n$ and $R_n(M,1,\dots,1)=n(M^2+n-1)/(M+n-1)^2\to n>2$ as $M\to\infty$, so $\{R_n>2\}$ is a nonempty open subset of $(0,\infty)^n$; it has positive probability because the joint density is positive on $(0,\infty)^n$. Since $R_n$ is scale invariant, its distribution does not depend on $\sigma$, and we take $\sigma=1$. All moments of $Z$ are finite, so by the strong law of large numbers $(m_2,m_1)\to(\mu_2,\mu_1)$ and $R_n\to r(\lambda)<2$ almost surely (Lemma~\ref{lem:ratio}), whence $P(R_n\ge2)\to0$. By the central limit theorem, $\sqrt n\{(m_2,m_1)-(\mu_2,\mu_1)\}$ converges in distribution to a centered normal distribution with the covariance matrix of $(Z^2,Z)$, and the delta method applied to $(t_2,t_1)\mapsto t_2/t_1^2$, whose gradient at $(\mu_2,\mu_1)$ is $(1/\mu_1^2,-2\mu_2/\mu_1^3)^\T$, gives the limit $N\{0,\nu^2(\lambda)\}$. Finally, $\nu^2(\lambda)>0$, because a nonconstant quadratic function of $Z$ is not almost surely constant when $Z$ has a continuous distribution. \qed

\subsection{Existence in regression}\label{sec:S-reg}

\begin{lemma}\label{lem:Dexp}
As $R\uparrow2$, $D(R)=(2-R)^2/8+O\{(2-R)^3\}$.
\end{lemma}

The constant $1/8$ equals $1/(2\cdot4)$, where $4=\operatorname{Var}(Z^2)-\operatorname{Cov}(Z^2,Z)^2/\operatorname{Var}(Z)$ for a unit exponential variable $Z$. When $\Delta=0$, $R(\hat\delta_E+u)=2+q^\T u+O(\|u\|^2)$, and Lemma~\ref{lem:Dexp} gives
\[
\ell_p(\hat\delta_E+u)-\ell_E(\hat\delta_E)=n\Big\{\tfrac18\{(q^\T u)_-\}^2-\tfrac12u^\T Hu\Big\}+o(\|u\|^2),\qquad x_-=\max(-x,0).
\]
By the Cauchy--Schwarz inequality, $(q^\T u)^2\le(q^\T H^{-1}q)(u^\T Hu)=4\Gamma\,u^\T Hu$, with equality along $u=-sH^{-1}q$; hence the leading term is positive for some $u$ if and only if $\Gamma>1$, that is, if moving the slopes in the direction $-H^{-1}q$ lowers $R$ below two faster than it lowers the exponential log-likelihood.

\subsubsection{Proof of Theorem~\ref{thm:exist-reg}}

\paragraph{Step 1: reduction to the homogeneous case.}
For fixed $\delta$, the transformation $w_i=z_i e^{-\tilde x_i^\T\delta}$ maps model \eqref{eq:reg-scale} to independent $\mathrm{TPN}(\sigma,\lambda)$ observations, with Jacobian $e^{-\tilde x_i^\T\delta}$. Hence
\[
\ell(\delta,\sigma,\lambda)=\ell_{\rm iid}\{\sigma,\lambda;w(\delta)\}-\sum_i\tilde x_i^\T\delta ,
\]
where $\ell_{\rm iid}(\sigma,\lambda;w)$ is the TPN log-likelihood of Theorem~\ref{thm:exist-iid} for data $w$, and, in natural parameters, $\ell(\delta,\eta)=n\{\eta_1m_2(\delta)+\eta_2m_1(\delta)-\psi(\eta)\}-\sum_i\tilde x_i^\T\delta$, which extends to $\eta\in\mathcal N$.

\paragraph{Step 2: scale reduction.}
From \eqref{eq:expfam}, $\psi(c^2\eta_1,c\eta_2)=\psi(\eta)-\log c$ for $c>0$. Substituting $\eta=(\eta_1'/m_1^2,\eta_2'/m_1)$,
\begin{gather*}
\sup_{\eta\in\mathcal N}n\{\eta_1m_2+\eta_2m_1-\psi(\eta)\}=n\{\varkappa(R)-\log m_1\},\\
\varkappa(R)=\sup_{\eta\in\mathcal N}\{\eta_1R+\eta_2-\psi(\eta)\}=D(R)-1 .
\end{gather*}
The function $\varkappa$ is convex, as a supremum of affine functions. It is finite on $(1,\infty)$: for $R>1$ choose $n'>R$ and $M>1$ such that the data $(M,1,\dots,1)$ of size $n'$ have ratio $R$ (possible because this ratio is continuous in $M$, equal to $1$ at $M=1$ and tends to $n'$ as $M\to\infty$), and rescale them so that $m_1=1$; since $\varkappa$ depends on the data only through $(m_1,m_2)$, $n'\varkappa(R)$ is the supremum of their homogeneous log-likelihood, which is finite by Theorem~\ref{thm:exist-iid}. Being convex and finite on an open interval, $\varkappa$ is continuous there. By Theorem~\ref{thm:exist-iid}(ii) with $m_1=1$, $\varkappa(R)=-1$ for $R\ge2$. For $R<2$, the proof of Theorem~\ref{thm:exist-iid} shows that the supremum over $\mathcal N$ is attained at a unique point, which lies in $\operatorname{int}\mathcal N$; hence it strictly exceeds the value $-1$ at the boundary point $(0,-1)$. As in the proof of Theorem~\ref{thm:exist-iid}, the supremum over $\mathcal N$ equals the supremum over $\operatorname{int}\mathcal N$. By Assumption~\ref{ass:design}(b) the $w_i(\delta)$ are not all equal for any $\delta$, since otherwise $(\log z_i)_i=(\tilde x_i^\T\delta+\text{const})_i$ would lie in the column space; hence $R(\delta)>1$ and $\varkappa\{R(\delta)\}$ is defined for every $\delta$. Therefore
\[
\sup_{\sigma,\lambda}\ell(\delta,\sigma,\lambda)=n[\varkappa\{R(\delta)\}-\log m_1(\delta)]-\sum_i\tilde x_i^\T\delta=\ell_E(\delta)+nD\{R(\delta)\}=\ell_p(\delta).
\]

\paragraph{Step 3: properties of $\ell_E$.}
Up to a constant, $\ell_E(\delta)=-n\log\sum_iz_ie^{-\tilde x_i^\T\delta}-\sum_i\tilde x_i^\T\delta$. The log-sum-exp of affine functions is convex, strictly so along any direction $e$ for which $(\tilde x_i^\T e)_i$ is not constant, which holds for every $e\neq0$ by Assumption~\ref{ass:design}(a). Hence $\ell_E$ is strictly concave. Along a ray $\delta=se$, $e\neq0$, with $a_i=\tilde x_i^\T e$, $\ell_E(se)=s\{n\min_ia_i-\sum_ia_i\}+O(1)\to-\infty$ as $s\to\infty$, because $\min_ia_i<n^{-1}\sum_ia_i$. Hence no nonzero direction belongs to the recession cone of the upper level set $\{\delta:\ell_E(\delta)\ge\ell_E(0)\}$. All nonempty upper level sets of the closed proper concave function $\ell_E$ have the same recession cone \citep[Thm.~8.7]{Rockafellar1970}, which is therefore $\{0\}$, and a closed convex set with recession cone $\{0\}$ is bounded \citep[Thm.~8.4]{Rockafellar1970}. Thus the upper level sets of $\ell_E$ are compact, and $\hat\delta_E$ exists and is unique.

\paragraph{Step 4: $R$ is bounded away from one.}
We claim $R_\ast=\inf_\delta R(\delta)>1$. Otherwise there is a sequence $\delta_k$ with $R(\delta_k)\to1$. With $v_i=w_i(\delta_k)/m_1(\delta_k)$, $\sum_i(v_i-1)^2=n\{R(\delta_k)-1\}\to0$, so $\max_i|\log v_i|\to0$, that is, $\log z_i-\tilde x_i^\T\delta_k-\log m_1(\delta_k)\to0$ for all $i$. Thus $(\log z_i)_i$ is a limit of vectors in the column space of the design matrix, a closed subspace, which contradicts Assumption~\ref{ass:design}(b).

\paragraph{Step 5: proof of (i).}
By Step~2, $D$ is convex and continuous on $(1,\infty)$, positive on $(1,2)$ and zero on $[2,\infty)$. It is nonincreasing: if $D(x)<D(y)$ for some $x<y$, convexity would give $D(s)\ge D(y)+(s-y)\{D(y)-D(x)\}/(y-x)\to\infty$ as $s\to\infty$, contradicting $D=0$ on $[2,\infty)$. Hence $D$ is bounded on $[R_\ast,\infty)$ by $\bar D=D(R_\ast)<\infty$, and $\ell_p\le\ell_E+n\bar D$ has compact upper level sets by Step~3. Since $\ell_p$ is continuous, it attains its maximum, which by Step~2 is the supremum of the log-likelihood.

\paragraph{Step 6: proof of (ii).}
By Step~2 the $w_i(\delta)$ are not all equal for any $\delta$. If $\ell_p$ is maximized at $\delta^\ast$ with $R(\delta^\ast)<2$, Theorem~\ref{thm:exist-iid}(i) gives a unique interior maximizer $(\sigma^\ast,\lambda^\ast)$ for the data $w(\delta^\ast)$, and $(\delta^\ast,\sigma^\ast,\lambda^\ast)$ attains $\sup\ell$. Conversely, if a maximizer $(\hat\delta,\hat\sigma,\hat\lambda)\in\R^p\times(0,\infty)\times\R$ exists, then $\hat\delta$ maximizes $\ell_p$ and $(\hat\sigma,\hat\lambda)$ attains the homogeneous supremum for $w(\hat\delta)$, which by Theorem~\ref{thm:exist-iid}(ii) requires $R(\hat\delta)<2$; by Theorem~\ref{thm:exist-iid}(i), $(\hat\sigma,\hat\lambda)$ is then the unique homogeneous maximizer for $w(\hat\delta)$.

\paragraph{Step 7: proof of (iii).}
If $R(\hat\delta_E)<2$, then for every $\delta$ with $R(\delta)\ge2$,
\[
\ell_p(\hat\delta_E)=\ell_E(\hat\delta_E)+nD\{R(\hat\delta_E)\}>\ell_E(\hat\delta_E)\ge\ell_E(\delta)=\ell_p(\delta).
\]
Hence every maximizer of $\ell_p$ satisfies $R<2$, and (ii) applies.

\paragraph{Step 8: proof of (iv).}
If the estimator does not exist, by (i) and (ii) $\ell_p$ has a maximizer and every maximizer $\delta^\ast$ satisfies $R(\delta^\ast)\ge2$, so $D\{R(\delta^\ast)\}=0$ and
\[
\ell_E(\delta^\ast)=\ell_p(\delta^\ast)\ge\ell_p(\hat\delta_E)\ge\ell_E(\hat\delta_E)\ge\ell_E(\delta^\ast).
\]
All inequalities are equalities, so $\delta^\ast$ maximizes $\ell_E$ and $\delta^\ast=\hat\delta_E$ by strict concavity; moreover $R(\hat\delta_E)\ge2$, and the supremum of the log-likelihood is $\ell_p(\hat\delta_E)=\ell_E(\hat\delta_E)$. \qed

\subsubsection{Proof of Theorem~\ref{thm:local}}

\paragraph{Rescaling.}
Replacing $z$ by $z/c$, $c>0$, multiplies every $w_i(\delta)$ by $1/c$ and leaves $R(\delta)$, $\hat\delta_E$, $q$, $H$, $\Delta$ and $\Gamma$ unchanged. By Step~2 of the proof of Theorem~\ref{thm:exist-reg}, $\ell(\delta,\eta;z)=\ell(\delta,c^2\eta_1,c\eta_2;z/c)-n\log c$, and likewise $\ell_E(\delta;z)=\ell_E(\delta;z/c)-n\log c$. The statements of the theorem are therefore invariant under rescaling, with $\rho$ in (i) for the data $z$ equal to $\min(1,c^{-2})$ times the $\rho$ obtained for $z/c$, and we assume $m_1(\hat\delta_E)=1$. The boundary fit is then the point $(\delta,\eta)=(\hat\delta_E,0,-1)$. Below, $Z$ denotes a unit exponential variable, with $\E Z^k=k!$; in particular $\E Z=\operatorname{Var}Z=1$, $\E Z^2=2$, $\operatorname{Cov}(Z^2,Z)=4$ and $\operatorname{Var}(Z^2)=20$.

\paragraph{Step 1: smoothness of $\psi$ at the boundary.}
Let $S=\{(\eta_1,\eta_2):\eta_1\le0,\ \eta_2<-1/2\}$. For integers $j,k\ge0$ the integrand $z^{2j+k}e^{\eta_1z^2+\eta_2z}$ is dominated on $S$ by $z^{2j+k}e^{-z/2}$, which is integrable. By dominated convergence, $\int_0^\infty z^{2j+k}e^{\eta_1z^2+\eta_2z}dz$ is continuous on $S$, and on $S\cap\{\eta_1<0\}$ it equals $\partial^{j+k}e^{\psi}/\partial\eta_1^j\partial\eta_2^k$ (differentiation under the integral sign, justified by the same bound). Hence $\psi=\log e^\psi$ is infinitely differentiable on $S\cap\{\eta_1<0\}$, and all its partial derivatives extend continuously to $S$, with values at $\eta_1=0$ given by cumulants of the exponential distribution. Let $\Xi$ be an infinitely differentiable function on $\R$ with $\Xi(\eta_2)=1$ for $\eta_2\le-3/4$ and $\Xi(\eta_2)=0$ for $\eta_2\ge-5/8$. The function $\Xi(\eta_2)\psi(\eta)$, set to zero where $\Xi(\eta_2)=0$, is infinitely differentiable on $\{\eta_1<0\}$ with all partial derivatives continuous up to $\{\eta_1=0\}$. By the extension theorem of \citet{Seeley1964} there is an infinitely differentiable function $\tilde\psi$ on $\R^2$ equal to $\Xi\psi$ on $\{\eta_1\le0\}$, and hence equal to $\psi$ on $U\cap\{\eta_1\le0\}$, where $U=\R\times(-\infty,-3/4)$ is an open neighborhood of $(0,-1)$. We write $\tilde\psi_{jk}$ for the partial derivatives of $\tilde\psi$ at $(0,-1)$; $\tilde\psi_{10}=\E Z^2=2$, $\tilde\psi_{01}=\E Z=1$, $\tilde\psi_{20}=\operatorname{Var}(Z^2)=20$, $\tilde\psi_{11}=\operatorname{Cov}(Z^2,Z)=4$ and $\tilde\psi_{02}=\operatorname{Var}Z=1$.

\paragraph{Step 2: the profile over $\eta_2$.}
For $\eta_1\le0$ and $\delta\in\R^p$ let
\[
\mathcal P(\eta_1,\delta)=\sup_{\eta_2:\,(\eta_1,\eta_2)\in\mathcal N}\Big[n\{\eta_1m_2(\delta)+\eta_2m_1(\delta)-\psi(\eta_1,\eta_2)\}\Big]-\sum_i\tilde x_i^\T\delta ,
\]
the log-likelihood (Step~1 of the proof of Theorem~\ref{thm:exist-reg}, in natural parameters) profiled over $\eta_2$ for fixed $\eta_1$. Thus $\ell(\delta,\eta)\le\mathcal P(\eta_1,\delta)$ for all $(\delta,\eta)$ with $\eta\in\mathcal N$. At $\eta_1=0$, $\psi(0,\eta_2)=-\log(-\eta_2)$, the supremum is attained only at $\eta_2=-1/m_1(\delta)$, and $\mathcal P(0,\delta)=\ell_E(\delta)$.
The map $F(\eta_1,\eta_2,\delta)=\partial\tilde\psi(\eta_1,\eta_2)/\partial\eta_2-m_1(\delta)$ is infinitely differentiable on $U\times\R^p$, with $F(0,-1,\hat\delta_E)=\tilde\psi_{01}-1=0$ and $\partial F/\partial\eta_2=\tilde\psi_{02}=1$ there. By the implicit function theorem there are an open neighborhood $V$ of $(0,\hat\delta_E)$ and an infinitely differentiable map $\eta_2^\ast:V\to(-\infty,-3/4)$ with $\eta_2^\ast(0,\hat\delta_E)=-1$ and $F\{\eta_1,\eta_2^\ast(\eta_1,\delta),\delta\}=0$ on $V$. For $(\eta_1,\delta)\in V$ with $\eta_1\le0$, the function $\eta_2\mapsto\eta_2m_1(\delta)-\psi(\eta_1,\eta_2)$ is strictly concave on $\{\eta_2:(\eta_1,\eta_2)\in\mathcal N\}$, an interval containing $(-\infty,-3/4)$ on which it coincides with $\eta_2\mapsto\eta_2m_1(\delta)-\tilde\psi(\eta_1,\eta_2)$; its derivative therefore vanishes at $\eta_2^\ast(\eta_1,\delta)$, which is its unique maximizer. Hence $\mathcal P=\tilde{\mathcal P}$ on $V\cap\{\eta_1\le0\}$, where
\[
\tilde{\mathcal P}(\eta_1,\delta)=n\big[\eta_1m_2(\delta)+\eta_2^\ast m_1(\delta)-\tilde\psi\{\eta_1,\eta_2^\ast\}\big]-\sum_i\tilde x_i^\T\delta,\qquad \eta_2^\ast=\eta_2^\ast(\eta_1,\delta),
\]
is infinitely differentiable on $V$.

\paragraph{Step 3: derivatives at the boundary fit.}
Since $F=0$ along $\eta_2^\ast$, the chain rule gives $\partial\tilde{\mathcal P}/\partial\eta_1=n\{m_2(\delta)-\partial_1\tilde\psi(\eta_1,\eta_2^\ast)\}$, and differentiating $F=0$ gives $\partial\eta_2^\ast/\partial\eta_1=-\tilde\psi_{11}/\tilde\psi_{02}$ and $\nabla_\delta\eta_2^\ast=\nabla m_1/\tilde\psi_{02}$ at $(0,\hat\delta_E)$. Since $m_2(\hat\delta_E)=R(\hat\delta_E)=2+\Delta$, at $(0,\hat\delta_E)$
\[
\frac{\partial\tilde{\mathcal P}}{\partial\eta_1}=n\Delta,\qquad
\frac{\partial^2\tilde{\mathcal P}}{\partial\eta_1^2}=-n\Big(\tilde\psi_{20}-\frac{\tilde\psi_{11}^2}{\tilde\psi_{02}}\Big)=-4n,\qquad
\nabla_\delta\frac{\partial\tilde{\mathcal P}}{\partial\eta_1}=n(\nabla m_2-4\nabla m_1),
\]
with $\nabla m_k=\nabla m_k(\hat\delta_E)$. Because $m_1(\hat\delta_E)=1$, $q=\nabla(m_2/m_1^2)=\nabla m_2-2(2+\Delta)\nabla m_1$, so the mixed derivative equals $n(q+2\Delta\nabla m_1)$. Since $\tilde{\mathcal P}(0,\delta)=\ell_E(\delta)$ for $\delta$ near $\hat\delta_E$, the derivatives with respect to $\delta$ at $\eta_1=0$ are those of $\ell_E$: $\nabla_\delta\tilde{\mathcal P}(0,\hat\delta_E)=0$ and $\nabla^2_\delta\tilde{\mathcal P}(0,\hat\delta_E)=-nH$. By Taylor's theorem there are a closed ball $B\subset V$ centered at $(0,\hat\delta_E)$ and a constant $C$ such that, with $u=\delta-\hat\delta_E$, for $(\eta_1,\hat\delta_E+u)\in B$,
\begin{equation}\label{eq:P-expansion}
\Big|\tilde{\mathcal P}(\eta_1,\hat\delta_E+u)-\ell_E(\hat\delta_E)-n\Big\{\Delta\eta_1+2\Delta\eta_1\nabla m_1^\T u+A(\eta_1,u)\Big\}\Big|\le C(|\eta_1|^3+\|u\|^3),
\end{equation}
where
\[
A(\eta_1,u)=-2\eta_1^2+\eta_1q^\T u-\tfrac12u^\T Hu=-\tfrac12(u-\eta_1H^{-1}q)^\T H(u-\eta_1H^{-1}q)+2(\Gamma-1)\eta_1^2 .
\]

\paragraph{Step 4: proof of (i).}
Let $N_\rho=\{(\eta_1,u):-\rho\le\eta_1\le0,\ \|u\|\le\rho\}$, with $\rho>0$ small enough that $(\eta_1,\hat\delta_E+u)\in B$ for $(\eta_1,u)\in N_\rho$; on $N_\rho$, $\mathcal P(\eta_1,\hat\delta_E+u)=\tilde{\mathcal P}(\eta_1,\hat\delta_E+u)$.

\emph{Case $\Delta>0$.} Since $\partial\tilde{\mathcal P}/\partial\eta_1$ is continuous and equals $n\Delta$ at $(0,\hat\delta_E)$, we may take $\rho$ small enough that $\partial\tilde{\mathcal P}/\partial\eta_1\ge n\Delta/2$ on $N_\rho$. For $(\eta_1,u)\in N_\rho$,
\[
\mathcal P(\eta_1,\hat\delta_E+u)=\ell_E(\hat\delta_E+u)-\int_{\eta_1}^0\frac{\partial\tilde{\mathcal P}}{\partial\eta_1}(s,\hat\delta_E+u)\,ds
\le\ell_E(\hat\delta_E+u)+\tfrac12n\Delta\eta_1\le\ell_E(\hat\delta_E)+\tfrac12n\Delta\eta_1 .
\]
The right-hand side is strictly below $\ell_E(\hat\delta_E)$ if $\eta_1<0$, and the middle term is strictly below it if $\eta_1=0$ and $u\ne0$, because $\hat\delta_E$ is the unique maximizer of $\ell_E$.

\emph{Case $\Delta=0$, $\Gamma<1$.} Then the linear term and the term $2\Delta\eta_1\nabla m_1^\T u$ in \eqref{eq:P-expansion} vanish. By the decomposition of $A$, both terms of which are nonpositive and vanish simultaneously only at $(0,0)$, $A$ is a negative definite quadratic form, so $A(\eta_1,u)\le-a(\eta_1^2+\|u\|^2)$ for some $a>0$. Since $|\eta_1|^3+\|u\|^3\le\rho(\eta_1^2+\|u\|^2)$ on $N_\rho$, taking $\rho\le na/(2C)$ gives $\mathcal P(\eta_1,\hat\delta_E+u)-\ell_E(\hat\delta_E)\le-\tfrac12na(\eta_1^2+\|u\|^2)$ on $N_\rho$.

In both cases $\mathcal P(\eta_1,\hat\delta_E+u)<\ell_E(\hat\delta_E)$ for $(\eta_1,u)\in N_\rho\setminus\{(0,0)\}$. Let $(\delta,\eta)$ satisfy $\eta\in\mathcal N$, $-\rho<\eta_1\le0$, $\|\delta-\hat\delta_E\|<\rho$ and $(\delta,\eta)\ne(\hat\delta_E,0,-1)$. If $(\eta_1,\delta)\ne(0,\hat\delta_E)$, then $\ell(\delta,\eta)\le\mathcal P(\eta_1,\delta)<\ell_E(\hat\delta_E)$. Otherwise $\eta=(0,\eta_2)$ with $\eta_2\ne-1$, and $\ell(\hat\delta_E,0,\eta_2)<\mathcal P(0,\hat\delta_E)=\ell_E(\hat\delta_E)$ because $-1$ is the unique maximizer in the definition of $\mathcal P(0,\hat\delta_E)$. In the original parameters, $-\rho<\eta_1<0$ is equivalent to $\sigma>(2\rho)^{-1/2}$, with $\lambda=\eta_2\sigma$ arbitrary.

\paragraph{Step 5: proof of (ii).}
Let $\Delta=0$ and $\Gamma>1$. For $s>0$ let $\delta_s=\hat\delta_E-sH^{-1}q$. Then $A(-s,-sH^{-1}q)=2(\Gamma-1)s^2$ and, by \eqref{eq:P-expansion}, $\tilde{\mathcal P}(-s,\delta_s)-\ell_E(\hat\delta_E)\ge2n(\Gamma-1)s^2-Cs^3(1+\|H^{-1}q\|^3)>0$ for small $s>0$. Let $\vartheta_s=(\delta_s,-s,\eta_2^\ast(-s,\delta_s))$, a point with $\eta_1<0$, that is, with finite $\sigma$ and $\lambda$. By Step~2, $\ell(\vartheta_s)=\mathcal P(-s,\delta_s)>\ell_E(\hat\delta_E)$. If the maximum likelihood estimator did not exist, Theorem~\ref{thm:exist-reg}(iv) would give $\sup\ell=\ell_E(\hat\delta_E)$, a contradiction. Since $\vartheta_s\to(\hat\delta_E,0,-1)$ as $s\downarrow0$ by continuity of $\eta_2^\ast$, the boundary fit is not a local maximizer.

\emph{Nearby response vectors.} Fix such an $s$ and keep the design fixed; write $\ell(\vartheta;z')$, $\ell_E(\delta;z')$ for the log-likelihoods computed from a response vector $z'\in(0,\infty)^n$, and $M(z')=\sup_\delta\ell_E(\delta;z')$. The map $z'\mapsto\ell(\vartheta_s;z')$ is continuous. The map $(\delta,z')\mapsto\nabla_\delta\ell_E(\delta;z')$ is infinitely differentiable, vanishes at $(\hat\delta_E,z)$, and has nonsingular derivative $-nH$ with respect to $\delta$ there; by the implicit function theorem it has a zero $\hat\delta_E(z')$ depending continuously on $z'$ near $z$, which is the maximizer of $\ell_E(\cdot;z')$ by strict concavity (Assumption~\ref{ass:design}(a) does not involve the responses). Hence $M(z')=\ell_E\{\hat\delta_E(z');z'\}$ is continuous near $z$. Assumption~\ref{ass:design}(b) defines an open set of response vectors. Since $\ell(\vartheta_s;z)>M(z)$, there is a neighborhood of $z$ in which Assumption~\ref{ass:design} holds and $\ell(\vartheta_s;z')>M(z')$, so that the maximum likelihood estimator exists by Theorem~\ref{thm:exist-reg}(iv).

\emph{Response vectors with $\Delta>0$.} Let $X$ be the $n\times(p+1)$ design matrix with rows $(1,\tilde x_i^\T)$ and $w=w(\hat\delta_E)$, with $m_1(\hat\delta_E)=1$. Since $\nabla\ell_E(\delta)=\sum_i\tilde x_i\{w_i(\delta)/m_1(\delta)-1\}$ and $\sum_i\{w_i(\delta)/m_1(\delta)-1\}=0$, the stationarity condition for $\ell_E$ is $X^\T\{w(\delta)/m_1(\delta)-\mathbf 1\}=0$; in particular $X^\T(w-\mathbf 1)=0$. Let $y$ be the orthogonal projection of $w$ onto the orthogonal complement of the column space of $X$. If $y=0$, then $w$ and, since $\mathbf 1$ is a column of $X$, also $w-\mathbf 1$ lie in that column space; together with $X^\T(w-\mathbf 1)=0$ this gives $w=\mathbf 1$ and $R(\hat\delta_E)=1$, a contradiction. Hence $y\ne0$. For $t>0$ let $z_i(t)=z_i(1+ty_i/w_i)$, which is positive for small $t$. Then $w_i(\hat\delta_E;z(t))=w_i+ty_i$; since $X^\T y=0$, $m_1(\hat\delta_E;z(t))=1+tn^{-1}\mathbf 1^\T y=1$ and $X^\T\{w(\hat\delta_E;z(t))-\mathbf 1\}=X^\T(w-\mathbf 1)+tX^\T y=0$, so $\hat\delta_E$ is still the maximizer of $\ell_E(\cdot;z(t))$. Its ratio is
\[
R(\hat\delta_E;z(t))=\frac1n\sum_i(w_i+ty_i)^2=2+\frac{2t\,w^\T y+t^2\|y\|^2}{n}=2+\frac{t(2+t)\|y\|^2}{n}>2,
\]
using $w^\T y=\|y\|^2$. Since $z(t)\to z$ as $t\downarrow0$, the neighborhood above contains response vectors with $\Delta>0$. \qed

\subsubsection{Proof of Lemma~\ref{lem:Dexp}}

For $\eta_1\le0$ let $K(\eta_1)=\sup\{\eta_2-\psi(\eta_1,\eta_2):(\eta_1,\eta_2)\in\mathcal N\}$, so that $D(R)=1+\sup_{\eta_1\le0}f_R(\eta_1)$ with $f_R(\eta_1)=\eta_1R+K(\eta_1)$. The function $(\eta_1,\eta_2)\mapsto\eta_2-\psi(\eta)$ is concave on the convex set $\mathcal N$, so its partial supremum $K$ is concave, and so is $f_R$; $f_R<\infty$ because $D(R)$ is finite for $R>1$. The function $K$ is the profile of Step~2 of the proof of Theorem~\ref{thm:local} with $m_1\equiv1$ and without the terms in $m_2$ and $\delta$. The argument given there, with $F(\eta_1,\eta_2)=\partial\tilde\psi/\partial\eta_2-1$, shows that $K$ coincides on $[-\rho_0,0]$, for some $\rho_0>0$, with the infinitely differentiable function $\tilde K(\eta_1)=\eta_2^\ast(\eta_1)-\tilde\psi\{\eta_1,\eta_2^\ast(\eta_1)\}$, where $\eta_2^\ast(0)=-1$. As in Step~3 there, $\tilde K(0)=-1-\psi(0,-1)=-1$, $\tilde K'(0)=-\tilde\psi_{10}=-2$ and $\tilde K''(0)=-(\tilde\psi_{20}-\tilde\psi_{11}^2/\tilde\psi_{02})=-4$. By Taylor's theorem there is $C$ such that, with $t=-\eta_1$ and $s=2-R$,
\[
f_R(-t)=-1+ts-2t^2+\varrho(t),\qquad|\varrho(t)|\le Ct^3,\qquad 0\le t\le\rho_0 ;
\]
decreasing $\rho_0$ if necessary, we may assume $C\rho_0\le1$. Let $0<s<\rho_0$. Then $f_R(-\rho_0)\le-1+\rho_0s-\rho_0^2<-1=f_R(0)$. For $\eta_1<-\rho_0$, the point $-\rho_0$ lies between $\eta_1$ and $0$, so concavity gives $f_R(-\rho_0)\ge\min\{f_R(\eta_1),f_R(0)\}$, and therefore $f_R(\eta_1)\le f_R(-\rho_0)<f_R(0)$. Hence
\[
D(R)=\sup_{0\le t\le\rho_0}\{ts-2t^2+\varrho(t)\}.
\]
For $s<t\le\rho_0$ the expression in braces is at most $ts-t^2<0$, while it is $0$ at $t=0$; for $0\le t\le s$ it is at most $ts-2t^2+Cs^3\le s^2/8+Cs^3$. At $t=s/4$ it is at least $s^2/8-Cs^3/64$. Hence $|D(R)-s^2/8|\le Cs^3$ for $0<s<\rho_0$, which is the claim. \qed

\subsection{A sample with $R(\hat\delta_E)\ge2$ for which the estimator exists}\label{sec:S-counter}

\begin{example}[Existence with $R(\hat\delta_E)\ge2$]\label{ex:counter}
Draw $n=400$ values $z_i$ from a unit exponential distribution (in R, \texttt{set.seed(3); z <- rexp(400)}), replace the largest, $4.255$, by the unique positive value that makes $R_n=2$, which is $9.233$, and use one covariate, the standardized residual of the least squares regression of $z_i^2$ on $(1,z_i)$. Since the covariate is a function of the responses, the data are not a draw from model \eqref{eq:reg-scale}. Assumption~\ref{ass:design} holds, and the covariate is orthogonal to $1$ and to $z$, so $\hat\delta_E=0$ and $\Delta=0$, while its correlation with $z^2$, $0.56$, gives $\Gamma=1.31$. By Theorem~\ref{thm:local}(ii), the maximum likelihood estimator exists, and, with the covariate held fixed, it exists for every response vector near $z$, including some with $\Delta>0$. For a second numerical example, with $\Delta>0$, replace instead the largest value by $9.258$, which makes $R_n=2.001$, and recompute the covariate from the modified responses, so that the design changes; then $\Delta=0.001$ and $\Gamma=1.32$. The UTPN log-likelihood has an interior local maximizer, at $\hat\lambda=-6.95$, whose log-likelihood exceeds $\ell_E(\hat\delta_E)$ by $0.0039$, so the maximum likelihood estimator exists by Theorem~\ref{thm:exist-reg}(iv), although the boundary fit is also a strict local maximizer (Theorem~\ref{thm:local}(i)): the profile log-likelihood in $\lambda$ exceeds $\ell_E(\hat\delta_E)$ only for $\lambda$ between about $-16.30$ and $-5.54$. The maximum is very flat; its location is explained by the expansion in the proof of Theorem~\ref{thm:local} (Section~\ref{app:counter-detail}).
\end{example}

The covariate in Example~\ref{ex:counter} is constructed to be correlated with $z^2$ but not with $z$. When the data follow model \eqref{eq:reg-scale} with fixed bounded covariates, $\Gamma=O_p(n^{-1})$ (Lemma~\ref{lem:Gamma}), so that the case $\Gamma>1$ of Theorem~\ref{thm:local}(ii) has probability tending to zero; moreover, part (ii) concerns response vectors with $R(\hat\delta_E)$ equal or close to two. The distribution of $\Gamma$ in the simulation designs is reported in Section~\ref{app:sim-existence}. A boundary fit that is a strict local maximizer need not be the global maximizer (Example~\ref{ex:counter}), and Theorems~\ref{thm:exist-reg} and \ref{thm:local} give no condition under which it is. The following procedure separates what the theorems guarantee from what is checked numerically.

\subsection{Checking existence in practice}\label{sec:S-check}

\begin{remark}[Checking existence]\label{rem:check}
Let $\ell^*(\lambda)=\sup_\gamma\ell(\gamma,\lambda)$ be the profile log-likelihood of $\lambda$ in the parameterization $\log\sigma_i=x_i^\T\gamma$ of \eqref{eq:reg-scale}, $\gamma=(\alpha,\delta^\T)^\T$, $\alpha=\log\sigma$.
(a) Compute $\hat\delta_E$ by maximizing the concave function $\ell_E$. If $R(\hat\delta_E)<2$, the maximum likelihood estimator exists (Theorem~\ref{thm:exist-reg}(iii)).
(b) Otherwise, report $\Delta$ and $\Gamma$, and evaluate $\ell^*$ on a grid of values of $\lambda$ that is fine over moderately negative values and extends to very negative ones. For $\lambda\le0$ each evaluation is a strictly concave maximization with a unique solution (Lemma~\ref{lem:profile}(i)); for $\lambda>0$ several starting values are needed.
(c) If $\ell(\gamma,\lambda)>\ell_E(\hat\delta_E)$ at some computed point, the maximum likelihood estimator exists, because by Theorem~\ref{thm:exist-reg}(iv) nonexistence implies that the supremum of the log-likelihood is $\ell_E(\hat\delta_E)$; the likelihood is then maximized from that point.
(d) If $\ell^*(\lambda)<\ell_E(\hat\delta_E)$ at every grid point, nonexistence is indicated but not proved. Under nonexistence $\ell^*(\lambda)\to\ell_E(\hat\delta_E)$ as $\lambda\to-\infty$ (Lemma~\ref{lem:profile}(ii)), so near ties at very negative $\lambda$ are expected and are compared with a tolerance; a near tie at a moderate value of $\lambda$ is not decided by the check, since Theorem~\ref{thm:exist-reg}(ii) allows an interior maximizer with the same log-likelihood as the boundary fit.
The conclusions of (a) and (c) are guaranteed by Theorem~\ref{thm:exist-reg}, up to the accuracy of the computed log-likelihoods; that of (d) is numerical, because a grid can miss an interval of $\lambda$ in which $\ell^*$ exceeds $\ell_E(\hat\delta_E)$, as $(-16.30,-5.54)$ in Example~\ref{ex:counter}. When $\Gamma>1$ and $\Delta$ is small, the likelihood should also be maximized from several starting values with moderately negative $\lambda$.
\end{remark}

\begin{remark}[Remedies and connection with boundary testing]
When the maximum likelihood estimator does not exist, the supremum of the log-likelihood equals the log-likelihood of the boundary fit (Theorem~\ref{thm:exist-reg}(iv)), and the boundary fit can be reported as such; finite estimates require additional structure, such as a weakly informative prior or a penalty on $\lambda$. The statistic $2\{\max_\delta\ell_p(\delta)-\ell_E(\hat\delta_E)\}$ is the likelihood ratio statistic for the hypothesis $\eta_1=0$ that the data follow the boundary model. In the homogeneous case it equals $2nD(R_n)$, and the corresponding test of exponentiality against truncated normal alternatives, based on the sample coefficient of variation, is uniformly most powerful unbiased \citep{delCastilloPuig1999}. In the regression case, where $\eta_1=0$ lies on the edge of $\mathcal N$, its null distribution requires the asymptotic theory for parameters on the boundary of the parameter space \citep{SelfLiang1987} and is not studied here.
\end{remark}

\subsubsection{A lemma for Remark~\ref{rem:check}}

\begin{lemma}\label{lem:profile}
Let Assumption~\ref{ass:design}(a) hold, and let $\ell(\gamma,\lambda)$ and $\ell^*(\lambda)$ be as in Remark~\ref{rem:check}.
(i) For $\lambda\le0$, $\gamma\mapsto\ell(\gamma,\lambda)$ is strictly concave and has a unique maximizer.
(ii) $\liminf_{\lambda\to-\infty}\ell^*(\lambda)\ge\ell_E(\hat\delta_E)$; if the maximum likelihood estimator does not exist, $\ell^*(\lambda)\to\ell_E(\hat\delta_E)$ as $\lambda\to-\infty$.
\end{lemma}

\begin{proof}
(i) With $v_i=z_ie^{-x_i^\T\gamma}$, the log-likelihood is $\sum_i\{-\tfrac12(v_i-\lambda)^2-x_i^\T\gamma\}$ up to terms in $\lambda$ only, and its Hessian in $\gamma$ is $-\sum_ix_ix_i^\T v_i(2v_i-\lambda)$, which for $\lambda\le0$ is negative definite under Assumption~\ref{ass:design}(a). Let $e\neq0$. If $x_i^\T e<0$ for some $i$, then $v_i\to\infty$ along $\gamma+se$ as $s\to\infty$ and the term $-\tfrac12(v_i-\lambda)^2$ dominates; otherwise $x_i^\T e\ge0$ for all $i$, with strict inequality for some $i$ by Assumption~\ref{ass:design}(a), the $v_i$ remain bounded and $-\sum_ix_i^\T(\gamma+se)\to-\infty$. A strictly concave function that tends to $-\infty$ along every ray has compact upper level sets and a unique maximizer.

(ii) For $z,\omega>0$ and $\lambda<0$, the log-density of $\mathrm{TPN}(|\lambda|\omega,\lambda)$ at $z$ equals $-z/\omega-\log\omega-z^2/(2\lambda^2\omega^2)-\{\lambda^2/2+\log|\lambda|+\log\Phi(\lambda)+\tfrac12\log(2\pi)\}$, and the term in braces tends to zero as $\lambda\to-\infty$ because $\Phi(\lambda)=\phi(\lambda)|\lambda|^{-1}\{1+o(1)\}$. The log-density therefore converges to $-z/\omega-\log\omega$, that of the exponential law with mean $\omega$. Evaluating $\ell$ at $\sigma_i=|\lambda|m_1(\hat\delta_E)\exp(\tilde x_i^\T\hat\delta_E)$ gives $\liminf_{\lambda\to-\infty}\ell^*(\lambda)\ge\ell_E(\hat\delta_E)$. If the estimator does not exist, $\ell^*(\lambda)\le\ell_E(\hat\delta_E)$ for every $\lambda$ by Theorem~\ref{thm:exist-reg}(iv), and the second claim follows.
\end{proof}

\subsubsection{The order of $\Gamma$}

\begin{lemma}\label{lem:Gamma}
Let $z_1,\dots,z_n$ follow model \eqref{eq:reg-scale} with true value $(\delta_0,\sigma_0,\lambda_0)$, with nonrandom covariates satisfying Assumption~\ref{ass:asn}(a). Then, with $q$, $H$ and $\Gamma$ as defined before Theorem~\ref{thm:local}, $\hat\delta_E-\delta_0=O_p(n^{-1/2})$, $n^{1/2}q=O_p(1)$ and $H\to\Sigma_{x,c}$ in probability, so that $n\Gamma=O_p(1)$; in particular, $P(\Gamma>1)\to0$.
\end{lemma}

\begin{proof}
Write $z_i=\sigma_0e^{\tilde x_i^\T\delta_0}W_i$ with $W_i$ independent $\mathrm{TPN}(1,\lambda_0)$, which have finite moments of every order. For $\delta\in\R^p$ and $k=1,2$ let $\pi^{(k)}_i(\delta)=w_i(\delta)^k/\sum_jw_j(\delta)^k$ and $\bar x^{(k)}(\delta)=\sum_i\pi^{(k)}_i(\delta)\tilde x_i$, and let $\bar x_n=n^{-1}\sum_i\tilde x_i$. Then $\nabla\ell_E(\delta)=n\{\bar x^{(1)}(\delta)-\bar x_n\}$, $-n^{-1}\nabla^2\ell_E(\delta)=H(\delta)=\sum_i\pi^{(1)}_i(\delta)\{\tilde x_i-\bar x^{(1)}(\delta)\}\{\tilde x_i-\bar x^{(1)}(\delta)\}^\T$, $\nabla R(\delta)=2R(\delta)\{\bar x^{(1)}(\delta)-\bar x^{(2)}(\delta)\}$, $q=\nabla R(\hat\delta_E)$ and $H=H(\hat\delta_E)$.

At $\delta_0$, $w_i(\delta_0)=\sigma_0W_i$, so $\bar x^{(k)}(\delta_0)-\bar x_n=\sum_i(W_i^k-\mu_k)(\tilde x_i-\bar x_n)/\sum_iW_i^k$, with $\mu_k=\E W^k$. The numerator is a sum of independent centered terms with variance at most $C_x^2\operatorname{Var}(W^k)$, hence $O_p(n^{1/2})$, and the denominator divided by $n$ tends to $\mu_k>0$ in probability; thus $\bar x^{(k)}(\delta_0)-\bar x_n=O_p(n^{-1/2})$. Similarly, by Chebyshev's inequality, $H(\delta_0)-\Sigma_{x,c}\to0$ in probability, because $n^{-1}\sum_iW_i\tilde x_i\tilde x_i^\T-\mu_1n^{-1}\sum_i\tilde x_i\tilde x_i^\T\to0$ and $n^{-1}\sum_i(W_i-\mu_1)\tilde x_i\to0$.

For $\|\delta-\delta_0\|\le1$, $w_i(\delta)/w_i(\delta_0)\in[e^{-C_x},e^{C_x}]$, so the weights $\pi^{(k)}_i(\delta)$ are within constant factors of $\pi^{(k)}_i(\delta_0)$, and the derivatives of $\bar x^{(k)}$, $H$ and $R$ with respect to $\delta$, which are weighted moments of the bounded $\tilde x_i$ (times $R$ for $\nabla R$), are bounded on that ball by constants times $1+R(\delta_0)=O_p(1)$. In particular, with $c_0=e^{-2C_x}$, $\pi^{(1)}_i(\delta)\ge c_0\pi^{(1)}_i(\delta_0)$ for all $i$, so that $H(\delta)\succeq c_0\sum_i\pi^{(1)}_i(\delta_0)\{\tilde x_i-\bar x^{(1)}(\delta)\}\{\tilde x_i-\bar x^{(1)}(\delta)\}^\T\succeq c_0H(\delta_0)$ there, because a weighted second moment about any point dominates the weighted covariance, and $H(\delta_0)$ is positive definite with probability tending to one. Since $\ell_E$ is concave, the usual argument for concave criteria gives $\hat\delta_E-\delta_0=O_p(n^{-1/2})$: on the sphere $\|\delta-\delta_0\|=Mn^{-1/2}$, $\ell_E(\delta)-\ell_E(\delta_0)\le Mn^{1/2}\|\bar x^{(1)}(\delta_0)-\bar x_n\|-\tfrac12c_0M^2\lambda_{\min}\{H(\delta_0)\}$, which is negative with probability at least $1-\epsilon$ for $M$ large, so that the maximizer lies inside the sphere. Finally, $\nabla\ell_E(\hat\delta_E)=0$ gives $\bar x^{(1)}(\hat\delta_E)=\bar x_n$, so that
\[
q=2R(\hat\delta_E)\{\bar x_n-\bar x^{(2)}(\hat\delta_E)\}=2R(\hat\delta_E)\big[\{\bar x_n-\bar x^{(2)}(\delta_0)\}+O_p(\|\hat\delta_E-\delta_0\|)\big]=O_p(n^{-1/2}),
\]
and $H=H(\delta_0)+O_p(n^{-1/2})\to\Sigma_{x,c}$, which is positive definite. Hence $\Gamma=\tfrac14q^\T H^{-1}q=O_p(n^{-1})$.
\end{proof}

\subsection{Information}\label{sec:S-info}

\begin{proposition}[Expected information in closed form]\label{prop:info}
In model \eqref{eq:gamma-param}, with $w_i=z_ie^{-x_i^\T\gamma}$, the score is
\[
U_\gamma=\sum_{i=1}^n x_i\{(w_i-\lambda)w_i-1\},\qquad U_\lambda=\sum_{i=1}^n\{w_i-\lambda-h(\lambda)\},
\]
and the expected Fisher information is
\begin{equation}\label{eq:info}
\mathcal I(\theta)=\begin{pmatrix} a(\lambda)\,X^\T X & \mu_1(\lambda)\,X^\T\mathbf 1\\[2pt] \mu_1(\lambda)\,\mathbf 1^\T X & n\,v(\lambda)\end{pmatrix}.
\end{equation}
If $X$ has full column rank, $\mathcal I(\theta)$ is positive definite for every $\theta$, and $\det\mathcal I(\theta)=n\,a(\lambda)^{p}\{a(\lambda)v(\lambda)-\mu_1(\lambda)^2\}\det(X^\T X)$.
\end{proposition}

Only the first two moments of the TPN distribution enter \eqref{eq:info}, because the log-likelihood is a quadratic function of $w_i$; in particular, the information matrix of the UTPN quantile regression model is available in closed form. Comparing with Proposition~\ref{prop:class-inf}(a), $I_{\rm loc}=a$, $I_{\gamma\lambda}=\mu_1$ and $I_{\lambda\lambda}=v$. Proposition~\ref{prop:class-inf}(a) therefore applies with $I_{\rm loc}=a$ and $J(\lambda)=\begin{pmatrix}a&\mu_1\\ \mu_1&v\end{pmatrix}$.

\begin{remark}[Information near the boundary]\label{rem:singular}
The determinant $a(\lambda)v(\lambda)-\mu_1(\lambda)^2$ of $J(\lambda)$ tends to $2$ as $\lambda\to\infty$ and
\[
a(\lambda)v(\lambda)-\mu_1(\lambda)^2=4|\lambda|^{-6}-96|\lambda|^{-8}+O(|\lambda|^{-10}),\qquad\lambda\to-\infty
\]
(Section~\ref{app:expansions}), while $a(\lambda)\to1$. Since $av$ and $\mu_1^2$ are of order $\lambda^{-2}$, the direct evaluation of $av-\mu_1^2$ in floating-point arithmetic loses all accuracy as $\lambda\to-\infty$ (in double precision its relative error exceeds one at $\lambda=-60$); the computations of this paper use the cancellation-free expressions of Section~\ref{app:stable}. The information about $\lambda$ adjusted for $\gamma$, $n\{a(\lambda)v(\lambda)-\mu_1(\lambda)^2\}/a(\lambda)$ (proof of Proposition~\ref{prop:info}), therefore vanishes as the law approaches the boundary model of Section~\ref{sec:utpn}. For $n=200$, the asymptotic standard deviation of $\hat\lambda$, $[a/\{n(av-\mu_1^2)\}]^{1/2}$, is $0.64$ for $\lambda=-1$, against $0.22$ for $\lambda=0.75$ and $0.17$ for $\lambda=3$. Monte Carlo checks of these values and of Table~\ref{tab:are} are given in Section~\ref{app:asy-checks}.
\end{remark}

\subsubsection{Proof of Proposition~\ref{prop:info}}

With $\varsigma_i=\log\sigma_i=x_i^\T\gamma$ and $w_i=z_ie^{-\varsigma_i}$, the log-likelihood of \eqref{eq:gamma-param} is $\ell(\theta)=\sum_i\{-\varsigma_i-\log\Phi(\lambda)-\tfrac12(w_i-\lambda)^2\}+\text{const}$. Since $\partial w_i/\partial\varsigma_i=-w_i$,
\[
\frac{\partial\ell}{\partial\varsigma_i}=-1+(w_i-\lambda)w_i,\qquad
\frac{\partial^2\ell}{\partial\varsigma_i^2}=-(2w_i^2-\lambda w_i),\qquad
\frac{\partial^2\ell}{\partial\varsigma_i\partial\lambda}=-w_i,
\]
\[
\frac{\partial\ell}{\partial\lambda}=\sum_i\{w_i-\lambda-h(\lambda)\},\qquad \frac{\partial^2\ell}{\partial\lambda^2}=-n\{1+h'(\lambda)\}=-n\{1-h(\lambda)(\lambda+h(\lambda))\},
\]
using $h'=-h(\lambda+h)$. Under the model $w_i\sim\mathrm{TPN}(1,\lambda)$, so $\E(2w_i^2-\lambda w_i)=2\mu_2-\lambda\mu_1=2+\lambda^2+\lambda h=a(\lambda)$ and $\E w_i=\mu_1$, which gives \eqref{eq:info}; the scores have zero mean because $\mu_2-\lambda\mu_1-1=0$ and $\mu_1-\lambda-h=0$. For positive definiteness, $J(\lambda)=\begin{pmatrix}a&\mu_1\\ \mu_1&v\end{pmatrix}$ is the per-observation information of the homogeneous model in $(\log\sigma,\lambda)$, which is positive definite because $(\log\sigma,\lambda)\mapsto\eta$ is a diffeomorphism onto $\operatorname{int}\mathcal N$ and the family is minimal; hence $av-\mu_1^2>0$. The Schur complement of the block $aX^\T X$ in \eqref{eq:info} is $nv-\mu_1^2\mathbf 1^\T X(aX^\T X)^{-1}X^\T\mathbf 1=n(av-\mu_1^2)/a>0$, because $\mathbf 1$ belongs to the column space of $X$. The determinant formula follows. \qed

\subsubsection{Asymptotic expansions for Remark~\ref{rem:singular} and Proposition~\ref{prop:bias}}\label{app:expansions}

As $\lambda\to\infty$, $h(\lambda)$ and $\lambda^kh(\lambda)$ tend to zero for every $k$. Exactly, $\mu_1=\lambda+h$, $\mu_2=1+\lambda^2+\lambda h$, $a=2+\lambda^2+\lambda h$, $v=1-\lambda h-h^2$ and $a'=2\lambda+h-\lambda h(\lambda+h)$. Every error term below is a sum of terms $\lambda^kh^j$ with $j\ge1$, hence $o(\lambda^{-m})$ for every $m$; thus $av-\mu_1^2=(2+\lambda^2)-\lambda^2+o(1)=2+o(1)$. Therefore $b(\lambda)=\lambda(1+\lambda^2)/\{2(2+\lambda^2)\}+o(1)\sim\lambda/2$, and $\mu_1\mu_2/a-a'/2=\lambda(1+\lambda^2)/(2+\lambda^2)-\lambda+o(\lambda^{-k})=-\lambda/(2+\lambda^2)+o(\lambda^{-k})$ for every $k$, so that $b_A(\lambda)\sim-1/(2\lambda)$.

As $\lambda\to-\infty$, put $s=-\lambda$. The Mills ratio has the asymptotic expansion $\Phi(-s)/\phi(s)=s^{-1}-s^{-3}+3s^{-5}-15s^{-7}+105s^{-9}-945s^{-11}+O(s^{-13})$, so that $h=s+\mu_1$ with
\[
\mu_1=h-s=s^{-1}-2s^{-3}+10s^{-5}-74s^{-7}+706s^{-9}+O(s^{-11}),
\]
$\mu_2=1-s\mu_1=2s^{-2}-10s^{-4}+74s^{-6}-706s^{-8}+O(s^{-10})$ and $a'=-2s+h+sh\mu_1=4s^{-3}-40s^{-5}+444s^{-7}+O(s^{-9})$. Hence
\begin{gather*}
\mu_1^2=s^{-2}-4s^{-4}+24s^{-6}-188s^{-8}+O(s^{-10}),\\ v=\mu_2-\mu_1^2=s^{-2}-6s^{-4}+50s^{-6}-518s^{-8}+O(s^{-10}),
\end{gather*}
and, with $a=1+\mu_2$,
\[
av=s^{-2}-4s^{-4}+28s^{-6}-284s^{-8}+O(s^{-10}),\qquad av-\mu_1^2=4s^{-6}-96s^{-8}+O(s^{-10}).
\]
Further, $\mu_1\mu_2=2s^{-3}-14s^{-5}+O(s^{-7})$ and $a(av-\mu_1^2)=4s^{-6}-88s^{-8}+O(s^{-10})$, so that
\[
b(\lambda)=\frac{2s^{-3}(1-7s^{-2})}{4s^{-6}(1-22s^{-2})}+O(s^{-1})=\tfrac12s^3(1-7s^{-2})(1+22s^{-2})+O(s^{-1})=\tfrac12s^3+\tfrac{15}2s+O(s^{-1}).
\]
Since $\mu_1\mu_2/a=2s^{-3}-18s^{-5}+O(s^{-7})$ and $a'/2=2s^{-3}-20s^{-5}+O(s^{-7})$, $\mu_1\mu_2/a-a'/2=2s^{-5}+O(s^{-7})$, and dividing by $av-\mu_1^2$ gives $b_A(\lambda)=\tfrac12s+O(s^{-1})$. In particular $\mu_2\to0$ and $a(\lambda)\to1$, and $b_A/b=s^{-2}+O(s^{-4})$. Moreover $a'(\lambda)=\operatorname{Cov}_\lambda(W,W^2)>0$, because $\mathrm{TPN}(1,\lambda)$ has density proportional to $e^{\lambda w-w^2/2}$ on $(0,\infty)$, so that $\partial\E_\lambda W^2/\partial\lambda=\operatorname{Cov}_\lambda(W^2,W)$, and $W$ and $W^2$ are strictly increasing functions of the nondegenerate variable $W>0$. Hence $a$ is strictly increasing, $a(\lambda)>1$ for every $\lambda$, and $a(\lambda)\downarrow1$ as $\lambda\to-\infty$.

For the coefficients after Proposition~\ref{prop:penalty}: since $a'=4s^{-3}+O(s^{-5})$ and $av-\mu_1^2=4s^{-6}+O(s^{-8})$, $a'/\{2(av-\mu_1^2)\}=\tfrac12s^3+O(s)$ and $b_J=b+a'/\{2(av-\mu_1^2)\}=s^3+O(s)$. Because $h'=-h(\lambda+h)$, the derivative of a polynomial in $\lambda$ and $h$ is again such a polynomial, and substituting the expansion of $h$ gives $(av-\mu_1^2)'=24s^{-7}+O(s^{-9})$ (with $'$ the derivative in $\lambda=-s$). Hence $b_{J0}=a(av-\mu_1^2)'/\{2(av-\mu_1^2)^2\}=\tfrac34s^5\{1+O(s^{-2})\}$.

\subsection{Global consistency}

\subsubsection{Lemma for the proof of Theorem~\ref{thm:global}}

\begin{lemma}\label{lem:Rbound}
Under the conditions of Theorem~\ref{thm:global}, there is $c>0$ such that $P\{\inf_{\delta\in\R^p}R(\delta)\ge1+c\}\to1$.
\end{lemma}

\begin{proof}
Write $z_i=\sigma_0e^{\tilde x_i^\T\delta_0}W_i$, with $W_i$ independent $\mathrm{TPN}(1,\lambda_0)$, and $T_i=\log W_i$, whose density $e^tf_W(e^t)$ is bounded, say by $\bar f$. Fix $\iota\in(0,1/2)$. For any $\delta$, let $\tilde w_i=w_i(\delta)/m_1(\delta)$, so that $R(\delta)-1=n^{-1}\sum_i(\tilde w_i-1)^2$. If $R(\delta)-1\le c$, then $|\tilde w_i-1|\le\iota$ for at least $(1-c/\iota^2)n$ indices, and for those $|\log\tilde w_i|\le2\iota$, that is, $|T_i-\vartheta-\tilde x_i^\T u|\le2\iota$ with $u=\delta-\delta_0$ and $\vartheta=\log m_1(\delta)-\log\sigma_0$. Hence the empirical proportion of points $(\tilde x_i,T_i)$ in the slab $S_{\vartheta,u}=\{(x,t):|t-\vartheta-x^\T u|\le2\iota\}$ is at least $1-c/\iota^2$. For every $(\vartheta,u)\in\R\times\R^p$ there is a rational $(\vartheta',u')\in\mathbb Q\times\mathbb Q^p$ with $|\vartheta-\vartheta'|+C_x\|u-u'\|\le\iota$; then $|t-\vartheta'-x^\T u'|\le|t-\vartheta-x^\T u|+\iota$ for $\|x\|\le C_x$, so that $S_{\vartheta,u}\cap\{(x,t):\|x\|\le C_x\}\subset S'_{\vartheta',u'}=\{(x,t):|t-\vartheta'-x^\T u'|\le3\iota\}$. Since every $\tilde x_i$ satisfies $\|\tilde x_i\|\le C_x$, it suffices to consider the countable class of slabs $S'_{\vartheta',u'}$ with rational $(\vartheta',u')$. These slabs form a Vapnik--Chervonenkis class (intersections of two half-spaces), and the pairs $(\tilde x_i,T_i)$ are independent, so the empirical proportions converge to their expectations uniformly over the class in probability: the symmetrization argument for Vapnik--Chervonenkis classes uses only independence, not identical distributions \citep{Pollard1990}, and the supremum over a countable class is measurable. The expectations are $n^{-1}\sum_iP(|T-\vartheta'-\tilde x_i^\T u'|\le3\iota)\le6\iota\bar f$. Choosing $\iota$ with $6\iota\bar f\le1/4$ and $c=\iota^2/2$, the event $\inf_\delta R(\delta)<1+c$ requires a slab $S'_{\vartheta',u'}$ with empirical proportion at least $1/2$ and expected proportion at most $1/4$, whose probability tends to zero.
\end{proof}

\subsubsection{Proof of Theorem~\ref{thm:global}}

\emph{Step 0: conditions.} Let $G_n$ be the empirical distribution of $\tilde x_1,\dots,\tilde x_n$ and $\|\tilde x_i\|\le C_x$. Since the closed ball of radius $C_x$ carries every $G_n$, it carries $G$, and $n^{-1}X^\T X=\int(1,x^\T)^\T(1,x^\T)\,dG_n\to\Sigma_x$, because the integrand coincides on that ball with a bounded continuous function. For $c=(c_0,c_1^\T)^\T\neq0$, $c^\T\Sigma_xc=\int(c_0+c_1^\T x)^2dG>0$ because $G$ is not supported on an affine hyperplane. Thus Assumption~\ref{ass:asn}(a) holds, and (b) and (c) hold for the UTPN model by the last statement of Proposition~\ref{prop:asn}, verified in its proof (Section~\ref{app:proof-asn}). Assumption~\ref{ass:design}(a) holds for all large $n$, and (b) holds with probability one, so Theorem~\ref{thm:exist-reg} applies. By the same argument, $\bar x_n=\int x\,dG_n\to\bar x=\int x\,dG$.

\emph{Notation.} The map $\theta\mapsto(\delta,\eta)$, with $\eta_1=-e^{-2\alpha}/2$ and $\eta_2=\lambda e^{-\alpha}$, is a diffeomorphism of $\R^{p+2}$ onto $\R^p\times\operatorname{int}\mathcal N$ (Section~\ref{sec:utpn}), and in these coordinates, by Step~1 of the proof of Theorem~\ref{thm:exist-reg},
\[
F_n(\delta,\eta):=n^{-1}\ell=\eta_1m_2(\delta)+\eta_2m_1(\delta)-\psi(\eta)-\bar x_n^\T\delta,\qquad m_k(\delta)=n^{-1}\sum_i\sigma_0^kW_i^ke^{k\tilde x_i^\T(\delta_0-\delta)} .
\]
Write $\eta_0$ for the true natural parameter and $M_k(\delta)=\sigma_0^k\E(W^k)\int e^{kx^\T(\delta_0-\delta)}dG(x)$, $k=1,2$, and $F(\delta,\eta)=\eta_1M_2(\delta)+\eta_2M_1(\delta)-\psi(\eta)-\bar x^\T\delta$.

\emph{Step 1: moments.} Each $m_k$ is convex in $\delta$. For fixed $\delta$,
\[\E m_k(\delta)=\sigma_0^k\E(W^k)\int e^{kx^\T(\delta_0-\delta)}dG_n\to M_k(\delta)\]
by weak convergence (the integrand is continuous and bounded on the ball carrying all $G_n$), and
\[\operatorname{Var}m_k(\delta)\le n^{-1}\sigma_0^{2k}\E(W^{2k})e^{2kC_x\|\delta_0-\delta\|}\to0.\] Hence $m_k(\delta)\to M_k(\delta)$ in probability for each $\delta$, and by the convexity lemma of \citet{HjortPollard2011} (pointwise convergence in probability of convex random functions implies uniform convergence in probability on compact sets) the convergence is uniform on compact sets. Moreover $M_2(\delta)/M_1(\delta)^2=r(\lambda_0)\int e^{2x^\T(\delta_0-\delta)}dG/\{\int e^{x^\T(\delta_0-\delta)}dG\}^2\ge r(\lambda_0)>1$ by Jensen's inequality and Lemma~\ref{lem:ratio}.

\emph{Step 2: profile and its limit.} By Step~2 of the proof of Theorem~\ref{thm:exist-reg}, for every $(t_1,t_2)$ with $t_1>0$ and $t_2/t_1^2>1$,
\begin{equation}\label{eq:sup-eta}
\sup_{\eta\in\operatorname{int}\mathcal N}\{\eta_1t_2+\eta_2t_1-\psi(\eta)\}=D(t_2/t_1^2)-1-\log t_1 .
\end{equation}
Hence $\sup_\eta F_n(\delta,\eta)=n^{-1}\ell_p(\delta)=D\{R(\delta)\}-1-\log m_1(\delta)-\bar x_n^\T\delta$ and $\sup_\eta F(\delta,\eta)=L(\delta):=D\{M_2/M_1^2\}-1-\log M_1(\delta)-\bar x^\T\delta$. On a compact set $\mathcal C$ of values of $\delta$, the continuous map $\delta\mapsto(M_1,M_2/M_1^2)$ has a compact range in $(0,\infty)\times(1,\infty)$; since $D$ and $\log$ are uniformly continuous on a compact neighborhood of that range, Step~1 gives $\sup_{\delta\in\mathcal C}|n^{-1}\ell_p(\delta)-L(\delta)|\to0$ in probability. The function $L$ is continuous.

\emph{Step 3: identification.} Under the model, given $x$, $Z=\sigma_0e^{x^\T\delta_0}W$. For $\eta\in\mathcal N$ let $f_{\delta,\eta}(z\mid x)=f(ze^{-x^\T\delta};\eta)e^{-x^\T\delta}$, with $f(w;\eta)=\exp\{\eta_1w^2+\eta_2w-\psi(\eta)\}$, the density of $e^{x^\T\delta}V$ with $V\sim f(\cdot;\eta)$. Then $F(\delta,\eta)=\int\E\{\log f_{\delta,\eta}(Z\mid x)\}\,dG(x)$, and $f_{\delta_0,\eta_0}(\cdot\mid x)$ is the true conditional density. By the information inequality, $F(\delta,\eta)\le F(\delta_0,\eta_0)$, with equality only if $f_{\delta,\eta}(\cdot\mid x)=f_{\delta_0,\eta_0}(\cdot\mid x)$ for $G$-almost every $x$. The law of $e^{c}V$ has natural parameter $(\eta_1e^{-2c},\eta_2e^{-c})$, and the family is minimal, so equality requires $\eta_1e^{-2x^\T(\delta-\delta_0)}=\eta_{0,1}<0$ for $G$-almost every $x$; then $x^\T(\delta-\delta_0)$ is $G$-almost surely constant, hence $\delta=\delta_0$ because $G$ is not supported on an affine hyperplane, and then $\eta=\eta_0$. In particular $L(\delta_0)=F(\delta_0,\eta_0)$. For $\delta\ne\delta_0$, the supremum in \eqref{eq:sup-eta} with $(t_1,t_2)=(M_1,M_2)$ is attained at some $\eta^\ast\in\mathcal N$, by the argument of the proof of Theorem~\ref{thm:exist-iid}, which uses only that $(t_2,t_1)$ lies in the interior of the convex support; hence $L(\delta)=F(\delta,\eta^\ast)<F(\delta_0,\eta_0)=L(\delta_0)$. Write $L_0=L(\delta_0)$.

\emph{Step 4: large values of $\delta$.} Let $c$ be as in Lemma~\ref{lem:Rbound}. The function $D$ is convex and constant on $[2,\infty)$, hence nonincreasing, so on the event of Lemma~\ref{lem:Rbound} $n^{-1}\ell_p(\delta)\le n^{-1}\ell_E(\delta)+D(1+c)$ for all $\delta$, where $n^{-1}\ell_E(\delta)=-1-\log m_1(\delta)-\bar x_n^\T\delta$. These functions are concave and, by Step~1, converge uniformly on compact sets to $L_E(\delta)=-1-\log M_1(\delta)-\bar x^\T\delta$. Up to an additive constant, $-L_E(\delta)=\log\int e^{(x-\bar x)^\T(\delta_0-\delta)}dG(x)$, which is finite, convex and tends to infinity along every ray, because $(x-\bar x)^\T d>0$ with positive $G$-probability for every $d\neq0$; hence $L_E$ is continuous, no nonzero direction is a recession direction of $-L_E$, and the upper level sets of $L_E$ are bounded \citep[Thms.~8.4 and 8.7]{Rockafellar1970}. Choose $B$ with $D(1+c)-B\le L_0-2$, and then $\bar r>0$ such that $\max_{S_{\bar r}}L_E<\min\{-B,L_E(\delta_0)\}-2$, where $S_{\bar r}=\{\delta:\|\delta-\delta_0\|=\bar r\}$. By uniform convergence on $S_{\bar r}\cup\{\delta_0\}$, with probability tending to one $n^{-1}\ell_E<\min\{-B,n^{-1}\ell_E(\delta_0)\}-1$ on $S_{\bar r}$. For $\|\delta-\delta_0\|>\bar r$, let $t=\bar r/\|\delta-\delta_0\|\in(0,1)$ and $s=\delta_0+t(\delta-\delta_0)\in S_{\bar r}$. Concavity gives $n^{-1}\ell_E(s)\ge(1-t)n^{-1}\ell_E(\delta_0)+t\,n^{-1}\ell_E(\delta)$, that is,
\[
n^{-1}\ell_E(\delta)\le n^{-1}\ell_E(s)+(t^{-1}-1)\{n^{-1}\ell_E(s)-n^{-1}\ell_E(\delta_0)\}<n^{-1}\ell_E(s)<-B .
\]
Hence, with probability tending to one, $\sup_{\|\delta-\delta_0\|\ge\bar r}n^{-1}\ell_p(\delta)\le D(1+c)-B\le L_0-2$.

\emph{Step 5: intermediate values of $\delta$.} For $\iota\in(0,\bar r)$, $C_\iota=\{\iota\le\|\delta-\delta_0\|\le \bar r\}$ is compact and $L<L_0$ on $C_\iota$ by Step~3, so $\max_{C_\iota}L=L_0-4\varpi_1$ for some $\varpi_1>0$. By Step~2, with probability tending to one $\sup_{C_\iota}n^{-1}\ell_p\le L_0-3\varpi_1$. With Step~4, $\sup\{F_n(\delta,\eta):\|\delta-\delta_0\|\ge\iota,\ \eta\in\operatorname{int}\mathcal N\}\le L_0-\min(3\varpi_1,2)$ with probability tending to one.

\emph{Step 6: values of $\eta$ for $\delta$ near $\delta_0$.} Let $\mathcal N_\rho$ be the closed ball of radius $\rho$ around $\eta_0$, with $\rho$ small enough that $\mathcal N_\rho\subset\operatorname{int}\mathcal N$. The function $F(\delta_0,\cdot)$ is strictly concave with unique maximizer $\eta_0$ (Step~3), so $\max_{\partial \mathcal N_\rho}F(\delta_0,\cdot)=L_0-4\varpi_2$ for some $\varpi_2>0$. Since $|F(\delta,\eta)-F(\delta_0,\eta)|\le\|\eta\|\{|M_2(\delta)-M_2(\delta_0)|+|M_1(\delta)-M_1(\delta_0)|\}+\|\bar x\|\|\delta-\delta_0\|$, we may take $\iota$ so small that $|F(\delta,\eta)-F(\delta_0,\eta)|\le\varpi_2$ on $\bar B_\iota\times \mathcal N_\rho$, where $\bar B_\iota=\{\|\delta-\delta_0\|\le\iota\}$. On $\bar B_\iota\times \mathcal N_\rho$, $F_n-F$ is bounded by $\sup_\eta\|\eta\|\sum_k\sup_{\bar B_\iota}|m_k-M_k|+\|\bar x_n-\bar x\|\sup\|\delta\|$, which tends to zero in probability by Step~1. Hence, with probability tending to one, $F_n\le L_0-2.5\varpi_2$ on $\bar B_\iota\times\partial \mathcal N_\rho$ and $F_n(\delta,\eta_0)\ge L_0-1.5\varpi_2$ for $\delta\in\bar B_\iota$. Let $\delta\in\bar B_\iota$ and $\eta\in\operatorname{int}\mathcal N\setminus \mathcal N_\rho$, and let $\varsigma$ be the point where the segment from $\eta_0$ to $\eta$ crosses $\partial \mathcal N_\rho$. Write $\varsigma=(1-t)\eta_0+t\eta$ with $t\in(0,1)$. If $F_n(\delta,\eta)>F_n(\delta,\varsigma)$, then, since also $F_n(\delta,\eta_0)>F_n(\delta,\varsigma)$, concavity of $F_n(\delta,\cdot)$ gives $F_n(\delta,\varsigma)\ge(1-t)F_n(\delta,\eta_0)+tF_n(\delta,\eta)>F_n(\delta,\varsigma)$, a contradiction. Therefore $F_n(\delta,\eta)\le F_n(\delta,\varsigma)\le L_0-2.5\varpi_2$.

\emph{Step 7: strict concavity near $\theta_0$.} The log-likelihood $\ell_n$ of $\log z_1,\dots,\log z_n$ and the log-likelihood $\ell$ of $z_1,\dots,z_n$ satisfy $\ell_n=\ell+\sum_i\log z_i$, where the last term does not depend on $\theta$, so they have the same derivatives and maximizers. Let $\nu$, $C$, $\rho_0$, $\bar M_n$ and $H_n$ be as in the proof of Proposition~\ref{prop:asn}, and choose $\rho'\le\rho_0$ with $2C\rho'\E M(\varepsilon)\le\nu/4$; $\rho'$ is nonrandom and does not depend on $n$. Since $\|H_n+\mathcal I_\infty(\theta_0)\|\to0$ and $\bar M_n\to\E M(\varepsilon)$ in probability, the event $E'_n$ on which $\|H_n+\mathcal I_\infty(\theta_0)\|\le\nu/4$ and $\bar M_n\le2\E M(\varepsilon)$ has probability tending to one, and on $E'_n$, by \eqref{eq:hess-lip}, $\|n^{-1}\nabla^2\ell_n(\theta)+\mathcal I_\infty(\theta_0)\|\le\nu/2$, hence $n^{-1}\nabla^2\ell_n(\theta)\preceq-(\nu/2)I$, for every $\theta\in B_{\rho'}$. Consequently, on $E'_n$, $\ell_n$ is strictly concave on the convex set $B_{\rho'}$, and for $\theta,\theta'\in B_{\rho'}$, $\{\nabla\ell_n(\theta)-\nabla\ell_n(\theta')\}^\T(\theta-\theta')\le-n(\nu/2)\|\theta-\theta'\|^2$, so $\ell_n$ has at most one critical point in $B_{\rho'}$.

\emph{Step 8: location of all maximizers.} The constants are fixed in the following order: $\rho'$ as in Step~7; then $\rho>0$ with $\mathcal N_\rho\subset\operatorname{int}\mathcal N$, which determines $\varpi_2$ in Step~6; then $\iota\in(0,\bar r)$ as in Step~6, which determines $\varpi_1$ in Step~5. The image of the interior of $B_{\rho'}$ under the coordinate change $\theta\mapsto(\delta,\eta)$ is an open neighborhood of $(\delta_0,\eta_0)$, so $\rho$ and $\iota$ may be taken so small, in addition, that
\[
\mathcal U=\{(\delta,\eta):\|\delta-\delta_0\|<\iota,\ \eta\in\operatorname{int}\mathcal N_\rho\}
\]
corresponds to a subset of $B_{\rho'}$. Decreasing $\iota$ keeps the conclusion of Step~6 valid. Let $\varpi=\min(\varpi_1,1,\varpi_2)$. The complement of $\mathcal U$ in the parameter space $\R^p\times\operatorname{int}\mathcal N$ is covered by three sets: $\{\|\delta-\delta_0\|\ge\bar r\}$ (Step~4), $\{\iota\le\|\delta-\delta_0\|\le\bar r\}$ (Step~5), and $\{\|\delta-\delta_0\|<\iota,\ \eta\in\operatorname{int}\mathcal N\setminus\operatorname{int}\mathcal N_\rho\}$ (Step~6), each with $\eta$ ranging over all of $\operatorname{int}\mathcal N$ in the first two. Moreover $F_n(\delta_0,\eta_0)=n^{-1}\sum_i\log f\{w_i(\delta_0);\eta_0\}-\bar x_n^\T\delta_0\to F(\delta_0,\eta_0)=L_0$ in probability by the law of large numbers, because the $w_i(\delta_0)$ are independent $\mathrm{TPN}(\sigma_0,\lambda_0)$ variables. Hence the event $E_n$ on which
\begin{equation}\label{eq:outside-U}
\sup\{F_n(\delta,\eta):(\delta,\eta)\in(\R^p\times\operatorname{int}\mathcal N)\setminus\mathcal U\}\le L_0-2\varpi\qquad\text{and}\qquad F_n(\delta_0,\eta_0)>L_0-\varpi
\end{equation}
has probability tending to one. The bound in \eqref{eq:outside-U} holds on the whole parameter space outside $\mathcal U$; in particular it covers sequences that leave every compact subset of the parameter space, that is, with $\|\delta\|\to\infty$, $|\lambda|\to\infty$ or $|\alpha|\to\infty$ (including $\sigma\to0$ or $\sigma\to\infty$), which in the coordinates $(\delta,\eta)$ means that $\|\delta\|\to\infty$ or that $\eta$ tends to the boundary of $\mathcal N$ or to infinity. The bound is uniform outside $\mathcal U$ and therefore applies to every sequence leaving compact subsets of the parameter space.

On $E_n$ the following hold. (i) The continuous function $F_n$ attains its maximum over the compact set $\bar{\mathcal U}\subset\R^p\times\operatorname{int}\mathcal N$, and this maximum is at least $F_n(\delta_0,\eta_0)>L_0-\varpi$, which exceeds the supremum of $F_n$ outside $\mathcal U$; hence it is the maximum of $F_n$ over the whole parameter space, and the maximum likelihood estimator exists. (ii) Every maximizer of $\ell$ over $\R^{p+2}$ has $F_n$-value $\sup F_n>L_0-\varpi$, so by \eqref{eq:outside-U} it lies in $\mathcal U$. (iii) Every sequence $(\theta_k)$ with $\ell(\theta_k)\to\sup\ell$ lies in $\mathcal U$ for all large $k$, so no maximizing sequence escapes to the boundary of the parameter space or to infinity.

\emph{Step 9: uniqueness, consistency and asymptotic normality.} On $E_n\cap E'_n$, whose probability tends to one, let $\theta_a$ and $\theta_b$ be maximizers of $\ell$ over $\R^{p+2}$. By Step~8(ii), both lie in $\mathcal U$, hence in $B_{\rho'}$. If $\theta_a\neq\theta_b$, the midpoint $(\theta_a+\theta_b)/2$ lies in the convex set $B_{\rho'}$, and the strict concavity of Step~7 gives $\ell\{(\theta_a+\theta_b)/2\}>\{\ell(\theta_a)+\ell(\theta_b)\}/2=\sup\ell$, which is impossible. Hence the maximizer $\hat\theta_n$ is unique; this concerns all maximizers of $\ell$ over the whole parameter space and does not use the consistent root of Proposition~\ref{prop:asn}. The argument does not exclude stationary points of $\ell$ outside $B_{\rho'}$ that are not global maximizers.

For consistency, let $\epsilon\in(0,\rho']$. Repeating Step~8 with $\rho'$ replaced by $\epsilon$ gives events of probability tending to one on which every maximizer lies in $B_\epsilon$; hence $P(\hat\theta_n\in B_\epsilon)\to1$, that is, $\hat\theta_n\to\theta_0$ in probability.

On $E_n\cap E'_n$, $\hat\theta_n$ is an interior maximizer of the differentiable function $\ell_n$ on $\R^{p+2}$, hence a critical point in $B_{\rho'}$. The consistent root $\tilde\theta_n$ of Proposition~\ref{prop:asn} lies in $B_{\rho'}$ with probability tending to one, and then, by Step~7, $\tilde\theta_n=\hat\theta_n$. Therefore $P(\tilde\theta_n=\hat\theta_n)\to1$, $\sqrt n(\hat\theta_n-\theta_0)$ has the limit distribution of Proposition~\ref{prop:asn}, and $\mathcal I_\infty(\theta_0)$ has the stated form by \eqref{eq:info} and Proposition~\ref{prop:class-inf}(a). \qed

\subsection{Second-order bias, adjustment and penalties}\label{sec:S-bias}

Proposition~\ref{prop:adjprofile} with $I_{\rm loc}=a$ gives the adjusted likelihood
\begin{equation}
\ell_A(\gamma,\lambda)=\ell(\gamma,\lambda)-\frac p2\log a(\lambda).
\end{equation}
The penalty does not depend on $\gamma$, so maximizing $\ell_A$ jointly is equivalent to maximizing the adjusted profile likelihood of $(\alpha,\lambda)$, and for fixed $\lambda$ the slopes are estimated by maximum likelihood. Profile intervals for $\lambda$ based on $\ell_A$ are examined in Study~B. The function $\ell_A$ is defined for uncentered covariates as well, and the shape component of its maximizer is the same whether or not the covariates are centered (proof of Proposition~\ref{prop:bias}). Unlike the correction of \citet{Firth1993}, which targets the whole second-order bias, \eqref{eq:adjusted} targets the part of the bias caused by estimating the slopes, which is the part that grows with the number of covariates.

The statements below concern the second-order bias of \citet{CoxSnell1968}, that is, the expectation of the $O_p(n^{-1})$ term of a stochastic expansion. It is not the bias $\E\tilde\lambda-\lambda$ of a statistic: in the homogeneous model the maximum likelihood estimator of the shape fails to exist with positive probability (Corollary~\ref{cor:prob}), and identifying the coefficient with a moment of the estimator would require control in mean of the remainder. Write $U=U(\theta_0)$, $V=\nabla^2\ell(\theta_0)+\mathcal I(\theta_0)$, $\mathcal K_{rst}=\E\,\partial^3\ell(\theta_0)/\partial\theta_r\partial\theta_s\partial\theta_t$ and $\mathcal K[u,u]_r=\sum_{s,t}\mathcal K_{rst}u_su_t$. If an estimator $\tilde\theta$ satisfies $\tilde\theta-\theta_0=A_1+A_2+O_p(n^{-3/2})$ with $A_1=\mathcal I(\theta_0)^{-1}U$ and $A_2=\mathcal I(\theta_0)^{-1}\{VA_1+\tfrac12\mathcal K[A_1,A_1]+d\}$, where $d$ is a nonrandom vector of order one, its second-order bias is $\E A_2$. Let $j_{\delta\delta}(\theta)=-\partial^2\ell/\partial\delta\partial\delta^\T=\sum_i\tilde x_i\tilde x_i^\T(2w_i^2-\lambda w_i)$, $a'(\lambda)=2\lambda+h-\lambda h\mu_1$ the derivative of $a$, and
\[
b(\lambda)=\frac{\mu_1\mu_2}{a\,(av-\mu_1^2)},\qquad b_A(\lambda)=\frac{\mu_1\mu_2/a-a'(\lambda)/2}{av-\mu_1^2}.
\]

\begin{proposition}[Adjusted estimator and second-order bias of the shape estimator]\label{prop:bias}
Consider the UTPN log-log model \eqref{eq:gamma-param}. Parts (i)--(iii) assume the conditions of Theorem~\ref{thm:global}; the first statement of (iv) assumes Assumption~\ref{ass:design}.
\begin{enumerate}[label=(\roman*)]
\item The second-order bias of the maximum likelihood estimator $\hat\lambda$ is $\{p\,b(\lambda)+b_0(\lambda)\}/n$, where $b_0(\lambda)/n$ is the second-order bias of $\hat\lambda$ in the homogeneous model (no covariates).
\item The second-order bias of the shape component $\hat\lambda_A$ of the maximizer of \eqref{eq:adjusted} is $\{p\,b_A(\lambda)+b_0(\lambda)\}/n$.
\item If the covariates are centered, then with probability tending to one the adjusted profile log-likelihood of \citet{CoxReid1987} computed with the observed information, $\ell(\alpha,\hat\delta_\varphi,\lambda)-\tfrac12\log\det j_{\delta\delta}(\alpha,\hat\delta_\varphi,\lambda)$, where $\varphi=(\alpha,\lambda)$ and $\hat\delta_\varphi$ is the local maximizer of $\ell(\varphi,\cdot)$ near $\delta_0$ defined in the proof, has a unique maximizer $\hat\varphi_O$ in a fixed neighborhood of $\varphi_0$, and the second-order bias of its shape component is $b_0(\lambda)/n$.
\item If the maximum likelihood estimator does not exist, $\ell_A$ has no maximizer. Under the conditions of Theorem~\ref{thm:global}, with probability tending to one $\ell_A$ has a unique maximizer $\hat\theta_A$, and $\hat\theta_A-\hat\theta_n=O_p(n^{-1})$; in particular $\sqrt n(\hat\theta_A-\theta_0)$ has the limit distribution of Theorem~\ref{thm:global}.
\end{enumerate}
\end{proposition}

The coefficient $b(\lambda)$ is positive for every $\lambda$, so the covariate part $p\,b(\lambda)/n$ of the second-order bias is positive and proportional to $p/n$; the bias of the maximum likelihood estimator of a normal variance is likewise proportional to the number of regression coefficients. The homogeneous coefficient $b_0(\lambda)$ follows from the formula of \citet{CoxSnell1968} for the two-parameter model and involves moments of $W$ up to order four; for example, $b_0(-1)=-12.05$, $b_0(0.75)=1.40$ and $b_0(3)=3.50$. For $\lambda=0.75$ and $p=10$, $\{p\,b(\lambda)+b_0(\lambda)\}/n$ equals $0.54$, $0.27$ and $0.13$ for $n=50$, $100$ and $200$, and $p\,b(\lambda)/n$ alone equals $0.51$, $0.26$ and $0.13$; the simulated biases of $\hat\lambda$ in Study~B, where the estimator exists in all replicates with $\lambda=0.75$, are $0.54$, $0.26$ and $0.13$ (Table~\ref{tab:adjusted}).
Numerically, $|b_A(\lambda)|\le0.114\,|b(\lambda)|$ on $[-60,200]$; for example, $b=2.55$ and $b_A=-0.13$ at $\lambda=0.75$, and $b=9.46$ and $b_A=0.34$ at $\lambda=-1$. As $\lambda\to-\infty$, $b(\lambda)\sim|\lambda|^3/2$ and $b_A(\lambda)\sim|\lambda|/2$, and as $\lambda\to\infty$, $b(\lambda)\sim\lambda/2$ and $b_A(\lambda)\sim-1/(2\lambda)$ (Section~\ref{app:expansions}); thus $b_A/b=O(\lambda^{-2})$ at both ends.

By Proposition~\ref{prop:bias}(iv), $\ell_A$ has no maximizer whenever the maximum likelihood estimator does not exist. The penalty $-\tfrac p2\log a(\lambda)$ increases to $0$ as $\lambda\to-\infty$ and therefore favors the boundary model; in Study~B, some samples with a finite ordinary maximum showed numerical evidence that the adjusted likelihood has no maximizer. Away from the boundary, $b_A$ is a small fraction of $b$, and $p\,b(\lambda)/n$ is the dominant part of the second-order bias when $p$ is not too small: for every $p$ at $\lambda=0.75$ ($b=2.55$, $b_0=1.40$), but only for $p\ge3$ at $\lambda=3$ ($b=1.48$, $b_0=3.50$). Near the exponential boundary, $b$ and $b_0$ are both large in absolute value, so that the expansion requires large samples, the information about $\lambda$ vanishes (Remark~\ref{rem:singular}), and the penalty moves the estimate towards the boundary model. Study~B (Section~\ref{sec:sim-B}) quantifies the two regimes.

Since $\ell_A$ inherits the nonexistence of the maximum likelihood estimator, finite estimates require a penalty; Proposition~\ref{prop:penalty}(i) gives a sufficient condition, divergence at the boundary. The Jeffreys-prior penalty $\tfrac12\log\det\mathcal I(\theta)$ \citep{Firth1993,KosmidisFirth2021} does so: by Proposition~\ref{prop:info} it equals, up to a constant,
\[
P_J(\lambda)=\frac p2\log a(\lambda)+\frac12\log\{a(\lambda)v(\lambda)-\mu_1(\lambda)^2\},
\]
and $av-\mu_1^2\to0$ at the boundary (Remark~\ref{rem:singular}). We also consider $P_{AJ}(\lambda)=-\tfrac p2\log a(\lambda)+\tfrac12\log\{a(\lambda)v(\lambda)-\mu_1(\lambda)^2\}$, which keeps the adjustment \eqref{eq:adjusted} for the slopes and adds the Jeffreys penalty $\tfrac12\log\det J(\lambda)$ of the homogeneous model in $(\alpha,\lambda)$.

The penalties $P_J$ and $P_{AJ}$ satisfy the conditions of Proposition~\ref{prop:penalty}(i); both are bounded above on $(-\infty,0]$ and at most $C(1+\log\lambda)$ for $\lambda\ge1$, for some constant $C$, so that Proposition~\ref{prop:penalty}(ii) applies to them with a global maximizer.

With $P=-\tfrac p2\log a$, Proposition~\ref{prop:penalty}(ii) gives Proposition~\ref{prop:bias}(ii). For $P_J$ and $P_{AJ}$ the second-order bias of the shape component is $\{p\,b_J(\lambda)+b_0(\lambda)+b_{J0}(\lambda)\}/n$ and $\{p\,b_A(\lambda)+b_0(\lambda)+b_{J0}(\lambda)\}/n$, respectively, with
\[
b_J=b+\frac{a'}{2(av-\mu_1^2)},\qquad b_{J0}=\frac{a\,(av-\mu_1^2)'}{2(av-\mu_1^2)^2}.
\]
At $\lambda=-1$, $0.75$ and $3$, $b_J=18.58$, $5.24$ and $3.11$, against $b=9.46$, $2.55$ and $1.48$, and $b_0+b_{J0}=53.19$, $8.58$ and $4.07$, against $b_0=-12.05$, $1.40$ and $3.50$. As $\lambda\to-\infty$, $b_J(\lambda)\sim|\lambda|^3$ and $b_{J0}(\lambda)\sim\tfrac34|\lambda|^5$ (Section~\ref{app:expansions}). The Jeffreys penalty thus changes the covariate contribution from $p\,b(\lambda)\sim p|\lambda|^3/2$ to $p\,b_J(\lambda)\sim p|\lambda|^3$, doubling it near the boundary, and adds $b_{J0}(\lambda)\sim\frac34|\lambda|^5$ to the homogeneous part; $P_{AJ}$ keeps the small covariate part $p\,b_A$ but adds $b_{J0}$ to the homogeneous part. The cost is not specific to these penalties. For any differentiable penalty satisfying the boundary condition in Proposition~\ref{prop:penalty}(i), $P(\lambda)\to-\infty$ as $\lambda\to-\infty$, the added term $aP'/(av-\mu_1^2)$ cannot be $O(|\lambda|^{5-\epsilon})$ for any $\epsilon>0$: since $a\to1$ and $av-\mu_1^2\sim4|\lambda|^{-6}$ as $\lambda\to-\infty$, such a bound would make $P'$ integrable at $-\infty$, and $P$ would have a finite limit there. This restricts the term contributed by the penalty, not the total second-order bias, in which it may partly cancel with $b_0$, nor the bias of the estimator itself. Study~B (Section~\ref{sec:sim-B}) compares the estimators.

The adjustment based on the observed information removes the term in $p/n$ entirely (Proposition~\ref{prop:bias}(iii)), but it requires an inner maximization for each $(\alpha,\lambda)$ and is undefined where $j_{\delta\delta}$ is not positive definite, which can happen away from $\theta_0$ since $2w_i^2-\lambda w_i<0$ for $0<w_i<\lambda/2$ (Section~\ref{app:obs-adj}). We use the explicit version \eqref{eq:adjusted}.

\subsubsection{Proof of Proposition~\ref{prop:bias}}

\emph{Notation.} Write $\varphi=(\alpha,\lambda)$, $\ell_r=\partial\ell/\partial\theta_r$, $\ell_{rs}$, $\ell_{rst}$ for the derivatives of the log-likelihood, $\mathcal K_{rst}=\E\ell_{rst}$, $\mathcal K_{rs,t}=\E(\ell_{rs}\ell_t)$, and $\mathcal K^{rs}$ for the entries of $\mathcal I(\theta)^{-1}$; $U$, $V$ and $\mathcal K[\cdot,\cdot]$ are as at the beginning of this section, and $\nabla^3\ell(\theta)[u,u]_r=\sum_{s,t}\ell_{rst}(\theta)u_su_t$. All derivatives of $\ell$ are polynomials in the $w_i$ with coefficients that are smooth in $\lambda$, and the moments of $w_i$ are smooth in $\theta$; hence all expectations below may be differentiated under the integral sign.

\emph{Derivative bounds.} Assume the conditions of Theorem~\ref{thm:global}, and let $\rho_0$ and $t_0$ be as in the proof of Proposition~\ref{prop:asn}. Since $\partial w_i/\partial\gamma=-x_iw_i$ and $\partial w_i/\partial\lambda=0$, each partial derivative of $\ell$ of order one to four is a sum over $i$ of a product of at most four coordinates of $x_i$ and a polynomial of degree at most two in $w_i(\theta)$, with coefficients that are polynomials in $\lambda$ and $h^{(k)}(\lambda)$, $k\le3$. On $B_{\rho_0}$, $w_i(\theta)=w_i(\theta_0)e^{-x_i^\T(\gamma-\gamma_0)}\le e^{t_0}w_i(\theta_0)$ and $\lambda$ lies in a compact interval, so there is a constant $C_0$ such that every partial derivative of $n^{-1}\ell$ of order one to four is bounded on $B_{\rho_0}$ in absolute value by $C_0\bar S_n$, where $\bar S_n=n^{-1}\sum_i\{1+w_i(\theta_0)^2\}\to1+\mu_2(\lambda_0)$ almost surely, the $w_i(\theta_0)$ being independent $\mathrm{TPN}(1,\lambda_0)$ variables. Each entry of $U$, $V$ and $\nabla^3\ell(\theta_0)-\E\nabla^3\ell(\theta_0)$ is a sum of $n$ independent terms with mean zero and bounded variances, because the covariates are bounded and $W$ has moments of all orders; by Chebyshev's inequality these entries are $O_p(n^{1/2})$. Finally, $n^{-1}\mathcal I(\theta_0)\to\mathcal I_\infty(\theta_0)$, which is positive definite, so $\|\mathcal I(\theta_0)^{-1}\|=O(n^{-1})$, and $\mathcal K_{rst}=O(n)$.

\emph{Validity of the expansion.} Let $\tilde\theta$ be an estimator such that $\tilde\theta-\theta_0=O_p(n^{-1/2})$ and, with probability tending to one, $U(\tilde\theta)+r_n=0$, where $r_n=d+O_p(n^{-1/2})$ and $d$ is a nonrandom vector of order one. Put $\tilde u=\tilde\theta-\theta_0$. With probability tending to one, $\tilde\theta\in B_{\rho_0}$, and a third-order Taylor expansion of each coordinate of $U$ about $\theta_0$ along the segment from $\theta_0$ to $\tilde\theta$, which lies in $B_{\rho_0}$, gives
\[
0=U+\nabla^2\ell(\theta_0)\tilde u+\tfrac12\nabla^3\ell(\theta_0)[\tilde u,\tilde u]+R_n+r_n,\qquad\|R_n\|\le(p+2)^4nC_0\bar S_n\|\tilde u\|^3=O_p(n^{-1/2}).
\]
Since $\nabla^2\ell(\theta_0)=-\mathcal I(\theta_0)+V$ and $\{\nabla^3\ell(\theta_0)-\E\nabla^3\ell(\theta_0)\}[\tilde u,\tilde u]=O_p(n^{1/2})O_p(n^{-1})$, writing $\mathcal I=\mathcal I(\theta_0)$,
\begin{equation}\label{eq:cs-step}
\mathcal I\tilde u=U+d+V\tilde u+\tfrac12\mathcal K[\tilde u,\tilde u]+O_p(n^{-1/2}).
\end{equation}
Here $V\tilde u=O_p(n^{1/2})O_p(n^{-1/2})$ and $\mathcal K[\tilde u,\tilde u]=O(n)O_p(n^{-1})$ are $O_p(1)$, and $\mathcal I^{-1}d=O(n^{-1})$, so $\tilde u=\mathcal I^{-1}U+O_p(n^{-1})=A_1+O_p(n^{-1})$. Substituting this into the right-hand side of \eqref{eq:cs-step}, $V\tilde u=VA_1+O_p(n^{1/2})O_p(n^{-1})$ and $\mathcal K[\tilde u,\tilde u]=\mathcal K[A_1,A_1]+O(n)O_p(n^{-1/2})O_p(n^{-1})$; that is, both change by $O_p(n^{-1/2})$. Multiplying \eqref{eq:cs-step} by $\mathcal I^{-1}$ therefore gives $\tilde u=A_1+A_2+O_p(n^{-3/2})$, with $A_2=\mathcal I^{-1}\{VA_1+\tfrac12\mathcal K[A_1,A_1]+d\}$. Since $\E U=0$, $\E(V_{st}U_u)=\E(\ell_{st}\ell_u)=\mathcal K_{st,u}$, and $\E(A_1A_1^\T)=\mathcal I^{-1}\E(UU^\T)\mathcal I^{-1}=\mathcal I^{-1}$. Hence, exactly,
\begin{equation}\label{eq:cs-bias}
\E(A_2)_r=\sum_{s,t,u}\mathcal K^{rs}\mathcal K^{tu}\big(\mathcal K_{st,u}+\tfrac12\mathcal K_{stu}\big)+(\mathcal I^{-1}d)_r .
\end{equation}
By Theorem~\ref{thm:global}, the maximum likelihood estimator satisfies these conditions with $r_n=0$ and $d=0$.

\emph{Reduction to centered covariates for (i) and (ii).} Replacing $\tilde x_i$ by $\tilde x_i-\bar x_n$ corresponds to the linear bijection $T_c:(\alpha,\delta,\lambda)\mapsto(\alpha+\bar x_n^\T\delta,\delta,\lambda)$ of the parameter space, which leaves $\lambda$, $\ell$ and $\ell_A$ unchanged. Under a linear change of coordinates, $U$, $\mathcal I$, $V$, $\mathcal K$ and $d$ transform as a gradient, two Hessians, a third-derivative array and a gradient, and substitution shows that $A_1$ and $A_2$ become $T_cA_1$ and $T_cA_2$. The row of $T_c$ for $\lambda$ is the corresponding unit vector, so the $\lambda$ components of $A_1$ and $A_2$, and hence the second-order biases of $\hat\lambda$ and $\hat\lambda_A$, are the same in both parameterizations. We therefore assume $\sum_i\tilde x_i=0$ in (i) and (ii).

(i) By \eqref{eq:info} and Proposition~\ref{prop:class-inf}(a), $\mathcal I$ is block diagonal, with $(\mathcal K^{\lambda\alpha},\mathcal K^{\lambda\lambda})=\{n(av-\mu_1^2)\}^{-1}(-\mu_1,a)$, $\mathcal K^{\lambda s}=0$ for $s$ in $\delta$, $\mathcal K^{tu}=0$ unless $t,u$ are both in $\varphi$ or both in $\delta$, and $\mathcal I_{\delta\delta}^{-1}=(a\tilde X^\T\tilde X)^{-1}$. In \eqref{eq:cs-bias} with $d=0$ and $r=\lambda$, only terms with $s$ in $\varphi$ remain. The terms with $t,u$ in $\varphi$ involve only derivatives with respect to $\alpha$ and $\lambda$; since the coordinate of $x_i$ corresponding to $\alpha$ is one, each $\mathcal K$ in them equals $n$ times the corresponding per-observation quantity of the homogeneous model, and the $\varphi$ block of $\mathcal I^{-1}$ equals $\{nJ(\lambda)\}^{-1}$, the inverse information of the homogeneous model with $n$ observations. These terms are therefore the second-order bias $b_0(\lambda)/n$ of the homogeneous model. For $t,u$ in $\delta$ and $s$ in $\varphi$, block diagonality holds at every $\theta$, so $\E_\theta\ell_{s\delta_t}=0$ for all $\theta$; differentiating with respect to $\delta_u$ gives $\mathcal K_{stu}+\mathcal K_{st,u}=0$. These terms therefore equal $-\tfrac12\sum_{s\in\varphi}\mathcal K^{\lambda s}\operatorname{tr}\{\mathcal I_{\delta\delta}^{-1}\E\,\partial_s\ell_{\delta\delta}\}$. Since $\ell_{\delta\delta}=-\sum_i\tilde x_i\tilde x_i^\T(2w_i^2-\lambda w_i)$ and $\partial w_i/\partial\alpha=-w_i$,
\[
\E\,\partial_\alpha\ell_{\delta\delta}=(4\mu_2-\lambda\mu_1)\tilde X^\T\tilde X,\qquad \E\,\partial_\lambda\ell_{\delta\delta}=\mu_1\tilde X^\T\tilde X,
\]
so the traces are $p(4\mu_2-\lambda\mu_1)/a$ and $p\mu_1/a$, and the terms sum to
\[
\frac{p\,\mu_1\{(4\mu_2-\lambda\mu_1)-a\}}{2a\,n\,(av-\mu_1^2)}=\frac pn\,\frac{\mu_1\mu_2}{a(av-\mu_1^2)}=\frac pn\,b(\lambda),
\]
because $4\mu_2-\lambda\mu_1-a=3\mu_2-\lambda\mu_1-1=2\mu_2$ by $\mu_2=1+\lambda\mu_1$.

(ii) Let $\pi(\theta)=-\tfrac p2\log a(\lambda)$, so that, with probability tending to one, $\hat\theta_A$ exists and solves $U(\theta)+\nabla\pi(\theta)=0$, and $\hat\theta_A-\theta_0=O_p(n^{-1/2})$, by (iv), proved below, and Theorem~\ref{thm:global}. The function $\nabla\pi$ depends only on $\lambda$ and $\nabla^2\pi$ is bounded on $B_{\rho_0}$, so $\nabla\pi(\hat\theta_A)=\nabla\pi(\theta_0)+O_p(n^{-1/2})$, and the conditions above hold with $d=\nabla\pi(\theta_0)$. By \eqref{eq:cs-bias} and (i), the second-order bias of the $\lambda$ component is that of $\hat\lambda$ plus $\mathcal K^{\lambda\lambda}\{-\tfrac p2a'(\lambda)/a(\lambda)\}=-\tfrac pn\,a'/\{2(av-\mu_1^2)\}$, and $b(\lambda)-a'/\{2(av-\mu_1^2)\}=b_A(\lambda)$.

(iii) The covariates are centered, so the $(\delta,\varphi)$ blocks of $\mathcal I(\theta)$ and of $\mathcal I_\infty(\theta_0)$ are zero (\eqref{eq:info} and Proposition~\ref{prop:class-inf}(a)). Let $\nu$ and $\rho'$ be as in Step~7 of the proof of Theorem~\ref{thm:global}, and let $\mathcal B_\varphi=\{\varphi:\|\varphi-\varphi_0\|\le\rho'/4\}$. We work on the event, of probability tending to one, on which $\|n^{-1}\nabla^2\ell(\theta)+\mathcal I_\infty(\theta_0)\|\le\nu/2$ for all $\theta\in B_{\rho'}$ (Step~7), so that $-\nabla^2\ell\succeq n(\nu/2)I$ on $B_{\rho'}$, and on which $\|n^{-1}U_\delta(\theta_0)\|\le\nu\rho'/24$, $\|\hat\theta_n-\theta_0\|\le\rho'/8$ and $\bar S_n\le2\{1+\mu_2(\lambda_0)\}$.

\emph{Inner maximization.} For $\varphi\in\mathcal B_\varphi$, the section $S_\varphi=\{\delta:(\varphi,\delta)\in B_{\rho'}\}$ is the closed ball about $\delta_0$ of radius $r_\varphi=(\rho'^2-\|\varphi-\varphi_0\|^2)^{1/2}\ge(\sqrt{15}/4)\rho'>2\rho'/3$, and $-\nabla^2_{\delta\delta}\ell\succeq n(\nu/2)I$ on it. Because the $(\delta,\varphi)$ block of $\mathcal I_\infty(\theta_0)$ is zero, the $(\delta,\varphi)$ block of $n^{-1}\nabla^2\ell$ has norm at most $\nu/2$ on $B_{\rho'}$. Integrating it along the segment from $\theta_0$ to $(\varphi,\delta_0)$ gives, for $k_\varphi=n^{-1}\nabla_\delta\ell(\varphi,\delta_0)$, $\|k_\varphi\|\le\|n^{-1}U_\delta(\theta_0)\|+(\nu/2)(\rho'/4)\le\nu\rho'/6$. For $\|\delta-\delta_0\|=r_\varphi$, strong concavity gives
\[
\ell(\varphi,\delta)-\ell(\varphi,\delta_0)\le n\|\delta-\delta_0\|\big\{\|k_\varphi\|-(\nu/4)\|\delta-\delta_0\|\big\}<0,
\]
since $(\nu/4)r_\varphi>\nu\rho'/6$. Hence the maximum of $\ell(\varphi,\cdot)$ over $S_\varphi$ is attained at an interior point $\hat\delta_\varphi$, which is a zero of $\nabla_\delta\ell(\varphi,\cdot)$ and, by strict concavity, the only zero in $S_\varphi$. The point $(\varphi,\hat\delta_\varphi)$ is interior to $B_{\rho'}$ and $\nabla^2_{\delta\delta}\ell$ is nonsingular there; by the implicit function theorem, for $\varphi^\ast$ near $\varphi$, $\nabla_\delta\ell(\varphi^\ast,\cdot)$ has a zero that depends infinitely differentiably on $\varphi^\ast$ and, for $\varphi^\ast\in\mathcal B_\varphi$ close enough to $\varphi$, lies in $S_{\varphi^\ast}$, so that it equals $\hat\delta_{\varphi^\ast}$. Thus $\varphi\mapsto\hat\delta_\varphi$ is infinitely differentiable on $\mathcal B_\varphi$, with $\partial\hat\delta_\varphi/\partial\varphi^\T=-\ell_{\delta\delta}^{-1}\ell_{\delta\varphi}$, and $j_{\delta\delta}(\varphi,\hat\delta_\varphi)\succeq n(\nu/2)I$. Consequently $\pi_O(\varphi)=-\tfrac12\log\det j_{\delta\delta}(\varphi,\hat\delta_\varphi)$ is well defined and infinitely differentiable on $\mathcal B_\varphi$.

\emph{Bounds on $\pi_O$.} Write $j=j_{\delta\delta}(\varphi,\hat\delta_\varphi)$ and $d/d\varphi_s$ for the derivative along $\varphi\mapsto(\varphi,\hat\delta_\varphi)$, so that $d\ell_{\delta\delta}/d\varphi_s=\partial_s\ell_{\delta\delta}+\sum_u\partial_{\delta_u}\ell_{\delta\delta}\,\partial_s\hat\delta_{\varphi,u}$. Then, for $s,t$ in $\varphi$,
\[
\partial_s\pi_O=\tfrac12\operatorname{tr}\Big\{j^{-1}\frac{d\ell_{\delta\delta}}{d\varphi_s}\Big\},\qquad
\partial_t\partial_s\pi_O=\tfrac12\operatorname{tr}\Big\{j^{-1}\frac{d\ell_{\delta\delta}}{d\varphi_t}j^{-1}\frac{d\ell_{\delta\delta}}{d\varphi_s}\Big\}+\tfrac12\operatorname{tr}\Big\{j^{-1}\frac{d^2\ell_{\delta\delta}}{d\varphi_td\varphi_s}\Big\}.
\]
For a $k$-way array of partial derivatives, let $\|\cdot\|$ denote its norm as a multilinear form on Euclidean spaces; it is at most $(p+2)^{k/2}$ times the largest absolute entry. By the derivative bounds, $K_n=(p+2)^2C_0\bar S_n$ bounds on $B_{\rho'}\subset B_{\rho_0}$ the norms of $n^{-1}$ times the arrays of partial derivatives of $\ell$ of orders two to four, and of their subarrays. On $\mathcal B_\varphi$, $\|j^{-1}\|\le2/(n\nu)$ and $\|\ell_{\delta\varphi}\|\le n\nu/2$, so $\|\partial\hat\delta_\varphi/\partial\varphi^\T\|\le1$. Hence $\|d\ell_{\delta\delta}/d\varphi_s\|\le\|\partial_s\ell_{\delta\delta}\|+\|\nabla_\delta\ell_{\delta\delta}\|\,\|\partial_s\hat\delta_\varphi\|\le2nK_n$, and, since $|\operatorname{tr}(AB)|\le p\|A\|\|B\|$ for $p\times p$ matrices,
\[
|\partial_s\pi_O|\le\frac p2\cdot\frac2{n\nu}\cdot2nK_n=\frac{2pK_n}\nu .
\]
The second derivatives of $\hat\delta_\varphi$ are $-\ell_{\delta\delta}^{-1}(d\ell_{\delta\varphi}/d\varphi_t)+\ell_{\delta\delta}^{-1}(d\ell_{\delta\delta}/d\varphi_t)\ell_{\delta\delta}^{-1}\ell_{\delta\varphi}$; as for $d\ell_{\delta\delta}/d\varphi_s$, $\|d\ell_{\delta\varphi}/d\varphi_t\|\le2nK_n$, so these second derivatives have norm at most $(2/(n\nu))2nK_n+(2/(n\nu))2nK_n(2/(n\nu))(n\nu/2)=8K_n/\nu$. Differentiating $d\ell_{\delta\delta}/d\varphi_s=\partial_s\ell_{\delta\delta}+\sum_u\partial_{\delta_u}\ell_{\delta\delta}\,\partial_s\hat\delta_{\varphi,u}$ along the same path gives a sum of four arrays of fourth derivatives of $\ell$, contracted with at most two first derivatives of $\hat\delta_\varphi$, and one array of third derivatives contracted with a second derivative of $\hat\delta_\varphi$, so that
\[
\Big\|\frac{d^2\ell_{\delta\delta}}{d\varphi_td\varphi_s}\Big\|\le nK_n\Big(4+\frac{8K_n}\nu\Big),
\]
and therefore
\[
|\partial_t\partial_s\pi_O|\le\frac p2\Big(\frac2{n\nu}\Big)^2(2nK_n)^2+\frac p2\cdot\frac2{n\nu}\cdot nK_n\Big(4+\frac{8K_n}\nu\Big)=p\Big(\frac{16K_n^2}{\nu^2}+\frac{4K_n}\nu\Big).
\]
Since $\varphi$ has two coordinates, $\sup_{\mathcal B_\varphi}(\|\nabla\pi_O\|+\|\nabla^2\pi_O\|)\le C_1(1+\bar S_n)^2$, with $C_1$ depending only on $p$, $\nu$ and $C_0$; this is $O_p(1)$.

\emph{Profile and maximizer.} Let $\ell_{\rm pr}(\varphi)=\ell(\varphi,\hat\delta_\varphi)$ for $\varphi\in\mathcal B_\varphi$. Since $\nabla_\delta\ell=0$ at $(\varphi,\hat\delta_\varphi)$, $\nabla\ell_{\rm pr}(\varphi)=\nabla_\varphi\ell(\varphi,\hat\delta_\varphi)$ and $\nabla^2\ell_{\rm pr}=\ell_{\varphi\varphi}-\ell_{\varphi\delta}\ell_{\delta\delta}^{-1}\ell_{\delta\varphi}$, the Schur complement of $\ell_{\delta\delta}$ in $\nabla^2\ell$. The inverse of the Schur complement of $-\ell_{\delta\delta}$ in $-\nabla^2\ell$ is the $\varphi$ block of $(-\nabla^2\ell)^{-1}\preceq\{2/(n\nu)\}I$, so $\nabla^2\ell_{\rm pr}\preceq-n(\nu/2)I$ on $\mathcal B_\varphi$. Since $\|\hat\theta_n-\theta_0\|\le\rho'/8$, $\hat\varphi_n$ is interior to $\mathcal B_\varphi$ and $\hat\delta_n$ is a zero of $\nabla_\delta\ell(\hat\varphi_n,\cdot)$ in $S_{\hat\varphi_n}$, so $\hat\delta_n=\hat\delta_{\hat\varphi_n}$ and $\nabla\ell_{\rm pr}(\hat\varphi_n)=\nabla_\varphi\ell(\hat\theta_n)=0$. By Taylor's theorem, $\ell_{\rm pr}(\varphi)\le\ell_{\rm pr}(\hat\varphi_n)-n(\nu/4)\|\varphi-\hat\varphi_n\|^2$ on $\mathcal B_\varphi$. The adjusted profile $\ell_{\rm pr}+\pi_O$ has Hessian at most $\{-n\nu/2+\sup_{\mathcal B_\varphi}\|\nabla^2\pi_O\|\}I$, which is negative definite with probability tending to one, and for $\varphi\in\partial\mathcal B_\varphi$, where $\|\varphi-\hat\varphi_n\|\ge\rho'/8$,
\[
(\ell_{\rm pr}+\pi_O)(\varphi)-(\ell_{\rm pr}+\pi_O)(\hat\varphi_n)\le-n\frac\nu4\Big(\frac{\rho'}8\Big)^2+\frac{\rho'}2\sup_{\mathcal B_\varphi}\|\nabla\pi_O\|,
\]
which is negative with probability tending to one. On that event, $\ell_{\rm pr}+\pi_O$ is strictly concave on $\mathcal B_\varphi$ and attains its maximum over $\mathcal B_\varphi$ at an interior point, which is therefore its unique maximizer $\hat\varphi_O$ in $\mathcal B_\varphi$. The point $\hat\theta_O=(\hat\varphi_O,\hat\delta_{\hat\varphi_O})\in B_{\rho'}$ satisfies $U_\delta(\hat\theta_O)=0$ and $U_\varphi(\hat\theta_O)+\nabla\pi_O(\hat\varphi_O)=0$. As in the proof of (iv), the strong concavity of $\ell$ on $B_{\rho'}$ gives $n(\nu/2)\|\hat\theta_O-\hat\theta_n\|^2\le-\{U(\hat\theta_O)-U(\hat\theta_n)\}^\T(\hat\theta_O-\hat\theta_n)\le\sup_{\mathcal B_\varphi}\|\nabla\pi_O\|\,\|\hat\theta_O-\hat\theta_n\|$, so $\|\hat\theta_O-\hat\theta_n\|\le2\sup_{\mathcal B_\varphi}\|\nabla\pi_O\|/(n\nu)=O_p(n^{-1})$; in particular $\hat\theta_O-\theta_0=O_p(n^{-1/2})$.

\emph{Bias.} By strong concavity of $\ell(\varphi_0,\cdot)$ on $S_{\varphi_0}$, $n(\nu/2)\|\hat\delta_{\varphi_0}-\delta_0\|^2\le U_\delta(\theta_0)^\T(\hat\delta_{\varphi_0}-\delta_0)$, so $\vartheta_0=(\varphi_0,\hat\delta_{\varphi_0})$ satisfies $\vartheta_0-\theta_0=O_p(n^{-1/2})$. By the derivative bounds and Chebyshev's inequality at $\theta_0$, $j_{\delta\delta}(\vartheta_0)=\mathcal I_{\delta\delta}+O_p(n^{1/2})$, $\partial_s\ell_{\delta\delta}(\vartheta_0)=\E\,\partial_s\ell_{\delta\delta}(\theta_0)+O_p(n^{1/2})$ and $\ell_{\delta s}(\vartheta_0)=O_p(n^{1/2})$, the last because $\E\ell_{\delta s}(\theta_0)=0$. Hence, at $\varphi_0$, $j^{-1}=\mathcal I_{\delta\delta}^{-1}+j^{-1}(\mathcal I_{\delta\delta}-j)\mathcal I_{\delta\delta}^{-1}=\mathcal I_{\delta\delta}^{-1}+O_p(n^{-3/2})$, $\partial_s\hat\delta_{\varphi_0}=-\ell_{\delta\delta}^{-1}\ell_{\delta s}=O_p(n^{-1/2})$, and
\[
\partial_s\pi_O(\varphi_0)=d_s+O_p(n^{-1/2}),\qquad d_s=\tfrac12\operatorname{tr}\{\mathcal I_{\delta\delta}^{-1}\E\,\partial_s\ell_{\delta\delta}(\theta_0)\},
\]
where, by (i), $d_\alpha=p(4\mu_2-\lambda\mu_1)/(2a)$ and $d_\lambda=p\mu_1/(2a)$ do not depend on $n$. Since $\mathcal B_\varphi$ is convex and $\sup_{\mathcal B_\varphi}\|\nabla^2\pi_O\|=O_p(1)$, $\nabla\pi_O(\hat\varphi_O)=\nabla\pi_O(\varphi_0)+O_p(n^{-1/2})=d_\varphi+O_p(n^{-1/2})$. Thus $\hat\theta_O$ satisfies the conditions of the expansion, with $d$ equal to $d_\varphi=(d_\alpha,d_\lambda)$ in the $\varphi$ coordinates and to zero in the $\delta$ coordinates. By \eqref{eq:cs-bias}, the second-order bias of the $\lambda$ component is that of $\hat\lambda$ plus $\sum_{s\in\varphi}\mathcal K^{\lambda s}d_s$, which by the computation in (i) equals $-p\,b(\lambda)/n$. The second-order bias is therefore $b_0(\lambda)/n$.

(iv) Suppose that Assumption~\ref{ass:design} holds and the maximum likelihood estimator does not exist. If $p=0$, $\ell_A=\ell$ and there is nothing to prove; let $p\ge1$. By Theorem~\ref{thm:exist-reg}(iv), $\sup\ell=\ell_E(\hat\delta_E)$, $R(\hat\delta_E)\ge2$ and the supremum is not attained. By Theorem~\ref{thm:exist-iid}(ii) applied to $w(\hat\delta_E)$, there are $(\sigma_k,\lambda_k)$ with $\lambda_k\to-\infty$ and $\ell(\hat\delta_E,\sigma_k,\lambda_k)\to\sup\ell$. Since $a(\lambda)>1$ for all $\lambda$ and $a(\lambda)\to1$ as $\lambda\to-\infty$ (Section~\ref{app:expansions}), $\ell_A<\ell\le\sup\ell$ everywhere while $\ell_A(\hat\delta_E,\sigma_k,\lambda_k)\to\sup\ell$; hence $\sup\ell_A=\sup\ell$ is not attained.

Now assume the conditions of Theorem~\ref{thm:global}, and let $\mathcal U$, $\varpi$, $L_0$, $\nu$ and $\rho'$ be as in Steps~7 and 8 of its proof, so that, with probability tending to one, $\sup_{\theta\notin\mathcal U}\ell\le n(L_0-2\varpi)$, $\ell(\theta_0)\ge n(L_0-\varpi)$, $\mathcal U$ corresponds to a subset of $B_{\rho'}$ and $\nabla^2\ell\preceq-n(\nu/2)I$ on $B_{\rho'}$. Since $\log a>0$, $\sup_{\theta\notin\mathcal U}\ell_A\le n(L_0-2\varpi)<n(L_0-\varpi)-\tfrac p2\log a(\lambda_0)\le\ell_A(\theta_0)$ for $n>p\log a(\lambda_0)/(2\varpi)$. Hence $\ell_A$ attains its maximum on $\bar{\mathcal U}$ and all its maximizers lie in $\mathcal U$. With $C_a$ and $C_a'$ the suprema of $|(\log a)'|$ and $|(\log a)''|$ over $[\lambda_0-\rho',\lambda_0+\rho']$, $\nabla^2\ell_A\preceq-n(\nu/2)I+\tfrac p2C_a'I\prec0$ on $B_{\rho'}$ for large $n$, so the maximizer $\hat\theta_A$ is unique. Finally, $U(\hat\theta_n)=0$ and $U(\hat\theta_A)=\tfrac p2(\log a)'(\hat\lambda_A)e_{p+2}$, where $e_{p+2}$ is the last unit vector. By the strong concavity of $\ell$ on $B_{\rho'}$, with $u=\hat\theta_A-\hat\theta_n$, $n(\nu/2)\|u\|^2\le-\{U(\hat\theta_A)-U(\hat\theta_n)\}^\T u\le\tfrac p2C_a\|u\|$, so $\|u\|\le pC_a/(n\nu)$. \qed

\subsubsection{Proof of Proposition~\ref{prop:penalty} and properties of $P_J$ and $P_{AJ}$}

(i) Let $M=\sup\ell$, which is finite by Theorem~\ref{thm:exist-reg}(i), fix $\theta^*=(\gamma^*,\lambda^*)$ and let $\ell^*=\ell_P(\theta^*)$. Since $\ell_P\le M+P(\lambda)$ and $P(\lambda)\to-\infty$ as $\lambda\to-\infty$, there is $\lambda_1$ such that $\ell_P<\ell^*$ whenever $\lambda<\lambda_1$. For $\lambda\ge1$ write $s_i=z_ie^{-x_i^\T\gamma}/\lambda$, so that $-x_i^\T\gamma=\log\lambda+\log s_i-\log z_i$ and
\[
\ell(\gamma,\lambda)=-\frac{\lambda^2}2\sum_i(s_i-1)^2+\sum_i\log s_i+n\log\lambda-\sum_i\log z_i-n\log\Phi(\lambda)-\frac n2\log(2\pi).
\]
With $\kappa=\sup_{s>0}\{\log s-(s-1)^2/4\}<\infty$, $-\tfrac{\lambda^2}4(s_i-1)^2+\log s_i\le\kappa$ for $\lambda\ge1$, so $\ell(\gamma,\lambda)\le-\tfrac{\lambda^2}4\sum_i(s_i-1)^2+n\log\lambda+C$, with $C$ not depending on $(\gamma,\lambda)$. Since the first column of $X$ is $\mathbf 1$, $s_i=z_ie^{-x_i^\T\gamma'}$ with $\gamma'=\gamma+e_1\log\lambda$, and $c=\inf_{\gamma'}\sum_i(z_ie^{-x_i^\T\gamma'}-1)^2>0$: otherwise $X\gamma'_k\to(\log z_1,\dots,\log z_n)^\T$ along a sequence, so that this vector lies in the closed column space of $X$, contradicting Assumption~\ref{ass:design}(b). Hence $\sup_\gamma\ell_P(\gamma,\lambda)\le-c\lambda^2/4+n\log\lambda+C+P(\lambda)\to-\infty$ as $\lambda\to\infty$, and there is $\lambda_2$ such that $\ell_P<\ell^*$ whenever $\lambda>\lambda_2$. For $\lambda\in[\lambda_1,\lambda_2]$, $(v_i-\lambda)^2\ge v_i^2/2-\lambda^2$ gives $\ell(\gamma,\lambda)\le g(\gamma)+C'$, with $g(\gamma)=\sum_i\{-\tfrac14z_i^2e^{-2x_i^\T\gamma}-x_i^\T\gamma\}$ and $C'$ not depending on $\gamma$. As in the proof of Lemma~\ref{lem:profile}(i), $g$ is strictly concave and tends to $-\infty$ along every ray, so its upper level sets are compact. Therefore $\{\theta:\ell_P(\theta)\ge\ell^*\}$ is a closed subset of a compact set, and the continuous function $\ell_P$ attains its maximum on it.

\emph{The penalties $P_J$ and $P_{AJ}$.} By Section~\ref{app:expansions}, $a(\lambda)\downarrow1$ and $av-\mu_1^2\sim4|\lambda|^{-6}$ as $\lambda\to-\infty$, and $a(\lambda)\sim\lambda^2$ and $av-\mu_1^2\to2$ as $\lambda\to\infty$. Hence $\log a(\lambda)\to0$ and $\tfrac12\log(av-\mu_1^2)\to-\infty$ as $\lambda\to-\infty$, while $\log a(\lambda)=O(\log\lambda)$ and $\log(av-\mu_1^2)$ is bounded as $\lambda\to\infty$. Both penalties therefore satisfy the conditions of (i). Being continuous and tending to $-\infty$ as $\lambda\to-\infty$, both are bounded above on $(-\infty,0]$; since $\log a>0$, $\log a(\lambda)=O(\log\lambda)$ and $\log(av-\mu_1^2)$ is bounded as $\lambda\to\infty$, both are at most $C(1+\log\lambda)$ for $\lambda\ge1$.

(ii) The proof of Proposition~\ref{prop:bias}(iv) applies with $-\tfrac p2\log a$ replaced by $P$. With $\mathcal U$, $\varpi$, $L_0$, $\nu$ and $\rho'$ as there, $P$ is bounded on the compact closure of $\mathcal U$, so for large $n$, with probability tending to one, $\ell_P$ is below $\ell_P(\theta_0)$ on the boundary of $\mathcal U$, strictly concave on $B_{\rho'}$, and has a unique maximizer $\hat\theta_P$ in $\mathcal U$, with $\|\hat\theta_P-\hat\theta_n\|\le2\sup_{\bar{\mathcal U}}|P'|/(n\nu)$. Suppose now that $P$ is bounded above on $(-\infty,0]$ and $P(\lambda)\le C_P(1+\log\lambda)$ for $\lambda\ge1$. By the proof of (i), for $\lambda\ge1$, $\sup_\gamma\ell(\gamma,\lambda)\le-c\lambda^2/4+n\log\lambda+C$, with $C=n\kappa-\sum_i\log z_i-n\log\Phi(1)-\tfrac n2\log(2\pi)$ and $c=\inf_{\gamma'}\sum_i(z_ie^{-x_i^\T\gamma'}-1)^2$. Minimizing first over the factor $e^{-\alpha'}$ common to all terms, $\min_{k>0}\sum_i(kw_i-1)^2=n\{R(\delta)-1\}/R(\delta)$ with $w_i=w_i(\delta)$, so that $c\ge n c_0/(1+c_0)$ on the event of Lemma~\ref{lem:Rbound}, with $c_0$ the constant there; moreover $C/n=O_p(1)$. Hence there is $\Lambda\ge1$ such that, with probability arbitrarily close to one for all large $n$, $\ell_P(\gamma,\lambda)\le n(L_0-2\varpi)$ for all $\gamma$ and $\lambda\ge\Lambda$. On $\{\lambda<\Lambda\}$, $P$ is bounded above by some $B_\Lambda$, so $\sup\{\ell_P(\theta):\theta\notin\mathcal U,\lambda<\Lambda\}\le n(L_0-2\varpi)+B_\Lambda$. Both bounds are below $\ell_P(\theta_0)\ge n(L_0-\varpi)+P(\lambda_0)$ for large $n$, so $\hat\theta_P$ is the global maximizer. The second-order bias follows as in the proof of Proposition~\ref{prop:bias}(ii) with $\pi=P$: the shape component of $\mathcal I(\theta_0)^{-1}\nabla P(\theta_0)$ is $\mathcal K^{\lambda\lambda}P'(\lambda)=a(\lambda)P'(\lambda)/[n\{a(\lambda)v(\lambda)-\mu_1(\lambda)^2\}]$, and this holds whether or not the covariates are centered, since the $(\lambda,\lambda)$ element of $\mathcal I_\infty(\theta)^{-1}$ is $a/(av-\mu_1^2)$ in either case. \qed

\section{Simulation Study}\label{sec:S-sim}

Under the correctly specified UTPN log-log model, Study A measures how often the boundary difficulty of Section~\ref{sec:utpn} arises, with up to ten correlated covariates, and how it affects estimation and inference; Study B compares maximum likelihood for $\lambda$ with the adjusted likelihood and the penalties of Section~\ref{sec:adjusted}. Study C compares estimated conditional quantiles from parametric and distribution-free methods when the link or the distribution is misspecified, under contamination, and when covariate effects vary with the quantile level. Additional results are given.

\subsection{Design}\label{sec:sim-design}

\paragraph{Studies A and B.} Data are generated from the UTPN log-log model \eqref{eq:gamma-param}, $Z_i=-\log Y_i\sim\mathrm{TPN}(\sigma_i,\lambda)$ with $\log\sigma_i=\alpha+\tilde x_i^\T\delta$ and intercept $\alpha=-1$. In each setting the covariates are generated once and kept fixed across replicates. They are obtained from $p$ latent standard normal vectors with exchangeable correlation $\rho$: the first $\lceil p/2\rceil$ are used as continuous covariates and the others are dichotomized at zero, and all are centered. The slopes alternate in sign, starting with a positive one, and their magnitudes alternate between $0.5/\sqrt p$ and $0.3/\sqrt p$; the slopes of the binary covariates, whose standard deviation is about $0.5$, are doubled, so that the variability of the linear predictor does not grow with $p$. For $p=1$ the single covariate is continuous and $\delta=0.5$. Estimates are computed by quasi-Newton maximization from four starting values of $\lambda$, refined by Newton's method. Existence of the maximum likelihood estimator is classified as in Remark~\ref{rem:check}: it holds by Theorem~\ref{thm:exist-reg}(iii) when $R(\hat\delta_E)<2$; otherwise it is certified, by Theorem~\ref{thm:exist-reg}(iv), when the log-likelihood at the optimizer or on a grid of $133$ values of $\lambda$ in $[-200,4]$ exceeds $\ell_E(\hat\delta_E)$ by more than $10^{-6}$, and nonexistence is otherwise indicated numerically but not proved. Existence of the adjusted estimator is classified by the same comparison. Wald intervals use the expected information of Proposition~\ref{prop:info}. The complete procedure is given in Section~\ref{app:sim-procedure}.

Study A has $p\in\{1,5,10\}$, $\rho\in\{0,0.5,0.8\}$ for $p>1$ and $\rho=0$ for $p=1$, $\lambda\in\{-1,0.75,3\}$ and $n\in\{50,100,200,500\}$, that is, $84$ settings, with $500$ replicates each. Study B uses the same model with $\rho=0$, $p\in\{5,10\}$, $\lambda\in\{-1,0.75,3\}$, $n\in\{50,100,200\}$ and $300$ replicates per setting, with covariates drawn independently of those of Study A.

\paragraph{Study C.} In each replicate, $x_i\sim N(0,1)$ and $b_i\sim\mathrm{Bernoulli}(0.5)$ are drawn independently, and responses are generated from six models: (1) UTPN log-log, $\log\sigma_i=-1+0.4x_i-0.3b_i$ and $\lambda=0.75$; (2) UTPN with logit link at $\tau_0=0.5$, median $\mu_i$ with $\logit(\mu_i)=0.3+0.8x_i-0.5b_i$ and $\lambda=0.75$; (3) Kumaraswamy quantile regression \citep{O15} with the same median and shape parameter $3$; (4) beta regression \citep{ferrari2004beta} with $\logit\{\E(Y_i)\}=0.3+0.6x_i-0.4b_i$ and precision $10$; (5) model (1) with $5\%$ of the responses replaced by values uniform on $(0.001,0.02)$; (6) a location-scale model for $\log Z_i$ with quantile-varying effects,
\[
\log Z_i=-1+0.4x_i-0.3b_i+e^{kx_i}\varepsilon_i,\qquad \varepsilon_i=\log W_i,\quad W_i\sim\mathrm{TPN}(1,0.75),
\]
with $k\in\{0,0.1,0.2\}$, that is, $Z_i=\sigma_iW_i^{s_i}$ with $\sigma_i$ as in model (1) and $s_i=e^{kx_i}$. For $k=0$, model (6) is model (1). For $k\neq0$ the conditional quantiles are not linear in $x$ on the log-log scale; their slopes in $x$ at $x=0$ range from $-0.48$ at $\tau=0.1$ to $-0.26$ at $\tau=0.9$ for $k=0.1$, and from $-0.56$ to $-0.11$ for $k=0.2$, so that neither the UTPN log-log model nor linear quantile regression of $\loglog(y)$ is correctly specified (Section~\ref{app:sim-details}). For $n\in\{100,300\}$ and $300$ replicates, we compare five methods: the UTPN log-log model (single fit, all quantiles from \eqref{eq:zeta}); the UTPN and Kumaraswamy models with the logit link, fitted separately at $\tau_0=\tau$ for each level $\tau$, as in \citet{O15} and \citet{H08}; and linear quantile regression (LQR) of $\logit(y)$ and of $\loglog(y)$ \citep{A01}, with the fitted values transformed back to the unit interval. The criterion is the root mean squared difference between the estimated and true conditional quantiles at the $n$ design points, averaged over replicates, for $\tau\in\{0.1,0.5,0.9\}$. Under (5) the target is the quantile of the uncontaminated model. No replicate is excluded in Study C. Existence of the UTPN log-log estimator is classified in every replicate as in Studies A and B: under models (1) to (4) and (6), $R(\hat\delta_E)<2$ in all replicates, so that the estimator exists by Theorem~\ref{thm:exist-reg}(iii), whereas under model (5) nonexistence is indicated numerically in all of them, and the values reported for the UTPN log-log model are, to the precision of the tables, those of the boundary fit, whose quantiles are $Q_\tau(x_i)=\tau^{\,m_1(\hat\delta_E)\exp(\tilde x_i^\T\hat\delta_E)}$ (Section~\ref{app:sim-procedure}).

\subsection{Study A: estimation and existence under correct specification}\label{sec:sim-A}

\begin{figure}[!htbp]
\centering
\includegraphics[width=\textwidth]{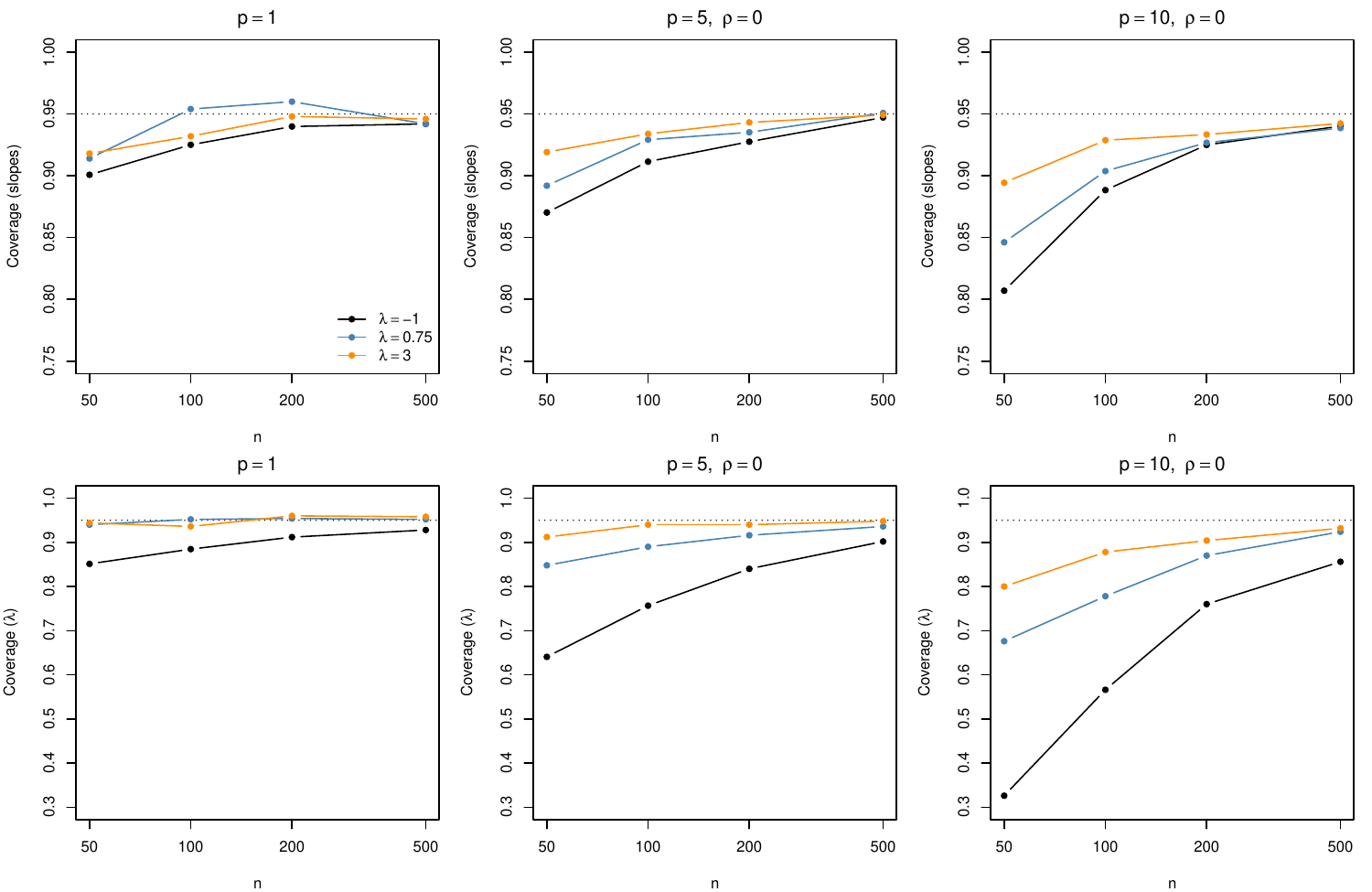}
\caption{Study A, $\rho=0$: empirical coverage of nominal $95\%$ Wald intervals based on the expected information (Proposition~\ref{prop:info}) for the slopes (top, average over the slopes) and for $\lambda$ (bottom), as a function of $n$, for $p=1,5,10$ covariates and $\lambda=-1,0.75,3$. The dotted line is the nominal level. Replicates in which nonexistence of the maximum likelihood estimator is indicated numerically (Section~\ref{sec:sim-design}) are excluded.}
\label{fig:simA}
\end{figure}

Table~\ref{tab:simA} and Figure~\ref{fig:simA} summarize the results for $\rho=0$ (Table~\ref{tab:simA-rho} for $\rho=0.8$; a detailed account is in Section~\ref{app:sim-details}); replicates in which nonexistence of the estimator is indicated numerically are excluded. The slope estimators are nearly unbiased, with average absolute bias at most $0.021$ in all settings but one, and their root mean squared error exceeds the asymptotic value of Proposition~\ref{prop:info} by at most $13\%$ for $n\ge100$. Their Wald intervals undercover for small $n$ and large $p$, with coverage between $0.80$ and $0.89$ for $p=10$ and $n=50$, and cover at least $0.92$ for $n\ge200$. As Proposition~\ref{prop:bias}(i) predicts, the shape estimator has a positive bias that grows with $p$ and decreases with $n$ ($0.07$, $0.26$ and $0.51$ for $\lambda=0.75$, $n=50$ and $p=1,5,10$), and its Wald intervals undercover severely when $p/n$ is large, down to $0.33$. In $41\,941$ of the $42\,000$ data sets $R(\hat\delta_E)<2$, so that the maximum likelihood estimator exists by Theorem~\ref{thm:exist-reg}(iii); in the other $59$ nonexistence is indicated numerically, at most $3.2\%$ of a setting ($p=1$, $\lambda=-1$, $n=50$) and never with $\lambda\in\{0.75,3\}$. In a separate design with one covariate, delta-method intervals for $Q_\tau(x)$ cover between $0.90$ and $0.95$ for $n=50$ and between $0.93$ and $0.96$ for $n=200$ (Section~\ref{app:deltacov}).

\begin{table}[!htbp]
\centering
\small
\caption{Study A, $\rho=0$, $n\in\{50,200,500\}$, $500$ replicates. Slopes: average over the slopes of the absolute bias (Abs.\ bias), of the root mean squared error (RMSE) with the asymptotic RMSE from Proposition~\ref{prop:info} in parentheses, and of the coverage (Cov.) of nominal $95\%$ Wald intervals. Shape: bias, median bias, RMSE and Wald coverage for $\lambda$. Replicates in which nonexistence of the maximum likelihood estimator is indicated numerically (Section~\ref{sec:sim-design}) are excluded. For $\lambda=-1$ and $n=50$, the root mean squared error of $\hat\lambda$ is dominated by single data sets near the boundary (Section~\ref{sec:sim-A}).}
\label{tab:simA}
\begin{tabular}{rrr ccc cccc}
\toprule
$\lambda$ & $p$ & $n$ & \multicolumn{3}{c}{Slopes} & \multicolumn{4}{c}{$\lambda$}\\
\cmidrule(lr){4-6}\cmidrule(lr){7-10}
 & & & Abs.\ bias & RMSE (asympt.) & Cov. & Bias & Med.\ bias & RMSE & Cov.\\
\midrule
$-1$ & 1 & 50 & 0.011 & 0.118 (0.110) & 0.90 & $-0.05$ & 0.37 & 2.27 & 0.85 \\
 & 1 & 200 & 0.001 & 0.062 (0.060) & 0.94 & $-0.05$ & 0.06 & 0.74 & 0.91 \\
 & 1 & 500 & 0.003 & 0.038 (0.037) & 0.94 & $-0.05$ & 0.00 & 0.46 & 0.93 \\
 & 5 & 50 & 0.011 & 0.198 (0.180) & 0.87 & 0.47 & 0.89 & 4.25 & 0.64 \\
 & 5 & 200 & 0.003 & 0.086 (0.083) & 0.93 & 0.20 & 0.30 & 0.66 & 0.84 \\
 & 5 & 500 & 0.001 & 0.051 (0.052) & 0.95 & 0.07 & 0.13 & 0.44 & 0.90 \\
 & 10 & 50 & 0.017 & 0.250 (0.212) & 0.81 & 1.29 & 1.47 & 1.60 & 0.33 \\
 & 10 & 200 & 0.003 & 0.093 (0.089) & 0.93 & 0.40 & 0.49 & 0.68 & 0.76 \\
 & 10 & 500 & 0.002 & 0.057 (0.056) & 0.94 & 0.16 & 0.22 & 0.43 & 0.86 \\
$0.75$ & 1 & 50 & 0.003 & 0.108 (0.096) & 0.91 & 0.07 & 0.12 & 0.48 & 0.94 \\
 & 1 & 200 & 0.003 & 0.043 (0.044) & 0.96 & 0.01 & 0.02 & 0.22 & 0.95 \\
 & 1 & 500 & 0.000 & 0.028 (0.027) & 0.94 & 0.00 & 0.00 & 0.14 & 0.95 \\
 & 5 & 50 & 0.007 & 0.143 (0.127) & 0.89 & 0.26 & 0.32 & 0.50 & 0.85 \\
 & 5 & 200 & 0.003 & 0.063 (0.060) & 0.94 & 0.07 & 0.08 & 0.22 & 0.92 \\
 & 5 & 500 & 0.003 & 0.037 (0.037) & 0.95 & 0.04 & 0.05 & 0.15 & 0.94 \\
 & 10 & 50 & 0.008 & 0.171 (0.143) & 0.85 & 0.51 & 0.54 & 0.64 & 0.68 \\
 & 10 & 200 & 0.003 & 0.067 (0.064) & 0.93 & 0.13 & 0.14 & 0.25 & 0.87 \\
 & 10 & 500 & 0.001 & 0.041 (0.040) & 0.94 & 0.06 & 0.07 & 0.15 & 0.92 \\
$3$ & 1 & 50 & 0.000 & 0.052 (0.050) & 0.92 & 0.10 & 0.09 & 0.39 & 0.94 \\
 & 1 & 200 & 0.001 & 0.022 (0.022) & 0.95 & 0.02 & 0.02 & 0.17 & 0.96 \\
 & 1 & 500 & 0.000 & 0.013 (0.013) & 0.95 & 0.00 & 0.00 & 0.11 & 0.96 \\
 & 5 & 50 & 0.003 & 0.069 (0.065) & 0.92 & 0.22 & 0.19 & 0.45 & 0.91 \\
 & 5 & 200 & 0.001 & 0.031 (0.031) & 0.94 & 0.05 & 0.05 & 0.19 & 0.94 \\
 & 5 & 500 & 0.000 & 0.019 (0.019) & 0.95 & 0.03 & 0.03 & 0.12 & 0.95 \\
 & 10 & 50 & 0.003 & 0.078 (0.072) & 0.89 & 0.42 & 0.38 & 0.62 & 0.80 \\
 & 10 & 200 & 0.001 & 0.035 (0.034) & 0.93 & 0.09 & 0.08 & 0.21 & 0.90 \\
 & 10 & 500 & 0.001 & 0.020 (0.020) & 0.94 & 0.04 & 0.05 & 0.12 & 0.93 \\
\bottomrule
\end{tabular}
\end{table}

\subsection{Study B: adjusted and penalized likelihoods for the shape}\label{sec:sim-B}

Table~\ref{tab:adjusted} compares two procedures for estimating $\lambda$ over all replicates. The maximum likelihood procedure (ML) reports $\hat\lambda$ when it exists and the boundary fit, $\lambda=-\infty$, otherwise; the adjusted rule (Rule) reports the shape component $\hat\lambda_A$ of the maximizer of \eqref{eq:adjusted} when it exists, otherwise $\hat\lambda$ when it exists, and otherwise the boundary fit. Existence is classified as in Section~\ref{sec:sim-design}. Wald intervals are those of the reported estimate, a boundary fit counting as non-covering. Profile intervals $\{\lambda:2\{\sup\ell-\ell^*(\lambda)\}\le\chi^2_{1,0.95}\}$ are computed from $\ell$ and, in the same way, from $\ell_A$; by Lemma~\ref{lem:profile} they are unbounded to the left whenever $2\{\sup\ell-\ell_E(\hat\delta_E)\}<\chi^2_{1,0.95}$. The median bias and the median absolute error (MdAE) are reported because the mean bias and the root mean squared error are infinite when a boundary fit occurs.

Away from the boundary ($\lambda\in\{0.75,3\}$) the maximum likelihood estimator exists in all replicates and the adjusted estimator in all but three. The adjusted rule removes most of the bias (at most $0.06$ in absolute value, against $0.07$ to $0.54$), has the smaller root mean squared error in nine of the $12$ settings, and its Wald and profile intervals cover between $0.91$ and $0.97$, against $0.66$ to $0.95$ for those based on $\ell$. Near the boundary ($\lambda=-1$) the penalty in \eqref{eq:adjusted} favors the boundary model, as Section~\ref{sec:adjusted} anticipates: nonexistence of the adjusted estimator is indicated numerically in up to $87$ of $300$ replicates, in most of them with $R(\hat\delta_E)<2$. The adjusted rule reduces the median bias, from between $0.27$ and $1.42$ to between $0.00$ and $0.66$, and the MdAE, but it has a long lower tail, and on the replicates in which both estimators exist the adjusted estimator has a larger root mean squared error than maximum likelihood in five of the six settings (Section~\ref{app:adjusted-cond}). The profile intervals based on $\ell_A$ cover in $0.94$ to $0.97$ of the replicates, but are unbounded to the left in $31\%$ to $86\%$ of them. In these designs the two regimes were separated empirically by $R(\hat\delta_E)<1.6$ (Section~\ref{app:sim-details}).

The second part of Study~B compares the penalties of Proposition~\ref{prop:penalty} on $300$ independent replicates per setting of the same design, computing on each data set $\hat\lambda$, $\hat\lambda_A$ and the shape components $\hat\lambda_J$ and $\hat\lambda_{AJ}$ of the maximizers of $\ell+P_J$ and $\ell+P_{AJ}$ (Section~\ref{app:jeffreys}). Both penalized estimators existed in every replicate, as Proposition~\ref{prop:penalty}(i) guarantees. The Jeffreys estimator $\hat\lambda_J$ had the largest median bias in every setting, between $0.10$ and $2.05$, and Wald coverage as low as $0.02$, as the coefficients $b_J$ and $b_{J0}$ anticipate. Away from the boundary, $\hat\lambda_{AJ}$ behaved like $\hat\lambda_A$: its root mean squared error was never larger than that of $\hat\lambda_A$, its median bias was between $0.02$ and $0.19$, and its Wald intervals covered between $0.89$ and $0.97$. Near the boundary ($\lambda=-1$), $\hat\lambda_{AJ}$ had a positive median bias between $0.32$ and $0.89$, comparable with that of maximum likelihood on these replicates ($0.28$ to $1.42$), but a finite root mean squared error ($0.54$ to $1.03$), the smallest median absolute error of the four estimators in five of the six settings, and Wald coverage between $0.70$ and $0.85$.

These results lead to a recommendation for the shape parameter. When $R(\hat\delta_E)$ is well below two, $\hat\lambda_A$ or $\hat\lambda_{AJ}$, with Wald or profile intervals, is preferable to maximum likelihood, and $\hat\lambda_{AJ}$ has the advantage of existing for every data set satisfying Assumption~\ref{ass:design}. Near the boundary, $\hat\lambda_{AJ}$ gives a finite estimate with the smallest typical error among those studied, but it is biased upwards and its Wald intervals undercover; we therefore recommend, as a reporting rule, giving it together with the profile interval based on $\ell_A$, one-sided when it is unbounded to the left, and with the existence check of Remark~\ref{rem:check}. The interval comes from the adjusted likelihood, not from inverting the criterion that defines $\hat\lambda_{AJ}$; it is recommended for its coverage in these designs.

\begin{table}[!htbp]
\centering
\caption{Study B, $\rho=0$, $300$ replicates, all replicates included. ML: maximum likelihood procedure (boundary fit, $\lambda=-\infty$, when the estimator does not exist); Rule: adjusted rule, which reports the adjusted estimate \eqref{eq:adjusted} when it exists, otherwise the ML estimate when it exists, otherwise the boundary fit (a reporting procedure, not the adjusted estimator alone; see Table~\ref{tab:adjusted-cond} for the latter). Nonex.: number of replicates in which nonexistence of the ML / adjusted estimator is indicated numerically (Section~\ref{sec:sim-design}). Bias, median bias, root mean squared error (RMSE), median absolute error (MdAE), and coverage of nominal $95\%$ Wald intervals (expected information at the reported estimate; boundary fits count as non-covering) and of profile intervals based on $\ell$ and on $\ell_A$ (unbounded to the left when $2\{\sup\ell-\ell_E(\hat\delta_E)\}<\chi^2_{1,0.95}$, and likewise for $\ell_A$). Profile intervals are obtained with the $\chi^2_1$ cut-off and evaluated empirically in these designs; their calibration near the boundary is not covered by the asymptotic results.}
\label{tab:adjusted}
\resizebox{\textwidth}{!}{%
\begin{tabular}{rrrc cc cc cc cc cccc}
\toprule
$p$ & $\lambda$ & $n$ & Nonex. & \multicolumn{2}{c}{Bias} & \multicolumn{2}{c}{Median bias} & \multicolumn{2}{c}{RMSE} & \multicolumn{2}{c}{MdAE} & \multicolumn{4}{c}{Coverage}\\
\cmidrule(lr){5-6}\cmidrule(lr){7-8}\cmidrule(lr){9-10}\cmidrule(lr){11-12}\cmidrule(lr){13-16}
 & & & ML/Adj. & ML & Rule & ML & Rule & ML & Rule & ML & Rule & Wald ML & Wald Rule & Profile $\ell$ & Profile $\ell_A$\\
\midrule
5 & $-1$ & 50 & 3/33 & $-\infty$ & $-\infty$ & 0.94 & 0.26 & $\infty$ & $\infty$ & 1.06 & 0.94 & 0.63 & 0.87 & 0.88 & 0.97 \\
5 & $-1$ & 100 & 2/9 & $-\infty$ & $-\infty$ & 0.49 & 0.08 & $\infty$ & $\infty$ & 0.66 & 0.64 & 0.76 & 0.87 & 0.88 & 0.96 \\
5 & $-1$ & 200 & 0/2 & 0.14 & $-0.16$ & 0.27 & 0.06 & 0.78 & 1.35 & 0.47 & 0.45 & 0.85 & 0.91 & 0.93 & 0.95 \\
5 & $0.75$ & 50 & 0/0 & 0.28 & $-0.01$ & 0.31 & 0.05 & 0.49 & 0.50 & 0.38 & 0.33 & 0.85 & 0.96 & 0.90 & 0.96 \\
5 & $0.75$ & 100 & 0/0 & 0.14 & 0.00 & 0.15 & 0.01 & 0.33 & 0.33 & 0.22 & 0.23 & 0.90 & 0.96 & 0.93 & 0.96 \\
5 & $0.75$ & 200 & 0/0 & 0.07 & 0.01 & 0.08 & 0.02 & 0.22 & 0.22 & 0.16 & 0.15 & 0.92 & 0.97 & 0.95 & 0.96 \\
5 & $3$ & 50 & 0/0 & 0.24 & 0.06 & 0.22 & 0.05 & 0.45 & 0.38 & 0.28 & 0.23 & 0.89 & 0.94 & 0.88 & 0.95 \\
5 & $3$ & 100 & 0/0 & 0.13 & 0.04 & 0.11 & 0.03 & 0.30 & 0.27 & 0.20 & 0.19 & 0.93 & 0.95 & 0.93 & 0.95 \\
5 & $3$ & 200 & 0/0 & 0.07 & 0.02 & 0.06 & 0.02 & 0.21 & 0.19 & 0.14 & 0.13 & 0.91 & 0.94 & 0.91 & 0.94 \\
\addlinespace
10 & $-1$ & 50 & 0/87 & 1.36 & 0.46 & 1.42 & 0.66 & 1.52 & 1.06 & 1.43 & 0.80 & 0.28 & 0.80 & 0.61 & 0.94 \\
10 & $-1$ & 100 & 0/14 & 0.73 & $-0.35$ & 0.82 & 0.04 & 1.04 & 1.73 & 0.85 & 0.70 & 0.58 & 0.87 & 0.78 & 0.96 \\
10 & $-1$ & 200 & 0/5 & 0.35 & $-0.20$ & 0.43 & 0.00 & 0.74 & 1.21 & 0.53 & 0.44 & 0.74 & 0.90 & 0.86 & 0.94 \\
10 & $0.75$ & 50 & 0/3 & 0.54 & $-0.03$ & 0.54 & 0.02 & 0.67 & 0.57 & 0.55 & 0.34 & 0.66 & 0.91 & 0.75 & 0.93 \\
10 & $0.75$ & 100 & 0/0 & 0.26 & $-0.02$ & 0.27 & 0.00 & 0.38 & 0.33 & 0.29 & 0.24 & 0.81 & 0.96 & 0.86 & 0.97 \\
10 & $0.75$ & 200 & 0/0 & 0.13 & $-0.01$ & 0.14 & 0.01 & 0.26 & 0.24 & 0.19 & 0.15 & 0.87 & 0.93 & 0.89 & 0.93 \\
10 & $3$ & 50 & 0/0 & 0.41 & 0.04 & 0.38 & 0.01 & 0.58 & 0.39 & 0.39 & 0.24 & 0.82 & 0.94 & 0.82 & 0.95 \\
10 & $3$ & 100 & 0/0 & 0.19 & 0.01 & 0.17 & 0.00 & 0.32 & 0.25 & 0.20 & 0.17 & 0.89 & 0.95 & 0.88 & 0.96 \\
10 & $3$ & 200 & 0/0 & 0.09 & 0.01 & 0.11 & 0.03 & 0.21 & 0.19 & 0.15 & 0.13 & 0.91 & 0.93 & 0.91 & 0.94 \\
\bottomrule
\end{tabular}}
\end{table}

\FloatBarrier
\subsection{Study C: estimation of conditional quantiles under misspecification}\label{sec:sim-C}

Tables~\ref{tab:simC-full} and \ref{tab:simC-het} report the root mean squared error of the estimated conditional quantiles; a detailed account is in Section~\ref{app:sim-details}. Under correct specification the single UTPN log-log fit is the most accurate method at $\tau\in\{0.1,0.5\}$ and within $0.01$ of the separate UTPN logit fits at $\tau=0.9$, where the error of LQR is $2.5$ to $2.7$ times larger, as the efficiencies of Table~\ref{tab:are} anticipate. Under link misspecification the separate logit fits are more accurate ($1.83$ against $2.53$ at the median with $n=300$, and by $5\%$ to $14\%$ at $\tau=0.1$ and $0.9$), although by Proposition~\ref{prop:incompat} the generating law is not in the logit models anchored at those levels: a model can predict one quantile well without containing the conditional law. Under distributional misspecification no parametric model dominates: with Kumaraswamy data the error of the UTPN fits at $\tau=0.9$ is $3.3$ to $6.9$ times that of LQR, and with beta data $1.7$ to $3.2$ times. With $5\%$ contamination near zero, $R(\hat\delta_E)$ exceeds two in every replicate, nonexistence is indicated numerically, the boundary fit is reported for the UTPN log-log model, and its error at $\tau=0.1$, about $24$, does not decrease with $n$, against $5.5$ to $7.9$ for LQR. With covariate effects that vary across quantiles and conditional quantiles that are nonlinear on the log-log scale (model (6)), the error of the single fit relative to LQR grows with $k$ and is largest at $\tau=0.9$: for $k=0.1$ the error of the single fit is never more than $9\%$ above that of LQR of $\loglog(y)$, but for $k=0.2$ and $n=300$ it is $2.1$ times larger at $\tau=0.9$ ($4.15$ against $1.98$) and hardly decreases with $n$, which is consistent with persistent approximation error; the separate UTPN logit fits do not remove it.

The gains of Proposition~\ref{prop:are} therefore depend on correct specification, and none of the parametric models considered is robust to distributional misspecification or to contamination. In practice we recommend four checks before relying on a single coherent fit: a test of common slopes on the linear quantile regression of $\loglog(y)$ \citep{KoenkerBassett1982,KoenkerXiao2002}, as in Section~\ref{sec:application}; quantile residuals \citep{DunnSmyth1996}; a comparison of the fitted quantiles with LQR; and, for the UTPN model, an inspection of the smallest responses, since a few values near zero are large on the scale of $z=-\log y$, push $R(\hat\delta_E)$ above two and move the fit to the boundary model, as under model (5).

\begin{table}[!htbp]
\centering
\small
\caption{Study C: root mean squared difference ($\times100$) between estimated and true conditional $\tau$-quantiles at the design points, averaged over $300$ replicates. Data: models (1) to (5) of Section~\ref{sec:sim-design}; contam.: model (1) with $5\%$ contamination. Methods: UTPN log-log model, single fit (UTPN-LL); UTPN model with logit link, separate fits at each $\tau$ (UTPN-logit); Kumaraswamy model with logit link, separate fits (Kum.); linear quantile regression (LQR) of $\logit(y)$ and of $\loglog(y)$. Under contamination, nonexistence of the UTPN log-log estimator is indicated numerically in all replicates, and UTPN-LL gives the errors of the boundary fit (Section~\ref{sec:sim-design}). The smallest value in each row is in bold.}
\label{tab:simC-full}
\setlength{\tabcolsep}{3pt}\footnotesize
\begin{tabular}{llc ccccc}
\toprule
Data & $n$ & $\tau$ & UTPN-LL & UTPN-logit & Kum. & LQR logit & LQR loglog\\
\midrule
UTPN log-log & 100 & 0.1 & \textbf{3.12} & 3.30 & 10.85 & 3.97 & 3.84 \\
 &  & 0.5 & \textbf{2.67} & 2.69 & 5.47 & 3.70 & 3.75 \\
 &  & 0.9 & 1.45 & \textbf{1.44} & 3.88 & 3.58 & 3.62 \\
\addlinespace
 & 300 & 0.1 & \textbf{1.80} & 2.12 & 11.01 & 2.52 & 2.19 \\
 &  & 0.5 & \textbf{1.54} & 1.64 & 5.05 & 2.27 & 2.20 \\
 &  & 0.9 & 0.80 & \textbf{0.79} & 2.31 & 2.12 & 2.16 \\
\midrule
UTPN logit & 100 & 0.1 & 3.30 & \textbf{3.07} & 16.24 & 3.75 & 3.98 \\
 &  & 0.5 & 3.72 & \textbf{3.24} & 7.46 & 4.62 & 4.85 \\
 &  & 0.9 & 3.15 & \textbf{2.99} & 7.07 & 6.50 & 6.70 \\
\addlinespace
 & 300 & 0.1 & 2.21 & \textbf{1.94} & 16.67 & 2.35 & 2.55 \\
 &  & 0.5 & 2.53 & \textbf{1.83} & 6.92 & 2.60 & 3.11 \\
 &  & 0.9 & 2.17 & \textbf{1.90} & 4.83 & 4.01 & 4.27 \\
\midrule
Kumaraswamy & 100 & 0.1 & 4.23 & 5.02 & \textbf{2.78} & 4.79 & 4.50 \\
 &  & 0.5 & 7.10 & 7.09 & \textbf{2.29} & 3.15 & 3.64 \\
 &  & 0.9 & 17.87 & 17.86 & \textbf{2.91} & 3.77 & 5.36 \\
\addlinespace
 & 300 & 0.1 & 2.71 & 3.38 & \textbf{2.03} & 2.94 & 2.58 \\
 &  & 0.5 & 6.96 & 7.09 & \textbf{1.33} & 1.85 & 2.57 \\
 &  & 0.9 & 18.51 & 18.61 & \textbf{2.21} & 2.69 & 4.51 \\
\bottomrule
\end{tabular}
\end{table}

\begin{table}[!htbp]
\centering
\small
\addtocounter{table}{-1}
\caption{(Continued) Study C: beta and contaminated data.}
\setlength{\tabcolsep}{3pt}\footnotesize
\begin{tabular}{llc ccccc}
\toprule
Data & $n$ & $\tau$ & UTPN-LL & UTPN-logit & Kum. & LQR logit & LQR loglog\\
\midrule
Beta & 100 & 0.1 & \textbf{3.02} & 3.30 & 6.86 & 4.11 & 3.83 \\
 &  & 0.5 & 3.58 & 3.50 & 3.34 & \textbf{2.97} & 3.28 \\
 &  & 0.9 & 7.09 & 7.03 & \textbf{3.48} & 3.76 & 4.13 \\
\addlinespace
 & 300 & 0.1 & \textbf{1.76} & 2.10 & 6.99 & 2.39 & 2.11 \\
 &  & 0.5 & 2.86 & 2.84 & 2.85 & \textbf{1.76} & 2.17 \\
 &  & 0.9 & 7.67 & 7.67 & 2.45 & \textbf{2.41} & 2.95 \\
\midrule
UTPN log-log, contam. & 100 & 0.1 & 23.90 & 24.21 & 26.85 & 7.94 & \textbf{7.64} \\
 &  & 0.5 & 8.13 & 8.20 & 6.13 & \textbf{3.98} & \textbf{3.98} \\
 &  & 0.9 & 2.62 & \textbf{2.61} & 3.69 & 3.92 & 3.99 \\
\addlinespace
 & 300 & 0.1 & 24.06 & 24.24 & 27.18 & 5.83 & \textbf{5.46} \\
 &  & 0.5 & 6.78 & 6.87 & 5.44 & 2.58 & \textbf{2.56} \\
 &  & 0.9 & 2.46 & 2.46 & 2.67 & \textbf{2.17} & 2.19 \\
\bottomrule
\end{tabular}
\end{table}

\begin{table}[!htbp]
\centering
\small
\caption{Study C, Scenario (6) with quantile-varying effects, $\log Z_i=-1+0.4x_i-0.3b_i+e^{kx_i}\varepsilon_i$, $\varepsilon_i=\log W_i$, $W_i\sim\mathrm{TPN}(1,0.75)$: root mean squared difference ($\times100$) between estimated and true conditional $\tau$-quantiles at the design points, averaged over $300$ replicates. Slope: derivative of $\loglog\{Q_\tau(x,b)\}$ with respect to $x$ at $x=0$, $-0.4-k\log c_{0.75}(\tau)$; for $k\neq0$ the derivative varies with $x$. The UTPN log-log model estimates one slope, common to all $\tau$ and $x$; the value $-0.40$ is the slope of the generating model for $k=0$ and the coefficient of its location part, on the log-log scale, for $k\neq0$. $k=0$ gives model (1). Methods as in Table~\ref{tab:simC-full}: UTPN-LL, UTPN log-log model, single fit; UTPN-logit and Kum., UTPN and Kumaraswamy models with logit link, separate fits at each $\tau$; LQR, linear quantile regression of $\logit(y)$ and of $\loglog(y)$. The smallest value in each row is in bold.}
\label{tab:simC-het}
\begin{tabular}{ccc c ccccc}
\toprule
$k$ & $n$ & $\tau$ & Slope & UTPN-LL & UTPN-logit & Kum. & LQR logit & LQR loglog\\
\midrule
0.0 & 100 & 0.1 & $-0.40$ & \textbf{3.05} & 3.22 & 10.66 & 3.94 & 3.81 \\
 &  & 0.5 & $-0.40$ & \textbf{2.64} & 2.66 & 5.25 & 3.72 & 3.72 \\
 &  & 0.9 & $-0.40$ & 1.51 & \textbf{1.50} & 3.89 & 3.86 & 3.92 \\
\addlinespace
 & 300 & 0.1 & $-0.40$ & \textbf{1.80} & 2.12 & 11.02 & 2.48 & 2.22 \\
 &  & 0.5 & $-0.40$ & \textbf{1.58} & 1.67 & 5.05 & 2.34 & 2.27 \\
 &  & 0.9 & $-0.40$ & \textbf{0.89} & \textbf{0.89} & 2.39 & 2.21 & 2.24 \\
\midrule
0.1 & 100 & 0.1 & $-0.48$ & \textbf{3.11} & 3.47 & 13.50 & 4.07 & 3.77 \\
 &  & 0.5 & $-0.40$ & 3.11 & \textbf{2.93} & 5.79 & 3.79 & 3.82 \\
 &  & 0.9 & $-0.26$ & 2.64 & \textbf{2.56} & 4.15 & 3.74 & 3.78 \\
\addlinespace
 & 300 & 0.1 & $-0.48$ & \textbf{1.84} & 2.45 & 13.94 & 2.65 & 2.20 \\
 &  & 0.5 & $-0.40$ & 2.24 & \textbf{2.03} & 5.76 & 2.39 & 2.35 \\
 &  & 0.9 & $-0.26$ & 2.27 & 2.19 & 2.63 & \textbf{2.08} & 2.09 \\
\midrule
0.2 & 100 & 0.1 & $-0.56$ & \textbf{3.34} & 4.11 & 16.57 & 4.44 & 3.77 \\
 &  & 0.5 & $-0.41$ & 4.16 & \textbf{3.71} & 6.38 & 3.90 & 3.97 \\
 &  & 0.9 & $-0.11$ & 4.38 & 4.23 & 4.39 & \textbf{3.56} & 3.59 \\
\addlinespace
 & 300 & 0.1 & $-0.56$ & \textbf{2.06} & 3.17 & 17.04 & 3.17 & 2.23 \\
 &  & 0.5 & $-0.41$ & 3.68 & 3.13 & 6.48 & 2.45 & \textbf{2.42} \\
 &  & 0.9 & $-0.11$ & 4.15 & 3.99 & 2.91 & \textbf{1.97} & 1.98 \\
\bottomrule
\end{tabular}
\end{table}


\section{Applications: Further Results}\label{sec:S-apps}

\subsection{Body fat data}\label{sec:S-bodyfat}

Predictive performance was assessed by ten-fold cross-validation repeated five times, with the check loss $\{y-\hat Q_\tau(x)\}[\tau-\mathbf 1\{y<\hat Q_\tau(x)\}]$, a proper scoring rule for quantile forecasts \citep{GneitingRaftery2007}, and the empirical coverage $\#\{y_i\le\hat Q_\tau(x_i)\}/n$. Table~\ref{tab:cv} shows that the single UTPN log-log fit has the smallest check loss at every quantile level. The differences are small: the check loss of the single UTPN log-log fit is $1.5\%$ to $3.0\%$ lower than that of the UTPN logit fits, single and separate ($1.9\%$ to $3.0\%$ against the separate fits alone), and $2.3\%$ to $6.7\%$ lower than that of linear quantile regression (LQR) of $\logit(y)$ \citep{A01}, in each case relative to the loss of the competing method.

\begin{table}[!htbp]
\centering
\caption{Body fat data: cross-validated check loss ($\times10^{2}$; smaller is better), ten-fold cross-validation repeated five times. LL: log-log link; ``single'': all quantiles derived from one fit at $\tau_0=0.5$; ``separate'': one fit at $\tau_0=\tau$ for each quantile level, with the logit link. UW: unit-Weibull; UGHN: unit-generalized half-normal; Kum.: Kumaraswamy; LQR: linear quantile regression of $\logit(y)$. The smallest value in each row is in bold.}
\label{tab:cv}
\begin{tabular}{lccccccc}
\toprule
$\tau$ & UTPN-LL & UTPN-logit & UTPN-logit & UW & UGHN & Kum. & LQR \\
    & single & single & separate & separate & separate & separate & \\
\midrule
0.10 & \textbf{0.911} & 0.925 & 0.929 & 0.950 & 0.974 & 1.082 & 0.976 \\
0.25 & \textbf{1.614} & 1.659 & 1.664 & 1.728 & 1.795 & 1.774 & 1.672 \\
0.50 & \textbf{2.042} & 2.103 & 2.103 & 2.159 & 2.239 & 2.108 & 2.090 \\
0.75 & \textbf{1.659} & 1.710 & 1.705 & 1.735 & 1.812 & 1.739 & 1.712 \\
0.90 & \textbf{0.931} & 0.957 & 0.953 & 1.060 & 1.266 & 1.002 & 0.992 \\
\bottomrule
\end{tabular}
\end{table}

Table~\ref{tab:bodyfat} reports the fit of the UTPN log-log model in the parameterization \eqref{eq:gamma-param}, with centered covariates. The estimates are of $\gamma=(\alpha,\delta^\T)^\T$, with $\delta=-\tilde\beta$, so that a positive slope increases the scale of $-\log Y$ and decreases every conditional quantile of $Y$. The standard errors computed from the expected information \eqref{eq:info} and from the observed information differ by at most $0.0003$. The slopes have an accelerated failure time interpretation: an increase of one unit in body mass index multiplies every quantile of $-\log Y$ by $e^{-0.0476}=0.954$, and therefore raises every conditional quantile of the proportion of fat in the arms. Figure~\ref{fig:centiles} shows conditional centile curves obtained from the single fit, with delta-method bands (Proposition~\ref{prop:delta}). For sedentary women aged 46 with body mass index 25, the estimated $0.9$-quantile is $0.466$, with delta-method interval $(0.447,0.484)$ and parametric bootstrap percentile interval $(0.447,0.485)$ from $300$ replicates.

\begin{table}[!htbp]
\centering
\caption{Body fat data: UTPN log-log model in the parameterization \eqref{eq:gamma-param}, $\log\sigma_i=\alpha+\tilde x_i^\T\delta$ with $\delta=-\tilde\beta$, centered covariates and age in decades. Reference categories: female, sedentary. Standard errors (SE) from the expected (exp.) and observed (obs.) information. Maximized log-likelihood $460.57$.}
\label{tab:bodyfat}
\begin{tabular}{lrrr}
\toprule
 & Estimate & SE (exp.) & SE (obs.)\\
\midrule
Intercept $\alpha$ & $-1.5342$ & 0.0410 & 0.0410\\
Age (decades) & $-0.0253$ & 0.0058 & 0.0059\\
Body mass index & $-0.0476$ & 0.0034 & 0.0034\\
Male & $0.4955$ & 0.0186 & 0.0186\\
IPAQ insufficiently active & $0.0719$ & 0.0272 & 0.0269\\
IPAQ active & $0.1454$ & 0.0261 & 0.0258\\
$\lambda$ & $6.3423$ & 0.2662 & 0.2662\\
\bottomrule
\end{tabular}
\end{table}

Table~\ref{tab:cvcov} reports the cross-validated coverage. The UTPN fits are close to the nominal level at $\tau=0.1$ and $\tau=0.9$ and slightly below it at the central levels, while the unit-generalized half-normal and unit-Weibull separate fits overcover at $\tau=0.9$ ($0.99$ and $0.97$). The out-of-sample log score at $\tau_0=0.5$, summed over the held-out observations and averaged over the five repetitions, is $450.1$ for the UTPN model, $409.8$ for the Kumaraswamy model, $401.7$ for the unit-Weibull model and $325.2$ for the unit-generalized half-normal model under the log-log link, and $441.5$, $413.2$, $393.5$ and $309.0$, respectively, under the logit link.

The UTPN model is the one whose link choice is at issue in the literature, and we have used it throughout this example, but the conclusions do not depend on it. Under the log-log link, the members with logistic and normal $\log W$, for which the model is a linear model for $\loglog(y)$ with logistic or normal errors, have log-likelihoods $470.90$ and $470.41$, about $10$ units above the UTPN fit with the same number of parameters; their slope estimates differ from those of Table~\ref{tab:bodyfat} by at most $0.023$, less than one standard error, and their estimated $0.9$-quantiles for the example above, $0.456$ and $0.459$, lie inside the UTPN interval. The common slopes shared by all these fits are compatible with the data: the joint Wald test of equal slopes in the linear quantile regressions of $\loglog(y)$ at $\tau\in\{0.1,0.25,0.5,0.75,0.9\}$ \citep{KoenkerBassett1982}, with the covariance estimator of \citet{HendricksKoenker1992}, gives $W=17.4$ on $20$ degrees of freedom ($P=0.63$; $P=0.68$ with a pairs bootstrap estimate of the covariance, $B=999$).

In the body fat data, $\hat\lambda=6.34$ and $\Phi(\hat\lambda)\approx1$, so at the fitted parameter values the effect of truncation is negligible and the distribution of $-\log Y$ is approximately normal. By Theorems~\ref{thm:exist-iid}(i) and \ref{thm:exist-reg}(ii), $\hat\lambda=r^{-1}\{R(\hat\delta)\}$, where $R(\hat\delta)$ is one plus the squared coefficient of variation (divisor $n$) of the standardized observations $w_i(\hat\delta)$; since $r$ is strictly decreasing (Lemma~\ref{lem:ratio}), a small relative dispersion of these values, as for proportions concentrated away from one, gives a large $\hat\lambda$. The truncation is active when $-\log Y$ has a large coefficient of variation, as for proportions spread over the unit interval with substantial mass near one; the data of Sections~\ref{sec:app-stemcell} and \ref{sec:app-water} are of this type.

\subsection{Recovery of CD34+ cells after stem cell transplantation}\label{sec:app-stemcell}

The second example asks what is gained by changing the distribution of $W$ within the class while keeping the coherent link. The stem cell data, available in the R package \texttt{simplexreg} \citep{ZhangQiuShi2016}, record the recovery rate of viable CD34+ cells for $n=239$ patients who received an autologous peripheral blood stem cell transplant, together with age, sex ($168$ men) and the chemotherapy protocol (one-day, $130$ patients, or three-day, $109$). The recovery rates range from $0.40$ to $0.99$, with median $0.80$. All models below use centered covariates, with age in decades, and have five parameters.

For the UTPN log-log model \eqref{eq:gamma-param}, $R(\hat\delta_E)=1.37<2$, so the maximum likelihood estimator exists by Theorem~\ref{thm:exist-reg}(iii). The maximum likelihood estimate of the shape parameter is $\hat\lambda=1.06$ and the adjusted estimate, which maximizes \eqref{eq:adjusted}, is $1.03$, with $95\%$ adjusted profile interval $(0.64,1.37)$. Since $\Phi(1.03)=0.85$, about $15\%$ of the underlying normal mass is truncated, and the truncation is active. The estimated slopes (adjusted fit, standard errors from the expected information) are $\hat\delta_{\rm age}=-0.124$ ($0.031$), $\hat\delta_{\rm male}=-0.070$ ($0.077$) and $\hat\delta_{\rm chemo}=-0.316$ ($0.083$).

The power-quantile class offers alternatives to the UTPN distribution with the same coherence properties, and the likelihood can be used to choose among them. The unit-Weibull log-log model has log-likelihood $199.89$, against $195.83$ for the unit-generalized half-normal and $195.22$ for the UTPN log-log models; outside the class, the beta regression with logit mean link reaches $195.36$ and the Kumaraswamy model with logit link $192.14$. The link matters little here: with the logit link at $\tau_0=0.5$, the log-likelihoods are $199.84$ for the unit-Weibull model and $195.17$ for the UTPN model. Quantile residuals are compatible with normality for the unit-Weibull log-log fit (Shapiro--Wilk $P$-value $0.39$) but not for the UTPN log-log fit ($P$-value $0.004$). In ten-fold cross-validation repeated five times, the single unit-Weibull log-log fit has the smallest check loss at $\tau\in\{0.1,0.5,0.75,0.9\}$ and the beta regression at $\tau=0.25$; the check losses of the six methods compared (the single unit-Weibull log-log fit, the single UTPN log-log fit with the adjusted likelihood, separate UTPN and Kumaraswamy logit fits, beta regression and LQR of $\loglog(y)$) differ by at most $4.1\%$ at every level, and the empirical coverages of the UTPN and unit-Weibull log-log fits differ from the nominal levels by at most $0.032$ and $0.020$, respectively. We therefore select the unit-Weibull log-log model. Since all the models compared have the same number of parameters, an information criterion leads to the same choice. The common-slopes restriction is not rejected: the Wald test of Section~\ref{sec:app-bodyfat} gives $W=19.0$ on $12$ degrees of freedom ($P=0.09$; $P=0.44$ with the bootstrap covariance), and the unit-Weibull model with $1/\lambda(x)$ linear in the covariates (Proposition~\ref{prop:shape-x}(a)) raises the log-likelihood by only $1.83$ with three additional parameters (likelihood ratio $P=0.30$).

\begin{figure}[!htbp]
\centering
\includegraphics[width=\textwidth]{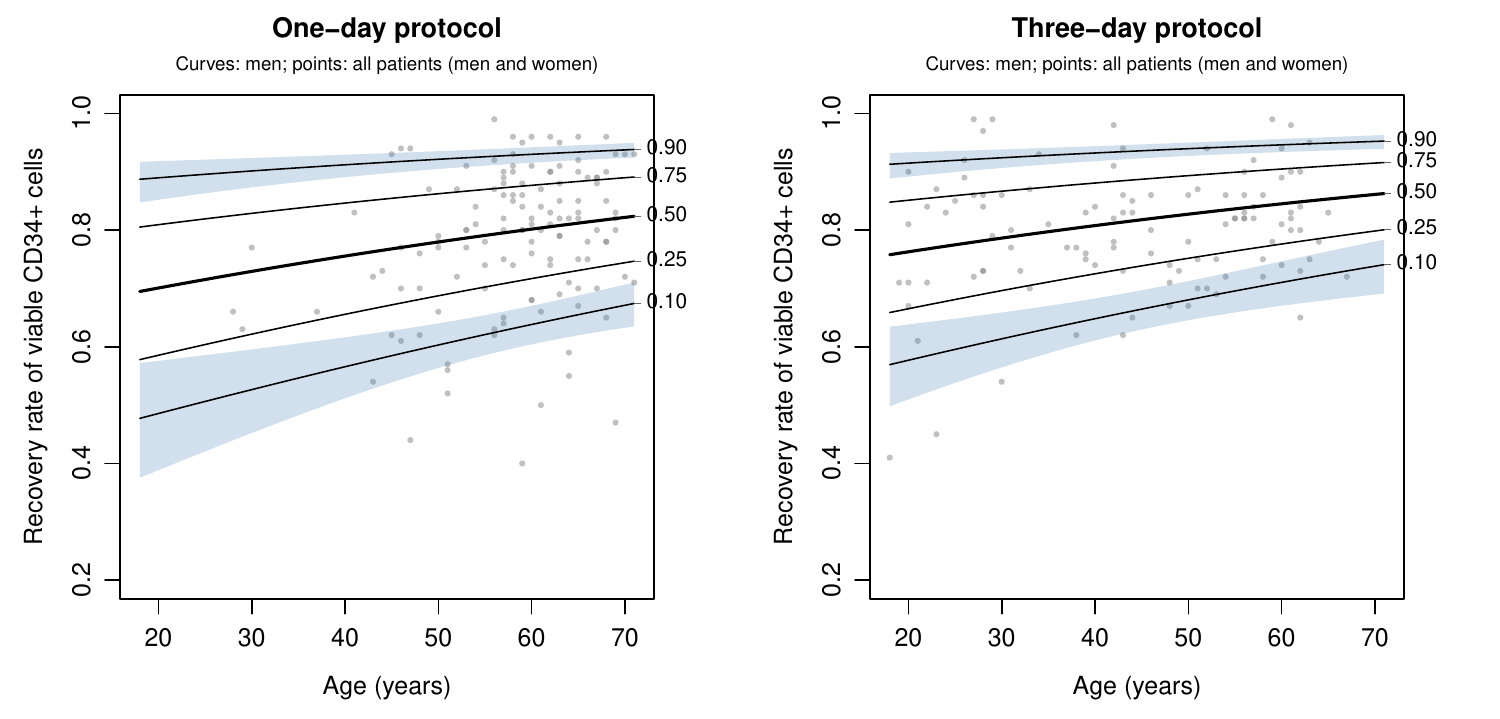}
\caption{Stem cell data: conditional centiles ($\tau=0.10,0.25,0.50,0.75,0.90$, labelled at the right end of each curve) of the recovery rate of viable CD34+ cells as functions of age, for men under the one-day (left) and three-day (right) chemotherapy protocols, from a single fit of the unit-Weibull log-log model. Shaded bands are pointwise $95\%$ delta-method intervals for $\tau=0.10$ and $\tau=0.90$, computed on the scale of $\zeta_\tau(x)=\log\{-\log Q_\tau(x)\}$ in \eqref{eq:zeta} from the observed information at the estimate. Points are the observed recovery rates of all patients (men and women) under each protocol.}
\label{fig:sdac}
\end{figure}

The unit-Weibull log-log model is a Weibull accelerated failure time model for $-\log Y$. Fitted with the \texttt{survreg} function of the R package \texttt{survival} to $z=-\log y$, it gives the same maximized log-likelihood after adding the Jacobian term $\sum_iz_i$, and regression coefficients equal to $-\tilde\beta$, that is, to the slopes $\delta$ in the parameterization of \eqref{eq:gamma-param}: $\hat\delta_{\rm age}=-0.119$ (standard error $0.033$), $\hat\delta_{\rm male}=-0.069$ ($0.084$) and $\hat\delta_{\rm chemo}=-0.273$ ($0.088$), with Weibull shape $1.69$ and $95\%$ Wald interval $(1.54,1.87)$, computed on the log scale. The slopes are similar to those of the UTPN fit. Each additional decade of age multiplies every quantile of $-\log Y$ by $e^{-0.119}=0.89$, and the three-day protocol multiplies them by $e^{-0.273}=0.76$; both are associated with higher recovery across the whole distribution, while the estimated association with sex is imprecise. Figure~\ref{fig:sdac} shows the conditional centiles by age and protocol from the single unit-Weibull log-log fit, with delta-method bands.

\section{Additional Numerical Results}\label{sec:S-numerics}



This document collects numerical results that complement Section~\ref{sec:class} and Sections~\ref{sec:utpn} to \ref{sec:application}. Unless stated otherwise, the simulations use the designs of Section~\ref{sec:sim-design}.

\subsection{Grids for Table~\ref{tab:membership}}\label{app:membership-grids}

The relative dispersion in Table~\ref{tab:membership} is computed over $\mu\in\{0.05,0.2,0.5,0.8,0.95\}$, maximized over $\tau\in\{0.05,0.1,0.25,0.75,0.9,0.95\}$, $\tau_0\in\{0.25,0.5,0.75\}$ and a grid of shape values: $\{0.5,1,2,5\}$ for the unit-Weibull, unit-generalized half-normal (both versions), unit-gamma, unit-Burr-XII, unit-Chen, unit-Gompertz, unit-Gumbel, unit-logistic, Johnson $S_B$, arcsecant hyperbolic Weibull, log-extended exponential-geometric, Kumaraswamy and unit log-log models; $\{0.3,0.7,1.5,3\}$ for the unit-Birnbaum--Saunders model; $\{0.1,0.3,0.6\}$ for the Vasicek model; $\varsigma\in\{-0.5,0,0.5\}$ for the transmuted unit-Rayleigh model; and $\{-1,0.75,3\}$ for the UTPN model. The unit-Lindley and unit Burr--Hatke models have no shape parameter, the log-Lindley model was evaluated in its one-parameter case, with second parameter equal to one, and for the unit Burr--Hatke model the pairs $(\mu,\tau_0)$ outside its parameter space were omitted. For the unit NET model, which links a rate rather than a quantile to the covariates, we vary the linked rate $r$ over $\{0.2,0.5,1,2,5\}$ and use the reference quantile $\mu(r)=Q(\tau_0;r)$ implied by the rate, both for the dispersion of $R$ and for the $T$-location column, with the other two parameters in $\{0.5,1,2\}\times\{-0.5,0.5\}$. Two entries thus go beyond the literal setting of Lemma~\ref{lem:membership}: the unit NET model links a rate rather than a quantile, and the alternative choice under which it belongs to the class fixes two parameters, a two-dimensional shape, whereas the inference results of Section~\ref{sec:general} are written for a scalar shape; and for the unit Burr--Hatke model the criterion is checked on a smaller domain than in the lemma.

\subsection{Evaluation of the moment functions for very negative shape}\label{app:stable}

As $\lambda\to-\infty$, $h(\lambda)=|\lambda|+O(|\lambda|^{-1})$, so that $\mu_1=\lambda+h$, $\mu_2=1+\lambda\mu_1$, $v=\mu_2-\mu_1^2$, $a'(\lambda)$ and, above all, $a v-\mu_1^2$, which is of order $|\lambda|^{-6}$ (Remark~\ref{rem:singular}), are differences of nearly equal quantities. Evaluated directly in double precision, $av-\mu_1^2$ has relative error $4.4\times10^{-5}$ at $\lambda=-20$, $6.4$ at $\lambda=-60$ and $1.2\times10^{13}$ at $\lambda=-1000$. For $\lambda=-s<-1$ all computations use Laplace's continued fraction $\Phi(-s)/\phi(s)=1/(s+T_1)$, with $T_j=j/(s+T_{j+1})$, $j\ge1$, which converges for $s>0$ \citep{Lee1992}; the $T_j$ are evaluated by backward recursion from $j=60+\lceil3000/s^2\rceil$. Then $h=s+T_1$ and $\mu_1=T_1$. Write $P_j=T_jT_{j+1}$, so that $sT_j=j-P_j$. From $T_1(s+T_2)=1$, $\mu_2=1-sT_1=P_1$, hence $v=T_1(T_2-T_1)$ and $a=1+P_1$. Since $T_1=1/(s+T_2)$ and $sT_2-2=-T_2T_3$, $T_2-2T_1=(sT_2+T_2^2-2)/(s+T_2)=T_1T_2(T_2-T_3)$. Therefore
\begin{gather*}
a'(\lambda)=2\lambda+h-\lambda h\mu_1=2T_1-T_2+P_1(T_2-T_1)=P_1(T_3-T_1),\\
2-r(\lambda)=2-\frac{T_2}{T_1}=T_2(T_3-T_2),\\
a v-\mu_1^2=T_1\{T_2-2T_1+P_1(T_2-T_1)\}=T_1^2T_2(2T_2-T_3-T_1),
\end{gather*}
where the second expression for $a'$ follows from $\lambda=-s$, $h=s+T_1$, $s^2T_1=s-sP_1$, $sT_1^2=T_1-P_1T_1$ and $sP_1=(1-P_1)T_2$. Finally, $s(2T_2-T_3-T_1)=P_1-2P_2+P_3$, and substituting $s^2P_j=(j-P_j)(j+1-P_{j+1})$ gives
\[
2T_2-T_3-T_1=s^{-3}\{2-2P_1+5P_2-3P_4+P_1P_2-2P_2P_3+P_3P_4\},
\]
in which the term in braces tends to $2$ as $s\to\infty$ and no nearly equal quantities are subtracted. For the log-likelihood, $\log\phi(w-\lambda)-\log\Phi(\lambda)=\log h(\lambda)+\lambda w-w^2/2$, and the inverse of \eqref{eq:info} is computed by blocks: when $X$ contains a column of ones, $\mathbf 1^\T X(X^\T X)^{-1}X^\T\mathbf 1=n$, so that the Schur complement of the block $aX^\T X$, $nv-\mu_1^2\mathbf 1^\T X(X^\T X)^{-1}X^\T\mathbf 1/a$, equals $n(av-\mu_1^2)/a$. For $\lambda\ge-1$ the direct formulas are used. Compared with values computed with $80$ significant digits at $2043$ values of $\lambda$ in $[-1000,10]$, the largest relative errors of the resulting double-precision values are $1.1\times10^{-13}$ for $av-\mu_1^2$ and for $b(\lambda)$, $4.8\times10^{-10}$ for $b_A(\lambda)$, $\lambda\neq0$, and below $2\times10^{-14}$ for $h$, $\mu_1$, $\mu_2$, $v$, $a$, $a'$ and $2-r$; with the direct formulas the largest relative errors on the same points are $1.2\times10^{13}$ for $av-\mu_1^2$, $6.4\times10^{2}$ for $b$ and $1.3$ for $b_A$. All numerical results involving these functions use the stable expressions given above.

\subsection{Numerical maximization in the homogeneous case}\label{app:iid-optimizer}

By Theorem~\ref{thm:exist-iid}, in the homogeneous UTPN model the maximum likelihood estimator exists if and only if $R_n<2$, so that existence is determined exactly by $R_n$ and no numerical classification is needed. To check that a standard optimizer detects nonexistence, we generated $1000$ samples for each $\lambda\in\{-1,0.75,3\}$ and $n\in\{10,20,50,100\}$ and maximized the log-likelihood in $(\log\sigma,\lambda)$ with box constraints, $\lambda\ge-60$. The optimizer stopped near the lower bound ($\hat\lambda<-55$) if and only if $R_n\ge2$ in more than $99\%$ of the samples of every setting. In all discordant samples $R_n\ge2$ and the optimizer stopped before reaching the bound, so, by Theorem~\ref{thm:exist-iid}, these are numerical failures.

\subsection{Existence in Study A}\label{app:sim-existence}

In the $42\,000$ data sets of Study A, the classification of Section~\ref{app:sim-procedure} gives existence by Theorem~\ref{thm:exist-reg}(iii) in the $41\,941$ data sets with $R(\hat\delta_E)<2$ and indicates nonexistence numerically in the other $59$: in each of these, $R(\hat\delta_E)\ge2$, the optimizer stopped at a point whose log-likelihood lies between $6.5\times10^{-5}$ and $5.2\times10^{-3}$ below $\ell_E(\hat\delta_E)$, and the profile log-likelihood stays below $\ell_E(\hat\delta_E)$ at all grid values, by at least $1.3\times10^{-6}$, its largest value being attained at the smallest grid value, $\lambda=-200$. \emph{Sensitivity of the classification.} Four alternative rules were applied to the same data sets: (a) the likelihood comparison alone, without step (i); (b) the rule $\hat\lambda<-20$; and (c) the likelihood comparison under the bounds $\lambda\ge-20$ and $\lambda\ge-60$, with the L-BFGS-B algorithm and the same starting values (in data sets whose unbounded fit has $\hat\lambda\ge-5$ and a log-likelihood more than $10^{-3}$ above $\ell_E(\hat\delta_E)$ the bounded comparison cannot differ). They differ from the hierarchical classification in at most five data sets, all with $\lambda=-1$ and $R(\hat\delta_E)\le2.018$, and every difference with $R(\hat\delta_E)<2$ concerns a data set in which existence is guaranteed by Theorem~\ref{thm:exist-reg}(iii). Two of these data sets show the gap between mathematical existence and statistical information. In the first ($p=5$, $\rho=0$, $n=50$, $R(\hat\delta_E)=1.9998$) the optimizer stops at $\hat\lambda=-25.6$, with a log-likelihood $3.4\times10^{-5}$ below $\ell_E(\hat\delta_E)$; the maximizer, computed as the root of the profile score $\sum_i\{w_i-\mu_1(\lambda)\}$ with $\mu_1$ evaluated as in Section~\ref{app:stable}, is $\hat\lambda=-90.5$, where the gradient is below $10^{-14}$ in absolute value and the log-likelihood exceeds $\ell_E(\hat\delta_E)$ by only $2.7\times10^{-7}$, of the order of the gain at the boundary slopes, $nD\{R(\hat\delta_E)\}\approx n\Delta^2/8=1.9\times10^{-7}$ (Theorem~\ref{thm:exist-reg}(i) and Lemma~\ref{lem:Dexp}), which is a lower bound for the gain when the slopes are also maximized; with $\mu_1$ evaluated directly as $\lambda+h(\lambda)$, rounding errors move the root to $\lambda\approx-89.2$. Existence in this data set therefore rests on Theorem~\ref{thm:exist-reg}(iii), not on the likelihood comparison. In the second ($p=1$, $n=50$, $R(\hat\delta_E)=1.998$) the optimizer stops at $\lambda=-62.1$ and the profile log-likelihood is maximized at $\hat\lambda=-36.1$, the value used in Section~\ref{sec:sim-A}. Under the bound $\lambda\ge-60$ only the first data set changes class, its bounded maximum lying $1.7\times10^{-7}$ below $\ell_E(\hat\delta_E)$; under $\lambda\ge-20$ both do.

To assess Theorem~\ref{thm:local} in these designs, $3000$ further data sets per setting were generated for $\lambda=-1$, $\rho=0$, $p\in\{1,5,10\}$ and $n\in\{50,200\}$. Among the $1984$ data sets with $R(\hat\delta_E)\in(1.8,2.3)$, the median of $\Gamma$ ranged from $0.004$ to $0.24$ across settings, its 99th percentile was at most $0.79$, and $\Gamma>1$ occurred once, with $\Gamma=1.01$.

\paragraph{Influence of single data sets on Table~\ref{tab:simA}.} For $\lambda=-1$, $p=1$ and $n=50$ the mean bias of $\hat\lambda$ is $-0.05$ and the median bias $0.37$; the root mean squared error, $2.27$, is strongly affected by one data set with $R(\hat\delta_E)=1.998$, in which the profile log-likelihood in $\lambda$ exceeds $\ell_E(\hat\delta_E)$ at every grid value in $[-200,-30]$, by at most $1.5\times10^{-5}$, and is maximized at $\hat\lambda=-36.1$; this data set contributes $2.5$ of the mean squared error $5.1$. For $\lambda=-1$, $p=5$, $\rho=0$ and $n=50$ the root mean squared error, $4.25$, is dominated by the first of the two data sets described above, whose estimate $\hat\lambda=-90.5$ contributes $16.1$ of the mean squared error $18.1$; without it, the bias and root mean squared error are $0.65$ and $1.41$, against $0.47$ and $4.25$ with it. The Wald intervals for $\lambda$ of these two data sets have half-widths $6.6\times10^3$ and $1.0\times10^5$ and contain the true value.

\subsection{Numerical procedure of Studies A and B}\label{app:sim-procedure}

Estimates are computed by maximizing the log-likelihood with the BFGS algorithm from four starting values of $\lambda$ ($-2$, $0$, $2$ and $6$), without bounds on the parameters. The existence of the maximum likelihood estimator is classified hierarchically, following Remark~\ref{rem:check}, with $\hat\delta_E$ obtained by maximizing the concave function $\ell_E$. (i) If $R(\hat\delta_E)<2$, the estimator exists by Theorem~\ref{thm:exist-reg}(iii), whatever the outcome of the numerical maximization; if the optimizer stops at a point whose log-likelihood does not exceed $\ell_E(\hat\delta_E)$ by more than $10^{-6}$, or at $\hat\lambda<-50$, the estimate is recomputed by maximizing the profile log-likelihood $\ell^*(\lambda)$ of Remark~\ref{rem:check} over $\lambda<0$. (ii) Otherwise, the estimator is classified as existing when the maximized log-likelihood, or $\ell^*$ at one of $133$ grid values of $\lambda$ in $[-200,4]$ (step $5$ on $[-200,-40]$, $1$ on $[-39,-10]$ and $0.2$ on $[-9.8,4]$), exceeds $\ell_E(\hat\delta_E)$ by more than $10^{-6}$; by Theorem~\ref{thm:exist-reg}(iv), this conclusion holds up to the accuracy of the computed log-likelihoods. (iii) If no such point is found, nonexistence is indicated numerically but not proved (Remark~\ref{rem:check}(d)). For the adjusted likelihood $\ell_A$ of \eqref{eq:adjusted} no analogue of Theorem~\ref{thm:exist-reg}(iii) is available, and the classification is numerical throughout: the adjusted estimator is classified as existing when the maximized $\ell_A$ exceeds $\ell_E(\hat\delta_E)$ by more than $10^{-6}$, $\ell_E(\hat\delta_E)$ being the limit of $\ell_A$ along the boundary sequences of Lemma~\ref{lem:profile} because $\log a(\lambda)\to0$ as $\lambda\to-\infty$; otherwise the profile of $\ell_A$ is evaluated on the same grid, and if it nowhere exceeds $\ell_E(\hat\delta_E)$ by more than $10^{-6}$, nonexistence of the adjusted estimator is indicated numerically. The only theorem-based statement on its existence is that $\ell_A$ has no maximizer when the maximum likelihood estimator does not exist (Proposition~\ref{prop:bias}(iv)). Every estimate classified as existing, of $\ell$ or of $\ell_A$, was then refined, starting from the computed value, by Newton's method with the observed information and, where Newton's method stalled, by locating the root of the derivative of the profile objective in $\lambda$, until every component of the score was below $10^{-10}$ in absolute value; the refined value was retained only if the objective did not decrease. Wald intervals use the expected information of Proposition~\ref{prop:info} evaluated at the estimate, computed with the expressions of Section~\ref{app:stable}, which remain accurate for very negative $\lambda$.

In Study C, when nonexistence of the estimator is indicated, the quantiles reported for the UTPN log-log model are those of the boundary fit. As a check of stability, the fit at which the optimizer stopped gives, in every such replicate, a root mean squared difference between estimated and true quantiles within $1.2\times10^{-4}$ of that of the boundary fit, and the same entries of Tables~\ref{tab:simC-full} and \ref{tab:simC-het} to the precision shown. The separate logit fits are reported as computed; under model (5) the separate UTPN logit fits stopped at very negative shape values, below $-3000$ at some level in every replicate.

\subsection{Detailed results of the simulation study}\label{app:sim-details}

\paragraph{Design of model (6) in Study C.} For $k=0$, model (6) is model (1). For $k\neq0$ the conditional quantiles are $Q_\tau(x_i,b_i)=\exp\{-\sigma_ic_{0.75}(\tau)^{s_i}\}$, so that $\loglog\{Q_\tau(x,b)\}=1-0.4x+0.3b-e^{kx}\log c_{0.75}(\tau)$, whose derivative with respect to $x$, $-0.4-ke^{kx}\log c_{0.75}(\tau)$, depends on $\tau$ and on $x$: for $k\neq0$ the conditional quantiles are not linear in $x$ on the log-log scale, and model (6) has no quantile-specific slopes that are constant in $x$. The slopes reported for model (6) are these derivatives at $x=0$, $-0.4-k\log c_{0.75}(\tau)$, which equal $-0.48$, $-0.40$ and $-0.26$ for $k=0.1$ and $-0.56$, $-0.41$ and $-0.11$ for $k=0.2$, at $\tau=0.1$, $0.5$ and $0.9$. The laws of model (6) with $k\neq0$ are not in the UTPN log-log model, which fits one slope common to all quantile levels (in the generating model, the location component has slope $-0.4$ on the log-log scale), while the error $\varepsilon_i$ has the distribution of $\log W$ under that model. Linear quantile regression of $\loglog(y)$ is not correctly specified either, since it fits a function linear in $x$ at each level.

\paragraph{Study A.} Table~\ref{tab:simA} and Figure~\ref{fig:simA} summarize the results for $\rho=0$; Table~\ref{tab:simA-rho} gives the results for $\rho=0.8$. Replicates in which nonexistence of the estimator is indicated numerically (Section~\ref{sec:sim-design}) are excluded from the summaries of bias, root mean squared error and coverage.

\emph{Slopes.} The average absolute bias of the slope estimators is at most $0.021$ in all settings except $p=10$, $\rho=0.8$, $\lambda=-1$, $n=50$, where it is $0.082$. Their root mean squared error exceeds the asymptotic value of Proposition~\ref{prop:info} by at most $13\%$ for $n\ge100$ and by at most $31\%$ for $n=50$. Correlation among the covariates increases the root mean squared error, and the asymptotic value increases with it; the coverage of the slope intervals is similar for $\rho=0$ and $\rho=0.8$. Wald intervals undercover for small $n$ and large $p$, with coverage between $0.80$ and $0.89$ for $p=10$ and $n=50$, but coverage exceeds $0.92$ for $n\ge200$ in all settings.

\emph{Shape parameter.} For $p\ge5$ the maximum likelihood estimator of $\lambda$ has a positive bias that grows with $p$ and decreases with $n$; for example, with $\lambda=0.75$, $n=50$ and $p=1,5,10$, the bias is $0.07$, $0.26$ and $0.51$. For $\lambda=-1$ and $n=50$ the root mean squared error is dominated by single data sets with $R(\hat\delta_E)$ just below two, in which the estimate is very negative ($\hat\lambda=-36.1$ for $p=1$ and $-90.5$ for $p=5$); the median bias is not affected by them (Section~\ref{app:sim-existence}). Wald intervals for $\lambda$ undercover severely when $p/n$ is large, down to $0.33$ for $\lambda=-1$, $p=10$, $n=50$. Study B examines the remedies.

\emph{Existence.} In $41\,941$ of the $42\,000$ data sets, $R(\hat\delta_E)<2$ and the maximum likelihood estimator exists by Theorem~\ref{thm:exist-reg}(iii). In one of them ($p=5$, $\rho=0$, $\lambda=-1$, $n=50$), $R(\hat\delta_E)=1.9998$: the estimator exists, at $\hat\lambda=-90.5$, but its log-likelihood exceeds that of the boundary fit by only $2.7\times10^{-7}$, below the tolerance $10^{-6}$, so that it is practically indistinguishable from the boundary model and the likelihood comparison alone would not have certified existence. In the other $59$ data sets, $R(\hat\delta_E)\ge2$, and neither the optimizer nor the profile grid found a point whose log-likelihood exceeds $\ell_E(\hat\delta_E)$ by more than $10^{-6}$: nonexistence is indicated numerically in these $59$ data sets, at most $3.2\%$ in a setting ($p=1$, $\lambda=-1$, $n=50$), and in none with $\lambda\in\{0.75,3\}$. In $18\,000$ further data sets with $\lambda=-1$ and $\rho=0$, $1984$ had $R(\hat\delta_E)\in(1.8,2.3)$; among these, $\Gamma$ exceeded one once ($\Gamma=1.01$), consistent with Lemma~\ref{lem:Gamma} (Section~\ref{app:sim-existence}).

\emph{Conditional quantiles.} Delta-method intervals for $Q_\tau(x)$ at $\tau\in\{0.1,0.5,0.9\}$ have coverage between $0.90$ and $0.95$ for $n=50$ and between $0.93$ and $0.96$ for $n=200$ (Section~\ref{app:deltacov}).

\paragraph{Study B.} Table~\ref{tab:adjusted} compares two procedures for estimating $\lambda$ over all replicates. Since either estimator may fail to exist, each procedure specifies what is reported. The maximum likelihood procedure (ML) reports $\hat\lambda$ when the maximum likelihood estimator exists and the boundary fit, $\lambda=-\infty$, otherwise. The adjusted rule (Rule) reports the adjusted estimate $\hat\lambda_A$, the shape component of the maximizer of $\ell_A$ in \eqref{eq:adjusted}, when it exists, otherwise $\hat\lambda$ when it exists, and otherwise the boundary fit. The adjusted estimator alone, over the replicates in which both estimators exist, is summarized in Section~\ref{app:adjusted-cond}. Existence is classified as in Section~\ref{sec:sim-design}. Wald intervals are those of the reported estimate; a boundary fit has no Wald interval and counts as non-covering. Profile intervals $\{\lambda:2\{\sup\ell-\ell^*(\lambda)\}\le\chi^2_{1,0.95}\}$, with $\ell^*$ the profile log-likelihood of Remark~\ref{rem:check}, are computed from $\ell$ and, in the same way, from $\ell_A$ in every replicate; they do not depend on the reporting rule. When the supremum is not attained it equals $\ell_E(\hat\delta_E)$, and whenever $2\{\sup\ell-\ell_E(\hat\delta_E)\}<\chi^2_{1,0.95}$ the interval is unbounded to the left, because $\liminf_{\lambda\to-\infty}\ell^*(\lambda)\ge\ell_E(\hat\delta_E)$ (Lemma~\ref{lem:profile}); the same holds for $\ell_A$, since $\log a(\lambda)\to0$. Mean bias and root mean squared error are infinite when a boundary fit occurs; the median bias and the median absolute error (MdAE) are finite in all settings of this study, since boundary fits occur in fewer than half of the replicates of each setting.

For $\lambda\in\{0.75,3\}$, $R(\hat\delta_E)<2$ in all replicates, so that the maximum likelihood estimator exists in all of them by Theorem~\ref{thm:exist-reg}(iii), and the adjusted estimator is classified as existing in all except three with $p=10$, $\lambda=0.75$, $n=50$; the adjusted rule therefore reports $\hat\lambda_A$ in all but these three replicates. The adjusted rule removes most of the bias: its bias is at most $0.06$ in absolute value, against $0.07$ to $0.54$ for maximum likelihood, and its root mean squared error is smaller in nine of the $12$ settings, equal to two decimals in two and larger in one ($0.50$ against $0.49$). The coverage of its Wald intervals lies between $0.91$ and $0.97$ and that of the profile intervals based on $\ell_A$ between $0.93$ and $0.97$, against $0.66$ to $0.93$ for the maximum likelihood Wald intervals and $0.75$ to $0.95$ for the profile intervals based on $\ell$. For $\lambda=0.75$ the profile intervals based on $\ell$ improve on the Wald intervals, and for $\lambda=3$ the two coverages differ by at most $0.01$; neither removes the undercoverage, which is driven by the bias (see also Table~\ref{tab:profile-ml}).

For $\lambda=-1$, nonexistence of the maximum likelihood estimator is indicated numerically in $3$ and $2$ replicates with $p=5$ and $n=50$, $100$, all with $R(\hat\delta_E)\ge2$, whereas nonexistence of the adjusted estimator is indicated numerically in $33$, $9$ and $2$ replicates with $p=5$ and in $87$, $14$ and $5$ with $p=10$, for $n=50$, $100$, $200$; in $145$ of these $150$ replicates $R(\hat\delta_E)<2$, so that the maximum likelihood estimator exists and the adjusted rule reports it. This agrees with Section~\ref{sec:adjusted}: the penalty favors the boundary. The adjusted rule reduces the median bias, from between $0.27$ and $1.42$ to between $0.00$ and $0.66$, and the median absolute error in all six settings, but it has a long lower tail: of the six settings with $\lambda=-1$, the root mean squared error is finite in four (boundary fits of the maximum likelihood procedure occur with $p=5$ and $n=50$, $100$), and in three of these four that of the adjusted rule exceeds that of maximum likelihood, for example $1.73$ against $1.04$ for $p=10$, $n=100$; the exception is $p=10$, $n=50$ ($1.06$ against $1.52$). Its Wald intervals cover with probability $0.80$ to $0.91$, against $0.28$ to $0.85$ for maximum likelihood. Since the adjusted rule falls back on $\hat\lambda$ in up to $87$ of the $300$ replicates, these figures do not describe the adjusted estimator alone; on the replicates in which both estimators exist, its root mean squared error exceeds that of the maximum likelihood estimator in five of the six settings with $\lambda=-1$ (Section~\ref{app:adjusted-cond}). The profile intervals based on $\ell_A$ cover in $0.94$ to $0.97$ of the replicates, but they are unbounded to the left in $31\%$ to $86\%$ of them, so that they mostly provide only an upper bound for $\lambda$; those based on $\ell$ cover in $0.61$ to $0.93$.

\emph{Regimes.} In these designs the statistic $R(\hat\delta_E)$ of Theorem~\ref{thm:exist-reg} separates two regimes. Its population counterpart $\E(W^2)/\{\E(W)\}^2$ equals $1.72$, $1.43$ and $1.11$ for $\lambda=-1$, $0.75$ and $3$, and equals $1.6$ at $\lambda\approx-0.17$. In the $4204$ data sets of Study B with $R(\hat\delta_E)<1.6$, the adjusted estimator is classified as existing in all, so that the adjusted rule reports $\hat\lambda_A$, and its root mean squared error is smaller than that of the maximum likelihood estimator in each of the $18$ settings. In the $1196$ data sets with $R(\hat\delta_E)\ge1.6$, $1187$ of them with $\lambda=-1$, nonexistence of the adjusted estimator is indicated numerically in $153$ ($12.8\%$), and for $\lambda=-1$ the root mean squared error of the adjusted rule exceeds that of maximum likelihood in each of the four settings in which both are finite on this subset, for example $2.08$ against $0.79$ for $p=10$, $n=100$ (Section~\ref{app:rule-subset}); the comparison differs from that over all replicates because the data sets with $R(\hat\delta_E)<1.6$ are excluded. The threshold $1.6$ is an empirical regularity of these designs ($p/n$ between $0.025$ and $0.2$), not a derived rule. Near the boundary ($\lambda=-1$, $R(\hat\delta_E)\ge1.6$) neither adjustment improved point estimation: the maximum likelihood estimator is biased upwards and its intervals undercover, the adjusted estimator often fails to exist and otherwise has a long lower tail, and the version based on the observed information is also classified as nonexistent in some data sets and, for $n=200$, has a larger root mean squared error than maximum likelihood (Section~\ref{app:obs-adj}). There, the profile interval based on $\ell_A$, reported as one-sided when it is unbounded to the left, summarized the information about $\lambda$ more faithfully than the point estimates considered.

\paragraph{Study C.} Tables~\ref{tab:simC-full} and \ref{tab:simC-het} report the root mean squared error of the estimated conditional quantiles and support five conclusions.
\begin{enumerate}[label=(\roman*)]
\item Under correct specification, the single UTPN log-log fit is the most accurate method at $\tau\in\{0.1,0.5\}$, and at $\tau=0.9$ its error exceeds that of the separate UTPN logit fits by $0.01$. The largest gains over LQR are at $\tau=0.9$, where the error of LQR is $2.5$ to $2.7$ times larger, consistent with the large efficiencies at $\tau=0.9$ in Table~\ref{tab:are}, whose square roots for $\lambda=0.75$ are $1.5$ for the quantile at the mean covariate and $4.7$ for the slopes.
\item Under link misspecification, the data come from a UTPN model with a linear logit predictor for the median. At the median the UTPN logit fit is correctly specified, and with $n=300$ its error is $1.83$, against $2.53$ for the log-log fit, which is close to LQR of $\logit(y)$ ($2.60$). At $\tau=0.1$ and $0.9$ the errors of the log-log fit are also larger than those of the separate logit fits, by $5\%$ to $14\%$, although by Proposition~\ref{prop:incompat} the generating law, whose median varies along a segment, is not in the logit models anchored at those levels: a model can predict one quantile well without containing the conditional law. At $\tau=0.9$ both UTPN fits have about half the error of LQR.
\item Under distributional misspecification the picture changes. With Kumaraswamy data, both UTPN fits estimate the $0.9$-quantile with an error $6.1$ to $8.4$ times that of the Kumaraswamy model and $3.3$ to $6.9$ times that of LQR. With beta data, the UTPN fits are the most accurate at $\tau=0.1$, but their errors at $\tau=0.9$ are $1.7$ to $3.2$ times those of LQR. The Kumaraswamy model, in turn, performs poorly with data from either UTPN model and with beta data at $\tau=0.1$. No parametric model dominates, and LQR is a safe, if less efficient, benchmark.
\item With $5\%$ contamination near zero, all three parametric methods are strongly affected in the lower and central quantiles. At $\tau=0.1$ the error of the UTPN fits is about $24$ for both sample sizes, against $7.6$ to $7.9$ for LQR with $n=100$ and $5.5$ to $5.8$ with $n=300$, so the error does not decrease with $n$; at $\tau=0.5$ it is two to three times that of LQR. At $\tau=0.9$ the UTPN fits are more accurate than LQR with $n=100$ ($2.62$ against $3.92$) and slightly less accurate with $n=300$ ($2.46$ against $2.17$). The contaminated values are large on the scale of $z=-\log y$ and push $R(\hat\delta_E)$ above two in every replicate, to between $2.03$ and $5.51$ with $n=100$ and between $3.29$ and $4.87$ with $n=300$, so that the sufficient condition of Theorem~\ref{thm:exist-reg}(iii) fails and the boundary fit is a strict local maximizer of the likelihood (Theorem~\ref{thm:local}(i)); nonexistence of the maximum likelihood estimator is indicated numerically in all replicates, and the errors reported for the UTPN log-log model under contamination are those of the boundary fit (Section~\ref{sec:sim-design}).
\item With quantile-varying effects (model (6), Table~\ref{tab:simC-het}), imposing common slopes has a cost that grows with $k$ and is largest at $\tau=0.9$, where the slope at $x=0$ departs most from $-0.40$. Since for $k\neq0$ the conditional quantiles are not linear in $x$ on the log-log scale, LQR of $\loglog(y)$ also approximates them, by a function linear in $x$ at each level, so that the comparison is between two approximations, one restricted to common slopes and one not. For $k=0$ the errors are close to those of model (1) in Table~\ref{tab:simC-full}, which are based on different replicates. For $k=0.1$, where the log-log slopes at $x=0$ are $-0.48$ and $-0.26$ at $\tau=0.1$ and $0.9$, the UTPN log-log fit is more accurate than both LQR fits at all three levels with $n=100$, and with $n=300$ its error exceeds that of LQR of $\loglog(y)$ only at $\tau=0.9$, by $9\%$ ($2.27$ against $2.09$). For $k=0.2$, with slopes at $x=0$ of $-0.56$ and $-0.11$, its error at $\tau=0.9$ is $1.2$ times that of LQR of $\loglog(y)$ with $n=100$ and $2.1$ times with $n=300$ ($4.15$ against $1.98$), and at $\tau=0.5$ with $n=300$ it is $1.5$ times ($3.68$ against $2.42$); this error hardly decreases with $n$ ($4.38$ and $4.15$ at $\tau=0.9$), which indicates that it is dominated by bias. At $\tau=0.1$ the UTPN log-log fit remains the most accurate method for every $k$. The separate UTPN logit fits, whose coefficients vary with $\tau$, do not remove the cost: their errors for $k=0.2$ and $n=300$ are $3.17$, $3.13$ and $3.99$, against $2.23$, $2.42$ and $1.98$ for LQR of $\loglog(y)$, because each fit still imposes the UTPN shape and the logit link.
\end{enumerate}
The gains of Proposition~\ref{prop:are} therefore depend on correct specification: parametric quantile regression for bounded data, with any of the models considered, is not robust to distributional misspecification or to contamination, and in the location-scale designs considered here the advantage of the single coherent fit over LQR diminished as the quantile-specific slopes on the log-log scale varied more with $\tau$; since model (6) mixes varying slopes with curvature in $x$, this is an observation about these designs rather than a selection rule. In practice the parametric fit should be accompanied by diagnostics, as in Section~\ref{sec:application}, and compared with LQR.

\subsection{Comparison with penalties that guarantee existence}\label{app:jeffreys}

The second part of Study~B uses the design of Section~\ref{sec:sim-design}, $p\in\{5,10\}$, $\rho=0$, $\lambda\in\{-1,0.75,3\}$, $n\in\{50,100,200\}$ and $300$ new replicates per setting, with covariates drawn anew. On each data set the profile log-likelihood $\ell^*(\lambda)$ was computed on a grid of $205$ values of $\lambda$ in $[-400,40]$, with step $0.25$ on $[-20,10]$, each by Newton's method in $\gamma$ from two starting values, and the penalized criteria $\ell^*(\lambda)+P(\lambda)$ were maximized by refining the best grid value. The functions $\log a$ and $\log(av-\mu_1^2)$ were tabulated with $80$-digit arithmetic and interpolated by cubic splines. Existence of $\hat\lambda$ and $\hat\lambda_A$ was classified as in Section~\ref{sec:sim-design}; nonexistence of the maximum likelihood estimator was indicated numerically in $4$, $3$, $2$ and $1$ replicates (for $p=5$, $n=50,100$ and $p=10$, $n=50,100$, all with $\lambda=-1$), and nonexistence of $\hat\lambda_A$ in $34$, $13$, $106$, $16$ and $4$ replicates with $\lambda=-1$ ($p=5$, $n=50,100$; $p=10$, $n=50,100,200$) and in $1$ replicate with $p=10$, $\lambda=0.75$, $n=50$, in line with Table~\ref{tab:adjusted}. No maximizer of a penalized criterion was at the end of the grid. Wald intervals use the expected information at the estimate.

\begin{table}[!htbp]
\centering
\caption{Study B, second part ($300$ independent replicates per setting): median bias and median absolute error (MdAE) of the maximum likelihood estimator (ML, $-\infty$ for a boundary fit), the adjusted estimator ($\ell_A$, $-\infty$ when nonexistence is indicated numerically), and the shape components of the maximizers of $\ell+P_J$ ($P_J$, Jeffreys penalty) and $\ell+P_{AJ}$ ($P_{AJ}$).}
\label{tab:jeffreys}
\small
\begin{tabular}{rrrrrrrrrrr}
\hline
$p$ & $\lambda$ & $n$ & \multicolumn{4}{c}{Median bias} & \multicolumn{4}{c}{MdAE} \\
 & & & ML & $\ell_A$ & $P_J$ & $P_{AJ}$ & ML & $\ell_A$ & $P_J$ & $P_{AJ}$ \\
\hline
5 & $-$1.00 & 50 & 0.89 & 0.16 & 1.49 & 0.83 & 1.01 & 0.98 & 1.49 & 0.84 \\
5 & $-$1.00 & 100 & 0.52 & 0.13 & 0.99 & 0.54 & 0.71 & 0.72 & 0.99 & 0.63 \\
5 & $-$1.00 & 200 & 0.28 & 0.07 & 0.60 & 0.32 & 0.45 & 0.45 & 0.61 & 0.40 \\
5 & 0.75 & 50 & 0.31 & 0.06 & 0.59 & 0.19 & 0.38 & 0.34 & 0.59 & 0.32 \\
5 & 0.75 & 100 & 0.17 & 0.04 & 0.33 & 0.11 & 0.25 & 0.23 & 0.34 & 0.23 \\
5 & 0.75 & 200 & 0.09 & 0.02 & 0.18 & 0.06 & 0.18 & 0.15 & 0.20 & 0.17 \\
5 & 3.00 & 50 & 0.26 & 0.09 & 0.43 & 0.10 & 0.31 & 0.24 & 0.43 & 0.24 \\
5 & 3.00 & 100 & 0.11 & 0.03 & 0.19 & 0.03 & 0.19 & 0.17 & 0.22 & 0.18 \\
5 & 3.00 & 200 & 0.06 & 0.02 & 0.10 & 0.02 & 0.11 & 0.11 & 0.13 & 0.11 \\
10 & $-$1.00 & 50 & 1.42 & 0.03 & 2.05 & 0.89 & 1.48 & 1.26 & 2.05 & 0.94 \\
10 & $-$1.00 & 100 & 0.84 & 0.08 & 1.37 & 0.56 & 0.88 & 0.82 & 1.37 & 0.61 \\
10 & $-$1.00 & 200 & 0.50 & 0.11 & 0.89 & 0.36 & 0.58 & 0.45 & 0.89 & 0.47 \\
10 & 0.75 & 50 & 0.52 & $-$0.01 & 0.92 & 0.15 & 0.53 & 0.38 & 0.92 & 0.35 \\
10 & 0.75 & 100 & 0.26 & 0.00 & 0.51 & 0.08 & 0.30 & 0.23 & 0.51 & 0.23 \\
10 & 0.75 & 200 & 0.15 & 0.02 & 0.29 & 0.06 & 0.19 & 0.16 & 0.30 & 0.16 \\
10 & 3.00 & 50 & 0.45 & 0.07 & 0.79 & 0.09 & 0.45 & 0.27 & 0.79 & 0.27 \\
10 & 3.00 & 100 & 0.18 & 0.01 & 0.35 & 0.02 & 0.23 & 0.19 & 0.35 & 0.18 \\
10 & 3.00 & 200 & 0.11 & 0.03 & 0.19 & 0.03 & 0.17 & 0.13 & 0.21 & 0.13 \\
\hline
\end{tabular}
\end{table}

\begin{table}[!htbp]
\centering
\caption{Study B, second part: root mean squared error (RMSE; $\infty$ when some estimate is $-\infty$) and coverage of nominal $95\%$ Wald intervals based on the expected information at the estimate, for the estimators of Table~\ref{tab:jeffreys}. A boundary fit counts as non-covering.}
\label{tab:jeffreys2}
\small
\begin{tabular}{rrrrrrrrrrr}
\hline
$p$ & $\lambda$ & $n$ & \multicolumn{4}{c}{RMSE} & \multicolumn{4}{c}{Wald coverage} \\
 & & & ML & $\ell_A$ & $P_J$ & $P_{AJ}$ & ML & $\ell_A$ & $P_J$ & $P_{AJ}$ \\
\hline
5 & $-$1.00 & 50 & $\infty$ & $\infty$ & 1.50 & 0.97 & 0.66 & 0.77 & 0.27 & 0.74 \\
5 & $-$1.00 & 100 & $\infty$ & $\infty$ & 1.05 & 0.76 & 0.75 & 0.83 & 0.47 & 0.78 \\
5 & $-$1.00 & 200 & 0.64 & 0.87 & 0.70 & 0.54 & 0.84 & 0.91 & 0.65 & 0.85 \\
5 & 0.75 & 50 & 0.50 & 0.50 & 0.68 & 0.44 & 0.82 & 0.94 & 0.59 & 0.91 \\
5 & 0.75 & 100 & 0.32 & 0.31 & 0.40 & 0.30 & 0.92 & 0.97 & 0.76 & 0.97 \\
5 & 0.75 & 200 & 0.23 & 0.22 & 0.26 & 0.22 & 0.95 & 0.97 & 0.87 & 0.96 \\
5 & 3.00 & 50 & 0.46 & 0.38 & 0.59 & 0.37 & 0.92 & 0.95 & 0.83 & 0.95 \\
5 & 3.00 & 100 & 0.30 & 0.27 & 0.35 & 0.27 & 0.91 & 0.94 & 0.86 & 0.95 \\
5 & 3.00 & 200 & 0.17 & 0.16 & 0.19 & 0.16 & 0.95 & 0.97 & 0.92 & 0.97 \\
10 & $-$1.00 & 50 & $\infty$ & $\infty$ & 2.04 & 1.03 & 0.35 & 0.50 & 0.02 & 0.70 \\
10 & $-$1.00 & 100 & $\infty$ & $\infty$ & 1.40 & 0.78 & 0.58 & 0.81 & 0.17 & 0.74 \\
10 & $-$1.00 & 200 & 0.82 & $\infty$ & 0.92 & 0.60 & 0.73 & 0.89 & 0.36 & 0.83 \\
10 & 0.75 & 50 & 0.66 & $\infty$ & 0.99 & 0.50 & 0.65 & 0.91 & 0.25 & 0.89 \\
10 & 0.75 & 100 & 0.40 & 0.38 & 0.57 & 0.34 & 0.81 & 0.94 & 0.49 & 0.92 \\
10 & 0.75 & 200 & 0.26 & 0.25 & 0.34 & 0.24 & 0.88 & 0.94 & 0.71 & 0.93 \\
10 & 3.00 & 50 & 0.67 & 0.44 & 0.96 & 0.44 & 0.80 & 0.92 & 0.51 & 0.92 \\
10 & 3.00 & 100 & 0.33 & 0.26 & 0.46 & 0.26 & 0.88 & 0.94 & 0.71 & 0.94 \\
10 & 3.00 & 200 & 0.24 & 0.20 & 0.29 & 0.20 & 0.89 & 0.92 & 0.81 & 0.92 \\
\hline
\end{tabular}
\end{table}

\subsection{Details of Example~\ref{ex:counter}}\label{app:counter-detail}

The UTPN log-likelihood has an interior local maximizer with $\hat\lambda=-6.95$, whose log-likelihood exceeds $\ell_E(\hat\delta_E)$ by $0.0039$, so the maximum likelihood estimator exists by Theorem~\ref{thm:exist-reg}(iv). The gradient there is below $10^{-6}$ in absolute value and the Hessian is negative definite, but the maximum is very flat: the smallest eigenvalue of the observed information in the parameterization $(\delta,\log\sigma,\lambda)$ is $0.0017$, in a direction close to that of $\lambda$. Since $\Delta>0$, the boundary fit is also a strict local maximizer (Theorem~\ref{thm:local}(i)): evaluated on a grid of values of $\lambda$, the profile log-likelihood in $\lambda$ exceeds $\ell_E(\hat\delta_E)$ only between $\lambda\approx-16.30$ and $\lambda\approx-5.54$, and approaches $\ell_E(\hat\delta_E)$ from below as $\lambda\to-\infty$. After rescaling so that $m_1(\hat\delta_E)=1$, the interior maximizer has $\eta_1=-0.0096$. Without its cubic remainder and the term $2\Delta\eta_1\nabla m_1^\T u$, the expansion \eqref{eq:P-expansion} in Section~\ref{sec:S-reg}, maximized over $u$, equals $n\{\Delta\eta_1+2(\Gamma-1)\eta_1^2\}$, which is negative for $-\Delta/\{2(\Gamma-1)\}<\eta_1<0$ and positive for $\eta_1<-\Delta/\{2(\Gamma-1)\}=-0.0015$; the interior maximizer lies in the second range.

\subsection{Monte Carlo checks of the asymptotic variances}\label{app:asy-checks}

With one centered standard normal covariate, $\gamma=(-0.5,0.4)^\T$, $\lambda=0.75$, $n=500$ and $400$ replicates, the ratio of the Monte Carlo variances of the LQR and maximum likelihood estimators of the slope was $2.63$ at $\tau=0.5$ and $23.8$ at $\tau=0.9$, against the asymptotic values $\mathrm{ARE}_\delta=2.70$ and $22.4$ of Table~\ref{tab:are}. With one centered normal and one centered binary covariate, $\gamma=(-0.5,0.4,-0.3)^\T$, $n=200$ and $400$ replicates, the Monte Carlo standard deviation of $\hat\lambda$ was $0.23$ and $0.17$ for $\lambda=0.75$ and $3$, against the asymptotic values $0.22$ and $0.17$ (Remark~\ref{rem:singular}); for $\lambda=-1$ it was $0.84$ against $0.64$, after excluding one replicate with $R(\hat\delta_E)=2.05$ in which nonexistence of the maximum likelihood estimator is indicated numerically (Section~\ref{app:sim-procedure}); in all other replicates $R(\hat\delta_E)<2$; at this sample size the asymptotic value is not yet accurate for $\lambda=-1$.

\subsection{Adjustment with the observed information}\label{app:obs-adj}

Table~\ref{tab:obs-adj} compares three estimators of $\lambda$: maximum likelihood, the maximizer of the adjusted likelihood \eqref{eq:adjusted}, and the maximizer of the adjusted profile log-likelihood of \citet{CoxReid1987} computed with the observed information, $\ell(\alpha,\hat\delta_\varphi,\lambda)-\tfrac12\log\det j_{\delta\delta}(\alpha,\hat\delta_\varphi,\lambda)$ (Proposition~\ref{prop:bias}(iii)), where $\hat\delta_\varphi$ maximizes $\ell$ for fixed $\varphi=(\alpha,\lambda)$. The latter was maximized over $\varphi$ with the Nelder--Mead algorithm, the slopes being re-estimated at each evaluation, and was treated as undefined wherever $j_{\delta\delta}$ was not positive definite. The data sets are those of Study~B with $p=10$ and $\rho=0$, and the three estimators were computed on the same data sets, so that the maximum likelihood and adjusted columns reproduce Table~\ref{tab:adjusted-cond}. The existence of the first two estimators is classified as in Section~\ref{sec:sim-design}. For the third, the limit of the objective at the boundary is not available in closed form, and it is classified as nonexistent when the optimizer returned $\hat\lambda<-20$ or the objective was undefined at the returned point; this happened in $15$, $5$ and $3$ replicates for $\lambda=-1$ and $n=50$, $100$, $200$, and never for $\lambda\in\{0.75,3\}$. In each of these replicates nonexistence of the adjusted estimator \eqref{eq:adjusted} is also indicated, so the replicates retained by all three fitting procedures are those of Table~\ref{tab:adjusted-cond}. For $\lambda\in\{0.75,3\}$ the two adjusted estimators have bias at most $0.06$ in absolute value and the same root mean squared error to two decimals, except for $\lambda=0.75$, $n=50$, where it is $0.51$ for the version with the observed information and $0.57$ for the adjusted estimator; both remove most of the bias of the maximum likelihood estimator. For $\lambda=-1$ the version with the observed information has the smaller root mean squared error of the two adjusted estimators in all three settings, but its bias at $n=50$ is $0.81$, against $0.40$, and at $n=200$ its root mean squared error exceeds that of the maximum likelihood estimator ($0.96$ against $0.67$).

\begin{table}[!htbp]
\centering
\small
\caption{Bias and root mean squared error (RMSE) of three estimators of $\lambda$, data sets of Study~B with $p=10$, $\rho=0$, $300$ replicates: maximum likelihood (ML), adjusted likelihood \eqref{eq:adjusted} with the expected information (Adj.\ exp.), and Cox--Reid adjusted profile likelihood with the observed information (Adj.\ obs.). Retained: replicates retained by all three fitting procedures (see text).}
\label{tab:obs-adj}
\begin{tabular}{rr r ccc ccc}
\toprule
 & & & \multicolumn{3}{c}{Bias} & \multicolumn{3}{c}{RMSE}\\
\cmidrule(lr){4-6}\cmidrule(lr){7-9}
$\lambda$ & $n$ & Retained & ML & Adj.\ exp. & Adj.\ obs. & ML & Adj.\ exp. & Adj.\ obs.\\
\midrule
$-1$ & 50 & 213 & 1.66 & 0.40 & 0.81 & 1.70 & 1.11 & 1.01 \\
$-1$ & 100 & 286 & 0.83 & $-0.31$ & 0.04 & 0.97 & 1.72 & 0.93 \\
$-1$ & 200 & 295 & 0.40 & $-0.16$ & $-0.10$ & 0.67 & 1.17 & 0.96 \\
$0.75$ & 50 & 297 & 0.55 & $-0.02$ & 0.03 & 0.67 & 0.57 & 0.51 \\
$0.75$ & 100 & 300 & 0.26 & $-0.02$ & 0.00 & 0.38 & 0.33 & 0.33 \\
$0.75$ & 200 & 300 & 0.13 & $-0.01$ & 0.00 & 0.26 & 0.24 & 0.24 \\
$3$ & 50 & 300 & 0.41 & 0.04 & 0.06 & 0.58 & 0.39 & 0.39 \\
$3$ & 100 & 300 & 0.19 & 0.01 & 0.03 & 0.32 & 0.25 & 0.25 \\
$3$ & 200 & 300 & 0.09 & 0.01 & 0.02 & 0.21 & 0.19 & 0.19 \\
\bottomrule
\end{tabular}
\end{table}

\subsection{Coverage of the delta-method intervals}\label{app:deltacov}

To assess the intervals of Proposition~\ref{prop:delta}, we generated data from the UTPN log-log model with one centered standard normal covariate, drawn once per setting, $\gamma=(-1,0.5)^\T$ as in Study A with $p=1$, $\lambda\in\{-1,0.75,3\}$, $n\in\{50,200\}$ and $500$ replicates per setting. Intervals for $Q_\tau(x)$, $\tau\in\{0.1,0.5,0.9\}$, were computed on the scale of $\zeta_\tau(x)=\log\{-\log Q_\tau(x)\}$ in \eqref{eq:zeta} at the mean and at the 95th percentile of the covariate, with the expected information evaluated at the estimate. Table~\ref{tab:deltacov} shows that the empirical coverage of the nominal $95\%$ intervals ranges from $0.90$ to $0.95$ for $n=50$ and from $0.93$ to $0.96$ for $n=200$. Estimates were computed and refined, and existence was classified hierarchically, as in Section~\ref{sec:sim-design}. In all replicates but $15$, $R(\hat\delta_E)<2$ and the estimator exists by Theorem~\ref{thm:exist-reg}(iii); in each of these $15$, $R(\hat\delta_E)\ge2$ and neither the optimizer nor the profile grid found a point whose log-likelihood exceeds $\ell_E(\hat\delta_E)$ by more than $10^{-6}$, so that nonexistence is indicated numerically. These replicates were excluded: $14$ for $\lambda=-1$ and $n=50$, one for $\lambda=-1$ and $n=200$, and none in the other settings.

\begin{table}[!htbp]
\centering
\caption{Empirical coverage of nominal $95\%$ delta-method intervals for $Q_\tau(x)$ (Proposition~\ref{prop:delta}), UTPN log-log model with one centered standard normal covariate, $\gamma=(-1,0.5)^\T$, $500$ replicates, at the mean ($\bar x$) and at the 95th percentile ($x_{95}$) of the covariate. Replicates in which nonexistence of the maximum likelihood estimator is indicated numerically are excluded: $14$ for $\lambda=-1$, $n=50$ and one for $\lambda=-1$, $n=200$.}
\label{tab:deltacov}
\begin{tabular}{cc cc cc cc}
\toprule
 & & \multicolumn{2}{c}{$\tau=0.1$} & \multicolumn{2}{c}{$\tau=0.5$} & \multicolumn{2}{c}{$\tau=0.9$}\\
\cmidrule(lr){3-4}\cmidrule(lr){5-6}\cmidrule(lr){7-8}
$\lambda$ & $n$ & $\bar x$ & $x_{95}$ & $\bar x$ & $x_{95}$ & $\bar x$ & $x_{95}$\\
\midrule
$-1$ & 50 & 0.92 & 0.90 & 0.94 & 0.92 & 0.95 & 0.93\\
     & 200 & 0.93 & 0.96 & 0.95 & 0.95 & 0.95 & 0.95\\
$0.75$ & 50 & 0.93 & 0.94 & 0.95 & 0.94 & 0.95 & 0.93\\
     & 200 & 0.93 & 0.95 & 0.93 & 0.94 & 0.93 & 0.94\\
$3$ & 50 & 0.93 & 0.94 & 0.95 & 0.94 & 0.91 & 0.93\\
     & 200 & 0.94 & 0.95 & 0.93 & 0.96 & 0.94 & 0.96\\
\bottomrule
\end{tabular}
\end{table}

\subsection{Study A with correlated covariates}\label{app:simA-rho}

Table~\ref{tab:simA-rho} reports Study A for exchangeable correlation $\rho=0.8$ among the latent covariates, in the format of Table~\ref{tab:simA}. Compared with $\rho=0$, the root mean squared error of the slopes is larger, in line with the asymptotic values, while the coverage of the slope intervals and the behavior of $\hat\lambda$ change little. The setting $p=10$, $\lambda=-1$, $n=50$ is the only one with a non-negligible slope bias.

\begin{table}[!htbp]
\centering
\small
\caption{Study A, $\rho=0.8$, $n\in\{50,200,500\}$, $500$ replicates. Columns as in Table~\ref{tab:simA}: slopes (average absolute bias, RMSE with asymptotic RMSE in parentheses, Wald coverage) and $\lambda$ (bias, median bias, RMSE, Wald coverage). Replicates in which nonexistence of the maximum likelihood estimator is indicated numerically are excluded.}
\label{tab:simA-rho}
\begin{tabular}{rrr ccc cccc}
\toprule
$\lambda$ & $p$ & $n$ & \multicolumn{3}{c}{Slopes} & \multicolumn{4}{c}{$\lambda$}\\
\cmidrule(lr){4-6}\cmidrule(lr){7-10}
 & & & Abs.\ bias & RMSE (asympt.) & Cov. & Bias & Med.\ bias & RMSE & Cov.\\
\midrule
$-1$ & 5 & 50 & 0.017 & 0.318 (0.286) & 0.87 & 0.74 & 0.94 & 1.28 & 0.64 \\
 & 5 & 200 & 0.003 & 0.137 (0.134) & 0.94 & 0.19 & 0.28 & 0.65 & 0.85 \\
 & 5 & 500 & 0.003 & 0.086 (0.085) & 0.94 & 0.09 & 0.18 & 0.45 & 0.89 \\
 & 10 & 50 & 0.082 & 0.525 (0.401) & 0.80 & 1.18 & 1.35 & 1.51 & 0.39 \\
 & 10 & 200 & 0.004 & 0.154 (0.148) & 0.92 & 0.40 & 0.47 & 0.68 & 0.75 \\
 & 10 & 500 & 0.003 & 0.096 (0.094) & 0.94 & 0.18 & 0.24 & 0.43 & 0.85 \\
$0.75$ & 5 & 50 & 0.014 & 0.237 (0.208) & 0.88 & 0.27 & 0.28 & 0.49 & 0.85 \\
 & 5 & 200 & 0.007 & 0.102 (0.098) & 0.94 & 0.07 & 0.08 & 0.23 & 0.92 \\
 & 5 & 500 & 0.003 & 0.061 (0.061) & 0.94 & 0.03 & 0.03 & 0.15 & 0.93 \\
 & 10 & 50 & 0.013 & 0.271 (0.222) & 0.84 & 0.52 & 0.54 & 0.65 & 0.68 \\
 & 10 & 200 & 0.004 & 0.116 (0.109) & 0.92 & 0.13 & 0.13 & 0.25 & 0.86 \\
 & 10 & 500 & 0.003 & 0.071 (0.068) & 0.94 & 0.05 & 0.06 & 0.15 & 0.92 \\
$3$ & 5 & 50 & 0.002 & 0.127 (0.123) & 0.92 & 0.24 & 0.18 & 0.48 & 0.90 \\
 & 5 & 200 & 0.001 & 0.053 (0.052) & 0.94 & 0.05 & 0.05 & 0.19 & 0.94 \\
 & 5 & 500 & 0.001 & 0.031 (0.030) & 0.94 & 0.02 & 0.02 & 0.11 & 0.95 \\
 & 10 & 50 & 0.008 & 0.163 (0.142) & 0.88 & 0.44 & 0.41 & 0.62 & 0.81 \\
 & 10 & 200 & 0.002 & 0.057 (0.055) & 0.93 & 0.09 & 0.09 & 0.21 & 0.91 \\
 & 10 & 500 & 0.001 & 0.035 (0.035) & 0.94 & 0.04 & 0.04 & 0.11 & 0.94 \\
\bottomrule
\end{tabular}
\end{table}

\subsection{Study B conditional on existence}\label{app:adjusted-cond}

Table~\ref{tab:adjusted-cond} summarizes the maximum likelihood and the adjusted estimators themselves, without a reporting rule, over the replicates of Study B in which both are classified as existing (Section~\ref{sec:sim-design}). Because the penalty favors the boundary, the retained replicates are those with larger values of $\hat\lambda$ when $\lambda=-1$: for $p=10$ and $n=50$, the bias of the maximum likelihood estimator is $1.66$ on the $213$ retained replicates against $1.36$ on all $300$ (Table~\ref{tab:adjusted}), and its Wald coverage $0.04$ against $0.28$. On the retained replicates with $\lambda=-1$, the adjusted estimator itself has median bias between $0.02$ and $0.60$ and profile coverage between $0.93$ and $0.98$, but its root mean squared error exceeds that of the maximum likelihood estimator in five of the six settings, and its mean bias is below its median bias in all six. For the maximum likelihood estimator, the hierarchical classification gives existence by Theorem~\ref{thm:exist-reg}(iii) in all $5400$ data sets of Study B except five, with $R(\hat\delta_E)\ge2$, in which neither the optimizer nor the profile grid found a point above $\ell_E(\hat\delta_E)+10^{-6}$ and nonexistence is indicated numerically. For the adjusted estimator, nonexistence is indicated numerically in $153$ data sets, in $148$ of which $R(\hat\delta_E)<2$; in all of them the profile of $\ell_A$ on the grid of Section~\ref{sec:sim-design} stays below $\ell_E(\hat\delta_E)+10^{-6}$, the largest excess over $\ell_E(\hat\delta_E)$ among them being $2.2\times10^{-8}$, positive but below the tolerance. These data sets are classified by the tolerance rule of Section~\ref{sec:sim-design}; the sign of the true excess is not decided, and nonexistence is indicated numerically at that tolerance. The classification coincides with that by $\hat\lambda<-20$ in all $5400$ data sets for the maximum likelihood estimator, and in all but one for the adjusted estimator: with $p=10$, $\lambda=-1$, $n=50$ and $R(\hat\delta_E)=1.60$, the optimizer of $\ell_A$ stopped at $\hat\lambda_A=-8.7$ with $\ell_A$ $5.6\times10^{-5}$ below $\ell_E(\hat\delta_E)$. Comparisons with $\ell_E(\hat\delta_E)$ of the maxima of $\ell$ and $\ell_A$ under the bounds $\lambda\ge-20$ and $\lambda\ge-60$ (L-BFGS-B) gave the same classification in all data sets.

\begin{table}[!htbp]
\centering
\small
\caption{Study B, $\rho=0$, $300$ replicates, conditional on existence: maximum likelihood (ML) and adjusted likelihood \eqref{eq:adjusted} (Adj.) estimators of $\lambda$. Valid: number of replicates, out of $300$, in which both estimators are classified as existing (Section~\ref{sec:sim-design}); all other columns are computed on these replicates. Bias, median bias, root mean squared error (RMSE), and coverage of nominal $95\%$ Wald intervals (expected information at each estimate) and of profile intervals based on $\ell_A$.}
\label{tab:adjusted-cond}
\setlength{\tabcolsep}{4pt}
\setlength{\tabcolsep}{3pt}\footnotesize
\begin{tabular}{rrrr cc cc cc ccc}
\toprule
$p$ & $\lambda$ & $n$ & Valid & \multicolumn{2}{c}{Bias} & \multicolumn{2}{c}{Median bias} & \multicolumn{2}{c}{RMSE} & \multicolumn{3}{c}{Coverage}\\
\cmidrule(lr){5-6}\cmidrule(lr){7-8}\cmidrule(lr){9-10}\cmidrule(lr){11-13}
 & & & & ML & Adj. & ML & Adj. & ML & Adj. & Wald ML & Wald Adj. & Profile Adj.\\
\midrule
5 & $-1$ & 50 & 267 & 0.95 & $-0.08$ & 1.03 & 0.41 & 1.11 & 1.75 & 0.60 & 0.87 & 0.98 \\
5 & $-1$ & 100 & 291 & 0.41 & $-0.27$ & 0.51 & 0.11 & 0.83 & 1.74 & 0.76 & 0.87 & 0.97 \\
5 & $-1$ & 200 & 298 & 0.17 & $-0.13$ & 0.28 & 0.07 & 0.68 & 1.30 & 0.85 & 0.91 & 0.95 \\
5 & $0.75$ & 50 & 300 & 0.28 & $-0.01$ & 0.31 & 0.05 & 0.49 & 0.50 & 0.85 & 0.96 & 0.96 \\
5 & $0.75$ & 100 & 300 & 0.14 & 0.00 & 0.15 & 0.01 & 0.33 & 0.33 & 0.90 & 0.96 & 0.96 \\
5 & $0.75$ & 200 & 300 & 0.07 & 0.01 & 0.08 & 0.02 & 0.22 & 0.22 & 0.92 & 0.97 & 0.96 \\
5 & $3$ & 50 & 300 & 0.24 & 0.06 & 0.22 & 0.05 & 0.45 & 0.38 & 0.89 & 0.94 & 0.95 \\
5 & $3$ & 100 & 300 & 0.13 & 0.04 & 0.11 & 0.03 & 0.30 & 0.27 & 0.93 & 0.95 & 0.95 \\
5 & $3$ & 200 & 300 & 0.07 & 0.02 & 0.06 & 0.02 & 0.21 & 0.19 & 0.91 & 0.94 & 0.94 \\
\addlinespace
10 & $-1$ & 50 & 213 & 1.66 & 0.40 & 1.61 & 0.60 & 1.70 & 1.11 & 0.04 & 0.77 & 0.93 \\
10 & $-1$ & 100 & 286 & 0.83 & $-0.31$ & 0.85 & 0.13 & 0.97 & 1.72 & 0.56 & 0.86 & 0.97 \\
10 & $-1$ & 200 & 295 & 0.40 & $-0.16$ & 0.44 & 0.02 & 0.67 & 1.17 & 0.73 & 0.90 & 0.96 \\
10 & $0.75$ & 50 & 297 & 0.55 & $-0.02$ & 0.55 & 0.03 & 0.67 & 0.57 & 0.65 & 0.91 & 0.94 \\
10 & $0.75$ & 100 & 300 & 0.26 & $-0.02$ & 0.27 & 0.00 & 0.38 & 0.33 & 0.81 & 0.96 & 0.97 \\
10 & $0.75$ & 200 & 300 & 0.13 & $-0.01$ & 0.14 & 0.01 & 0.26 & 0.24 & 0.87 & 0.93 & 0.93 \\
10 & $3$ & 50 & 300 & 0.41 & 0.04 & 0.38 & 0.01 & 0.58 & 0.39 & 0.82 & 0.94 & 0.95 \\
10 & $3$ & 100 & 300 & 0.19 & 0.01 & 0.17 & 0.00 & 0.32 & 0.25 & 0.89 & 0.95 & 0.96 \\
10 & $3$ & 200 & 300 & 0.09 & 0.01 & 0.11 & 0.03 & 0.21 & 0.19 & 0.91 & 0.93 & 0.94 \\
\bottomrule
\end{tabular}
\end{table}

\subsection{Study B: the reporting rule for $R(\hat\delta_E)\ge1.6$}\label{app:rule-subset}

For the data sets with $R(\hat\delta_E)\ge1.6$ and $\lambda=-1$, the root mean squared errors of the adjusted rule and of maximum likelihood are finite in four settings: $0.99$ against $0.93$ for $p=10$, $n=50$ ($88$ data sets, in $87$ of which nonexistence of the adjusted estimator is indicated numerically and the rule reports the maximum likelihood estimate); $2.08$ against $0.79$ for $p=10$, $n=100$ ($185$ data sets); $1.26$ against $0.67$ for $p=10$, $n=200$ ($259$); and $1.39$ against $0.75$ for $p=5$, $n=200$ ($273$). For $p=10$, $n=50$, the adjusted rule is more accurate over all replicates ($1.06$ against $1.52$, Table~\ref{tab:adjusted}) because of the data sets with $R(\hat\delta_E)<1.6$.

\subsection{Likelihood-based intervals for the shape parameter}\label{app:profile-ml}

Table~\ref{tab:profile-ml} compares three nominal $95\%$ intervals for $\lambda$ based on the unadjusted likelihood: Wald intervals with the expected information of Proposition~\ref{prop:info}, Wald intervals with the observed information, and profile likelihood intervals obtained by inverting the likelihood ratio statistic with the $\chi^2_1$ quantile. The data sets are those of Study~B with $p=10$ and $\rho=0$, $300$ per setting; the maximum likelihood estimator exists in all of them. The two Wald intervals differ by at most $0.03$ in coverage. The profile intervals improve the coverage for $\lambda\in\{-1,0.75\}$ but remain below the nominal level in every setting, and for $\lambda=3$ the three coverages differ by at most $0.01$.

\begin{table}[!htbp]
\centering
\small
\caption{Coverage of nominal $95\%$ intervals for $\lambda$ based on the likelihood $\ell$: Wald intervals with the expected and with the observed information, and profile likelihood intervals. Data sets of Study~B with $p=10$, $\rho=0$, $300$ replicates; the maximum likelihood estimator exists in all replicates.}
\label{tab:profile-ml}
\begin{tabular}{rr ccc}
\toprule
$\lambda$ & $n$ & Wald (expected) & Wald (observed) & Profile\\
\midrule
$-1$ & 50 & 0.28 & 0.31 & 0.61 \\
$-1$ & 100 & 0.58 & 0.59 & 0.78 \\
$-1$ & 200 & 0.74 & 0.74 & 0.86 \\
$0.75$ & 50 & 0.66 & 0.66 & 0.75 \\
$0.75$ & 100 & 0.81 & 0.81 & 0.86 \\
$0.75$ & 200 & 0.87 & 0.88 & 0.89 \\
$3$ & 50 & 0.82 & 0.82 & 0.82 \\
$3$ & 100 & 0.89 & 0.89 & 0.88 \\
$3$ & 200 & 0.91 & 0.91 & 0.91 \\
\bottomrule
\end{tabular}
\end{table}

\subsection{Cross-validated coverage in the body fat data}\label{app:bodyfat-cvcov}

Table~\ref{tab:cvcov} gives the empirical coverage of the estimated conditional quantiles in the cross-validation of Section~\ref{sec:app-bodyfat}.

\begin{table}[!htbp]
\centering
\caption{Body fat data: cross-validated empirical coverage $\#\{y_i\le\hat Q_\tau(x_i)\}/n$, ten-fold cross-validation repeated five times; the nominal value is $\tau$. Columns as in Table~\ref{tab:cv}: UTPN-LL, UTPN log-log; UW, unit-Weibull; UGHN, unit-generalized half-normal; Kum., Kumaraswamy; LQR, linear quantile regression of $\logit(y)$.}
\label{tab:cvcov}
\begin{tabular}{lccccccc}
\toprule
$\tau$ & UTPN-LL & UTPN-logit & UTPN-logit & UW & UGHN & Kum. & LQR\\
    & single & single & separate & separate & separate & separate & \\
\midrule
0.10 & 0.097 & 0.102 & 0.104 & 0.096 & 0.091 & 0.093 & 0.103\\
0.25 & 0.213 & 0.214 & 0.214 & 0.186 & 0.170 & 0.204 & 0.256\\
0.50 & 0.478 & 0.475 & 0.475 & 0.462 & 0.458 & 0.538 & 0.493\\
0.75 & 0.730 & 0.734 & 0.734 & 0.765 & 0.797 & 0.785 & 0.746\\
0.90 & 0.921 & 0.918 & 0.920 & 0.966 & 0.987 & 0.917 & 0.891\\
\bottomrule
\end{tabular}
\end{table}

\end{document}